\pdfoutput=1
\documentclass[11pt]{article}
\usepackage[margin=1in]{geometry}
\usepackage[T1]{fontenc}
\usepackage{amsmath,amssymb,amsthm,mathtools,comment}
\usepackage{thmtools}
\usepackage[expansion=false]{microtype}
\usepackage{xcolor}
\usepackage{etoolbox}
\usepackage{tikz}
\usetikzlibrary{decorations.pathreplacing,calc,arrows.meta,positioning,fit,backgrounds,shapes.misc,shapes.geometric}
\usepackage{pgfplots}
\pgfplotsset{compat=1.17}
\usepackage{booktabs,array,multirow}
\usepackage[inline]{enumitem}
\usepackage[font=small]{caption}
\usepackage{hyperref}
\hypersetup{hypertexnames=false,colorlinks=true,linkcolor=blue!50!black,citecolor=blue!50!black,urlcolor=blue!50!black}
\usepackage[capitalise,noabbrev]{cleveref}

\crefname{fact}{Fact}{Facts}\Crefname{fact}{Fact}{Facts}
\crefname{claim}{Claim}{Claims}\Crefname{claim}{Claim}{Claims}
\crefname{conjecture}{Conjecture}{Conjectures}\Crefname{conjecture}{Conjecture}{Conjectures}
\crefname{hypothesis}{Hypothesis}{Hypotheses}\Crefname{hypothesis}{Hypothesis}{Hypotheses}
\crefname{problem}{Problem}{Problems}\Crefname{problem}{Problem}{Problems}

\Crefname{equation}{Eq.}{Eqs.}
\crefname{equation}{Eq.}{Eqs.}

\newtheorem{theorem}{Theorem}[section]
\newtheorem{lemma}[theorem]{Lemma}
\newtheorem{proposition}[theorem]{Proposition}
\newtheorem{corollary}[theorem]{Corollary}

\theoremstyle{definition}
\newtheorem{definition}[theorem]{Definition}

\theoremstyle{remark}
\newtheorem{remark}[theorem]{Remark}
\numberwithin{equation}{section}

\newcommand{\Z}{\mathbb{Z}}
\newcommand{\Q}{\mathbb{Q}}

\newcommand{\F}{\mathbb{F}}
\newcommand{\eps}{\varepsilon}
\newcommand{\OO}{\widetilde O}

\DeclareMathOperator{\nnz}{nnz}

\newcommand{\MM}{\textup{\textsf{MM}}}

\DeclareMathOperator{\polyop}{poly}
\DeclareMathOperator{\polylog}{polylog}
\makeatletter
\DeclareRobustCommand{\poly}{\@ifnextchar\log{\poly@log}{\polyop}}
\def\poly@log\log{\polylog}
\makeatother

\newcommand{\defn}[1]{\textbf{\emph{#1}}}

\newcommand{\T}{\mathsf T}

\newcommand{\Cstar}{C_{\star}}

\definecolor{inA}{RGB}{31,119,180}
\definecolor{inB}{RGB}{44,160,44}
\definecolor{acc}{RGB}{214,39,40}
\definecolor{warm}{RGB}{255,127,14}
\definecolor{soft}{RGB}{238,238,238}

\newcommand{\grp}[1]{\left(#1\right)}

\newcommand{\Nthin}{N_{\textup{thin}}}

\newcommand{\Dthin}{D_{\textup{thin}}}
\newcommand{\DSthin}{\mathcal{D}_{\textup{thin}}}

\newcommand{\PreProduct}{\mathcal{C}_{\textup{pre}}}

\newcommand{\Tenc}{T_{\textup{enc}}}

\newcommand{\Tprod}{P_{\textup{pre}}}

\newcommand{\Ppre}{\Tprod}
\newcommand{\Tbox}{T_{\textup{box}}}
\newcommand{\Pnew}{P_{\textup{new}}}
\newcommand{\Trel}{T_{\textup{rel}}}
\newcommand{\Tpre}{T_{\textup{pre}}}
\newcommand{\Tquery}{T_{\textup{query}}}
\newcommand{\Tquerynew}{T_{\textup{query}}^{\textup{new}}}

\newcommand{\Tprenew}{T_{\textup{pre}}^{\textup{new}} }

\newcommand{\scaleout}{\lambda_{\textup{out}}}
\newcommand{\scalein}{\lambda_{\textup{in}}}

\newcommand{\Cbox}{\mathcal{C}_{\textup{box}}}
\newcommand{\CnewA}{\mathcal{C}_{\textup{new}}^A}
\newcommand{\CnewB}{\mathcal{C}_{\textup{new}}^B}
\newcommand{\Crel}{\mathcal{C}_{\textup{rel}}}

\newcommand{\Ithin}{I_{\textup{thin}}}
\newcommand{\Jthin}{J_{\textup{thin}}}

\newcommand{\prodimp}{\beta_{\textup{pre}}}
\newcommand{\queryimp}{\beta_{\textup{query}}}
\newcommand{\dimimp}{\delta_{\textup{imp}}}
\newcommand{\scaledimimp}{\lambda_{\textup{imp}}}
\newcommand{\prodnewimp}{\gamma_{\textup{pre}}}
\newcommand{\querynewimp}{\gamma_{\textup{query}}}

\newcommand{\sub}{\subseteq}
\newcommand{\set}[1]{\left\{#1\right\}}

\newcommand{\Tbase}{T_{\textup{base}}}
\newcommand{\Trev}{T_{\textup{rev}}}
\newcommand{\outputset}{\mathcal{O}}
\newcommand{\bigoutput}{\mathfrak{o}}
\newcommand{\bigmid}{\boldsymbol{k}}
\newcommand{\bigproduct}{\mathfrak{p}}
\newcommand{\baseproducts}{P_{\textup{base}}}
\newcommand{\productset}{\mathcal{P}}
\newcommand{\privatemap}{\rho_{\textup{pri}}}
\newcommand{\iplength}{\textup{len}}
\newcommand{\avglogiplength}{\overline{\textup{len}}(\pi)}
\newcommand{\relproductset}{\mathcal{P}_{\textup{rel}}}

\newcommand{\baseleftvars}{\mathcal{I}}
\newcommand{\baserightvars}{\mathcal{J}}
\newcommand{\basemidvars}{\mathcal{K}}

\newcommand{\Tbig}{T_{\textup{big}}}

\newcommand{\wt}{\textup{wt}}

\newcommand{\threshold}{\eta_{\textup{pre}}}

\newcommand{\tO}{\widetilde O}
\DeclareMathOperator{\MinPlus}{MinPlus}
\DeclareMathOperator{\diam}{diam}
\DeclareMathOperator{\rad}{rad}
\DeclareMathOperator{\vol}{vol}

\makeatletter
\newcommand{\addperiod}[1]{#1\@addpunct{.}}
\newcommand\proofparagraph{\@startsection{paragraph}{5}{\z@}{\medskipamount}{-1em}{\normalfont\normalsize\bfseries\addperiod}}
\makeatother
\crefname{step}{step}{steps}\Crefname{step}{Step}{Steps}
\crefname{property}{Property}{Properties}\Crefname{property}{Property}{Properties}
\definecolor{BrickRed}{cmyk}{0,0.89,0.94,0.28}
\definecolor{ForestGreen}{cmyk}{0.91,0,0.88,0.12}

\newif\ifcomments\commentstrue

\title{Subquadratic Time Matrix Multiplication Data Structures Beyond the Dual Exponent, with Applications}
\author{Josh Alman\thanks{Columbia} \and Jakob Nogler\thanks{MIT} \and Virginia Vassilevska Williams\thanks{MIT}}
\date{\vspace{-2ex}}

\begin{document}
\pagenumbering{roman}
\maketitle
\thispagestyle{empty}
\pagestyle{empty}

\begin{abstract}
In the matrix multiplication data structure problem, we preprocess an $N\times D$ matrix $X$ and a $D\times N$ matrix $Y$, and then must answer queries $(i,j)$ by returning the corresponding entries $(XY)[i,j]$ of the matrix product. A solution is nontrivial if it has preprocessing time $O(N^{2-\varepsilon})$ and query time $O(D^{1-\varepsilon})$ for some constant $\varepsilon>0$.

Alman and Vassilevska Williams~\cite{AV26} recently gave the first nontrivial solution to this problem for $D<N^{0.1204}$, by extending a static algorithm discovered by Anthropic that was used to refute the 3SUM and APSP hypotheses. Subsequent work by Majdoddin~\cite{Maj26} extended this to $D<N^{0.172}$.
The exponent of $0.172$ is related to the \emph{dual exponent} of matrix multiplication $\alpha$, the largest real such that $N\times N^\alpha$ and $N^\alpha\times N$ matrices can be multiplied in $N^{2+o(1)}$ time: $0.172$ is the lower bound for $\alpha$ implied by using the approximate bilinear identity of Sch\"onhage~\cite{Cop82} that underlies the construction of \cite{Maj26}.
The current best known bound for the dual exponent is $\alpha\ge 0.5$~\cite{Uzn26,ABZ26}.

In this paper, we present a nontrivial matrix multiplication data structure whenever $D<N^{0.5012}$. Perhaps surprisingly, our exponent $0.5012$ is larger than the current best bound on $\alpha$ (i.e., we achieve subquadratic preprocessing time in a regime where even quadratic time for offline matrix multiplication remains open). 
Our data structure builds on prior work with two key new ideas. First, we give a generic reduction which improves the inner dimension of \emph{any} algebraic matrix multiplication data structure of a particular ``bilinear'' type, using \emph{any} bound on $\alpha$ (under a mild condition). Second, we design a new operation on approximate bilinear identities called enlargement, inspired by a construction of Coppersmith and Winograd~\cite{CW82}, which iteratively improves the identities underlying these data structures.

Via known and novel reductions, we use this new data structure to obtain new polynomial speedups over longstanding running times for a variety of algorithmic problems, including the following (throughout $\delta>0$ is a constant):
\begin{itemize}
\item The product of a dense $\sqrt n\times n$ matrix and an $n\times n$ matrix with $n^{3/2}$ nonzero entries in $O(n^{2-\delta})$ time.
\item Fully sparse Boolean matrix multiplication~\cite{AP09,ABFK24} in $O(m^{4/3-\delta})$ time, where $m$ is the total number of nonzero entries in the input and the output.
\item A randomized $5/3$-approximation of the girth of a graph~\cite{RV12} in $O(n^{2-\delta})$ time.
\item Maintaining the inverse of an $n\times n$ matrix $A$~\cite{San04,BNS19} with $O(n^{3/2-\delta})$ time to change an entry of $A$ and $O(n^{1/2-\delta})$ time to query an entry of $A^{-1}$.
\item The minimum witness product of Boolean $n\times n$ matrices~\cite{CKL07}, and all-pairs bottleneck paths in vertex-weighted graphs~\cite{SYZ07}, in $O(n^{5/2-\delta})$ time.
\item Distances and reachability from $\sqrt n$ sources, and approximations of the diameter, radius, and eccentricities~\cite{RV13,CGR16,BRSVW21}, in $O(n^{2-\delta})$ time for unweighted graphs with $n^{3/2}$ edges.
\end{itemize}

\end{abstract}

\newpage
\setcounter{tocdepth}{2}
\makeatletter\patchcmd{\l@section}{1.0em}{0.6em}{}{}\makeatother
{\small\tableofcontents}
\setcounter{tocdepth}{2}
\newpage
\pagestyle{plain}
\pagenumbering{arabic}

\section{Introduction}
\label{sec:intro}

One of the most successful ways to speed up algorithms is to invoke matrix multiplication.
This is because matrix multiplication admits surprisingly fast algorithms that significantly beat the brute-force cubic runtime implied by its definition.
In general, $n\times n$ matrices can be multiplied in $n^{\omega+o(1)}$ time, where $\omega\leq 9/4$ (see \cite{OpenAI26,ABZ26,Pas26,Shp26}, following a long line of work~\cite{Str69,Pan78,BCRL79,Sch81,Rom82,CW82,Str86,CW90,Sto10,Vas12,LeG14,AV21,DWZ23,VXXZ24,ADVXXZ25}), and there are also specialized bounds for rectangular matrices beyond the square case (\cite{Uzn26,ABZ26}, following~\cite{Cop82,LR83,Cop97,HP98,LeG12,LU18,VXXZ24,ADVXXZ25}).

A common drawback of fast matrix multiplication and other algebraic techniques, however, is their seeming inability to efficiently handle \emph{sparse} instances of problems.

For example, consider the task of detecting a triangle in an $n$-node graph.
This problem can be reduced to multiplying $n\times n$ matrices~\cite{IR78}, and thus can be solved in $n^{\omega+o(1)}$ time.
Intuitively, this approach seems good for dense graphs with $m = \Theta(n^2)$ edges, because if optimal matrix multiplication algorithms turn out to exist (so that $\omega = 2$), then this running time would be almost-linear in the input size, and hence be the ``right answer'' to the problem.

What if the graph is sparse, and has only $m\ll n^2$ edges?
In this case, the fastest known approaches take $m^{2\omega/(\omega+1) + o(1)}$ time~\cite{AYZ97}.
Even in a world where $\omega = 2$, this algorithm would take superlinear $\Omega(m^{4/3})$ time.
At a high level, this running time is a result of a meet-in-the-middle technique:
split the graph into a dense part, where fast matrix multiplication can be effectively used, and a sparse part, where brute-force search is employed.
The exponent $2\omega/(\omega+1)$ arises from trading off between these two approaches.

This type of issue, where matrix multiplication must be combined with brute force or other inefficient combinatorial routines, arises frequently in the literature whenever one attempts to employ algebraic techniques to solve sparse or weighted problems, for instance to detect small patterns in sparse graphs~\cite{KKM00,EG04,YZ04,VWWY15,DVV19}, to multiply sparse matrices~\cite{YZ05,AP09,ABFK24}, or to compute shortest paths in graphs with small weights~\cite{AGM97,SZ99,Zwi02}.
These combinations lead to slower algorithms than one might hope for, especially when comparing their time complexity with the best known running times on dense instances. Fine-grained complexity identified the core difficulty of many such problems, building a theory of ``intermediate'' problems and relating them to each other and to various dense problems such as All-Pairs Shortest Paths (APSP) and $3$SUM~\cite{LPV20,CVX22,CVX23,Pat10,KPP16,VW18,VX20a,Vas18}. A central problem that was identified as a bottleneck for many sparse problems~\cite{Pat10,KPP16,VX20a,CX24} is the all-edges version of triangle detection, All-Edges Sparse Triangle: given an $m$-edge graph, report for each edge whether it appears in a triangle.

Recently, the algorithm discovered by Anthropic and presented by Alman and Vassilevska Williams~\cite{AV26} introduced an extension of fast matrix multiplication that solves a ``lopsided'' version of All-Edges Sparse Triangle, and for certain problems can solve sparse instances purely algebraically, without recourse to brute force, largely avoiding the meet-in-the-middle approach.
Anthropic's result solves the \emph{masked product} problem: given two thin rectangular matrices $A$ and $B$, compute a selected set of entries of their product polynomially faster than computing the full product.

Alman and Vassilevska Williams~\cite{AV26} extended Anthropic's result to a fast matrix multiplication \emph{data structure} for the masked product that can efficiently compute each desired entry on demand.
Concretely, given input matrices $A$ and $B$ of dimensions $N\times D$ and $D\times N$ respectively, the data structure first preprocesses $A$ and $B$ in some time $\Tpre$, and then on query $(I,J)\in [N]^2$ returns the corresponding entry $(AB)[I,J]$ of the matrix product in some time $\Tquery$.
Let $\MM(a,b,c)$ be the time needed to multiply an $a\times b$ matrix with a $b\times c$ matrix.
For this data structure to be nontrivial, its preprocessing
\[\Tpre \ll \MM(N,D,N)\]
should be faster than the time needed to compute all entries of $AB$,
and it should answer queries
\[\Tquery \ll D\]
quicker than the time needed to find an entry of $AB$ by computing an inner product of $D$-dimensional row and column vectors (here $\ll$ means polynomially smaller).
The natural benchmark is to compute about $N^2/D$ entries: when $D$ is a small power of $N$, computing them as inner products and computing all of $AB$ both take about $N^2$ time, while a nontrivial data structure computes them in truly subquadratic total time (that is, in $O(N^{2-\gamma})$ time for a constant $\gamma>0$).
The construction of~\cite{AV26} achieves precisely these sorts of guarantees, for a certain range of parameters $N$ and $D$.

This matrix multiplication data structure has far-reaching consequences: in particular, it can be leveraged to disprove the longstanding 3SUM and APSP hypotheses~\cite[Theorem~2]{AV26}, refute the Hinted OMv conjectures~\cite[Theorem~4]{AV26} of van den Brand, Nanongkai, and Saranurak~\cite{BNS19} for thin inputs, and obtain faster algorithms for a plethora of other graph-theoretic and arithmetic problems.

Despite its many consequences, the data structure presented in~\cite{AV26} does suffer from one notable limitation: it is only capable of handling quite \emph{thin} matrix products.
In particular, the structure requires that its input matrices have inner dimension $D\le N^{0.1204}$ \cite[Theorem~24]{AV26}, much smaller than the outer dimension $N$.
Recent improvements to this data structure also suffer from a similar issue: Majdoddin~\cite{Maj26} replaced the identity used in~\cite{AV26} by a five-term identity attributed to Sch\"onhage~\cite{Cop82} to handle products with inner dimension up to $D\le N^{0.172}$, and Karingula and Lovett~\cite{KL26} gave a simpler construction based on another identity, again for thin products.

Increasing the range of allowable inner dimensions $D$ could potentially help improve the quantitative bounds for problems solved faster by~\cite{AV26}, like APSP and 3SUM. 
More importantly, it would enable faster algorithms for many other problems that prior work was not able to handle.

For example,~\cite{AV26} used their data structure to disprove the Hinted OMv conjectures, but only for relatively thin matrix products.
These conjectures were introduced by~\cite{BNS19} as hardness barriers for the problem of dynamically maintaining the inverse of a matrix, and in this context, they applied the conjectures to matrix products with inner dimension $D$ close to $\sqrt{N}$: if the conjectures hold for such products, then the known algorithms for dynamic matrix inverse are optimal.
Since the arguments of~\cite{AV26} only apply to inner dimension $D\le N^{0.1204} \ll \sqrt{N}$, they say nothing about these ``hard instances'' of dynamic matrix inverse.
If one could extend the reach of their data structure to $D=\sqrt{N}$, then the Hinted OMv conjectures would be refuted in this regime, and there would no longer be any ``barrier'' to obtaining faster algorithms for dynamic matrix inverse.

As another example, consider the version of All-Edges Sparse Triangle where one is given a tripartite graph with vertex set $X\sqcup Y\sqcup Z$ and $m$ edges, and is tasked with reporting for each edge $(x,z)\in X\times Z$ whether it participates in a triangle with some node in $Y$.
This is exactly a masked product: it amounts to computing the product of the $X\times Y$ and $Y\times Z$ adjacency matrices, at the positions of the edges between $X$ and $Z$.
Using their data structure,~\cite{AV26} obtained faster algorithms for this problem (in terms of $m$) in the regime where $|X| = |Z| = N$ and $|Y| = D$ for $D\le N^{0.1204}$, but they could say nothing new about instances where $D\gg N^{0.1204}$.
The data structure of Majdoddin~\cite{Maj26} extends this to slightly larger values of $D$, up to $D\le N^{0.172}$, but these values are still far from $D=\sqrt{N}$.
Instances with larger values of $D$ are relevant because Abboud, Bringmann, Fischer, and K\"unnemann~\cite[Theorem~1.3]{ABFK24} proved that solving All-Edges Sparse Triangle on instances with $N^{3/2}$ edges, $|X| = |Z| = N$, and $|Y| = \sqrt{N}$ (up to transposition, which preserves the complexity of bilinear algorithms; see \cref{sec:applications}) is equivalent to solving an important algebraic problem: Fully Sparse Matrix Multiplication.
This is an ``output-sensitive'' version of standard matrix multiplication, where we wish to compute the product of two matrices in time depending on $m$, the total number of nonzero entries in the two input matrices and in their product.
With the current bounds on rectangular matrix multiplication, the algorithm of~\cite{ABFK24} takes $m^{4/3+o(1)}$ time, which is also what~\cite{AYZ97} would give for sparse triangle detection if $\omega=2$; improving the exponent $4/3$ would refute their partially sparse all-edges triangle hypothesis~\cite[Hypothesis~1.9 and Theorem~1.10]{ABFK24}.
By their equivalence, data structures with $D\ll \sqrt{N}$ do not suffice here, while an efficient data structure for $D=\sqrt{N}$ would refute this hypothesis and break the $m^{4/3}$ barrier.

Achieving inner dimension $\sqrt{N}$ is also a natural goal for matrix multiplication data structures because it represents the largest products where we know how to solve the corresponding offline problem in optimal time.
Let $\omega(a,b,c)$ be the exponent of multiplying $n^a\times n^b$ by $n^b\times n^c$ matrices, so that 
\[\MM(n,n^s,n)=n^{\omega(1,s,1)+o(1)},\] 
and let $\alpha$ denote the dual exponent of matrix multiplication, defined to be the largest real such that $\MM(n,n^\alpha, n) = n^{2+o(1)}$, or equivalently $\omega(1,\alpha,1)=2$.
The current best bounds on rectangular matrix multiplication~\cite{Uzn26,ABZ26}, which build on the recent bound $\omega\le 9/4$~\cite{OpenAI26}, state that over fields of characteristic zero,
\begin{equation}
\label{intro:rect}
    \omega(1,s,1)\le 2\quad\text{for } s\le\tfrac12,\qquad\text{and}\qquad \omega(1,s,1)\le 1+s+\tfrac{1}{4s}\quad\text{for } s>\tfrac12,
\end{equation}
and in particular, they yield $\alpha \ge 1/2$.
Thus, we can multiply $N\times D$ and $D\times N$ matrices in almost-quadratic time when $D=\sqrt{N}$ (and this running time is essentially optimal, since the output matrix has $N^2$ entries), but when $D = N^{1/2+\delta}$ the fastest known algorithms are truly superquadratic, for any constant $\delta > 0$.

All of this motivates the question:

\begin{center}
    \textit{Can we design efficient data structures for multiplying $N\times D$ and $D\times N$ matrices when $D = \sqrt{N}$?}
\end{center}

In this paper, we resolve this question by demonstrating that not only can we get fast data structures in the regime where $D = \sqrt{N}$, we can do so even when $D = N^{1/2+\delta}$ for some small constant $\delta > 0$.
That is, we can preprocess $N\times D$ and $D\times N$ matrices with $D = N^{1/2+\delta}$ in \emph{truly subquadratic} $O(N^{2-\beta_{\textup{pre}}})$ time for some constant $\beta_{\textup{pre}} > 0$, and then answer queries to compute entries of their product in $O(N^{1/2-\beta_{\textup{query}}})$ time for some constant $\beta_{\textup{query}} > 0$.

A priori this seems quite surprising, since when $D = N^{1/2+\delta}$ we do not even know how to compute $N\times D$ and $D\times N$ matrix products in almost-\emph{quadratic} time in the offline setting.
In the same vein, our queries take polynomially less than $\sqrt N$ time, although computing a single entry of such a product from scratch requires reading $2D\gg\sqrt N$ input entries.

We state our main technical result in terms of the dual exponent~$\alpha$, defined as the largest constant for which $\omega(1,\alpha,1)=2$. The current bound (from~\eqref{intro:rect} above) is that $\alpha \geq 0.5$, but our data structure would directly use any future improvements as well. 
All data structures below are deterministic and allow adaptive queries.

\begin{theorem}[\cref{thm:together-alpha}]
    \label{thm:mmult-ds}
    For every constant $0<\alpha'<\alpha$, there is a constant $\beta>0$ with the following property.
    Let $N, D\ge 1$ be integers with $D\le N^{\alpha'}$.
    Let $A$ and $B$ be input $N\times D$ and $D\times N$ matrices respectively, over a field of characteristic zero.
    Then we can preprocess $A$ and $B$ in $O(N^{2-\beta})$ time, such that upon any query $(I,J)\in [N]^2$ we can compute the entry $(AB)[I,J]$ of the matrix product in $O(N^{\alpha'-\beta})$ time.
    In particular, any $N^{2-\alpha'}$ entries of $AB$ can be computed in $O(N^{2-\beta})$ time.

    Moreover, if $\omega(1,s,1)$ satisfies a mild smoothness condition at $s=\alpha$,\footnote{The condition is that $\omega(1,s,1)$ grows from $2$ with slope zero at $s=\alpha$, i.e., 
    \begin{equation}
    \label{intro:smooth}
        \omega(1,\alpha+x,1)\le 2+o(x)\quad\text{as } x\to 0^+.
    \end{equation}
    See \cref{sec:datastructures,sec:together} for details.}
    then there are constants $\delta,\gamma>0$ such that for all integers $N,D\ge1$ with $D\le N^{\alpha+\delta}$, we can preprocess $A$ and $B$ as above in $O(N^{2-\gamma})$ time, such that upon any query $(I,J)\in[N]^2$ we can compute $(AB)[I,J]$ in $O(N^{\alpha-\gamma})$ time.
\end{theorem}

In particular, \eqref{intro:rect} shows that the smoothness condition holds at the current bound on $\alpha$ of $0.5$, and so \cref{thm:mmult-ds} gives data structures for inner dimension $\sqrt N$ and slightly beyond.
By optimizing our construction for the bounds~\eqref{intro:rect}, we obtain the following explicit exponents.

\begin{corollary}[\cref{mp:certified,mp:frontier}]
    \label{cor:intro-explicit}
    Let $A$ and $B$ be input $N\times D$ and $D\times N$ matrices respectively, over a field of characteristic zero.
    \begin{enumerate}[label=(\roman*)]
        \item If $D\le\sqrt N$, then we can preprocess $A$ and $B$ in $O(N^{1.9997334})$ time, such that upon any query $(I,J)\in [N]^2$ we can compute the entry $(AB)[I,J]$ in $O(N^{0.4997334})$ time.
        In particular, any $N^{3/2}$ entries of $AB$ can be computed in $O(N^{1.9997334})$ time.
        \item For every fixed $0<\delta\le 0.0012157$, there are constants $\beta_{\textup{pre}},\beta_{\textup{query}}>0$ such that if $D\le N^{1/2+\delta}$, then we can preprocess $A$ and $B$ in $O(N^{2-\beta_{\textup{pre}}})$ time, such that upon any query $(I,J)\in [N]^2$ we can compute the entry $(AB)[I,J]$ in $O(N^{1/2-\beta_{\textup{query}}})$ time.
    \end{enumerate}
\end{corollary}

Our approach has three parts, which \cref{sec:overview} describes in more detail.
\begin{enumerate}
\item First, we \emph{lift} data structures for thin products to much larger inner dimensions by rectangular matrix multiplication; this already takes the data structure of~\cite{AV26} beyond the square root, to inner dimension $N^{0.5000625}$, but saves only a factor of about $N^{0.000007}$ in its preprocessing time (\cref{cor:boost-ds-example}).
\item Second, we generalize the construction of thin data structures in~\cite{AV26,Maj26} from their specific identities to identities for general block tensors, and we measure such an identity by a single number, its \emph{score} (\cref{sec:ds-from-identities,sec:building-ds}).
\item Third, we raise the score by a new operation on identities that we call \emph{enlargement} (\cref{sec:enlarge}).
\end{enumerate}

Our data structures are \emph{bilinear}, in a sense made precise in \cref{subsec:bilinear-data-structures}; in particular, for a fixed $A$ and fixed queries, they compute a linear function of $B$.
So by the transposition principle~\cite{BCS97}, \cref{cor:intro-explicit} also yields an algorithm that multiplies a dense $\sqrt n\times n$ matrix by an $n\times n$ matrix with $n^{3/2}$ nonzero entries in $O(n^{1.9997334})$ time (\cref{rem:transposed,cor:together-transpose}), whereas computing this product entry by entry, or by fast rectangular matrix multiplication, takes $n^{2+o(1)}$ time.
Most of the applications below use either this product or the data structure itself.

\subsection{Algorithmic Applications of the Data Structures}

We now summarize many (but not all) applications of our new data structure. Some of them were foreshadowed in earlier work and already discussed above, but many of them are novel. 
In \cref{sec:applications} below we give more details and background references about each.

\subsubsection*{Less Lopsided All-Edges Sparse Triangle}

Our data structure for the masked product immediately implies that, given a tripartite graph with vertex set $X\sqcup Y\sqcup Z$, where $|X|=|Z|=n$, $|Y|=\sqrt n$, and the number of edges between $X$ and $Z$ is $O(n^{3/2})$, one can decide for every edge $(x,z)\in X\times Z$ whether it is in a triangle in truly subquadratic $O(n^{1.9997334})$ time (\cref{cor:intro-explicit,lem:together-ram}).
This has many applications.

\subsubsection*{Girth Approximation}

The girth of a graph, the length of its shortest cycle, can be computed in $n^{\omega+o(1)}$ time, and computing it is as hard as detecting a triangle~\cite{IR78}.
Since the answer is a single number, an approximation need not even take quadratic time, and Roditty and Vassilevska Williams~\cite{RV12} gave a $2$-approximation algorithm running in $\tO(n^{5/3})$ time.
Below the factor $2$, in truly subquadratic time, only approximations with an additive error were known for general graphs~\cite{KRSVZ22}.

Roditty and Vassilevska W.~\cite{RV12} conjectured that detecting a triangle in a graph without cycles of lengths $4$ and $5$, which a $(2-\varepsilon)$-approximation must do, requires $n^{2-o(1)}$ time~\cite[Conjecture~1]{RV12}. 
They gave a truly subquadratic-time $8/5$-approximation for triangle-free graphs~\cite[Theorem~1.4]{RV12}, and reduced the case of graphs with a triangle, which their approach leaves open, to detecting a triangle in exactly the $n,\sqrt{n},n$ unbalanced regime in graphs with $O(n^{3/2})$ edges~\cite[Section~6 and Lemma~6.1]{RV12}; our All-Edges Sparse Triangle algorithm in particular solves this detection problem.
Our result then gives a randomized $n^{1.9998667+o(1)}$-time algorithm (\cref{thm:girth}) that, in an undirected unweighted graph with girth $g$, returns a cycle of length at most $5g/3$. In particular, for graphs with no cycles of length $4$ or $5$, the algorithm solves triangle detection and refutes~\cite[Conjecture~1]{RV12}.

\subsubsection*{Fully Sparse Matrix Multiplication}

In the Fully Sparse Matrix Multiplication problem, we are given matrices $A$ and $B$, and wish to compute their product $AB$, with running time depending on the \emph{total sparsity} $m$: the total number of nonzero entries in $A$, $B$, and $AB$.
Amossen and Pagh~\cite{AP09} solved it for Boolean matrices in $m^{2\omega/(\omega+1)+o(1)}$ time, matching the bound for triangles in sparse graphs~\cite{AYZ97}.
As mentioned earlier, Abboud, Bringmann, Fischer, and K\"unnemann~\cite{ABFK24} (with the current bounds on rectangular matrix multiplication) improved the running time
to $m^{4/3+o(1)}$. Also as mentioned earlier, they proved that Fully Sparse Matrix Multiplication is equivalent to solving All-Edges Sparse Triangle on instances with $N^{3/2}$ edges, $|X| = |Z| = N$, and $|Y| = \sqrt{N}$ (up to transposition; see \cref{sec:applications}). As we can now solve All-Edges Sparse Triangle in this regime in truly subquadratic time, we 
immediately improve their algorithm: for matrices with nonnegative integer entries bounded by $m^{O(1)}$, and in particular for Boolean matrices, Fully Sparse Matrix Multiplication can be done in deterministic $O(m^{1.3332742})$ time (\cref{thm:fully-sparse}), which refutes~\cite[Hypothesis~1.9]{ABFK24}.
Similar bounds hold for the transitive closure of a directed graph~\cite{VGWWZ15,ABFK24}, measured in the number of edges of the closure, and for join-project queries of two relations~\cite{AP09,VGWWZ15,DHK20}.

\subsubsection*{Dynamic Matrix Inverse}

Maintaining the inverse of a matrix whose entries change is a basic tool of dynamic algorithms, introduced by Sankowski~\cite{San04}, and it underlies dynamic algorithms for reachability, strongly connected components, and transitive reduction~\cite{BNS19,KS23,GKMP25}.
The known algorithms~\cite{San04,BNS19} take $n^{3/2+o(1)}$ worst-case time per update with queries in about $\sqrt n$ time, and van den Brand, Nanongkai, and Saranurak~\cite{BNS19} showed that this trade-off is optimal under their Mv-hinted Mv conjecture~\cite[Conjecture~5.7]{BNS19}, one of the Hinted OMv conjectures.
For nonsingular matrices over fields of characteristic zero, we give a deterministic data structure with worst-case update time $O(n^{1.4998668})$ and query time $O(n^{0.4998668})$ (\cref{thm:dynamic-inverse}).
This beats, simultaneously, the update time $n^{3/2}$ and the query time $\sqrt n$ that~\cite[Corollary~5.9]{BNS19} shows to be optimal under the conjecture, and refutes the Mv-hinted Mv conjecture for the thicker products, with inner dimension $\sqrt n$.
It improves the update times of the dynamic algorithms for single-source reachability, strongly connected components, and transitive reduction that use the dynamic inverse (\cref{cor:inverse-applications}), and of dynamic approximate shortest paths from a set of sources~\cite{BFN22} and dynamic $k$-center~\cite{CFGNS24} (\cref{thm:dynamic-approx-mssp,cor:dynamic-distance-applications}).

\subsubsection*{Minimum Witness Product}

There is a large class of ``intermediate'' matrix products, such as the min-max, min, and min-equality products and the minimum witness product, which lie between Boolean matrix multiplication and the min-plus product~\cite{GILPU21,Fis26}.
Of these, one of the most stubborn is the Minimum Witness Product: given two Boolean $n\times n$ matrices $A$ and $B$, compute for every pair $(i,j)$ the smallest $k$ with $A_{ik}=B_{kj}=1$.
It was first studied in the context of lowest common ancestors in directed acyclic graphs~\cite{CKL07}, and it is equivalent to all-pairs bottleneck paths in vertex-weighted graphs~\cite{SYZ07}.
As for many intermediate products, the fastest known algorithm, due to Czumaj, Kowaluk, and Lingas~\cite{CKL07}, takes $n^{5/2+o(1)}$ time with the current bounds on rectangular matrix multiplication, and still $n^{5/2+o(1)}$ time even if $\omega=2$~\cite{GILPU21}; however, unlike for the min-max, min, and min-equality products, even the APSP hypothesis (before it was refuted~\cite{AV26}) implied no matching lower bound for it~\cite{Fis26}.
Our new tools allow us to compute the Minimum Witness Product deterministically in $O(n^{2.4998668})$ time (\cref{thm:minwitness}), and obtain the same bound for all-pairs bottleneck paths in vertex-weighted graphs (\cref{cor:vertex-bottleneck}).

\subsubsection*{Diameter, Radius, and Eccentricities}

The eccentricity $e(v)$ of a vertex $v$ in a graph is the maximum over all other vertices $u$ of $d(v,u)$, the distance from $v$ to $u$.
The diameter of the graph is the maximum eccentricity and the radius is the minimum. Diameter, radius, and eccentricities are natural, well-studied graph parameters.
A long line of work~\cite{ACIM99,RV13,CLRSTV14,CGR16,DVVW19,BRSVW21,KRQVW26} studies the time-approximation trade-offs for these problems.

For $3/2$-approximations of the diameter and the radius, and $5/3$-approximations of the eccentricities (with a small additive error), the best known algorithms take $\tO(m\sqrt n)$ time~\cite{RV13,CGR16}, which is still quadratic for $m=n^{3/2}$, and Backurs, Roditty, Segal, Vassilevska Williams, and Wein~\cite{BRSVW21} obtained the same approximations in $\tO(n^2)$ time for graphs with any number of edges.

Our algorithms for these problems are randomized.
For connected undirected unweighted graphs with at most $n^{3/2}$ edges, we compute in $\tO(n^{1.9999201})$ time an estimate $\widetilde\Delta$ of the diameter $\Delta$ with $\Delta\le\widetilde\Delta\le\frac32\Delta+\frac12$, estimates $\widetilde e(v)$ with $e(v)\le\widetilde e(v)\le\frac53e(v)+\frac23$ of all eccentricities, and a vertex whose eccentricity is at most $\frac32R+\frac12$, where $R$ is the radius (\cref{thm:distance-parameters}). These are the same approximation guarantees as in prior work, but in truly subquadratic time.

With positive integer weights at most $W\le n^{O(1)}$, we obtain $(\frac32+\varepsilon)$-approximations of the diameter and the radius, up to an additive error $W$, in $\tO_\varepsilon(n^{1.9997334})$ time (\cref{thm:weighted-distance-parameters}).
For connected undirected unweighted graphs with $m\le n^{2-\gamma}$ edges, for any constant $0<\gamma\le1$, we obtain the same approximations as for $m\le n^{3/2}$, with slightly larger additive errors, in $O_\gamma(n^{2-0.0000133\gamma})$ time, below the $\tO(n^2)$ bound of~\cite{BRSVW21} (\cref{thm:dense-distance-parameters}).
We also speed up the algorithms for the $S$--$T$ and bichromatic variants of these problems~\cite{DVVW19,BRSVW21} (\cref{thm:st-distance-parameters}).
Similar improvements can be obtained for the approximation algorithms of Cairo, Grossi, and Rizzi~\cite{CGR16}.

\subsubsection*{Multiple Source Distances and Reachability}

Computing distances or reachability from a set $S$ of $\lceil\sqrt n\rceil$ sources in a graph with $n$ vertices and $m=n^{3/2}$ edges was stuck at quadratic time: a search from every source takes $\Theta(|S|m)=\Theta(n^2)$ time, and dense rectangular matrix multiplication~\cite{Zwi02,EN21,KP26,SXY26} takes $\Omega(n^2)$ time, as it reads the $n\times n$ adjacency matrix as an array.
A tripartite instance shows that all these problems contain the dense-by-sparse product above (\cref{fig:tripartite}).
With Las Vegas algorithms, which are always correct and run within the stated time with high probability, we compute exact distances from $\lceil\sqrt n\rceil$ sources in undirected unweighted graphs with at most $n^{3/2}$ edges in $O(n^{1.9999201})$ time (\cref{thm:mssp-sqrt}), and, for positive integer weights at most $n^{O(1)}$, $(1+\varepsilon)$-approximate distances in $\tO_\varepsilon(n^{1.9997334})$ time (\cref{thm:weighted-mssp}).
Deterministically, we decide reachability from any set $S$ of sources in directed graphs in $O((m+n|S|)^{1.3332742})$ time (\cref{thm:directed-reachability}).

\subsubsection*{Other Applications: Dynamic Algorithms, Spanners}

\Cref{sec:applications} also gives incremental and offline dynamic algorithms that report paths~\cite{KMS22} (\cref{thm:incremental-paths,cor:offline-paths}), additive-two spanners with $O(n^{3/2})$ edges~\cite{ACIM99,Knu17} in truly subquadratic time for graphs with up to $n^{9/5-\varepsilon}$ edges (\cref{thm:full-spanner}), and dynamic near-additive spanners~\cite{BHGWW21} with their applications (\cref{thm:dynamic-near-additive-spanner,cor:dynamic-approx-paths-steiner}).

\subsubsection*{3SUM and APSP}

\cite{AV26} gave the first nontrivial solution to the matrix multiplication data structure problem in order to solve 3SUM and APSP faster, and through reductions as in~\cite{AV26,Maj26}, our data structure also further speeds up these algorithms. 
With some optimization\footnote{We omit the details here since better exponents are already known.}, it gives deterministic algorithms for 3SUM on $n$ integers of polynomial size in $O(n^{1.993488})$ time, and for APSP on directed $n$-vertex graphs with polynomially bounded integer weights in $O(n^{2.993340})$ time.
That said, many more improved bounds have been announced since~\cite{AV26}, including the writeups \cite{Maj26,SY26,CIMY26}, and the best announced exponents that we know of are $2.99295$ for APSP and $1.92028$ for 3SUM, both listed on the Big O Speedrun website~\cite{BigO26}, which are better than the exponents we achieve here.
Notably, for 3SUM, a related but different approach based on subset convolution gives smaller exponents than the matrix multiplication approach; see~\cite{CIMY26} for an exposition of this approach and~\cite{BigO26} for the ever-improving current best implementation.

\paragraph{Exponents.}
For 3SUM, APSP, and all these other applications, we deliberately did not optimize the exponents of our algorithms fully. There are more tricks that can be used to get slight improvements, for instance when all queries to the data structure are known in advance. Moreover, like with 3SUM~\cite{CIMY26}, we suspect that approaches specialized for each application would lead to further improvements. Rather, our objective is to show how our single new data structure leads to polynomial speedups for many diverse problems.

\paragraph{Organization.}
In \cref{sec:overview} we give an overview of our techniques, and in \cref{sec:prelim} we give some preliminaries.
In \cref{sec:datastructures} we define bilinear data structures and show how to lift them to larger inner dimensions.
In \cref{sec:ds-from-identities} we explain how to build bilinear data structures from approximate bilinear identities and define the score of an identity, deferring the proofs to \cref{sec:building-ds}.
In \cref{sec:enlarge} we construct the enlarged identities, and in \cref{sec:together} we put everything together, proving \cref{thm:mmult-ds} and, with a careful choice of parameters, \cref{cor:intro-explicit}.
Finally, in \cref{sec:applications} we present the applications of our data structures, which we prove there and in the appendices.

\section{Technical Overview}
\label{sec:overview}

Our data structures combine three ingredients.
The first is a reduction that lifts a data structure for thin products to much thicker ones (\cref{sec:datastructures}).
The second is a framework that builds such thin data structures from approximate bilinear identities, and measures each identity by a single number, its score (\cref{sec:ds-from-identities} and \cref{sec:building-ds}).
The third is an operation on identities, enlargement, that increases the score (\cref{sec:enlarge}).
So enlargement gives better identities, the framework turns them into thin data structures, and the reduction turns these into data structures for much thicker products.
We describe the three ingredients in turn, and then explain how they combine into \cref{thm:mmult-ds} and \cref{cor:intro-explicit}.

\subsection{Lifting Thin Data Structures}

All data structures for matrix multiplication that we are aware of, including that of~\cite{AV26}, work in the same way.
During preprocessing, they encode $A$ and $B$ into vectors of linear forms $\Phi(A)$ and $\Psi(B)$, compute the products $\Phi_s(A)\Psi_s(B)$ for a set of indices $s$, and store linear combinations of these products.
A query then adds up a few stored values, and computes a few new products of linear forms in $A$ and in $B$.
All linear forms, indices, and coefficients here are fixed in advance, and those that a query uses depend only on the queried position, and not on $A$ and $B$.
We call such a data structure \emph{bilinear} (\cref{subsec:bilinear-data-structures}).

Now suppose that we have a bilinear data structure for multiplying $\Nthin\times\Dthin$ and $\Dthin\times\Nthin$ matrices, and we want to multiply $N\times D$ and $D\times N$ matrices with $N = \scaleout\Nthin$ and $D = \scalein\Dthin$.
We split $A$ into a $\scaleout\times\scalein$ grid of $\Nthin\times\Dthin$ submatrices $A_{ik}$, and $B$ into a $\scalein\times\scaleout$ grid of submatrices $B_{kj}$, so that the $(i,j)$ submatrix of $AB$ is $\sum_k A_{ik}B_{kj}$, a sum over the $\scalein$ \emph{middle blocks} $k$.
Running the thin data structure on all $\scaleout^2\scalein$ triples $(i,k,j)$ would be too slow, since if its preprocessing time is $\Nthin^{2-\beta}$, this takes time $\scaleout^2\scalein\Nthin^{2-\beta}=N^2\scalein/\Nthin^{\beta}$, which is more than $N^2$ when there are more than $\Nthin^{\beta}$ middle blocks.
Instead, note that every entry of the $(i,j)$ submatrix of $AB$ is the sum over $k$ of the corresponding entries of the products $A_{ik}B_{kj}$, and that the thin data structure would compute each of these from stored values and new products.
The coefficients with which a query combines the stored values depend only on the position of the entry, and not on $k$ or on the input matrices.
So by linearity, we can add up the stored values over the middle blocks in advance, for which we only need the sums $\sum_{k}\Phi_s(A_{ik})\Psi_s(B_{kj})$, while the few new products of a query are computed separately in each of the $\scalein$ middle blocks.
For a fixed $s$, these sums over all pairs $(i,j)$ are the entries of a single product of a $\scaleout\times\scalein$ matrix and a $\scalein\times\scaleout$ matrix.
So the preprocessing becomes one rectangular matrix product per precomputed product, and a query costs $\scalein$ queries of the thin data structure.
Since $\scalein=D/\Dthin$, if the thin data structure answers a query in time $\Dthin/\Nthin^{\beta}$ for a constant $\beta>0$, then a query now takes time about $D/\Nthin^{\beta}$, which is still polynomially less than $D$.

\begin{theorem}[Lifting; \cref{lem:thin-to-fat-generic-reduction,lem:quantitative-boost-template}]
\label{thm:intro-lifting}
    Let $0<\alpha'<1$ satisfy~\eqref{intro:smooth} with $\alpha'$ in place of $\alpha$, let $0<\kappa\le\alpha'$ be a constant, and suppose that for all large $\Nthin$, there is a bilinear data structure for multiplying $\Nthin\times\Nthin^{\kappa}$ and $\Nthin^{\kappa}\times\Nthin$ matrices with preprocessing time $O(\Nthin^{2-\beta})$ and query time $O(\Nthin^{\kappa-\beta})$, for a constant $\beta > 0$.
    Then there are constants $\delta,\gamma > 0$ and a bilinear data structure for multiplying $N\times N^{\alpha'+\delta}$ and $N^{\alpha'+\delta}\times N$ matrices with preprocessing time $O(N^{2-\gamma})$ and query time $O(N^{\alpha'-\gamma})$.
\end{theorem}

The reason why the lifting goes beyond $\alpha'$ is that, by~\eqref{intro:smooth}, the overhead $\omega(1,s,1)-2$ of rectangular matrix multiplication over quadratic time vanishes with slope zero at $s=\alpha'$.
For the bounds~\eqref{intro:rect}, it is $(s-\frac12)^2/s$, which grows only quadratically beyond $s=\frac12$.
Roughly speaking, take thin products of size $\Nthin=N^{t}$ for a small constant $t$, with $\Dthin=\Nthin^{\kappa}$ for a constant $\kappa<\alpha'$, and let $D=N^{\alpha'+\delta}$ with $\delta=O(t)$.
Then $\scaleout=N^{1-t}$ and $\scalein=\scaleout^{s}$ for $s=\alpha'+(\delta+t(\alpha'-\kappa))/(1-t)=\alpha'+O(t)$, so if the thin data structure has preprocessing time $\Nthin^{2-\beta}$, the rectangular products cost about $\scaleout^{\omega(1,s,1)}\Nthin^{2-\beta}=N^{2-t\beta+(1-t)(\omega(1,s,1)-2)}$.
So the thin data structure saves $t\beta$ in the exponent, while the rectangular products lose only $o(t)$, and only $O(t^2)$ for the bounds~\eqref{intro:rect}.
Note that $s>\alpha'$ even for $\delta=0$, so the loss can be positive, and~\eqref{intro:smooth} is what makes it $o(t)$ rather than linear in $t$, like the saving.
The lifted savings are only as good as the savings of the thin data structure, so to get better savings, we need better thin data structures.

\subsection{Data Structures from Approximate Bilinear Identities, and the Score}

We build the thin data structures from approximate bilinear identities~\cite{BCRL79,Sch81}, using the method of~\cite{AV26}, which Majdoddin~\cite{Maj26} and Karingula and Lovett~\cite{KL26} later applied to other identities.
Since the construction mostly follows these works, we only sketch it here, and we give the details in \cref{sec:ds-from-identities} and the proofs in \cref{sec:building-ds}.
We focus on a single number that we assign to every identity, its \emph{score}, which measures how thick a product the construction can handle with that identity.

An approximate bilinear identity computes several inner products at once with few multiplications, as in fast matrix multiplication.
Its \emph{outputs} are inner products of left variables, which will hold entries of $A$, with right variables, which will hold entries of $B$, and the \emph{length} of an output is its number of summands.
The identity uses $r$ \emph{products}, each a linear combination of left variables times a linear combination of right variables, and it computes each output as a linear combination of these products.
The coefficients are polynomials in a parameter $\eps$, and the linear combination for an output gives the output times a fixed power of $\eps$, plus an error term with higher powers of $\eps$.
Standard techniques remove such error terms, so we ignore them here.

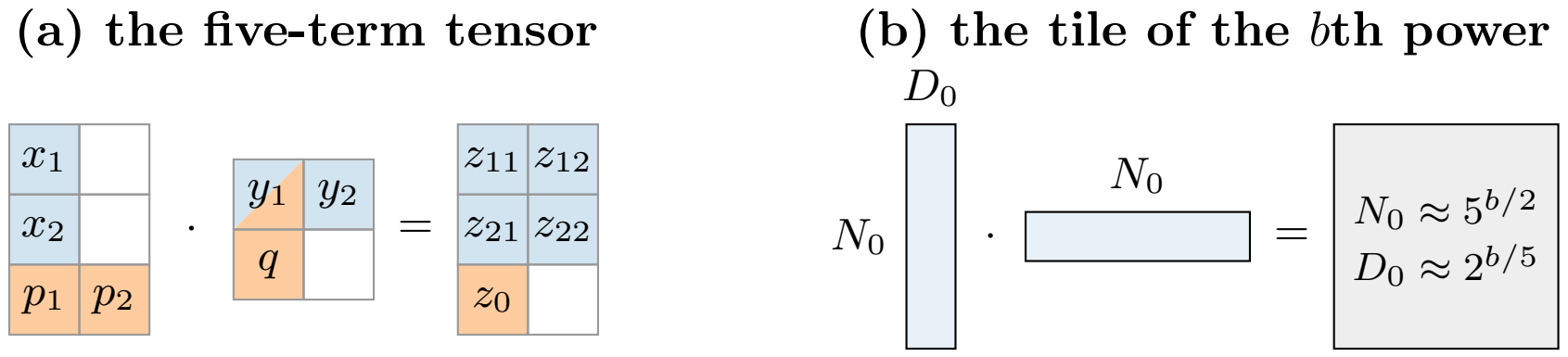
\begin{figure}[t]
\centering
\begin{tikzpicture}[font=\footnotesize]
\begin{scope}
\node[font=\small\bfseries,anchor=west] at (-0.1,0.65) {(a)~the five-term tensor};
\fill[inA!20] (0,0) rectangle (0.5,-1);
\fill[warm!40] (0,-1) rectangle (1,-1.5);
\foreach \i in {0,1,2} \foreach \j in {0,1} \draw[black!40] ({\j*0.5},{-\i*0.5}) rectangle ++(0.5,-0.5);
\node at (0.25,-0.25) {$x_1$};
\node at (0.25,-0.75) {$x_2$};
\node at (0.25,-1.25) {$p_1$};
\node at (0.75,-1.25) {$p_2$};
\node at (1.3,-0.75) {$\cdot$};
\begin{scope}[shift={(1.6,-0.25)}]
\fill[inA!20] (0,0) -- (0.5,0) -- (0,-0.5) -- cycle;
\fill[warm!40] (0.5,0) -- (0.5,-0.5) -- (0,-0.5) -- cycle;
\fill[inA!20] (0.5,0) rectangle (1,-0.5);
\fill[warm!40] (0,-0.5) rectangle (0.5,-1);
\foreach \i in {0,1} \foreach \j in {0,1} \draw[black!40] ({\j*0.5},{-\i*0.5}) rectangle ++(0.5,-0.5);
\node at (0.25,-0.25) {$y_1$};
\node at (0.75,-0.25) {$y_2$};
\node at (0.25,-0.75) {$q$};
\end{scope}
\node at (2.9,-0.75) {$=$};
\begin{scope}[shift={(3.2,0)}]
\fill[inA!20] (0,0) rectangle (1,-1);
\fill[warm!40] (0,-1) rectangle (0.5,-1.5);
\foreach \i in {0,1,2} \foreach \j in {0,1} \draw[black!40] ({\j*0.5},{-\i*0.5}) rectangle ++(0.5,-0.5);
\node at (0.25,-0.25) {$z_{11}$};
\node at (0.75,-0.25) {$z_{12}$};
\node at (0.25,-0.75) {$z_{21}$};
\node at (0.75,-0.75) {$z_{22}$};
\node at (0.25,-1.25) {$z_0$};
\end{scope}
\end{scope}
\begin{scope}[shift={(6.4,0)}]
\node[font=\small\bfseries,anchor=west] at (-0.5,0.65) {(b)~the tile of the $b$th power};
\fill[inA!10] (0,0) rectangle (0.35,-1.6);
\draw (0,0) rectangle (0.35,-1.6);
\node[left] at (0,-0.8) {$N_0$};
\node[above] at (0.175,0) {$D_0$};
\node at (0.6,-0.8) {$\cdot$};
\fill[inA!10] (0.85,-0.625) rectangle (2.45,-0.975);
\draw (0.85,-0.625) rectangle (2.45,-0.975);
\node[above] at (1.65,-0.625) {$N_0$};
\node at (2.75,-0.8) {$=$};
\fill[soft] (3.05,0) rectangle (4.65,-1.6);
\draw (3.05,0) rectangle (4.65,-1.6);
\node[align=center,font=\scriptsize] at (3.85,-0.8) {$N_0\approx5^{b/2}$\\[2pt]$D_0\approx2^{b/5}$};
\end{scope}
\end{tikzpicture}
\caption{(a)~The five-term tensor as a partial $3\times2\times2$ matrix product. Its two blocks are the product of $(x_1,x_2)^{\mathsf T}$ and $(y_1,y_2)$ (blue), whose entries are the four outputs $z_{ij}$, of length one, and the product of $(p_1,p_2)$ and $(y_1,q)^{\mathsf T}$ (orange), which is the output $z_0$, of length two. The blocks share $y_1$. (b)~The tile of the $b$th power of the five-term identity. Its entries are the outputs of the power with $z_0$ in $b/5$ of the $b$ copies. So $N_0\approx5^{b/2}$ and $D_0\approx2^{b/5}$, that is, $D_0\approx N_0^{\sigma}$ for the score $\sigma=2\log2/(5\log5)\approx0.172$.}
\label{fig:five-term-tile}
\end{figure}

Our running example is a five-term identity of Sch\"onhage~\cite{Cop82}.
It has the left variables $x_1,x_2,p_1,p_2$ and the right variables $y_1,y_2,q$, and it computes the four outputs $z_{ij}=x_iy_j$ for $i,j\in\{1,2\}$, of length one, and the output $z_0=p_1y_1+p_2q$, of length two, from the five products
\begin{gather*}
P_{11}=(x_1+\eps^2p_1)\,y_1,\qquad P_{21}=x_2\,(y_1-\eps q),\qquad P_{12}=(x_1-\eps p_2)\,y_2,\\
P_{22}=(x_2+\eps p_2)(y_2+\eps q),\qquad P_0=(-x_1-x_2)(y_1+y_2).
\end{gather*}
Each $z_{ij}$ is computed from the single product $P_{ij}$, since $\eps^2P_{ij}=\eps^2z_{ij}+O(\eps^3)$, and $z_0$ is computed from all five products, since $P_{11}+P_{21}+P_{12}+P_{22}+P_0=\eps^2z_0$ exactly.
So the identity computes six summands with five products.
As \cref{fig:five-term-tile} shows, these outputs form two matrix products, one whose entries are the four outputs $z_{ij}$, and one whose only entry is $z_0$.
We only use identities whose outputs split into matrix products in this way.
We call these matrix products the \emph{blocks} of the identity, and we say that the identity is for a \emph{block tensor}.

To multiply large matrices, we take the $b$th tensor power of the identity, the tensor product of $b$ copies of it.
Each output of the power is formed from one output of the identity in each copy, and its length is the product of their lengths.
Since the blocks are matrix products, many outputs of the power together form one large matrix product, of an $N_0\times D_0$ and a $D_0\times N_0$ matrix, which we call a \emph{tile}.
We use the tile whose entries are the outputs of the power in which every output of the identity occurs in about the same number of copies.
For the five-term identity, these are the outputs with $z_0$ in $b/5$ of the $b$ copies.

The score describes the shape of this tile.
Suppose that the identity is \emph{bijective}, that is, it has as many outputs as products, like the five-term identity.
If it has $r$ products, then its power has $r^b$ outputs, and the tile contains about $r^b$ of them, so $N_0\approx r^{b/2}$.
Each entry of the tile has length about $e^{b\bar\ell}$, where $\bar\ell$ is the average of the logarithms of the lengths of the $r$ outputs of the identity, since each of these outputs occurs in about $b/r$ copies.
So $D_0\approx N_0^{\sigma}$ for
\[
\sigma=\frac{2\bar\ell}{\log r},
\]
which we call the \emph{score} of the identity.
\Cref{def:fw-score} extends this definition to identities that are not bijective.
For the five-term identity, $r=5$ and $\bar\ell=(\log2)/5$, since four outputs have length one and one has length two, so $N_0\approx5^{b/2}$ and $D_0\approx2^{b/5}$, and the score is $\sigma=2\log2/(5\log5)\approx0.172$.

The score limits how thick a product the construction can handle on its own, that is, with one middle block and without the lifting of \cref{thm:intro-lifting}.
For $N\times D$ and $D\times N$ matrices, the tiles then have inner dimension $D_0=D$ and hence outer dimension about $D^{1/\sigma}$, which has to be at most $N$, so this works only for $D$ up to about $N^{\sigma}$.
This explains the limit $D\le N^{0.172}$ of~\cite{Maj26}, who used the five-term identity, and the limit $D\le N^{0.1204}$ of~\cite{AV26}, whose identity has score $0.1204$.

It remains to explain how a tile gives a data structure, which we do as in~\cite{AV26}.
Precomputing all $r^b\approx N_0^2$ products of the power would take quadratic time, and computing the products for an entry only when it is queried would be too slow, since an entry is usually computed from many more products than its length.
For instance, an entry of the five-term tile has length $2^{b/5}$, but it is computed from $5^{b/5}$ products, since it needs all five products in each of the $b/5$ copies with $z_0$.
So during preprocessing, we compute only the products of the power that are used by many outputs, and some sums of them, and a query adds up a few of the stored sums and computes the few remaining products that it needs.
A \emph{weight function} on the products of the identity decides which products of the power we precompute, with low weights for products that are used by many outputs.
\Cref{thm:intro-score} needs the weight function to be strict and compatible, two technical properties that we define in \cref{subsec:fw-powering}, and the five-term identity has such a weight function.
The following theorem shows that, below the score, this gives thin data structures with subquadratic preprocessing time and queries as fast as desired.

\begin{theorem}[The Score; \cref{thm:fw-ds}\ref{item:fw-ds-score}]
\label{thm:intro-score}
    Let $\sigma>0$ be the score of a bijective identity for a block tensor with a strict compatible weight function. Then, without any bound on rectangular matrix multiplication, for all constants $0<\kappa<\sigma$ and $q_0>0$ there is a constant $\gamma>0$ and a bilinear data structure for $N\times D$ and $D\times N$ matrices with $D=N^{\kappa}$ over a field of characteristic zero, with preprocessing time $O(N^{2-\gamma})$ and query time $O(D^{q_0})$.
\end{theorem}

\Cref{thm:intro-score} thus provides the thin data structures for \cref{thm:intro-lifting}, so every such identity with a positive score gives data structures beyond every $\alpha'$ that satisfies~\eqref{intro:smooth}, in particular beyond the square root.
We also use the score to compare identities, although it only describes the simplest version of the construction.
With other tiles and weight functions, the construction trades the range of inner dimensions against the savings, and we use such choices for the explicit bounds of \cref{cor:intro-explicit}.

\subsection{Enlargement}

The score does not change under tensor powers, since the number of products and the lengths of the outputs both multiply.
It increases, however, if the same products compute longer outputs.
\Cref{sec:enlarge} gives an operation that does exactly this, which we call \emph{enlargement}.
It is inspired by a construction of Coppersmith and Winograd~\cite{CW82} that adds a new output to an identity without adding products.
Their construction, however, needs more products than outputs.
Applied to a bijective identity, it must first add products, and the result is not bijective.

Call an output \emph{central} if the identity computes it exactly, with no error term, as the sum of all $r$ products of the identity, such as $z_0=p_1y_1+p_2q$ for the five-term identity.
If such an output is an inner product of length $d$, then $d\le r-(n_A-d)-(n_B-d)$, where $n_A$ and $n_B$ are the numbers of left and right variables, so $n_A-d$ and $n_B-d$ count the variables that do not occur in the central output.
This follows from a dimension count, which we give in \cref{sec:enlarge}.
Roughly, if we view each variable as the vector of its coefficients in the $r$ products, then the $n_A-d$ left variables that do not occur in the central output must be orthogonal to all right variables, since the sum of all products contains no monomial in one of them and a right variable, and this leaves room for at most $r-(n_A-d)$ right variables.
Enlargement lengthens the central output up to this bound, by removing those of its variables that occur in no other output and adding new ones, without adding products and without changing the other outputs.
The five-term identity attains the bound, since it has $r=5$, $n_A=4$, $n_B=3$, and $d=2$.
Its tensor square does not, since it has $r=25$ products, $n_A=16$ left and $n_B=9$ right variables, and a central output of length $4$, while the bound allows length $25-12-5=8$.
So we apply enlargement to tensor squares.
We call an identity \emph{$\eps$-homogeneous} if each variable carries the same power of $\eps$ in every product in which it occurs, and we say that it has a \emph{central block} if one of its blocks has a single output, which is central.
These are technical conditions that the theorem below needs.
Roughly, the first lets us give the new variables high powers of $\eps$, so that they do not affect the other outputs, and the second ensures that the left variables of the central output occur in no other output.
The five-term identity satisfies them, and enlargement preserves them, so we can apply enlargement repeatedly.

\begin{theorem}[Enlargement; \cref{enl:lemma,enl:identities}]
\label{thm:intro-enlargement}
    Let $T$ be a bijective, $\eps$-homogeneous identity for a block tensor with a central block (\cref{enl:five-section}) whose output has length $d$, with $r$ products, $n_A$ left and $n_B$ right variables, and a strict compatible weight function (\cref{subsec:fw-powering}).
    Let $d' = r^2-(n_A^2-d^2)-(n_B^2-d^2)$.
    Then there is a bijective, $\eps$-homogeneous identity for a block tensor with a central block, with $r^2$ products, indexed like those of the tensor square of $T$, with $n_A^2-d^2+d'$ left and $n_B^2-d^2+d'$ right variables, and with a strict compatible weight function, which computes the same outputs as the tensor square, except that its central output has length $d'$ instead of $d^2$.
    Applying this three times to the five-term identity gives identities with $5^2$, $5^4$, and $5^8$ products and scores $0.1894977$, $0.1900226$, and $0.1900231$, respectively.
\end{theorem}

For the five-term identity, the central output of the tensor square gets length $8$ instead of $4$, and the score increases from $0.1723$ to $0.1895$.
Each further application increases the score less (a fourth would add less than $10^{-12}$): whereas each iteration of the construction of~\cite{CW82} improves their bound on $\omega$, enlargement saturates at a score of about $0.19002$.

\subsection{Putting Everything Together}

Enlargement improves the score of the identities, and we use it to obtain the final bounds in this paper.
For \cref{thm:mmult-ds}, any identity as in \cref{thm:intro-score} would do. Using \cref{thm:intro-lifting}, we lift the thin data structures of \cref{thm:intro-score} for the enlarged identity with $5^4$ products (\cref{sec:together}).
For the explicit bounds of \cref{cor:intro-explicit}, we build the thin data structures from the same identity, but with optimized tiles and weight functions, and we lift them with many middle blocks, using the rectangular matrix multiplication bounds~\eqref{intro:rect}.
The optimized parameters give the preprocessing and query exponents $2-0.0002666$ and $\frac12-0.0002666$ at $D=\sqrt N$, and nontrivial data structures for all $D\le N^{1/2+0.0012157}$.

\section{Preliminaries}\label{sec:prelim}

\paragraph*{General Notation.}
    Given a positive integer $a$, we let $[a] = \set{1, \dots, a}$ denote the set of the first $a$ consecutive positive integers.
    By default $\log$ denotes the natural logarithm.
    We write $[x]_+=\max\{x,0\}$.
    The notation $\tO(\cdot)$ hides factors polylogarithmic in the input size, and a subscript, as in $O_\gamma(\cdot)$ or $\tO_\varepsilon(\cdot)$, indicates that the hidden constant may depend on the subscripted parameter.
    We occasionally write $\exp(b)$ to denote the exponential $e^b$ of the argument $b$.

    \paragraph*{Matrix Notation.}
        Given a matrix $A$ with row set $I$ and column set $J$ and a matrix $B$ with row set $I'$ and column set $J'$, their Kronecker product $A\otimes B$ is defined to be the matrix with row set $I\times I'$ and column set $J\times J'$, whose entries are given by 
            \[(A\otimes B)[(i,i'), (j,j')] = A[i,j]\cdot B[i',j'].\]

        For Boolean matrices $A\in\{0,1\}^{a\times b}$ and $B\in\{0,1\}^{b\times c}$, the \emph{Boolean product} is $(A\odot B)_{ij}=\bigvee_{k=1}^{b}A_{ik}\wedge B_{kj}$. Matrices may be indexed by finite sets, as in $\{0,1\}^{S\times V}$. For a matrix $A$ and sets $I$ and $J$ of row and column indices, $A_{I,J}$ is the submatrix formed by the rows in $I$ and the columns in $J$; $*$ stands for all rows or all columns, and $A_{i,*}$ and $A_{*,j}$ are row $i$ and column $j$. The \emph{support} of a matrix is the Boolean matrix of its nonzero positions, or of its finite positions for a matrix over $\Z\cup\{\infty\}$.

    \paragraph*{Tensor Notation.}
        A \emph{tensor} over a field $\F$ is a trilinear polynomial
            \[T=\sum_{a\in[n_A]}\ \sum_{b\in[n_B]}\ \sum_{w\in\outputset}t_{abw}\,x_a\,y_b\,z_w,\qquad t_{abw}\in\F,\]
        in \emph{left variables} $x=(x_1,\dots,x_{n_A})$, \emph{right variables} $y=(y_1,\dots,y_{n_B})$, and \emph{output variables} $z_w$, indexed by a finite set $\outputset$ of \emph{outputs}.
        The coefficient of $z_w$ in $T$ is the bilinear form $q_w=\sum_{a,b}t_{abw}x_ay_b$, which the tensor asks to compute, and we identify the output $w$ with $q_w$.
        We call $w$ an \emph{inner product of length $d$} if $q_w=\sum_{k=1}^{d}x_{a_k}y_{b_k}$ with distinct $a_1,\dots,a_d$ and distinct $b_1,\dots,b_d$.
        For example, the outputs of the \emph{$u\times v\times t$ matrix product} $\sum_{i\in[u]}\sum_{k\in[v]}\sum_{j\in[t]}x_{ik}y_{kj}z_{ij}$ are the entries $\sum_{k\in[v]}x_{ik}y_{kj}$ of the product of a $u\times v$ matrix of left variables and a $v\times t$ matrix of right variables, which are inner products of length $v$.

        The \emph{Kronecker product} of $T$ and a tensor $T'=\sum_{a',b',w'}t'_{a'b'w'}\,x'_{a'}\,y'_{b'}\,z'_{w'}$ is
            \[T\otimes T'=\sum_{a,a'}\ \sum_{b,b'}\ \sum_{w,w'}t_{abw}\,t'_{a'b'w'}\,(x_a\otimes x'_{a'})\,(y_b\otimes y'_{b'})\,(z_w\otimes z'_{w'}),\]
        where each $x_a\otimes x'_{a'}$ is a single left variable, which we think of as the pair $(x_a,x'_{a'})$, and similarly for the right and output variables.
        So the output $(w,w')$ of $T\otimes T'$ is the bilinear form $q_w\otimes q'_{w'}$ with these variables, and the Kronecker product of inner products of lengths $d$ and $d'$ is an inner product of length $dd'$.
        The $L^{\text{th}}$ \emph{Kronecker power}, or \emph{tensor power}, $T^{\otimes L}$ is the Kronecker product of $L$ copies of $T$; its variables and outputs are indexed by strings of $L$ indices of $T$, such as $w_1w_2\cdots w_L$, and $T^{\otimes 2}$ is the \emph{tensor square} of $T$.
        The \emph{restriction} of $T$ to a set $S\sub\outputset$ of outputs is obtained by setting $z_w=0$ for all $w\notin S$.

        An \emph{approximate bilinear identity} for $T$ with $r$ \emph{products}~\cite{BCRL79,Sch81} is an identity
            \begin{equation}\label{pre:identity}
            \sum_{i=1}^{r}(Ux)_i\,(Vy)_i\,(C^{\mathsf T}z)_i=\eps^{h}\,T+O(\eps^{h+1}),
            \end{equation}
        where the \emph{encoding matrices} $U$ and $V$, of sizes $r\times n_A$ and $r\times n_B$, and the \emph{decoding matrix} $C$, with rows indexed by $\outputset$ and $r$ columns, have entries that are polynomials in an indeterminate $\eps$ with coefficients in $\F$, $h\ge0$ is an integer, and $O(\eps^{h+1})$ stands for a polynomial in $\eps$ and the variables that is divisible by $\eps^{h+1}$.
        Comparing the coefficients of $z_w$, the identity computes each output $w$ as a linear combination $\sum_{i=1}^{r}C_{wi}(Ux)_i(Vy)_i=\eps^hq_w+O(\eps^{h+1})$ of the $r$ products $(Ux)_i(Vy)_i$ of the identity, and we say that it computes its outputs at degree~$h$.
        We sometimes drop the word ``approximate'', and often just say identity.
        The \emph{border rank} of $T$ is the smallest number of products of an approximate bilinear identity for $T$.
        Multiplying identities~\eqref{pre:identity} for $T$ and $T'$, with $r$ and $r'$ products, gives an identity for $T\otimes T'$ with $rr'$ products, indexed by pairs, the encoding matrices $U\otimes U'$ and $V\otimes V'$, and the decoding matrix $C\otimes C'$, which computes its outputs at degree $h+h'$.

\paragraph*{Rectangular Matrix Multiplication.}
Write $\MM(u,v,w)$ for the number of arithmetic operations needed to multiply a $u\times v$ matrix by a $v\times w$ matrix by a bilinear algorithm, including reading the inputs and writing the output, so that $\MM(u,v,w)\ge uv+vw+uw$. Let $\omega(a,b,c)$ be the exponent of multiplying an $n^{a}\times n^{b}$ matrix by an $n^{b}\times n^{c}$ matrix, so that $\MM(n^{a},n^{b},n^{c})=n^{\omega(a,b,c)+o(1)}$; it is symmetric in its arguments and homogeneous. A \defn{rectangular overhead} is a function $\rho\colon[0,\infty)\to[0,\infty)$ with $\omega(1,s,1)\le2+\rho(s)$ for all $s\ge0$. Our reductions hold for every rectangular overhead,\footnote{\Cref{lem:quantitative-boost-template}, which lifts data structures beyond~$\alpha$, needs in addition that the overhead is differentiable with $\rho(\alpha)=\rho'(\alpha)=0$.} and we evaluate them with the bounds of~\cite{Uzn26,ABZ26} (see \cref{intro:rect}), which give
\begin{equation}\label{pre:rho}
 \rho(s)=\begin{cases}0,&0\le s\le\frac12,\\[2pt] \dfrac{(s-\frac12)^2}{s},&s>\frac12,\end{cases}
\end{equation}
since $1+s+\frac1{4s}=2+(s-\frac12)^2/s$.
Every rectangular multiplication algorithm we use is \defn{bilinear}: a fixed exact bilinear scheme applied recursively to blocks, which is how an exponent bound is turned into an algorithm, and which loses nothing in the exponent~\cite[Chapter~15]{BCS97}; so restricting $\MM$ to bilinear algorithms does not change $\omega(a,b,c)$. In particular, when one factor is fixed, such an algorithm is a linear straight-line program~\cite[Chapter~13]{BCS97} in the entries of the other factor, of size its operation count. The \defn{dual exponent} of matrix multiplication is
\[
 \alpha=\sup\bigl\{s\ge0:\ \omega(1,s,1)=2\bigr\}.
\]
We state some results of \cref{sec:datastructures,sec:together} in terms of~$\alpha$; as in \cref{sec:intro}, they hold equally for every $0<\alpha'<1$ that satisfies~\eqref{intro:smooth}, with $\alpha'$ in place of~$\alpha$.
Since $\omega(1,s,1)$ is nondecreasing in $s$, for every fixed $s<\alpha$ and every fixed $\zeta>0$ an $n\times\lceil n^{s}\rceil$ by $\lceil n^{s}\rceil\times n$ product is computed by a bilinear algorithm in $O(n^{2+\zeta})$ operations. Coppersmith proved $\alpha>0.172$~\cite{Cop82}, the bound before~\cite{OpenAI26} was $\alpha>0.321334$~\cite{VXXZ24}, and~\eqref{pre:rho} gives $\alpha\ge\frac12$. In their three-argument form, the bounds of~\cite{Uzn26} read as follows: over fields of characteristic zero, for all $x\ge y\ge z\ge0$,
\begin{equation}\label{eq:U}
 \omega(x,y,z)\le
 \begin{cases}
  x+y,&z\le xy/(x+y),\\[3pt]
  \displaystyle\frac{x+y+z}{2}
   +\frac14\left(\frac{xy}{z}+\frac{xz}{y}+\frac{yz}{x}\right),
   &z>xy/(x+y).
 \end{cases}
\end{equation}
The applications of \cref{sec:applications} all use the bounds~\eqref{eq:U}. If $\omega=2$, then~\eqref{eq:U} holds: then $\omega(x,y,z)=x+y$, and $4z$ times the difference of the second case and $x+y$ is $(z(x+y)/\sqrt{xy}-\sqrt{xy})^2\ge0$; so these applications also hold if $\omega=2$. On a word RAM a bilinear algorithm multiplies Boolean matrices, and integer matrices with polynomially bounded entries, in $\tO(\MM(u,v,w))$ time. The bounds on $\omega$ are bounds on exponents: every statement of the form $O(N^{c})$ below keeps a fixed positive margin that absorbs the $N^{o(1)}$ of the multiplication algorithm, the polylogarithmic factors of our constructions, and the rounding of dimensions.

    \paragraph*{Graph Notation.}
        A graph $G=(V,E)$ is simple and, unless it is called directed, undirected, has $n=|V|$ vertices and $m=|E|$ edges, and is given by adjacency lists. Its edges may carry positive integer weights $\operatorname{wt}(u,v)$; a graph without weights is unweighted, and its edges have weight one. We write $d_G(u,v)$ for the weighted distance between $u$ and $v$, with $d_G(u,v)=\infty$ if no path exists, and a $u\leadsto v$ path is a path from $u$ to $v$. For $u\in V$, $\deg(u)$ is the degree of $u$, and $N[u]$, the closed neighborhood of $u$, is the set of $u$ and its neighbors. For $C\subseteq V$, $N[C]=\bigcup_{u\in C}N[u]$, and $G[C]$ is the subgraph of $G$ induced by $C$.

\section{Improving Data Structures for Matrix Multiplication}
\label{sec:datastructures}

In this section, we describe a generic way of extending the range of bilinear data structures for matrix multiplication.
Previous work designed efficient data structures for multiplying $N\times D$ and $D\times N$ matrices in the \emph{thin} regime, where $D\le N^\varepsilon$ for some small constant $\varepsilon\in (0,0.172)$ \cite{AV26,Maj26,KL26}.
We show how to use rectangular matrix multiplication to lift such structures to much thicker instances, where the inner dimension $D$ can be as large as $N^{1/2 + \delta}$, for some constant $\delta > 0$.

To describe this improvement, we first review at a high level how previous data structures for matrix multiplication work.
We observe that the computations they perform in their preprocessing and query phases can be captured entirely by bilinear arithmetic circuits of a simple form.

\subsection{Bilinear Data Structures}
\label{subsec:bilinear-data-structures}

\subsubsection*{Intuition}

Fast matrix multiplication algorithms can be viewed as following three simple steps~\cite{BCS97}.
First, we \emph{encode} the input matrices $A$ and $B$ by calculating various linear combinations of their entries separately.
Second, we compute certain specially chosen \emph{products} of these linear forms.
Third and last, we \emph{decode} the entries of $AB$ by linearly aggregating the products.

Data structures for matrix multiplication function in much the same way. 
Intuitively, in the preprocessing phase we ``partially evaluate'' a matrix multiplication algorithm, encoding the input matrices as before in step 1, but only precomputing a small number of products from step 2 and linear combinations from step 3. 
When we then get a query for a particular entry of the matrix product $AB$, only at that time do we compute the additional products from step 2 and combinations from step 3 needed to obtain that specific entry.

In our work, as well as all the previous algorithms of \cite{AV26,Maj26,KL26}, the specific linear combinations and products used above do not depend on the values of the input matrices.
Because of this, we can view data structures for matrix multiplication as collections of arithmetic circuits, which describe the linear combinations and products computed in the preprocessing and query phases. 
We next describe these circuits and their complexities more formally.

\subsubsection*{Formal Definition}

A bilinear data structure for matrix multiplication is a collection of arithmetic circuits with the properties of \cref{def:bilinear-ds} below.
Most of these circuits are \emph{linear}: they only use scalar multiplications and additions, outputting a linear combination of their inputs.
All circuits are \emph{uniform}, in the sense that if a circuit has size $s$ we can construct it in $O(s)$ time.

\begin{definition}[Bilinear Data Structure]
\label{def:bilinear-ds}
    Let $A$ and $B$ be $N\times D$ and $D\times N$ input matrices of indeterminate variables.
    A \emph{bilinear data structure} for multiplying $N\times D$ and $D\times N$ matrices consists of the following uniform arithmetic circuits.
    \begin{itemize}
        \item \emph{Encoding.} A linear circuit $\Phi$, which takes in the matrix $A$ and outputs linear combinations of its entries, and a linear circuit $\Psi$, which takes in the matrix $B$ and outputs linear combinations of its entries.
        The \emph{encoding complexity} $\Tenc$ is the sum of the sizes of $\Phi$ and $\Psi$.
        \item \emph{Products.} For a positive integer $\Tprod$, the \emph{number of precomputed products}, and for each $p\in[\Tprod]$, the product
            \begin{equation}
            \label{eq:precomputed-product}
            \PreProduct[p] = \Phi(A)[a_p] \cdot \Psi(B)[b_p]
            \end{equation}
        of the $a_p$th linear form in $\Phi(A)$ with the $b_p$th linear form in $\Psi(B)$, for indices $a_p$ and $b_p$ that are fixed, that is, do not depend on $A$ and $B$.
        We write $\PreProduct$ both for the $\Ppre$-dimensional vector of these products and for the multi-output circuit that computes them from the outputs of $\Phi$ and $\Psi$ with one multiplication gate per product, which has size at most $\Ppre$.
        \item \emph{Storage.} A multi-output linear circuit $\Cbox$, which takes in the products~\eqref{eq:precomputed-product} and outputs linear combinations of them, the \emph{stored values}.
        The \emph{storage complexity} $\Tbox$ is the size of $\Cbox$.
        \item \emph{Decoding.} For each possible query $(I,J)\in[N]^2$, multi-output linear circuits $\CnewA = \CnewA(I,J)$ and $\CnewB = \CnewB(I,J)$, which take in the outputs of $\Phi(A)$ and $\Psi(B)$ respectively and output linear combinations of them, and a linear circuit $\Crel = \Crel(I,J)$, which returns a linear combination of the outputs of $\Cbox$.
        The \emph{number of new products} $\Pnew$ is the maximum over all $(I,J)$ of the sum of the sizes of $\CnewA$ and $\CnewB$, and the \emph{relevant contribution} $\Trel$ is the maximum over all $(I,J)$ of the number of outputs of $\Cbox$ that $\Crel$ combines.
    \end{itemize}
    The \emph{preprocessing time} and the \emph{query time} of the data structure are
        \begin{equation}
        \label{eq:ds-query-definition}
        \Tpre = \Tenc + \Ppre + \Tbox \qquad\text{and}\qquad \Tquery = \Pnew + \Trel.
        \end{equation}
    Finally, the circuits must be correct: for all $(I,J)\in[N]^2$, the $(I,J)$ entry of $AB$ is the output of $\Crel(I,J)$ plus the inner product of the outputs of $\CnewA(I,J)$ and $\CnewB(I,J)$, that is, dropping the dependence on $(I,J)$,
        \begin{equation}
        \label{eq:query-bilinear}
        (AB)[I,J] = \Crel(\Cbox(\PreProduct)) + \sum_{p=1}^{\Pnew} \CnewA(\Phi(A))[p]\cdot \CnewB(\Psi(B))[p],
        \end{equation}
    where an index $p\in[\Pnew]$ outside the output range of $\CnewA$ or $\CnewB$ contributes zero.
\end{definition}

Intuitively, $\Tenc$ is the preprocessing time spent on encoding the inputs.
The circuit $\Cbox$ represents all linear aggregations of products we precompute (in our later algorithm this corresponds to storing the values of certain ``boxes'' of products), and $\Tbox$ is intuitively the time we spend partially decoding $AB$ before a query comes in and we need to explicitly evaluate an entry.
We occasionally omit the dependence of $\CnewA, \CnewB$, and $\Crel$ on $(I,J)$ in our notation.
We use the name \emph{number of new products} because $\Pnew$ upper bounds the number of possible outputs of $\CnewA$ and $\CnewB$, and thus can also be used as a convenient upper bound for the number of additional products we compute in the query phase.
In all our data structures, $\Pnew$ is within a factor of two of this number of products, because $\CnewA$ only outputs scalar multiples of outputs of $\Phi(A)$ and $\CnewB$ only outputs scalar multiples of outputs of $\Psi(B)$ (but we do not require this in \cref{def:bilinear-ds}).
Note that $\Trel$ also bounds the maximum circuit size of $\Crel$.

\Cref{eq:query-bilinear} says that we can answer entrywise queries for the matrix product $AB$ by adding a linear combination of at most $\Trel$ stored values, which are linear combinations of precomputed products (this is the first term $\Crel(\Cbox(\PreProduct))$), to a combination of at most $\Pnew$ newly computed products of encoded entries (this is the sum on the right-hand side).

To turn a bilinear data structure into a standard data structure that can efficiently compute entries in the product of matrices with scalar entries, we can just evaluate its arithmetic circuits on the entries of the input matrices.
The preprocessing and query times of the bilinear structure as defined above then correspond precisely to the usual notion of preprocessing and query times for data structures (because we assume our circuits are uniform), with additional overhead corresponding to the time needed to multiply and add two scalar inputs.

\subsection{Lifting Bilinear Data Structures}

We  now describe how to improve the parameters in a bilinear data structure for thin matrix multiplication.

In the lemmas below, we assume $\DSthin$ is really a \emph{family} of data structures, for multiplying $\Nthin\times \Dthin$ and $\Dthin\times\Nthin$ matrices as the parameter $\Nthin$ ranges among all sufficiently large integers.
We also round the parameters $N$ and $D$ as needed to the nearest integer without explicitly writing this out (this does not affect the correctness of our arguments).

\begin{lemma}[Lifting Data Structures]
    \label{lem:thin-to-fat-generic-reduction}
    Let $\DSthin$ be a bilinear data structure for multiplying $\Nthin\times \Dthin$ and $\Dthin\times \Nthin$ matrices, with encoding complexity $\Tenc$, number of precomputed products $\Ppre$, storage complexity $\Tbox$, and query time $\Tquery$.
    Additionally let $\scaleout,\scalein\ge 1$ be real scaling parameters, and set $N = \scaleout \Nthin$ and $D = \scalein \Dthin$.
    
    Then we can construct a new bilinear data structure $\mathcal{D}$ for multiplying $N\times D$ and $D\times N$ matrices, that has preprocessing time at most
        \begin{equation}
        \label{eq:new-preprocessing-time}
        \Tprenew \le
            \scaleout\scalein\cdot \Tenc
            +
            \MM(\scaleout,\scalein,\scaleout)\cdot \Ppre 
            +
            \scaleout^2\cdot \Tbox
        \end{equation}
    and query time at most 
        \begin{equation}
        \label{eq:new-query-time}
        \Tquerynew \le \scalein \cdot \Tquery.
        \end{equation}
\end{lemma}
\begin{proof}
    Let $A$ and $B$ be the input $N\times D$ and $D\times N$ matrices of indeterminate variables respectively.
    Our goal is to efficiently compute entries of $AB$.
    We split $A$ and $B$ into blocks of the size that $\DSthin$ handles, encode every block with $\DSthin$, and batch the precomputed products of $\DSthin$ over the blocks with rectangular matrix multiplication.

    Split the rows and columns of $A$ into $\scaleout = N/\Nthin$ strips of size $\Nthin$ and $\scalein = D/\Dthin$ strips of size $\Dthin$ respectively (here, a ``strip'' is a consecutive set of rows or columns, and we call the $\scalein$ strips of the inner dimension \emph{middle blocks}). 
    Similarly, split the rows and columns of $B$ into $\scalein = D/\Dthin$ strips of size $\Dthin$ and $\scaleout = N/\Nthin$ strips of size $\Nthin$ respectively.
    Let $\tilde{A}_{ik}$ be the $\Nthin\times \Dthin$ submatrix of $A$ with rows in the $i^{\text{th}}$ strip and columns in the $k^{\text{th}}$ strip. 
    Similarly, let $\tilde{B}_{kj}$ be the $\Dthin\times\Nthin$ submatrix of $B$ with rows in the $k^{\text{th}}$ strip and columns in the $j^{\text{th}}$ strip. 

    For each $i,j\in [\scaleout]$, let $(AB)_{ij}$ denote the submatrix of $AB$ with rows corresponding to the $i^{\text{th}}$ strip of $A$ and columns corresponding to the $j^{\text{th}}$ strip of $B$.
    These submatrices naturally split $AB$ into $\scaleout^2$ separate blocks of dimension $\Nthin\times\Nthin$. 
    Moreover, by the definition of matrix multiplication, we have 
        \begin{equation}
        \label{eq:big-product-split-thin}
        (AB)_{ij} = \sum_{k=1}^{\scalein} \tilde{A}_{ik}\tilde{B}_{kj}.
        \end{equation}
        
    This decomposition suggests a natural strategy to design a bilinear structure for $AB$.
    At a high level, we will use the bilinear structure $\DSthin$ to  get information about entries in each of the small blocks $(AB)_{ij}$.
    Each term $\tilde{A}_{ik}\tilde{B}_{kj}$  is the product of an $\Nthin\times \Dthin$ and $\Dthin\times \Nthin$ matrix, so we can use $\DSthin$ on it. 
    Precomputing products separately for each $(i,k,j)$ triple would be too slow, however, since it would add a $\scaleout^2\scalein\cdot \Ppre$ term in the preprocessing time. 
    To avoid this, we use that $\DSthin$ is a \emph{bilinear} data structure.
    By~\eqref{eq:query-bilinear}, the part of a query that uses the precomputed products is the linear function $\Crel\circ\Cbox$ of them, and for a query at a fixed position within the blocks, it is the same function for every $i$, $j$, and $k$.
    So to answer queries in $(AB)_{ij}$, it suffices to know, for each $p\in[\Ppre]$, the sum over $k$ of the $p$th products that $\DSthin$ would precompute for $\tilde{A}_{ik}$ and $\tilde{B}_{kj}$, and these sums for all pairs $(i,j)$ are the entries of a single product of a $\scaleout\times\scalein$ and a $\scalein\times\scaleout$ matrix, which we compute by rectangular matrix multiplication.
    Only the new products of a query are computed separately for each $k$.

    We now proceed with the details of the construction. 
    We reuse the notation from \cref{subsec:bilinear-data-structures} for the arithmetic circuits in $\DSthin$.
    Our new bilinear data structure $\mathcal{D}$ to multiply $A$ and $B$ works as follows:

    \paragraph*{Encode.}
        Let $\Phi$ and $\Psi$ be the arithmetic circuits from $\DSthin$ for computing linear combinations of entries of input $\Nthin\times \Dthin$ and $\Dthin\times \Nthin$  matrices respectively. 
        We get a new arithmetic circuit that outputs linear combinations of the entries of the matrix $A$ by concatenating the outputs of $\Phi(\tilde{A}_{ik})$ for all $i\in [\scaleout]$ and $k\in [\scalein]$.
        Similarly, we get a new arithmetic circuit outputting linear combinations of the entries of matrix $B$ by concatenating the outputs of $\Psi(\tilde{B}_{kj})$ for all $k\in [\scalein]$ and $j\in [\scaleout]$.

        This step contributes 
        \begin{equation}
        \label{eq:encoding-time-reduction}
        \scaleout\scalein\cdot \Tenc
        \end{equation}
        to the preprocessing time of the new structure $\mathcal{D}$.

    \paragraph*{Products.}
        Extending the notation of \cref{subsec:bilinear-data-structures}, for each $i,j\in[\scaleout]$, $k\in[\scalein]$, and $p\in [\Ppre]$, let 
            \begin{equation}
            \label{eq:pre-products-various-strips}
            \mathcal{C}_{\textup{pre}}^{ijk}[p] = \Phi(\tilde{A}_{ik})[a_p] \cdot \Psi(\tilde{B}_{kj})[b_p]
            \end{equation}
        denote the $p^{\text{th}}$ product that $\DSthin$ would precompute if given $\tilde{A}_{ik}$ and $\tilde{B}_{kj}$.
        By \cref{eq:precomputed-product}, this is the product of the $a_p$th linear form from $\Phi(\tilde{A}_{ik})$ and the $b_p$th linear form from $\Psi(\tilde{B}_{kj})$.
        Let $X_p[i,k] = \Phi(\tilde{A}_{ik})[a_p]$ and $Y_p[k,j] = \Psi(\tilde{B}_{kj})[b_p]$ denote these two linear forms.
        Since $a_p$ and $b_p$ are fixed, $X_p[i,k]$ does not depend on $j$, and $Y_p[k,j]$ does not depend on $i$.
        
        We can view $X_p$ and $Y_p$ as $\scaleout\times\scalein$ and $\scalein\times\scaleout$ matrices respectively.

        If we wanted to be able to access each entry of $\tilde{A}_{ik}\tilde{B}_{kj}$ with $\DSthin$ simultaneously,  we would at this point precompute the product $\mathcal{C}_{\textup{pre}}^{ijk}[p] = X_p[i,k]\cdot Y_p[k,j]$ for all strips $i,k,j$ and index $p$. 
        Since the queries of $\DSthin$ use the precomputed products only through the linear function $\Crel\circ\Cbox$, we only need their sums over $k$, so we will not do that, and instead we compute the matrix product
            \[Z_p = X_p Y_p\]
        for each $p\in [\Ppre]$. 
        Concretely, we are viewing the entries of $Z_p$ as outputs of an arithmetic circuit for rectangular matrix multiplication, which is fed the entries of $X_p$ and $Y_p$ as input 
        (which are themselves $\Phi(\tilde{A}_{ik})$ and $\Psi(\tilde{B}_{kj})$ values we already precomputed in the encode step).
        The entries of matrix $Z_p$ intuitively capture the contribution of the $p^{\text{th}}$ products $\mathcal{C}_{\textup{pre}}^{ijk}$ in $\DSthin$ for all $(i,j)$ simultaneously.

        Note that by the definition of matrix multiplication, we have 
            \begin{equation}
            \label{eq:multiplication-projected-matrices}
            Z_p[i,j] = \sum_{k=1}^{\scalein} X_p[i,k]Y_p[k,j] = \sum_{k=1}^{\scalein}\mathcal{C}_{\textup{pre}}^{ijk}[p].
            \end{equation}

        In other words, the $(i,j)$ entry of $Z_p$ records exactly the contribution of the $p^{\text{th}}$ product that $\DSthin$ would feed into the circuit $\Cbox$ (which in turn would have its outputs fed into $\Crel$) to help compute an entry of $\tilde{A}_{ik}\tilde{B}_{kj}$ in \cref{eq:query-bilinear}. 

        Since each $Z_p$ is computed by multiplying a pair of $\scaleout\times \scalein$ and $\scalein\times\scaleout$ matrices, and such a product admits arithmetic circuits of size $\MM(\scaleout,\scalein,\scaleout)$ by definition, this step contributes 
            \begin{equation}
            \label{eq:precompute-product-time-reduction}
            \MM(\scaleout,\scalein,\scaleout)\cdot \Ppre
            \end{equation}
        to the preprocessing time of the new structure $\mathcal{D}$.

        Now, for each choice of $i,j\in[\scaleout]$, we feed the entries $Z_p[i,j]$ as $p$ ranges over $[\Ppre]$ into the arithmetic circuit $\Cbox$ of $\DSthin$.
        Since $\Cbox$ computes a linear function of its inputs, it is additive and so by \cref{eq:multiplication-projected-matrices} this lets us compute
            \begin{equation}
            \label{eq:Cbox-sum}
            \sum_{k=1}^{\scalein} \Cbox(\mathcal{C}^{ijk}_{\textup{pre}})
            \end{equation}
        for each fixed pair $(i,j)$.
        Here $\mathcal{C}^{ijk}_{\textup{pre}}$ is the vector whose $p^{\text{th}}$ entry is given by \cref{eq:pre-products-various-strips}.
        
        This step contributes 
            \begin{equation}
            \label{eq:storage-complexity-reduction}
            \scaleout^2\cdot \Tbox
            \end{equation}
        to the preprocessing time of the new structure $\mathcal{D}$.

        This completes all the preprocessing steps for $\mathcal{D}$.
        By adding the contributions from \cref{eq:encoding-time-reduction,eq:precompute-product-time-reduction,eq:storage-complexity-reduction}, we get that this structure has preprocessing time
            \[\Tprenew \le
            \scaleout\scalein\cdot \Tenc
            +
            \MM(\scaleout,\scalein,\scaleout)\cdot \Ppre 
            +
            \scaleout^2\cdot \Tbox
            \]
        as desired.

    \paragraph*{Decode and Correctness.}
        Suppose we get a query $(I,J)\in [N]^2$.
        Then there are unique $i,j\in [\scaleout]$ such that the $(I,J)$ entry of $AB$ is in block $(AB)_{ij}$.
        Let $\Ithin, \Jthin\in [\Nthin]$ be the position of the desired entry within this block, so that
        \[(AB)[I,J] = (AB)_{ij}[\Ithin, \Jthin].\]
        By \cref{eq:big-product-split-thin}, this entry equals
            \begin{equation}
            \label{eq:big-product-split-thin-specialized}
            (AB)[I,J] = \sum_{k=1}^{\scalein} \grp{\tilde{A}_{ik}\tilde{B}_{kj}}[\Ithin, \Jthin]
            \end{equation}

        By correctness of $\DSthin$ and \cref{eq:query-bilinear}, for any fixed $k$ we have 
            \[ \grp{\tilde{A}_{ik}\tilde{B}_{kj}}[\Ithin, \Jthin] = \Crel(\Cbox(\mathcal{C}^{ijk}_{\textup{pre}})) + \sum_{p=1}^{\Pnew} \CnewA(\Phi(\tilde{A}_{ik}))[p]\cdot \CnewB(\Psi(\tilde{B}_{kj}))[p]\]
        where for convenience we have not written out the dependence of $\Crel, \CnewA$, and $\CnewB$ on $(\Ithin, \Jthin)$.
        Here, we let $\Pnew$ denote the number of new products for $\DSthin$.
        
        If we add the above equations together as $k$ ranges over $[\scalein]$, by \cref{eq:big-product-split-thin-specialized} the left-hand side simplifies to $(AB)[I,J]$. 
        On the other hand, since $\Crel$ is a linear function, the right-hand side simplifies to
            \begin{equation}
            \label{eq:reduction-final-query}
            (AB)[I,J] = \Crel\grp{\sum_{k=1}^{\scalein} \Cbox(\mathcal{C}^{ijk}_{\textup{pre}})} + \sum_{k=1}^{\scalein}\sum_{p=1}^{\Pnew}  \CnewA(\Phi(\tilde{A}_{ik}))[p]\cdot \CnewB(\Psi(\tilde{B}_{kj}))[p].
            \end{equation}
        
        Of course, in the \textbf{Products} phase of our preprocessing, we  already computed the sums from \cref{eq:Cbox-sum} being fed into $\Crel$ in the above equation.
        Thus the relevant contribution (number of terms in $\Crel$) we need remains the same between $\mathcal{D}$ and $\DSthin$.
        However, \cref{eq:reduction-final-query} shows that if $\DSthin$ has $\Pnew$ new products, then our new structure $\mathcal{D}$ has at most $\scalein\cdot \Pnew$ new products.
        Since the query time of a structure is defined in \cref{eq:ds-query-definition} to be the sum of its  relevant contribution and its number of new products, this shows that $\mathcal{D}$ has query time 
            \[\Tquerynew \le \scalein\cdot \Tquery\]
        as claimed.

        Let us end by explaining why $\mathcal{D}$ is indeed a \emph{bilinear} data structure.
        Intuitively, this is because in every step we either use arithmetic circuits from $\DSthin$ (which are guaranteed to satisfy the conditions needed in a bilinear data structure), or we call rectangular matrix multiplication on matrices whose entries are either all linear combinations of entries in $A$ or all linear combinations of entries in $B$.
        Since the circuits for rectangular matrix multiplication are themselves bilinear~\cite[Chapter~15]{BCS97} (they amount to computing some linear combinations of the entries within each input matrix separately, calculating some products of those linear forms, and then aggregating those results in a linear fashion), they satisfy the conditions in the definition of a bilinear data structure from \cref{subsec:bilinear-data-structures} as well.

        In more detail: 
        
            \begin{itemize}
                \item
                    The encoding circuits (the analogues for $\Phi$ and $\Psi$) of $\mathcal{D}$ come from concatenating the outputs of $\Phi$ and $\Psi$ at each $\tilde{A}_{ik}$ and $\tilde{B}_{kj}$ matrix respectively, \emph{and} concatenating all the linear combinations of these values computed by the rectangular matrix multiplication circuits across the  $Z_p = X_pY_p$ multiplications.   

                \item 
                    The precomputed products circuit (the analogue for $\PreProduct$) of $\mathcal{D}$ comes from concatenating the products computed by the rectangular matrix multiplication circuits across the $Z_p = X_pY_p$ matrix multiplication circuits.

                \item   
                    The storage circuit (the analogue for $\Cbox$) of $\mathcal{D}$ first applies the linear decoding parts of the rectangular matrix multiplication circuits to the precomputed products, which gives the entries of all the $Z_p$ matrices, and then feeds these entries into $\scaleout^2$ copies of the $\Cbox$ circuit of $\DSthin$, one for each pair $(i,j)$.
                    The encoding, product, and decoding parts of a rectangular matrix multiplication circuit together have size $\MM(\scaleout,\scalein,\scaleout)$, which is why \cref{eq:new-preprocessing-time} is an upper bound.

                \item
                    For each fixed $(I,J)$ pair, the new products circuits (the analogues for $\CnewA$ and $\CnewB$) of $\mathcal{D}$ come from fixing the corresponding pairs $(\Ithin, \Jthin)$ and $(i,j)$, and then concatenating the outputs of circuits
                    $\CnewA(\Ithin, \Jthin)$ and $\CnewB(\Ithin, \Jthin)$ from $\DSthin$ across the input matrices $\tilde{A}_{ik}$ and $\tilde{B}_{kj}$ for all $k$. 

                \item 
                    For each fixed $(I,J)$ pair, the relevant contribution circuit (the analogue for $\Crel$) of $\mathcal{D}$ comes from fixing the corresponding pairs $(\Ithin, \Jthin)$ and $(i,j)$, and then feeding the appropriate output of $\Cbox$ computed in \cref{eq:Cbox-sum} (which depends on $i$ and $j$) into the $\Crel(\Ithin, \Jthin)$ circuit of $\DSthin$.
            \end{itemize}

        This completes the proof and shows the desired result. 
        \end{proof}

    \Cref{lem:thin-to-fat-generic-reduction} shows that to design stronger data structures for matrix multiplication, we need two ingredients: a fast rectangular matrix multiplication algorithm, and a weak ``starter'' bilinear structure for thin matrix multiplication. 
    The next lemma shows that under fairly generic conditions, any nontrivial multiplication algorithm and bilinear structure can be used to obtain new, efficient data structures.

    \begin{lemma}[Lifting Data Structures Beyond $\alpha$]
        \label{lem:quantitative-boost-template}
        Fix $\alpha\in (0,1)$ satisfying\footnote{In this lemma and in \cref{thm:together-alpha}, we abuse notation: $\alpha$ is any value that satisfies the hypotheses, such as the $\alpha'$ of \cref{sec:intro}, and not necessarily the dual exponent of \cref{sec:prelim}. We apply the lemma with $\alpha=\frac12$ and, in the proof of \cref{thm:together-main}, with $\alpha=\delta$.}
        \begin{equation}
        \label{eq:alpha-dual-example}
        \omega(1,\alpha,1) = 2.
        \end{equation}
        Suppose further that for all $s\ge 0$, we can bound $\omega(1,s,1) \le 2 + \rho(s)$ for some nonnegative, differentiable function $\rho(\cdot)$ with  $\rho(\alpha) = \rho'(\alpha) = 0$.
        Let $\DSthin$ be a bilinear data structure for multiplying $\Nthin\times \Dthin$ and $\Dthin\times \Nthin$ matrices,
        where $\Dthin = \Nthin^{\eps}$ for some constant $\eps\in (0,\alpha]$.
        Let $\DSthin$ have 
        \begin{itemize}
            \item 
                preprocessing time at most
                \[\Tpre \le O(\Nthin^{2-\prodimp})\]
                for some positive constant $\prodimp$, and
            \item 
                query time at most 
                    \[\Tquery \le O(\Nthin^{\eps - \queryimp})\]
                for some positive constant $\queryimp$.
        \end{itemize}
        
        Then there exist constants $\dimimp, \prodnewimp, \querynewimp > 0$, depending on $\alpha,\eps$, $\prodimp,\queryimp$, and $\rho(\cdot)$,
        such that
        we can construct a new bilinear data structure $\mathcal{D}$ for multiplying $N\times D$ and $D\times N$ matrices, where  $D = N^{\alpha + \dimimp}$,
        whose preprocessing time is at most $O(N^{2-\prodnewimp})$ and query time is at most $O(N^{\alpha-\querynewimp})$.
        
    \end{lemma}

        The above lemma states that given any bilinear data structure $\DSthin$ for multiplying thin matrices of dimension $\Nthin \times \Dthin$ and $\Dthin \times \Nthin$, where $\Dthin = \Nthin^{\eps}$ for $\eps \le \alpha$ satisfying \cref{eq:alpha-dual-example}, 
        we can transform it into a new data structure $\mathcal{D}$ that multiplies $N\times D$ and $D\times N$ matrices with much larger inner dimension $D = N^{\alpha + \dimimp}$ actually surpassing $\alpha$.
        In particular, if we take $\alpha$ to be the dual exponent for matrix multiplication (i.e., the supremum over all reals satisfying \cref{eq:alpha-dual-example}) and there exists $\rho(\cdot)$ satisfying the listed properties, we get a data structure with \emph{subquadratic} preprocessing time and nontrivial query time beyond the regime where we know how to multiply matrices in quadratic time.
        
        In the statement of \cref{lem:quantitative-boost-template}, the parameters $\prodimp, \queryimp > 0$ represent how much $\DSthin$ improves over a trivial data structure for matrix multiplication.
        Indeed, if we had $\Theta(\Nthin^2)$ preprocessing time, we could just precompute all entries of the matrix product with fast matrix multiplication (since $\omega(1,\alpha,1) = 2$, and we assume that $\Dthin = \Nthin^\eps$ with $\eps \le \alpha$). 
        Similarly, if we had $\Theta(\Nthin^\eps) = \Theta(\Dthin)$ query time, we could just compute any given entry of the matrix product by manually calculating the inner product of the corresponding row and column as a sum of $\Dthin$ products. 

        In a similar fashion, the parameters $\prodnewimp, \querynewimp > 0$ intuitively also represent the extent by which the new data structure $\mathcal{D}$ improves over a trivial structure for multiplying $N\times D$ and $D\times N$ matrices.
        Note, however, that when $\alpha$ is the dual exponent, achieving even just quadratic $O(N^2)$ preprocessing time in $\mathcal{D}$ would have been interesting for matrix products of this shape, since we do not know how to compute the product of $N\times D$ and $D\times N$ matrices in $N^{2+o(1)}$ time in the offline setting (since $D = N^{\alpha+\dimimp}$ for $\dimimp > 0$).
        Similarly, even just achieving $O(N^{\alpha})$ query time in $\mathcal{D}$ would have been interesting, since this is still polynomially less than the time needed to compute the inner product of two vectors of dimension $D = N^{\alpha + \dimimp}$.

        Given the above context for the parameters in the statement of \Cref{lem:quantitative-boost-template}, we proceed with the proof.
        For convenience, we ignore $o(1)$ terms in runtime exponents, and just pretend that $\MM(n,n^s,n) \le O(n^{\omega(1,s,1)})$.
        This does not affect the correctness of our arguments.

    \begin{proof}[Proof of \cref{lem:quantitative-boost-template}]
        We apply \cref{lem:thin-to-fat-generic-reduction} to $\DSthin$ with thin data structures of size $\Nthin = N^t$, which then forces $\Dthin = \Nthin^{\eps} = N^{\eps t}$, and with inner dimension $D = N^{\delta}$, where
        \begin{equation}
        \label{eq:delta-scale-def}
        \delta = \alpha + t\scaledimimp
        \end{equation}
        for constants $t\in(0,1)$ and $\scaledimimp > 0$ that we choose below; the lemma then holds with $\dimimp = t\scaledimimp$.
        We write
        \begin{equation}
        \label{eq:scalein-scaleout-t-param}
        \scaleout = N/\Nthin = N^{1-t}\quad \text{and} \quad\scalein = D/\Dthin = N^{\delta - \eps t}.
        \end{equation}

        We bound the three terms of the preprocessing time~\eqref{eq:new-preprocessing-time} and the query time~\eqref{eq:new-query-time} in turn.
        The first and third terms of the preprocessing time are truly subquadratic, and the query time is $O(N^{\alpha-\Omega(1)})$, once $\scaledimimp<\queryimp$ and $t$ is small.
        The middle term, the cost of the rectangular products, needs the most care.
        There, the thin data structure saves $t\prodimp$ in the exponent, while the rectangular products lose $(1-t)\rho(s)$ for some $s$ slightly above $\alpha$, which is $o(t)$ because $\rho(\alpha)=\rho'(\alpha)=0$.

        \paragraph*{Preprocessing Time.}
        The bound in
        \cref{eq:new-preprocessing-time} from \cref{lem:thin-to-fat-generic-reduction} implies that $\mathcal{D}$ has preprocessing time at most 
            \begin{equation}
            \label{eq:quantitative-pre-red}
            \scaleout\scalein\cdot \Tenc
            +
            \MM(\scaleout,\scalein,\scaleout)\cdot \Ppre 
            +
            \scaleout^2\cdot \Tbox
            \end{equation}
        where $\Tenc, \Ppre, \Tbox \le O(\Nthin^{2-\prodimp}) \le O(N^{t(2-\prodimp)})$ are bounded above by the preprocessing time for $\DSthin$.
        Let us inspect each of the terms in the above expression one at a time.

        The first term from \cref{eq:quantitative-pre-red} is asymptotically at most
            \begin{equation}
            \label{eq:first-t-constraint}
            \scaleout\scalein\cdot \Tenc \le N^{1-t}\cdot N^{\delta-\eps t}\cdot N^{t(2-\prodimp)} = N^{1+\delta + t(1-\eps-\prodimp)} = N^{(1+\alpha) + t(1+\scaledimimp - \eps - \prodimp)}
            \end{equation}
        where in the last step we substitute in \cref{eq:delta-scale-def}.
        
        Since $\alpha < 1$ is constant, if we take $t$ sufficiently small in terms of $\eps,\prodimp, \scaledimimp$, we can ensure the above expression is bounded above by $N^{2-\prodnewimp}$ for some constant $\prodnewimp > 0$.

        The third term from \cref{eq:quantitative-pre-red} is asymptotically at most 
            \begin{equation}
            \label{eq:t-trivial-1}
            \scaleout^2 \cdot \Tbox \le (N^{1-t})^2\cdot N^{t(2-\prodimp)} \le N^{2-t\prodimp}.
            \end{equation}

        Provided $t$ is a positive constant, the above expression is again bounded above by $N^{2-\prodnewimp}$  for some constant $\prodnewimp > 0$.

        It remains to consider the middle term from \cref{eq:quantitative-pre-red}.
        By \cref{eq:scalein-scaleout-t-param}, we can write
            \begin{equation}
            \label{eq:middle-term}
            \MM(\scaleout,\scalein,\scaleout)\cdot N^{t(2-\prodimp)} = \MM(N^{1-t}, N^{\delta-\eps t}, N^{1-t})\cdot N^{t(2-\prodimp)}.
            \end{equation}

        Using \cref{eq:delta-scale-def}, we can define the function
            \begin{equation}
            \label{eq:matrix-scale-modified}
            s(t) = \frac{\delta-\eps t}{1-t} = \frac{(\alpha + t \scaledimimp) - \eps t}{1-t}
            =
            \alpha + t\grp{\frac{\alpha + \scaledimimp - \eps}{1-t}}
            \end{equation}
        to be the power satisfying $(N^{(1-t)})^{s(t)} = N^{\delta - \eps t}$,
        so that we can write
            \[\MM(N^{1-t}, N^{\delta-\eps t}, N^{1-t}) = N^{(1-t)\omega(1,s(t),1)}.\]

        Since $\eps\le \alpha$ by assumption and we will eventually pick $\scaledimimp > 0$, the rightmost expression from \cref{eq:matrix-scale-modified} shows that $s(t) > \alpha$.
        By the hypothesis on $\rho(\cdot)$, we have
        \[\MM(N^{1-t}, N^{\delta-\eps t}, N^{1-t}) \le (N^{1-t})^{2 + \rho(s(t))}.\]
        Substituting this into \cref{eq:middle-term}, we see that we can bound the middle term by
            \begin{equation}
            \label{eq:middle-term-beyond}
            N^{(1-t)(2+\rho(s(t))) + t(2-\prodimp)} = N^{2 + (1-t)\rho(s(t)) - t\prodimp }.
            \end{equation}
        To make this term subquadratic, we need to pick $t$ and $\delta$ to force $(1-t)\rho(s(t))$ to be smaller than $t\prodimp$.

        We now show that the second term in the exponent on the right-hand side of the above equation, $(1-t)\rho(s(t))$, is $o(t)$ as $t\to 0$.
        From the assumptions in the lemma statement we have $\rho(\alpha) = \rho'(\alpha) = 0$, hence we know that 
            \[\lim_{\Delta\to 0} \frac{\rho(\alpha + \Delta)}{\Delta} = 0\]
        for any parameter $\Delta$ tending to zero. 
        In particular, applying this observation to 
            \[\Delta = t\grp{\frac{\alpha + \scaledimimp - \eps}{1-t}}\]
        and using \cref{eq:matrix-scale-modified}, we see that by picking $t$ small enough in terms of the constants $\alpha$, $\eps$, and $\prodimp$, the parameter $\scaledimimp$, and the function $\rho$, we can force
            \[\rho(s(t)) \le (\prodimp/4)\grp{\frac{t}{1-t}},\]
        since the right-hand side is just a constant multiple of $\Delta$ for fixed $\alpha$, $\eps$, $\prodimp$, and $\scaledimimp$.
        
        By picking $t\le 1/2$ so that $t/(1-t) \le 2t$,  we can in fact guarantee
            \[\rho(s(t)) \le (\prodimp/2)t.\]
        This then implies that $(1-t)\rho(s(t)) \le \rho(s(t)) \le (\prodimp/2)t.$
        Substituting this last bound back into \cref{eq:middle-term-beyond}, we see that the middle term is at most 
            \[N^{2 + t(\prodimp/2) - t\prodimp} = N^{2-t\prodimp/2}\]
        which is of the form $N^{2-\prodnewimp}$ for some constant $\prodnewimp > 0$, provided $t$ is a positive constant.

        The discussion so far proves that if we set $t$ small enough in terms of $\alpha$, $\eps$, $\prodimp$, $\scaledimimp$, and $\rho$, the new data structure $\mathcal{D}$ has preprocessing time at most $O(N^{2-\prodnewimp})$ for some constant $\prodnewimp > 0$ as desired.
        
        \paragraph*{Query Time.}
        The bound in \cref{eq:new-query-time} from \cref{lem:thin-to-fat-generic-reduction} implies that $\mathcal{D}$ has query time asymptotically at most 
            \begin{equation}
            \label{eq:setting-scaledimimp}
            \scalein\cdot \Tquery \le N^{\delta-\eps t} \cdot (N^t)^{\eps - \queryimp}  = N^{\delta - t \queryimp} = N^{\alpha + t(\scaledimimp - \queryimp)}.
            \end{equation}
        If we set $\scaledimimp \le \queryimp/2$ and $t$ to be any positive constant, the above quantity is less than $N^{\alpha - \querynewimp}$ for some constant $\querynewimp > 0$.

        Thus overall, if we set $\scaledimimp$ to be a small enough constant in terms of $\queryimp$, and then set $t$ to be a small enough constant in terms of $\alpha$, $\eps$, $\prodimp$, $\scaledimimp$, and $\rho$, we achieve the desired preprocessing and query time bounds for the data structure $\mathcal{D}$.

        Since $\scaledimimp$ and $t$ are both positive constants in this setup, \cref{eq:delta-scale-def} shows that this data structure multiplies $N\times D$ and $D\times N$ matrices with inner dimension 
        \[D = N^{\delta} = N^{\alpha + \dimimp}\]
        for constant $\dimimp = t\scaledimimp > 0$.
        This proves the desired result. 
        \end{proof}

    \begin{remark}[Parameter Dependence in \Cref{lem:quantitative-boost-template}]
        \label{remark:rectangular-reduction-parameter-dependence}
        We briefly inspect the proof of \Cref{lem:quantitative-boost-template}, and note how one can derive concrete values for the improved parameters
        $\prodnewimp,\querynewimp$, and $\dimimp$ in terms of the constants $\alpha,\eps,\prodimp,\queryimp$ and function $\rho(\cdot)$ provided in the statement of \Cref{lem:quantitative-boost-template}.
        
        We first describe what values to set for two parameters in the proof, $\scaledimimp$ and $t$.

        By the discussion around \cref{eq:setting-scaledimimp}, we can set $\scaledimimp = \queryimp/2$.
        More generally, we can take $\scaledimimp$ to be any positive constant satisfying $\scaledimimp < \queryimp$.
        
        After setting $\scaledimimp$,
        the discussions following \cref{eq:first-t-constraint} and \cref{eq:middle-term-beyond} show that we can set $t\le 1/2$ to be any positive constant satisfying
            \[(1+\scaledimimp-\eps-\prodimp)t < 1-\alpha\]
        and
            \[\grp{\frac{1-t}{t}}\cdot\rho(s(t)) < \prodimp,\]
        where $s(\cdot)$ is a function of $t$ defined in \cref{eq:matrix-scale-modified}.
        For general functions $\rho(\cdot)$ it is not immediately clear that the second inequality above can be guaranteed by taking $t$ small enough, but the proof of \Cref{lem:quantitative-boost-template} shows that this is indeed the case, under the assumption that $\rho(\cdot)$ is differentiable with $\rho(\alpha) = \rho'(\alpha) = 0$.

        Once we have set $\scaledimimp$ and $t$, the end of the proof of \Cref{lem:quantitative-boost-template} shows we can take $\dimimp = t\scaledimimp$. 
        
        We also get that $\querynewimp = t(\queryimp-\scaledimimp) > 0$ by  \cref{eq:setting-scaledimimp} and our choice of $\scaledimimp$.

        Finally, by \cref{eq:first-t-constraint,eq:middle-term-beyond},
        we get that
         $\prodnewimp$ is the minimum of the two terms
            \[(1-\alpha) - (1+\scaledimimp-\eps-\prodimp)t\]
        and
            \[t\prodimp - (1-t)\rho(s(t)),\]
        which are both positive by our choice of $t$. 
        We can ignore the bound on $\prodnewimp$ from \cref{eq:t-trivial-1}, since this only says that $\prodnewimp \le t\prodimp$, which is already implied by the second term above. 
    \end{remark}

    We now instantiate \Cref{lem:quantitative-boost-template} with existing  rectangular matrix multiplication algorithms and bilinear structures for thin multiplication to get better data structures.

    The following result is proved in \cite{Uzn26,ABZ26}.

    \begin{proposition}[Rectangular Matrix Multiplication]
        \label{prop:rectangular-mmult-example}
        Over fields of characteristic zero, we have $\omega(1,s,1) \le 2 + \rho(s)$, for the differentiable function
            \[\rho(s) = \begin{cases}
                0 &\text{if }s\le 1/2 \\
                (s-1/2)^2/s &\text{if } s> 1/2
            \end{cases}\]
        satisfying $\rho(1/2) = \rho'(1/2) = 0$.
    \end{proposition}

    The following result is an example data structure  presented in \cite[Theorem~3]{AV26}.

    \begin{proposition}[Simple Thin Data Structure]
        \label{prop:thin-ds-example}
        There is a bilinear data structure $\DSthin$ that multiplies $\Nthin\times \Dthin$ and $\Dthin\times\Nthin$ matrices, where $\Dthin = \Nthin^{\eps}$ for $\eps = 1/18$, using $O(\Nthin^{2-\prodimp})$ preprocessing time, for $\prodimp = 0.063\eps$, and query time $O(\Nthin^{\eps - \queryimp})$, for $\queryimp = 0.563\eps$.
    \end{proposition}

    By plugging \cref{prop:rectangular-mmult-example,prop:thin-ds-example} into the framework of \cref{lem:quantitative-boost-template}, we  deduce the following. 

    \begin{corollary}[Example Lifted Data Structure]
        \label{cor:boost-ds-example}
        There is a data structure $\mathcal{D}$ that multiplies $N\times D$ and $D\times N$ matrices, where $D = N^{0.5000625}$, using at most $O(N^{1.9999928})$
        preprocessing time, and at most $O(N^{0.4999375})$ query time.
    \end{corollary}
    \begin{proof}
        By \Cref{prop:rectangular-mmult-example}, we can take $\alpha = 1/2$ and the function $\rho$ of \Cref{prop:rectangular-mmult-example} in the statement of \Cref{lem:quantitative-boost-template}.
        
        By \Cref{prop:thin-ds-example}, we can take $\eps = 1/18$, $\prodimp = 0.063\eps = 0.0035$, and $\queryimp = 0.563\eps \ge 0.03127$ in the statement of \Cref{lem:quantitative-boost-template}.

        By applying \Cref{lem:quantitative-boost-template} with these constants and function, we get a new data structure $\mathcal{D}$ satisfying the desired properties.
        More precisely, following the parameter settings as detailed in \Cref{remark:rectangular-reduction-parameter-dependence},
        we see that by taking $\scaledimimp = \queryimp/2 \ge 0.01563$,
        and then assigning $t=0.004$, we can achieve
            \[\dimimp = t\scaledimimp \ge 0.00006252,\]
        as well as 
            \[\querynewimp = t(\queryimp - \scaledimimp) \ge 0.00006252\]
        and
            \[\prodnewimp \ge 0.000007224,\]
        which then explains why we can multiply matrices with inner dimension 
        \[D = N^{1/2 + \dimimp} \ge  N^{0.5000625},\]
        and why we achieve 
        \[O(N^{2-\prodnewimp}) \le O(N^{1.9999928})\]
        preprocessing time and 
        \[O(N^{\alpha - \querynewimp})\le O(N^{0.4999375})\]
        query time.

        We note that we could have taken the much larger value $t = 0.00826$ and still gotten a nontrivial data structure, with larger inner dimension $D$ and better query time.
        For this choice of $t$, however, the improvement in the preprocessing time would be even smaller, $\prodnewimp \approx 6.6\times 10^{-9}$, so we chose $t=0.004$, which is close to the value $t\approx0.0041$ at which $\prodnewimp$ is largest.
    \end{proof}

    Although \Cref{cor:boost-ds-example} demonstrates we can get nontrivial data structures for multiplying $N\times D$ and $D\times N$ matrices even when $D\gg \sqrt{N}$, as the runtimes in the corollary suggest, the improvements over trivial are quite slight if we start from the bilinear structures in previous work.
    To get somewhat better quantitative bounds, in the next sections we design better starting data structures for thin matrix multiplication.

\providecommand{\blockset}{\mathfrak{B}}

\section{Data Structures from Approximate Bilinear Identities}
\label{sec:ds-from-identities}

In this section, we explain how to build data structures for thin matrix multiplication from fairly generic approximate bilinear identities, which can then be lifted to larger inner dimensions with the results of \cref{sec:datastructures}.
This framework includes the previous data structures for matrix multiplication as special cases.
It assigns to every approximate bilinear identity a number, its \emph{score}, which measures how large an inner dimension the simplest version of the construction reaches with that identity.
The construction follows the algorithm discovered by Anthropic and presented by Alman and Vassilevska Williams~\cite{AV26}, which was later applied to other identities by Majdoddin~\cite{Maj26} and by Karingula and Lovett~\cite{KL26}.
So we only state its definitions and results here, and defer all proofs to \cref{sec:building-ds}.

\subsection{The Five-Term Identity}
\label{subsec:five-term-identity}

    Our running example, which illustrates the definitions in this section and in \cref{sec:building-ds}, is a five-term identity\footnote{This identity was also used by Majdoddin~\cite{Maj26}.} studied by Coppersmith~\cite{Cop82} and attributed to Sch\"onhage, from which \cref{sec:enlarge} builds all the identities we use in this paper.
    In this subsection, we state it together with the facts about it that we use.
    The rest of this section turns these facts into the properties that our construction needs from a general identity. 

    The \emph{five-term tensor}  is
    \begin{equation}\label{fw:T5}
 T_5=\sum_{i,j\in\{1,2\}}x_iy_jz_{ij}+(p_1y_1+p_2q)\,z_0 .
\end{equation}
    It has four \emph{short} outputs $z_{ij} = x_iy_j$, which are inner products of length one, and a \emph{central} output $z_0 = p_1y_1 + p_2q$, which is an inner product of length two.
    The central output shares the right variable $y_1$ with the short outputs $z_{11}$ and $z_{21}$, but it shares no left variable with them.
    The tensor $T_5$ can be computed approximately using five products:
        \begin{align}
        &(x_1+\eps^2p_1)\,y_1\,(z_0+\eps^2z_{11})
        + x_2\,(y_1-\eps q)\,(z_0+\eps^2z_{21})
        + (x_1-\eps p_2)\,y_2\,(z_0+\eps^2z_{12})\notag\\
        &\qquad + (x_2+\eps p_2)(y_2+\eps q)\,(z_0+\eps^2z_{22})
        + (-x_1-x_2)(y_1+y_2)\,z_0
        = \eps^2T_5 + O(\eps^3).\label{eq:fw-five-identity}
        \end{align}
    This identity underlies the first construction of Coppersmith~\cite{Cop82}.
    We call the five products on the left-hand side $P_{11}$, $P_{21}$, $P_{12}$, $P_{22}$, and $P_0$, in this order, so that, for example, $P_{21} = x_2(y_1 - \eps q)$ and $P_0 = (-x_1-x_2)(y_1+y_2)$.
    We will use the following facts about this identity, all of which can be read off directly from it.

    \begin{enumerate}[label=(F\arabic*)]
        \item\label{item:T5-decoding} (Decoding.)
        The coefficient of $z_{ij}$ on the left-hand side of \cref{eq:fw-five-identity} is $\eps^2P_{ij}$, and $P_{ij} = x_iy_j + O(\eps)$.
        The coefficient of $z_0$ is $P_{11} + P_{21} + P_{12} + P_{22} + P_0$, and multiplying out shows that this sum equals $\eps^2(p_1y_1 + p_2q)$ exactly.
        So each short output $z_{ij}$ is computed from the single product $P_{ij}$, with coefficient $\eps^2$, and the central output $z_0$ is computed from all five products, each with coefficient $1$.
        In both cases, the linear combination of products vanishes modulo $\eps^2$, and its coefficient of $\eps^2$ is the output.
        \item\label{item:T5-blocks} (Two blocks.)
        The short outputs are the entries of the $2\times 1\times 2$ matrix product of the column $(x_1,x_2)^{\mathsf{T}}$ with the row $(y_1,y_2)$, and the central output is the $1\times 2\times 1$ matrix product of the row $(p_1,p_2)$ with the column $(y_1,q)^{\mathsf{T}}$.
        These two matrix products have disjoint sets of left variables, while the right variable $y_1$ appears in both.
        \item\label{item:T5-private} (Private products.)
        Sending $z_{ij}$ to $P_{ij}$ and $z_0$ to $P_0$ is a bijection between the five outputs and the five products, and it sends every output to one of the products used to compute it.
        \item\label{item:T5-weight} (A weight.)
        The product $P_0$ is used only to compute $z_0$.
        So if we give $P_0$ weight $1$ and the four products $P_{ij}$ weight $0$, then for every output, the product that \cref{item:T5-private} assigns to it is heavier than every other product used to compute it.
    \end{enumerate}

    In the terminology of \cref{subsec:fw-base,subsec:fw-powering}, \cref{item:T5-blocks} says that $T_5$ is a block tensor with two blocks, \cref{item:T5-decoding} says that the identity computes $T_5$ with $h = 2$ and determines its relevant products, \cref{item:T5-private} says that the identity has a private map and is bijective, and \cref{item:T5-weight} gives a strict weight function compatible with this private map.
    We return to each of these facts when we introduce the corresponding notion.

\subsection{Framework Summary}
\label{subsec:frameworksummery}

We return to our framework to build data structures for thin matrix multiplication from fairly generic approximate bilinear identities.
At a high level, the construction works in the following steps.
\begin{enumerate}[label=\textbf{Step \arabic*.}, leftmargin=*]
    \item We start from a fixed tensor of constant size whose outputs split into blocks, each of which is a matrix product, together with an approximate bilinear identity for it (\cref{subsec:fw-base}).
    \item We raise the identity to a large tensor power, and we only use the outputs of the power in which each block occurs a prescribed number of times. These outputs simulate a large matrix product, which we call the \emph{tile} (\cref{subsec:fw-powering}).
    \item With a weight function on the products of the identity, we choose which products of the powered identity to precompute: the \emph{light} products, which are shared by many outputs of the tile. During preprocessing, we compute them and some linear combinations of them (\cref{subsec:fw-powering,subsec:fw-building}).
    \item When we get a query for an entry of the tile, we add up a few of the stored linear combinations, and compute the few remaining products that this entry needs (\cref{subsec:fw-building}).
    \item We lift the resulting data structure for the tile to much larger matrices with \cref{lem:thin-to-fat-generic-reduction} (\cref{subsec:fw-boosting}).
\end{enumerate}
The costs of the resulting data structures depend on the identity and on our choices only through four exponents, which we call \emph{rates}.
In \cref{subsec:fw-score}, we discuss how to choose the parameters, and we introduce the score.
\Cref{subsec:fw-final} states the final theorem of this section, which gives the preprocessing and query times of our data structures in terms of the rates.

\subsection{The Base Identity}
\label{subsec:fw-base}

    In this subsection, we introduce notation for the base identity from which we build our data structures.

    Since our ultimate goal is to multiply matrices, we assume that the outputs of the tensor can be indexed into like matrices.
    Concretely, we assume that its outputs split into \emph{blocks}, each of which is itself a matrix multiplication.

    \begin{definition}[Block Tensor; \Cref{def:block-tensor}]
    \label{def:fw-block-tensor}
        Let $\baseleftvars, \basemidvars, \baserightvars$ be finite sets, and let $\blockset$ be a finite set of blocks.
        Each block $\beta\in\blockset$ comes with nonempty sets of rows $\baseleftvars_\beta\sub\baseleftvars$, middle indices $\basemidvars_\beta\sub\basemidvars$, and columns $\baserightvars_\beta\sub\baserightvars$, and the row sets of different blocks are disjoint.
        The \emph{block tensor} defined by this data is
            \[\Tbase = \sum_{\beta\in\blockset}\ \sum_{i\in\baseleftvars_\beta}\ \sum_{k\in\basemidvars_\beta}\ \sum_{j\in\baserightvars_\beta} x_{ik}\,y_{kj}\,z_{ij}.\]
        We write $\mathcal{X}$ for its set of left variables $x_{ik}$, and $\mathcal{Y}$ for its set of right variables $y_{kj}$.
    \end{definition}

    We write $\outputset$ for the set of outputs $z_{ij}$ of $\Tbase$.
    Each output $o\in\outputset$ is an inner product, and we let $\iplength(o)$ denote its length; if $o$ lies in block $\beta$, then $\iplength(o) = |\basemidvars_\beta|$.
    Since the row sets are disjoint, every left variable belongs to exactly one block.
    However, a right variable $y_{kj}$ may belong to several blocks.
    This sharing of right variables makes embedding matrix multiplication into powers of $\Tbase$ slightly tricky, but it is also what makes some identities useful.

    For example, the five-term tensor $T_5$ of \cref{fw:T5} is a partial $3\times2\times2$ matrix multiplication: identifying $x_i = x_{i1}$, $p_1 = x_{31}$, $p_2 = x_{32}$, $y_j = y_{1j}$, $q = y_{21}$, and $z_0 = z_{31}$, it has the two blocks of \cref{item:T5-blocks}, namely a short block with rows $\set{1,2}$, middle index $\set{1}$, and columns $\set{1,2}$, whose outputs are the $z_{ij}$, and a central block with row $\set{3}$, middle indices $\set{1,2}$, and column $\set{1}$, whose only output is $z_0$.
    The right variable $y_1 = y_{11}$ belongs to both blocks.

    Now suppose we have an approximate bilinear identity~\cite{BCRL79,Sch81} for $\Tbase$ (\cref{sec:prelim}) that uses a collection $\productset$ of $\baseproducts = |\productset|$ products.
    Its coefficients are polynomials in an indeterminate $\eps$ with rational coefficients, and it computes every output of $\Tbase$ as the coefficient of $\eps^{h}$ of a linear combination of the products, for a fixed integer $h\ge0$.
    For each output $o$, we let $\relproductset(o)$ be its set of \emph{relevant products}, the products that appear with nonzero coefficient in the linear combination for $o$, and we assume that all of them appear there with the same coefficient.
    For example, by \cref{item:T5-decoding}, the five-term identity~\eqref{eq:fw-five-identity} has $h = 2$, its relevant products are $\relproductset(z_{ij}) = \set{P_{ij}}$ and $\relproductset(z_0) = \productset$, and the relevant products of each output appear with the same coefficient, namely $\eps^2$ for $z_{ij}$ and $1$ for $z_0$.

    We also fix a \emph{private map}: an injective function $\privatemap\colon\outputset\to\productset$ with $\privatemap(o)\in\relproductset(o)$ for every output $o$.
    That is, $\privatemap$ assigns to each output a relevant product of its own, which we call its \emph{private product}.
    For $T_5$, we take the private map $\privatemap(z_{ij}) = P_{ij}$ and $\privatemap(z_0) = P_0$ of \cref{item:T5-private}.
    If $|\outputset| = \baseproducts$, so that $\privatemap$ is a bijection and every product is the private product of exactly one output, we say that the identity is \emph{bijective}; the identity for $T_5$ is bijective.

    The private map is useful because it also tensors up to the powered identity, where it lets us label each linear combination of products that we precompute by a single product, which bounds their number.
    The following lemma, which we prove in \cref{sec:deferred}, shows that private maps always exist, so the real constraint will be how the private map interacts with the products we decide to precompute.

    \begin{lemma}[Sizes of the Identity; \Cref{lem:base-identity-sizes}]
    \label{lem:fw-sizes}
        We have $|\mathcal{X}|\le\baseproducts$, $|\mathcal{Y}|\le\baseproducts$, and $|\outputset|\le\baseproducts$.
        Every output $o$ has at least $\iplength(o)$ relevant products.
        Moreover, the identity has a private map.
    \end{lemma}

\subsection{Powering Up the Base Identity}
\label{subsec:fw-powering}

    The tensor $\Tbase$ has constant size.
    To use its identity to multiply large matrices, we first raise it to a large tensor power (\cref{sec:prelim}).
    Let $L\ge1$ be an integer, let $\Trev$ be the tensor obtained from $\Tbase$ by swapping the roles of its left and right variables, and let
        \[\Tbig = (\Tbase^{\otimes L})\otimes(\Trev^{\otimes L}).\]
    We use $\Trev$ for the second half to make the two outer dimensions of the simulated matrix product equal, since we want to multiply $N\times D$ and $D\times N$ matrices.
    We identify the outputs and products of $\Trev$ with those of $\Tbase$, so that blocks, lengths, relevant products, the private map, and the weights introduced below carry over to $\Trev$.
    The outputs of $\Tbig$ are then strings $\bigoutput = o_1o_2\cdots o_{2L}$ of outputs of $\Tbase$, and the identity for $\Tbase$ tensors up to an identity for $\Tbig$ whose products are strings $\bigproduct = p_1p_2\cdots p_{2L}$ of products of the base identity.
    A product $\bigproduct$ is relevant to an output $\bigoutput$ exactly when $p_\ell\in\relproductset(o_\ell)$ for every index $\ell$.

    \subsubsection*{Parameterizing Which Outputs to Use}

        We will not use all outputs of $\Tbig$.
        Instead, we use a subset of outputs that is small enough to handle efficiently with a data structure, yet contains outputs with long enough inner products to simulate a large matrix multiplication.

        To that end, let $\pi$ be a probability distribution on $\outputset$ that takes rational values and is uniform within each block.
        We write $\pi(\beta)$ for the total probability of block $\beta$, and we call $L$ \emph{admissible} if $L\pi(\beta)$ is an integer for every block $\beta$.
        We call an output $\bigoutput = o_1\cdots o_{2L}$ of $\Tbig$ \emph{selected} if, for every block $\beta$, exactly $L\pi(\beta)$ of $o_1,\dots,o_L$ lie in $\beta$, and likewise exactly $L\pi(\beta)$ of $o_{L+1},\dots,o_{2L}$ lie in $\beta$.
        We take $\pi$ uniform within each block because the outputs of a fixed sequence of blocks form a single matrix product, and we constrain the two halves separately because the first half will index the rows of the matrix product we simulate, while the second half will index its columns.

        Let $H(\pi)$ be the entropy of $\pi$, and let
            \[\avglogiplength = \sum_{o\in\outputset}\pi(o)\log\grp{\iplength(o)}\]
        be the expected log-length of the inner product of a random output drawn from $\pi$, which we assume to be positive.

    \subsubsection*{Embedding Matrix Multiplication into the Identity}

        The selected outputs simulate a matrix product.
        Some care is needed, however, since a right variable that is shared between blocks can only receive one value.
        We handle this by fixing a consistent labeling of the middle and column indices, shared by all sequences of blocks, so that a shared right variable receives the same matrix entry in every sequence of blocks that uses it (\cref{lem:common-labels}).
        This leads to the following lemma.

        \begin{lemma}[The Tile; \Cref{lem:tile-embedding}]
        \label{lem:fw-tile}
            For every sufficiently large admissible $L$, there are dimensions
                \begin{equation}
                \label{eq:fw-tile-dimensions}
                N_0 = e^{L\cdot H(\pi)}\cdot L^{-O(1)}\qquad\text{and}\qquad D_0 = e^{2L\cdot\avglogiplength}\cdot L^{-O(1)},
                \end{equation}
            and maps that place an $N_0\times D_0$ matrix $A$ and a $D_0\times N_0$ matrix $B$ linearly into the left and right inputs of $\Tbig$, such that every entry of $AB$ equals a different selected output of $\Tbig$, evaluated at these inputs.
            These maps can be computed deterministically in $\baseproducts^{2L}\cdot\poly(L)$ time.
        \end{lemma}

        We call the matrix product of \cref{lem:fw-tile} the \emph{tile}.
        Its outer dimension $N_0$ is about the number of first halves of selected outputs, and its inner dimension $D_0$ is about the common length $\exp(2L\cdot\avglogiplength)$ of the inner products of the selected outputs.
        We call
            \[\nu = \frac{H(\pi)}{2\avglogiplength}\]
        the \emph{tile exponent}, so that $N_0 = D_0^{\nu + o(1)}$.

    \subsubsection*{Parameterizing Which Products to Precompute}

        To keep the preprocessing time low, we will not evaluate all products of the identity for $\Tbig$.
        Instead, we precompute a specially chosen subset of them, small enough to keep the preprocessing cheap, yet expressive enough that a query only needs a few new products.

        To that end, let $\wt(\cdot)$ assign a nonnegative weight to each product $p\in\productset$.
        We require the weights to be \emph{compatible} with the private map, in the following sense:
        \begin{itemize}
            \item for every output $o$ and every $p\in\relproductset(o)$, we have $\wt(p)\le\wt(\privatemap(o))$, that is, the private product of an output is one of its heaviest relevant products, and
            \item $\wt(\privatemap(o))$ only depends on the block $\beta$ of $o$; we denote it by $\wt(\beta)$.
        \end{itemize}
        We say the weight function is \emph{strict} if its values are integers and $\wt(p)<\wt(\privatemap(o))$ for every output $o$ and every relevant product $p\neq\privatemap(o)$ of $o$.

        Let $\mu = \sum_{\beta\in\blockset} \pi(\beta)\wt(\beta)$ be the expected weight of the private product of a random output drawn from $\pi$, and let $\threshold$ be a threshold with $0\le\threshold\le\mu$.
        We only precompute products $\bigproduct = p_1\cdots p_{2L}$ whose average weight $\frac{1}{2L}\sum_{\ell=1}^{2L}\wt(p_\ell)$ is at most $\threshold$, and we call such products \emph{light}.

        Intuitively, we assign lower weights to products that are relevant to many outputs, so that the light products are the ones shared by many selected outputs.
        In prior work~\cite{AV26,Maj26}, the corresponding rule amounted to singling out the private product of the central output, and only precomputing products of the power in which it shows up few times.
        For $T_5$, this is captured by setting $\wt(P_0) = 1$ and $\wt(P_{ij}) = 0$, which by \cref{item:T5-weight} is a strict weight function compatible with the private map above.

\subsection{Building the Data Structure}
\label{subsec:fw-building}

    We now build a bilinear data structure, in the sense of \cref{subsec:bilinear-data-structures}, for the tile.

    \subsubsection*{Intuition}

        At each product $\bigproduct$, the identity for $\Tbig$ multiplies two numbers: the value $\Phi_{\bigproduct}$ of the left linear form of $\bigproduct$ on the inputs of \cref{lem:fw-tile}, and the value $\Psi_{\bigproduct}$ of its right linear form.
        Each entry of the tile can be read off from the \emph{leaf sum}
            \[\mathcal{S}_{\bigoutput} = \sum_{\bigproduct\text{ relevant to }\bigoutput}\Phi_{\bigproduct}\Psi_{\bigproduct}\]
        of the corresponding selected output $\bigoutput$.
        Evaluating this sum directly would be far too slow, since it typically has many more terms than the length of the inner product that $\bigoutput$ computes.
        Instead, we split the sum into a part that involves light products, which are shared by many outputs and which we aggregate during preprocessing, and a part that involves the few remaining products, which we compute at query time.

    \subsubsection*{Boxes}

        We aggregate light products by grouping them into boxes.
        For outputs $o_1,\dots,o_k$ and products $p_{k+1},\dots,p_{2L}$, the \emph{box}
            \[\mathfrak{b} = (\ast_{o_1},\dots,\ast_{o_k},p_{k+1},\dots,p_{2L})\]
        is the set of products whose $\ell^{\text{th}}$ coordinate is relevant to $o_\ell$ for $\ell\le k$ and equals $p_\ell$ for $\ell > k$, and its \emph{value} is the sum of $\Phi_{\bigproduct}\Psi_{\bigproduct}$ over its products.
        We name the box by the pair $(\kappa,k)$, where $\kappa$ is the product obtained by replacing each symbol $\ast_{o_\ell}$ by the private product $\privatemap(o_\ell)$.
        This is where the private map is used: since it is injective, the pair $(\kappa,k)$ determines the box.
        We only store boxes whose names $\kappa$ are light, so the number of stored values is at most $2L+1$ times the number of light products.
        By the first compatibility condition, no product in a box is heavier than its name, so a box with a light name contains only light products.
        At query time, the leaf sum of $\bigoutput$ is the sum of the values of a few stored boxes, which together contain exactly the light products relevant to $\bigoutput$, and of the products relevant to $\bigoutput$ that are not light (\cref{lem:query-decomposition}).

    \subsubsection*{Counting}

        It remains to count the stored values and the terms in a query.
        Both counts use exponential moments.
        For a parameter $\theta\ge0$, define
            \begin{equation}
            \label{eq:fw-moments}
            f = \log\sum_{p\in\productset}e^{-\theta\cdot\wt(p)} + \theta\threshold \qquad\text{and}\qquad \xi = \sum_{\beta\in\blockset}\pi(\beta)\log Z_\beta + \mu - \threshold,
            \end{equation}
        where $Z_\beta = \max_{o\in\beta}\sum_{p\in\relproductset(o)}e^{-(\wt(\privatemap(o)) - \wt(p))}$.
        Intuitively, $e^{2Lf}$ bounds the number of light products, and $e^{2L\xi}$ bounds the number of terms in a query.

        \begin{lemma}[Stored Values and Queries; \Cref{lem:query-decomposition,lem:stored-value-counts}]
        \label{lem:fw-boxes}
            For every sufficiently large admissible $L$, there is a set of at most $(2L+1)e^{2Lf}$ stored values with the following properties.
            \begin{itemize}
                \item Each stored value is a sum of products $\Phi_{\bigproduct}\Psi_{\bigproduct}$, and all stored values can be computed from the light products using at most $\baseproducts$ additions per stored value, in $e^{2Lf}\cdot\poly(L)$ time in total.
                \item For every selected output $\bigoutput$, the leaf sum $\mathcal{S}_{\bigoutput}$ is a sum of at most $e^{2L\xi}\cdot\poly(L)$ terms, each of which is either a stored value or a product $\Phi_{\bigproduct}\Psi_{\bigproduct}$ for some $\bigproduct$ relevant to $\bigoutput$, and these terms can be found in $e^{2L\xi}\cdot\poly(L)$ time.
            \end{itemize}
        \end{lemma}

    \subsubsection*{The Data Structure for One Tile}

        We can now bound the costs of the data structure for the tile.
        Encoding the inputs of the tile with the identity for $\Tbig$ costs about $\baseproducts^{2L}$ operations, the light products and the stored values cost about $e^{2Lf}$, and a query costs about $e^{2L\xi}$.
        By \cref{eq:fw-tile-dimensions}, these counts are powers of the dimensions of the tile: we have $\baseproducts^{2L} = N_0D_0^{E + o(1)}$, $e^{2Lf} = N_0^2D_0^{-\Gamma + o(1)}$, and $e^{2L\xi} = D_0^{Q + o(1)}$, where
            \begin{equation}
            \label{eq:fw-rates}
            E = \frac{2\log\baseproducts - H(\pi)}{2\avglogiplength}, \qquad \Gamma = \frac{H(\pi) - f}{\avglogiplength}, \qquad Q = \frac{\xi}{\avglogiplength}.
            \end{equation}
        We call $E$ the \emph{encoding rate}, $\Gamma$ the \emph{table saving}, since it measures how much smaller than $N_0^2$ the table of stored values is, and $Q$ the \emph{query exponent}.
        Together with the tile exponent $\nu$, these are the four \emph{rates} of our data structures.
        Since the leaf sums are polynomials in $\eps$, we work with $O(L)$ values of $\eps$ at once and recover the desired coefficient by interpolation, which gives the following.

        \begin{lemma}[One Tile; \Cref{thm:ds-from-base-identity}]
        \label{lem:fw-one-tile}
            For every sufficiently large admissible $L$, there is a bilinear data structure for multiplying $N_0\times D_0$ and $D_0\times N_0$ matrices with
                \[\Tenc \le \OO(N_0D_0^{E}),\qquad \Ppre + \Tbox \le \OO(N_0^2D_0^{-\Gamma}),\qquad \Tquery\le\OO(D_0^{Q}),\]
            whose query circuits can be constructed in $\OO(D_0^{Q})$ time.
        \end{lemma}

        The tile has inner dimension $D_0 = N_0^{1/\nu + o(1)}$, so this is a data structure for thin matrix multiplication.
        On its own, it does not save anything yet, since its encodings consist of about $N_0D_0^{E} = N_0^{1+E/\nu}$ values, which is at least $N_0^2$ because $E\ge\nu$ (\cref{prop:fw-score}).
        Instead, we use it as the thin data structure in \cref{lem:thin-to-fat-generic-reduction}, which applies it to many pairs of strips of larger inputs.

\subsection{Lifting to Larger Matrices}
\label{subsec:fw-boosting}

    We now apply the data structure for one tile to larger inputs.
    Given $A\in\F^{N\times D}$ and $B\in\F^{D\times N}$ with $N\ge N_0$, we pad $A$ and $B$ with zeros, split the rows of $A$ and the columns of $B$ into $\scaleout = \lceil N/N_0\rceil$ strips of size $N_0$, and split the inner dimension into $\scalein = \lceil D/D_0\rceil$ \emph{middle blocks} of size $D_0$ (not to be confused with the blocks of $\Tbase$).
    By \cref{lem:thin-to-fat-generic-reduction} with $\Nthin = N_0$ and $\Dthin = D_0$, and \cref{eq:new-preprocessing-time,eq:new-query-time}, we obtain a bilinear data structure with preprocessing time
        \[\OO\grp{ND\cdot D_0^{E-1} + D_0^{2\nu-\Gamma}\cdot\MM(\scaleout,\scalein,\scaleout)}\]
    and query time $\OO(D\cdot D_0^{Q-1})$ (\cref{cor:ds-many-middle-blocks}); the term $\scaleout^2\Tbox$ of \cref{eq:new-preprocessing-time} is dominated by the second term, since $\MM(\scaleout,\scalein,\scaleout)\ge\scaleout^2$.
    Intuitively, the first term is the cost of encoding every strip of the inputs, and the second term is the cost of the rectangular products that compute the stored values of all pairs of strips at once; a query runs a query of the tile in each of the $\scalein$ middle blocks.

    Writing these bounds in terms of exponents, with $D = N^{\delta}$ and $D_0 = N^{\delta_0 + o(1)}$, the preprocessing time becomes $N^{\max\set{p_{\textup{enc}},p_{\textup{tab}}}+o(1)}$ and the query time becomes $N^{q_{\textup{query}}+o(1)}$, where $p_{\textup{enc}}$, $p_{\textup{tab}}$, and $q_{\textup{query}}$ are given in \cref{eq:fw-exponents} below.
    The exponent $\delta_0$ of the tile size trades off these costs.
    For $\delta_0 = \delta$, there is a single middle block, so no rectangular product is needed, and the preprocessing time is $\OO(ND^{E} + N^2D^{-\Gamma})$.
    This works for inner dimensions up to about $N^{1/\nu}$, since the tile must fit into the inputs, and it keeps the encodings subquadratic only up to about $N^{1/E}$.
    As $\delta_0$ decreases, the encodings get cheaper, while the rectangular products get more expensive and each query runs in more middle blocks; this lets us handle larger inner dimensions.

\subsection{Choosing the Parameters and the Score Function}
\label{subsec:fw-score}

    The results above reduce the analysis of our data structures to the four rates $\nu$, $E$, $\Gamma$, and $Q$.
    These rates depend on the identity only through the number $\baseproducts$ of its products, the sizes of its blocks, and the weights of the relevant products of its outputs, and they depend on the lengths of the inner products only through the denominator $\avglogiplength$.
    We now discuss how to choose the parameters, and then which identities are good.

    The counting parameter $\theta$ only appears in $f$, so we choose it to minimize $f$.
    Lowering the threshold $\threshold$ makes fewer products light, which decreases the number of stored values but increases the number of products we compute at query time; so it raises both the table saving $\Gamma$ and the query exponent $Q$.
    Scaling the weights and the threshold by a common factor does not change which products are light, nor $f$ after re-optimizing $\theta$, but it does change $\xi$, and hence $Q$.
    Finally, the distribution $\pi$ determines both the shape of the tile, through $\nu$, and the cost of its encodings, through $E$.

    Which identities are good for this method?
    Our goal is to handle inner dimensions that are as large as possible, and the first obstacle is the cost of the encodings.
    With one middle block and $D = N^{\delta}$, the encodings cost about $ND^{E} = N^{1+\delta E}$, which is subquadratic only if $\delta < 1/E$.
    The encoding rate is always at least the tile exponent: the entropy of a distribution on $\outputset$ is at most $\log|\outputset|$, and $|\outputset|\le\baseproducts$ by \cref{lem:fw-sizes}, so $2\log\baseproducts - H(\pi)\ge H(\pi)$, that is, $E\ge\nu$.
    Equality holds exactly when the identity is bijective and $\pi$ is the uniform distribution on the outputs.
    In this case, the encodings of a tile cost about as much as the number $N_0^2$ of its entries, so no work is wasted on the encodings; in all other cases, $E > \nu$.
    This suggests measuring an identity at the uniform distribution: for a bijective identity, it is the one distribution for which the limit $1/E$ imposed by the encodings equals the limit $1/\nu$ imposed by the size of the tile.
    Other distributions can lower $E$ by putting more weight on long outputs, but then work is wasted on the encodings, and the table and query costs have to be analyzed separately.

    \begin{definition}[Score; \Cref{def:score}]
    \label{def:fw-score}
        Let $U$ be the uniform distribution on $\outputset$.
        The \emph{score} of the identity is the reciprocal of the encoding rate $E$ for $\pi = U$, namely
            \[\sigma = \frac{2\cdot\overline{\iplength}(U)}{2\log\baseproducts - \log|\outputset|},\qquad\text{where}\qquad \overline{\iplength}(U) = \frac{1}{|\outputset|}\sum_{o\in\outputset}\log\grp{\iplength(o)}.\]
        For a bijective identity, this simplifies to $\sigma = 2\cdot\overline{\iplength}(U)/\log\baseproducts$.
    \end{definition}

    In words, for a bijective identity, the score is twice the average log-length of the outputs, divided by the logarithm of the number of products.
    The following proposition records the facts above.

    \begin{proposition}[What the Score Measures; \Cref{prop:score-meaning}]
    \label{prop:fw-score}
        The following hold.
        \begin{enumerate}[label=(\roman*)]
            \item For every $\pi$, we have $E\ge\nu$, with equality exactly when the identity is bijective and $\pi = U$, in which case $\nu = E = 1/\sigma$.
            \item With one middle block and $D = N^{\delta}$, the encodings consist of $\widetilde{\Theta}(ND^{E})$ values, so they have size $O(N^{2-\gamma})$ for a constant $\gamma > 0$ only if $\delta < 1/E$, and for $\pi = U$ only if $\delta < \sigma$.
        \end{enumerate}
    \end{proposition}

    Conversely, for a bijective identity with a strict weight function, every inner dimension $N^{\delta}$ with $\delta < \sigma$ is achieved with one middle block, with subquadratic preprocessing and queries as fast as desired (\cref{thm:fw-ds}\ref{item:fw-ds-score} below).
    So for a bijective identity with a strict weight function and $\pi = U$, the score is exactly the supremum of the exponents $\delta$ for which one middle block works.
    However, this only concerns the simplest version of the construction.
    With other distributions and weights, and with many middle blocks, the construction goes beyond $N^{\sigma}$.
    For instance, with the bounds of~\cite{Uzn26,ABZ26}, every bijective identity with a strict weight function and positive score reaches inner dimensions beyond $\sqrt N$ (\cref{thm:fw-ds}\ref{item:fw-ds-score}).

    The score does not change under tensor powers, since $\overline{\iplength}(U)$, $\log\baseproducts$, and $\log|\outputset|$ all scale by the same factor.
    It increases, however, if the same products compute longer outputs, which is the idea behind the enlargement of \cref{sec:enlarge}.

    \subsubsection*{Examples}

        Sch\"onhage's identity~\cite{Sch81} with parameters $k_1,k_2\ge 2$ has two blocks that share no variables: an outer product with $k_1k_2$ outputs of length one, and one inner product of length $(k_1-1)(k_2-1)$.
        It uses $k_1k_2+1$ products and is bijective, so its score is
            \[\sigma = \frac{2\log((k_1-1)(k_2-1))}{(k_1k_2+1)\log(k_1k_2+1)}.\]
        This is $0.1204$ for the identity with $k_1 = k_2 = 3$ used in~\cite{AV26}, and $0.1018$ for the identity with $k_1 = 2$ and $k_2 = 3$ whose powers Karingula and Lovett~\cite{KL26} use.
        However, the identity that Karingula and Lovett~\cite{KL26} actually use is the restriction of a power of Sch\"onhage's identity for $k_1 = 2$ and $k_2 = 3$ to the outputs that use the inner product in exactly one of the factors.
        This identity is not bijective, since it uses more products than it has outputs, so $E > \nu$ even for $\pi = U$ (\cref{subsec:score-function}).

        The five-term identity looks like Sch\"onhage's identity for $k_1 = k_2 = 2$, which also has five products and an outer product with four outputs.
        However, its two blocks share the right variable $y_1$, which lets its inner product have length two instead of one.
        So its score is $\sigma = 2\log2/(5\log5) = 0.1723$, which matches the limit $D\le N^{0.172}$ of the construction of Majdoddin~\cite{Maj26}, while Sch\"onhage's identity for $k_1 = k_2 = 2$ has score zero.

\subsection{The Final Theorem}
\label{subsec:fw-final}

    We can now state the main result of this section, which collects the data structures we obtain from a base identity.
    Recall from \cref{sec:datastructures} that a bilinear data structure gives, for arbitrary input matrices, a deterministic data structure with the same preprocessing and query times, by evaluating its circuits.
    Below, $\rho(\cdot)$ denotes a rectangular overhead as in \cref{sec:prelim}, not to be confused with the private map $\privatemap$.

    \begin{theorem}[Data Structures from a Base Identity]
    \label{thm:fw-ds}
        Fix a block tensor $\Tbase$ with an identity and a private map.
        For items \ref{item:fw-ds-one-block} and \ref{item:fw-ds-many-blocks}, also fix a compatible weight function, a distribution $\pi$ on $\outputset$ with rational values that is uniform within each block and has $\avglogiplength > 0$, a threshold $0\le\threshold\le\mu$, and a parameter $\theta\ge 0$, and let $\nu, E, \Gamma, Q$ be the rates defined in \cref{subsec:fw-powering,subsec:fw-building}.
        \begin{enumerate}[label=(\roman*)]
            \item\label{item:fw-ds-one-block} (One middle block.) For every fixed $\Delta < 1/\nu$ and $2\le D\le N^{\Delta}$, arbitrary $A\in\F^{N\times D}$ and $B\in\F^{D\times N}$ admit a deterministic data structure with preprocessing time and space $\OO(ND^E + N^2D^{-\Gamma})$ and worst-case query time $\OO(D^Q)$ for adaptive queries.
            In particular, any $M$ entries of $AB$ are computed in $\OO(ND^E + N^2D^{-\Gamma} + MD^Q)$ time.
            This does not use any bound on rectangular matrix multiplication.
            \item\label{item:fw-ds-many-blocks} (Many middle blocks.) Suppose that $\omega(1,s,1)\le 2 + \rho(s)$ for all $s\ge 0$.
            Fix constants $0 < \delta_0\le\delta$ with $\nu\delta_0 < 1$, where the tiles will have inner dimension $N^{\delta_0+o(1)}$, and let
                \begin{equation}
                \label{eq:fw-exponents}
                p_{\textup{enc}} = 1 + \delta + \delta_0(E - 1), \qquad p_{\textup{tab}} = 2 - \delta_0\Gamma + (1 - \nu\delta_0)\cdot\rho\grp{\frac{\delta - \delta_0}{1 - \nu\delta_0}}, \qquad q_{\textup{query}} = \delta - \delta_0(1-Q)
                \end{equation}
            be the exponents of the cost of the encodings, of the cost of the table of stored values, and of the query time.
            Then for $D = N^\delta$, arbitrary $A\in\F^{N\times D}$ and $B\in\F^{D\times N}$ admit a deterministic data structure with preprocessing time and space $N^{\max\set{p_{\textup{enc}},p_{\textup{tab}}}+o(1)}$ and worst-case query time $N^{q_{\textup{query}}+o(1)}$ for adaptive queries.
            In particular, any $M = N^{\zeta}$ entries of $AB$ are computed in $N^{\max\set{p_{\textup{enc}},\,p_{\textup{tab}},\,\zeta+q_{\textup{query}}}+o(1)}$ time.
            \item\label{item:fw-ds-score} (The score.) Suppose that the identity is bijective, admits a strict compatible weight function, and has score $\sigma > 0$.
            Then for all fixed constants $0 < \delta < \sigma$ and $q_0 > 0$, there is a constant $\gamma > 0$ such that for $D = N^\delta$, arbitrary $A\in\F^{N\times D}$ and $B\in\F^{D\times N}$ admit a deterministic data structure with preprocessing time and space $O(N^{2-\gamma})$ and worst-case query time $O(D^{q_0})$ for adaptive queries, without using any bound on rectangular matrix multiplication.
            Moreover, with the bound on rectangular matrix multiplication from \cref{prop:rectangular-mmult-example}, there are constants $\delta_1,\gamma_1 > 0$ such that for $D = N^{1/2+\delta_1}$, arbitrary $A\in\F^{N\times D}$ and $B\in\F^{D\times N}$ admit a deterministic data structure with preprocessing time and space $O(N^{2-\gamma_1})$ and worst-case query time $O(N^{1/2-\gamma_1})$ for adaptive queries.
        \end{enumerate}
        All these data structures are given by bilinear data structures.
        These statements hold over every field of characteristic zero.
        The $\OO$ notation hides factors polynomial in $\log N$.
    \end{theorem}

    Item~\ref{item:fw-ds-one-block} is \cref{thm:ds-from-base-identity}\ref{item:ds-one-block}, which uses tiles with $D_0\ge D$ in a single middle block, and pads the inner dimension.
    Item~\ref{item:fw-ds-many-blocks} is \cref{cor:ds-many-middle-blocks}, applied to the tile for the smallest admissible $L$ with $D_0\ge N^{\delta_0}$.
    Since the admissible values of $L$ are the multiples of a fixed integer, consecutive ones change $D_0$ by a constant factor, so $D_0 = N^{\delta_0+o(1)}$, and $N_0 = D_0^{\nu+o(1)}\le N$ since $\nu\delta_0 < 1$.
    If $D_0 > D$, which for large $N$ happens only if $\delta_0 = \delta$, we first pad the inner dimension to $D_0$, which changes the bounds by at most a constant factor.
    Item~\ref{item:fw-ds-score} is \cref{prop:score-meaning}\ref{item:score-achievable} and \cref{cor:score-beyond-sqrt}, which use $\pi = U$ with suitable weights, threshold, and $\theta$.
    Its second part follows from its first part and \cref{lem:quantitative-boost-template} with $\alpha = 1/2$.

    To apply \cref{thm:fw-ds}, it remains to choose a good identity and good values of $\pi$, the weights, $\threshold$, $\theta$, and $\delta_0$.
    In \cref{sec:enlarge}, we construct identities with larger scores than the five-term identity, and afterwards we choose the parameters and put everything together.

\section{Enlargement}\label{sec:enlarge}\label{enl:cw-section}

In this section, we construct the identities that we use in our data structures. Recall from \cref{thm:fw-ds}\ref{item:fw-ds-score} that a bijective identity (one with as many outputs as products) with a strict weight function and score $\sigma>0$ gives data structures for multiplying $N\times D$ and $D\times N$ matrices with truly subquadratic preprocessing time, and query time $O(D^{q_0})$ for any constant $q_0>0$, for all inner dimensions $D=N^\delta$ with $\delta<\sigma$. Our goal here is to take a bijective identity and methodically turn it into a better bijective identity, i.e., one with a larger score. A bijective identity with $r$ products has $r$ outputs, so by \cref{def:fw-score} with $\baseproducts = r$, its score is
\[
 \sigma=\frac{2}{r\log r}\sum_{w\in\outputset}\log\iplength(w),
\]
where $\outputset$ is its set of outputs, and $\iplength(w)$ is the length of the output $w\in\outputset$, i.e., the number of summands of the inner product $w$. For example, the output $z_0=p_1y_1+p_2q$ of the five-term identity~\eqref{eq:fw-five-identity} has length $2$. Thus, we would like to compute longer outputs with the same number of products. At the end of the section, we apply our construction to the five-term identity, and obtain bijective identities with scores up to $0.19002$.

There are two natural approaches to this from prior work which one could try. We describe them next, and explain why neither of them works on its own, although we will build on them both below.

\paragraph{Tensor Powers.}
Recall from \cref{sec:prelim} that the products of an identity with $r$ products are $(Ux)_i(Vy)_i$ for $i\in[r]$, where $x$ and $y$ are the vectors of its $n_A$ left and $n_B$ right variables, and the encoding matrices $U$ and $V$ are $r\times n_A$ and $r\times n_B$ matrices whose entries are polynomials in $\eps$ with rational coefficients. So each product is a linear combination of the left variables times a linear combination of the right variables. The identity computes each output $w\in\outputset$ as a linear combination of its products,
\begin{equation}\label{enl:identity}
 \sum_{i=1}^rC_{wi}\,(Ux)_i\,(Vy)_i=\eps^hq_w+O(\eps^{h+1}),
\end{equation}
where $q_w$ is the bilinear form in $x$ and $y$ that the identity computes at the output $w$ (for example, $p_1y_1+p_2q$ at the output $z_0$ of the five-term identity), the coefficients $C_{wi}$ of this linear combination (the decoding coefficients) are polynomials in $\eps$, $h\ge0$ is an integer, and $O(\eps^{h+1})$ stands for an error term, which is a polynomial in $\eps$ and the variables that is divisible by $\eps^{h+1}$. We say that the identity computes its outputs at degree $h$.

Substituting the identity into each of its own products gives an identity for the tensor square of the tensor that it computes. Its products, left variables, right variables, and outputs are the pairs of products, left variables, right variables, and outputs of the original identity, its encoding matrices are the Kronecker products $U\otimes U$ and $V\otimes V$, its decoding matrix is $C\otimes C$, and it computes its outputs at degree $2h$. If the identity computes a block tensor (in the sense of \cref{def:fw-block-tensor}), then its tensor square computes the tensor square of this block tensor, which is again a block tensor, whose blocks are the pairs of blocks of the original one. Recall from \cref{subsec:fw-base} that the relevant products of an output are the products whose decoding coefficients for this output are nonzero. As in \cref{subsec:fw-powering}, the relevant products of an output $(w,w')$ of the tensor square are the pairs $(i,i')$ of a relevant product $i$ of $w$ and a relevant product $i'$ of $w'$, and $(w,w')$ is an inner product of length $\iplength(w)\iplength(w')$.

In particular, if the identity is bijective, then its tensor square has $r^2$ products and $r^2$ outputs, so it is bijective too, and its score is
\[
 \frac{2}{r^2\log r^2}\sum_{w,w'\in\outputset}\log\bigl(\iplength(w)\iplength(w')\bigr)=\frac{2}{r\log r}\sum_{w\in\outputset}\log\iplength(w)=\sigma .
\]
Thus, taking tensor powers gives larger bijective identities, with longer outputs, but it does not change the score since the lengths and the number of products both multiply.

\paragraph{The Construction of Coppersmith and Winograd.}
Coppersmith and Winograd~\cite{CW82} showed how to take an approximate bilinear identity with a certain structure, and add a new output to it, which is an inner product in new variables, without adding any new products (i.e., without increasing the border rank). They used this construction to show that no single approximate bilinear identity gives the exact value of $\omega$ through the asymptotic sum inequality~\cite{Sch81}.

This is quite similar to what we would like here. However, a part of the structure needed for their result to apply is that the number of products must be more than the number of outputs, and a bijective identity never has this structure, since it has as many outputs as products\footnote{For an identity with the same number of outputs as products, their construction first adds some new products, and then adds only one new output, so the result is in general not bijective, and \cref{thm:fw-ds}\ref{item:fw-ds-score} does not apply to it. For instance, if we apply their construction~\cite[Corollary~3.1]{CW82} (see also~\cite[Section~5]{AL26}) to the third tensor power of the five-term identity, which has $125$ products and $125$ outputs, we get an identity with $125+8=133$ products but only $126$ outputs, whose new output is an inner product of length $42$ in new variables.}.

In this section, we build on both approaches. We take the tensor square of an identity, and then, instead of adding a new output as Coppersmith and Winograd do, we lengthen one of its outputs without adding any products, that is, we turn it into a longer inner product, using new variables. The result is again a bijective identity, but with a larger score than the identity we started with. We call this \defn{enlargement}.

\subsection{The Main Idea}\label{enl:idea-section}

Our construction focuses on optimizing for a simple count. Suppose that one of the outputs $w_0$ of an identity is an inner product of length $d$, and that the identity computes $w_0$ as the sum of all its products, with no error term, that is,
\begin{equation}\label{enl:central}
 \sum_{i=1}^r(Ux)_i\,(Vy)_i=\eps^h\sum_{k=1}^dx_{u_k}y_{v_k}
\end{equation}
for some distinct $u_1,\dots,u_d\in[n_A]$ and some distinct $v_1,\dots,v_d\in[n_B]$. Equivalently, in~\eqref{enl:identity} for $w=w_0$, all the decoding coefficients $C_{w_0i}$ are one, and there is no $O(\eps^{h+1})$ term. We call such an output a \defn{central output}. If we write $U_{\cdot u}$ and $V_{\cdot v}$ for the columns of $U$ and $V$ corresponding to $x_u$ and $y_v$, then the left-hand side of~\eqref{enl:central} is
\[
 x^{\T}U^{\T}V\,y=\sum_{u\in[n_A]}\sum_{v\in[n_B]}\bigl(U_{\cdot u}\cdot V_{\cdot v}\bigr)\,x_uy_v,\qquad\text{where}\qquad U_{\cdot u}\cdot V_{\cdot v}=\sum_{i=1}^rU_{iu}V_{iv},
\]
so~\eqref{enl:central} says that $U_{\cdot u}\cdot V_{\cdot v}=\eps^h$ if $(u,v)=(u_k,v_k)$ for some $k\in[d]$, and $U_{\cdot u}\cdot V_{\cdot v}=0$ otherwise. Moreover, if the identity computes a block tensor, as all of our identities do, then the columns of $U$ are linearly independent, and so are the columns of $V$ (as vectors whose entries are rational functions of $\eps$).\footnote{Suppose that $U\lambda=0$ for a nonzero vector $\lambda$. We may assume that the entries of $\lambda$ are polynomials in $\eps$, and that their constant terms form a nonzero vector $\lambda_0\in\Q^{n_A}$. Substituting $x=\lambda$ into~\eqref{enl:identity} shows that $q_w(\lambda_0,y)=0$ for every output $w$. But if $x_{ik}$ is a left variable of a block tensor (in the notation of \cref{def:fw-block-tensor}) and $j$ is a column of its block, then the coefficient of $y_{kj}$ in $q_{z_{ij}}(\lambda_0,y)$ is the entry of $\lambda_0$ at $x_{ik}$. So $\lambda_0=0$, a contradiction. The same argument applies to $V$.} Then
\begin{equation}\label{enl:room}
 n_A+n_B\le r+d .
\end{equation}
In other words, such an identity has at most $r+d$ variables. To see why this is the case, consider the $n_A-d$ left variables $x_u$ which do not occur in $w_0$, that is, which are not among $x_{u_1},\dots,x_{u_d}$. By the above, the column $U_{\cdot u}$ of each of them is orthogonal to all the columns of $V$. So the $n_B$ columns of $V$, which are linearly independent, lie in the orthogonal complement of $n_A-d$ linearly independent vectors of length $r$, which has dimension $r-(n_A-d)$. Hence $n_B\le r-(n_A-d)$, which is~\eqref{enl:room}.

The inequality~\eqref{enl:room} is useful because it bounds the length of the central output. Indeed, since $n_A-d$ of the left variables and $n_B-d$ of the right variables do not occur in $w_0$, we can rewrite~\eqref{enl:room} as
\[
 d\le r-(n_A-d)-(n_B-d).
\]
That is, the central output is at most as long as the number of products minus the number of variables that do not occur in it. In our construction, we will not add any products, and we will only delete or add variables that occur in the central output. So this inequality bounds how long we can make the central output, and if an identity has strict inequality in~\eqref{enl:room}, then~\eqref{enl:room} leaves room to lengthen its central output.

\paragraph{Lengthening the Central Output.}
Next, we use~\eqref{enl:room} to bound how much we can lengthen the central output of a tensor square. If $w_0$ is a central output of length $d$, then $(w_0,w_0)$ is a central output of the tensor square of length $d^2$, whose summands are the products of the pairs $(x_{u_k},x_{u_l})$ and $(y_{v_k},y_{v_l})$, for $k,l\in[d]$, each of which is a single variable of the tensor square. Suppose that our identity has equality in~\eqref{enl:room}, and let $a=n_A-d$ and $b=n_B-d$ be the numbers of its left and right variables which do not occur in $w_0$, so that $r=a+b+d$. The tensor square has $r^2=(a+b+d)^2$ products. A left variable of the tensor square is a pair of left variables, and it occurs in $(w_0,w_0)$ if and only if both of them occur in $w_0$, so $(a+d)^2-d^2=a^2+2ad$ left variables of the tensor square do not occur in $(w_0,w_0)$. Similarly, $b^2+2bd$ right variables do not occur in it. If we keep these variables and do not add any products, then~\eqref{enl:room}, applied to the tensor square and its central output $(w_0,w_0)$, allows us to lengthen $(w_0,w_0)$ from length $d^2$ to length at most
\begin{equation}\label{enl:gain}
 d'=(a+b+d)^2-(a^2+2ad)-(b^2+2bd)=d^2+2ab .
\end{equation}
Intuitively, if we expand $(a+b+d)^2$, then $a^2+2ad$ and $b^2+2bd$ count the left and right variables of the tensor square which do not occur in $(w_0,w_0)$, and $d^2$ is the current length of $(w_0,w_0)$, but nothing in the tensor square corresponds to the cross term $2ab$, since every variable of the tensor square is a pair of two left variables or of two right variables. This type of calculation is inspired by the work of Coppersmith and Winograd~\cite[Theorem~B]{CW82}, where a similar one arises (see also~\cite[Theorem~6.2]{AL26}).

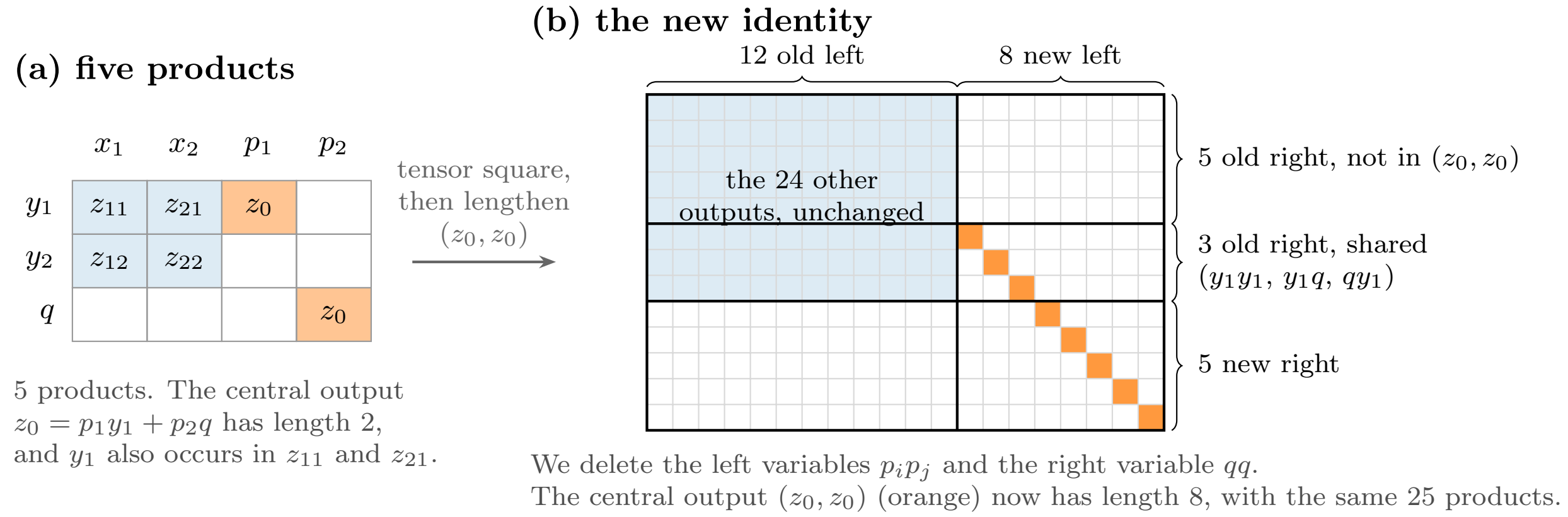
\begin{figure}[t]
\centering
\resizebox{\textwidth}{!}{%
\begin{tikzpicture}[font=\footnotesize]
\begin{scope}
\def\cwd{0.78}\def\cht{0.56}
\node[font=\small\bfseries,anchor=west] at (-0.75,1.15) {(a) five products};
\foreach \c/\n in {0/{x_1},1/{x_2},2/{p_1},3/{p_2}} \node at ({(\c+0.5)*\cwd},0.35) {$\n$};
\foreach \r/\n in {0/{y_1},1/{y_2},2/{q}} \node[anchor=east] at (-0.05,{-(\r+0.5)*\cht}) {$\n$};
\foreach \r/\c/\t in {0/0/{z_{11}},0/1/{z_{21}},1/0/{z_{12}},1/1/{z_{22}}} {\fill[inA!15] ({\c*\cwd},{-\r*\cht}) rectangle ({(\c+1)*\cwd},{-(\r+1)*\cht}); \node at ({(\c+0.5)*\cwd},{-(\r+0.5)*\cht}) {$\t$};}
\foreach \r/\c in {0/2,2/3} {\fill[warm!45] ({\c*\cwd},{-\r*\cht}) rectangle ({(\c+1)*\cwd},{-(\r+1)*\cht}); \node at ({(\c+0.5)*\cwd},{-(\r+0.5)*\cht}) {$z_0$};}
\foreach \r in {0,1,2} \foreach \c in {0,1,2,3} \draw[black!40] ({\c*\cwd},{-\r*\cht}) rectangle ({(\c+1)*\cwd},{-(\r+1)*\cht});
\node[align=left,anchor=north west,font=\scriptsize,text=black!70] at (-0.75,-1.95) {$5$ products. The central output\\ $z_0=p_1y_1+p_2q$ has length $2$,\\ and $y_1$ also occurs in $z_{11}$ and $z_{21}$.};
\end{scope}
\draw[-{Stealth[length=5pt]},thick,black!60] (3.55,-0.85) -- node[above,font=\scriptsize,align=center]{tensor square,\\ then lengthen\\ $(z_0,z_0)$} (5.05,-0.85);
\begin{scope}[xshift=6.0cm,yshift=0.9cm]
\def\csz{0.27}
\node[font=\small\bfseries,anchor=west] at (-1.35,0.75) {(b) the new identity};
\fill[inA!15] (0,0) rectangle ({12*\csz},{-8*\csz});
\foreach \k in {0,...,7} \fill[warm!80] ({(12+\k)*\csz},{-(5+\k)*\csz}) rectangle ({(13+\k)*\csz},{-(6+\k)*\csz});
\draw[black!15,step=\csz] (0,{-13*\csz}) grid ({20*\csz},0);
\draw[thick] (0,0) rectangle ({20*\csz},{-13*\csz});
\draw[thick] ({12*\csz},0) -- ({12*\csz},{-13*\csz});
\draw[thick] (0,{-5*\csz}) -- ({20*\csz},{-5*\csz});
\draw[thick] (0,{-8*\csz}) -- ({20*\csz},{-8*\csz});
\node[align=center,font=\scriptsize] at ({6*\csz},{-4*\csz}) {the $24$ other\\ outputs, unchanged};
\draw[decorate,decoration={brace,amplitude=3pt}] (0,0.08) -- ({12*\csz},0.08) node[midway,above=3pt,font=\scriptsize] {$12$ old left};
\draw[decorate,decoration={brace,amplitude=3pt}] ({12*\csz},0.08) -- ({20*\csz},0.08) node[midway,above=3pt,font=\scriptsize] {$8$ new left};
\draw[decorate,decoration={brace,amplitude=3pt}] ({20*\csz+0.08},0) -- ({20*\csz+0.08},{-5*\csz}) node[midway,right=4pt,font=\scriptsize,align=left] {$5$ old right, not in $(z_0,z_0)$};
\draw[decorate,decoration={brace,amplitude=3pt}] ({20*\csz+0.08},{-5*\csz}) -- ({20*\csz+0.08},{-8*\csz}) node[midway,right=4pt,font=\scriptsize,align=left] {$3$ old right, shared\\ ($y_1y_1$, $y_1q$, $qy_1$)};
\draw[decorate,decoration={brace,amplitude=3pt}] ({20*\csz+0.08},{-8*\csz}) -- ({20*\csz+0.08},{-13*\csz}) node[midway,right=4pt,font=\scriptsize,align=left] {$5$ new right};
\node[align=left,anchor=north west,font=\scriptsize,text=black!70] at (-1.35,{-13*\csz-0.12}) {We delete the left variables $p_ip_j$ and the right variable $qq$.\\ The central output $(z_0,z_0)$ (orange) now has length $8$, with the same $25$ products.};
\end{scope}
\end{tikzpicture}}
\caption{Lengthening the central output of the tensor square of the five-term identity. Columns are left variables and rows are right variables. (a)~The five-term identity~\eqref{eq:fw-five-identity}. Each cell shows the outputs in which the product of its two variables occurs. (b)~The new identity, still with $25$ products. The blue block contains its $24$ outputs other than $(z_0,z_0)$, which are unchanged, so we keep their variables, including $y_1y_1$, $y_1q$, and $qy_1$, which they share with $(z_0,z_0)$. We delete $p_ip_j$ for $i,j\in\{1,2\}$ and $qq$, which only occur in $(z_0,z_0)$, and add $8$ new left and $5$ new right variables, so that the central output $(z_0,z_0)$ (orange) has length $8=4+2\cdot2\cdot1$, as in~\eqref{enl:gain}.}
\label{fig:enlarge}
\end{figure}

For example, by \cref{item:T5-decoding}, $z_0$ is a central output of the five-term identity~\eqref{eq:fw-five-identity}, of length $d=2$. This identity has $r=5$ products, $n_A=4$ left variables $x_1,x_2,p_1,p_2$, and $n_B=3$ right variables $y_1,y_2,q$, so it has equality in~\eqref{enl:room}, with $a=2$ and $b=1$. Hence,~\eqref{enl:room} allows us to lengthen the central output $(z_0,z_0)$ of its tensor square from length $4$ to length at most $d'=4+2\cdot2\cdot1=8$. \Cref{fig:enlarge} shows which variables we keep, delete, and add to achieve this.

\subsection{The Construction}\label{enl:five-section}

In this subsection, we show that for identities with two additional properties, which we define next, we can always lengthen the central output up to the bound~\eqref{enl:room}, without adding any products. Then we apply this to tensor squares.

\paragraph{$\eps$-Homogeneity and Central Blocks.}
Consider a bijective identity for a block tensor (both defined in \cref{subsec:fw-base}), with $r$ products, $n_A$ left variables, and $n_B$ right variables, which computes its outputs at degree $h$. We say that the identity is \defn{$\eps$-homogeneous} if every column of its encoding matrices $U$ and $V$ is a power of $\eps$ times a vector of rational numbers, that is,
\[
 U=\bar U\operatorname{diag}(\eps^{g_1},\dots,\eps^{g_{n_A}})\qquad\text{and}\qquad V=\bar V\operatorname{diag}(\eps^{g'_1},\dots,\eps^{g'_{n_B}})
\]
for a rational $r\times n_A$ matrix $\bar U$, a rational $r\times n_B$ matrix $\bar V$, and integers $g_u,g'_v\ge0$, which we call the \defn{exponents} of $x_u$ and $y_v$.\footnote{All that matters here is that $\bar U$ and $\bar V$ do not depend on $\eps$. Their entries are rational numbers because all the coefficients of our identities are rational, as in \cref{subsec:fw-base}, but the construction in this section works in the same way over any field.} We say that the identity \defn{has a central block} if one of its blocks has only one output, and this output is a central output, as defined in \cref{enl:idea-section}. We call this block the \defn{central block}.

In an $\eps$-homogeneous identity, each variable appears in all the products with the same power of $\eps$, which is $\eps^{g_u}$ for the left variable $x_u$ and $\eps^{g'_v}$ for the right variable $y_v$. The exponents let us keep track of the powers of $\eps$ variable by variable. In our construction, we will give the new variables large exponents, so that they do not affect the other outputs. The output of a central block behaves like the inner product in Sch\"onhage's identities. The identity computes it as the sum of all the products, and since every left variable belongs to exactly one block (as noted after \cref{def:fw-block-tensor}), its left variables do not occur in any other output. Hence we can replace them without affecting the other outputs.

Sch\"onhage's identities~\cite{Sch81}, which we discussed in the examples in \cref{subsec:fw-score}, are $\eps$-homogeneous and have a central block. For $k_1,k_2\ge2$ and $t=(k_1-1)(k_2-1)$, the identity for the $k_1k_2$ outputs $x_iy_j$ and the inner product $\sum_{s=1}^{t}p_sq_s$ has the left variables $x_1,\dots,x_{k_1},p_1,\dots,p_t$ and the right variables $y_1,\dots,y_{k_2},q_1,\dots,q_t$, and it can be written as
\[
 \sum_{i\in[k_1],\,j\in[k_2]}\Bigl(x_i+\eps\sum_{s=1}^t\alpha^{(s)}_{ij}p_s\Bigr)\Bigl(y_j+\eps\sum_{s=1}^t\beta^{(s)}_{ij}q_s\Bigr)+\Bigl(-\sum_{i\in[k_1]}x_i\Bigr)\Bigl(\sum_{j\in[k_2]}y_j\Bigr)=\eps^2\sum_{s=1}^tp_sq_s ,
\]
where $\alpha^{(1)},\dots,\alpha^{(t)}$ and $\beta^{(1)},\dots,\beta^{(t)}$ are rational $k_1\times k_2$ matrices with zero column sums and zero row sums, respectively, such that $\sum_{i,j}\alpha^{(s)}_{ij}\beta^{(s')}_{ij}$ is $1$ if $s=s'$ and $0$ otherwise (for instance, a basis of the $t$-dimensional space of matrices with zero row and column sums, and its dual basis). The identity computes each output $x_iy_j$ as $\eps^2$ times the $(i,j)$th product, and the inner product $\sum_sp_sq_s$ as the sum of all the products. Thus, the variables $x_i$ and $y_j$ have exponent $0$, the variables $p_s$ and $q_s$ have exponent $1$, and the inner product is a central output, which is the only output of its block. In the five-term identity~\eqref{eq:fw-five-identity}, which is also $\eps$-homogeneous and has a central block, $p_1$ has exponent $2$, $p_2$ and $q$ have exponent $1$, all other variables have exponent $0$, and $z_0$ is the only output of its block by \cref{item:T5-blocks}. Not every identity is $\eps$-homogeneous, since in general a variable may appear in different products with different powers of $\eps$. However, as we will see, tensor squares and our construction preserve both properties, so we can apply our construction repeatedly.

From now on, we fix a bijective identity for a block tensor as above, which is $\eps$-homogeneous and has a central block, and we write its central output $w_0$ as in~\eqref{enl:central}, with length $d$. Note that the columns of $\bar U$ and of $\bar V$ are linearly independent, since those of $U$ and $V$ are, as we showed in \cref{enl:idea-section}.

\paragraph{The Central Output in Matrix Form.}
Since $U_{\cdot u}\cdot V_{\cdot v}=\eps^{g_u+g'_v}\,\bar U_{\cdot u}\cdot\bar V_{\cdot v}$, we can express~\eqref{enl:central} in terms of $\bar U$ and $\bar V$. We order the left variables so that $x_{u_1},\dots,x_{u_d}$ come last, in this order, and the right variables so that $y_{v_1},\dots,y_{v_d}$ come last, in this order, and we write $\bar U=\begin{pmatrix}\bar U_0&\bar U_1\end{pmatrix}$ and $\bar V=\begin{pmatrix}\bar V_0&\bar V_1\end{pmatrix}$, where $\bar U_1$ and $\bar V_1$ consist of the last $d$ columns. Then~\eqref{enl:central} holds if and only if $g_{u_k}+g'_{v_k}=h$ for all $k\in[d]$, and
\begin{equation}\label{enl:inner}
 \begin{pmatrix}\bar U_0&\bar U_1\end{pmatrix}^{\T}\begin{pmatrix}\bar V_0&\bar V_1\end{pmatrix}=\begin{pmatrix}0&0\\0&I_d\end{pmatrix}.
\end{equation}
That is, the column in $\bar U$ or $\bar V$ of every variable which does not occur in $w_0$ is orthogonal to all the columns on the other side, and for $k,l\in[d]$, the dot product of the column of $x_{u_k}$ in $\bar U$ and the column of $y_{v_l}$ in $\bar V$ is $1$ if $k=l$, and $0$ otherwise.

\paragraph{Shared Variables.}
Our construction keeps all the outputs other than $w_0$, with the same bilinear forms, so it must keep every variable that occurs in one of them. It deletes the remaining variables of $w_0$, and replaces them by new variables. No left variable of $w_0$ occurs in another output, as we saw above. However, a right variable of $w_0$ may occur in other outputs, and we call it \defn{shared} if it does. For example, the right variable $y_1$ of the central output $z_0=p_1y_1+p_2q$ of the five-term identity is shared, since it also occurs in $z_{11}$ and $z_{21}$, while $q$ is not shared. Thus, the shared variables are the only variables of $w_0$ that we must keep.

By~\eqref{enl:room}, the length $d$ of $w_0$ is at most $r-(n_A-d)-(n_B-d)$, the number of products minus the number of variables that do not occur in $w_0$. Our main lemma shows that we can always lengthen $w_0$ up to this bound, while keeping all the other outputs.

\begin{lemma}[Enlargement]\label{enl:lemma}
Suppose that we have a bijective identity for a block tensor, with $r$ products, $n_A$ left variables, and $n_B$ right variables, which is $\eps$-homogeneous and has a central block with the central output $w_0$ of length $d$. Let $d^*=r-(n_A-d)-(n_B-d)$. Then there is an identity with $r$ products, $n_A-d+d^*$ left variables, and $n_B-d+d^*$ right variables, which has the following properties.
\begin{enumerate}[label=(\alph*)]
\item It has the same outputs as the given identity, and it computes the same bilinear forms at all of them except $w_0$.
\item It is $\eps$-homogeneous and has a central block with the central output $w_0$, which now has length $d^*$.
\item It computes a block tensor whose blocks consist of the same outputs as those of the given identity, and if we index its products by $[r]$ like those of the given identity, then every output has the same relevant products in both identities.
\end{enumerate}
In particular, the new identity is bijective, with the same private map as the given identity, and every strict weight function compatible with this private map remains so for the new identity.
\end{lemma}

The new identity has equality in~\eqref{enl:room}, since $(n_A-d+d^*)+(n_B-d+d^*)=r+d^*$. Moreover, $d^*-d=r+d-n_A-n_B$, so the lemma lengthens $w_0$ if and only if the given identity has strict inequality in~\eqref{enl:room}. As we saw in \cref{enl:idea-section}, the tensor square of an identity with equality in~\eqref{enl:room} leaves room to lengthen its central output, so we will apply the lemma to tensor squares.

\begin{proof}
We use the notation from above for the given identity. We keep the shared variables and the variables that do not occur in $w_0$, with their columns and exponents, and we replace the other variables of $w_0$ by new variables with large exponents.

\emph{The columns.}
We split the last $d$ columns of $\bar V$ as $\bar V_1=\begin{pmatrix}S&R\end{pmatrix}$, where the columns of $S$ correspond to the shared variables, whose number we denote by $e$, and those of $R$ to the other right variables of $w_0$. By~\eqref{enl:inner}, $\bar U_0^{\T}\bar V=0$, so as in the proof of~\eqref{enl:room}, the $n_B$ linearly independent columns of $\bar V$ lie in the kernel $W$ of $\bar U_0^{\T}$, which is a subspace of $\Q^r$ of dimension $r-(n_A-d)=(n_B-d)+d^*$. In particular, $n_B\le(n_B-d)+d^*$, so $e\le d\le d^*$, and we can extend the $(n_B-d)+e$ columns of $\bar V_0$ and $S$ to a basis of $W$ by adding $d^*-e$ vectors, which we take as the columns of a matrix $T$. Let $\bar V'_1=\begin{pmatrix}S&T\end{pmatrix}$ and $\bar V'=\begin{pmatrix}\bar V_0&\bar V'_1\end{pmatrix}$. Since the columns of $\bar V'$ are linearly independent, there is a rational $r\times d^*$ matrix $\bar U'_1$ with $\bar V_0^{\T}\bar U'_1=0$ and $(\bar V'_1)^{\T}\bar U'_1=I_{d^*}$. Then $\bar U'=\begin{pmatrix}\bar U_0&\bar U'_1\end{pmatrix}$ and $\bar V'$ satisfy~\eqref{enl:inner} with $d^*$ in place of $d$, since $\bar U_0^{\T}\bar V'=0$ as the columns of $\bar V'$ lie in $W$, and $(\bar U'_1)^{\T}\bar V'=\begin{pmatrix}0&I_{d^*}\end{pmatrix}$ by the choice of $\bar U'_1$.

We delete the variables corresponding to the columns of $\bar U_1$ and $R$, that is, the left variables of $w_0$ and its right variables which are not shared, and we add new left variables $x'_1,\dots,x'_{d^*}$ and new right variables $y'_{e+1},\dots,y'_{d^*}$, corresponding to the columns of $\bar U'_1$ and $T$. We also write $y'_1,\dots,y'_e$ for the shared variables, in the order of the columns of $S$, so that the $k$th columns of $\bar U'_1$ and $\bar V'_1$ correspond to $x'_k$ and $y'_k$. In particular, the new identity has $n_A-d+d^*$ left and $n_B-d+d^*$ right variables.

\emph{The exponents and the decoding coefficients.}
The variables that we keep also keep their exponents. We pick an integer $K$ which is larger than $h$ and than all the exponents of the given identity. We give every new right variable the exponent $K$, and for every $k\in[d^*]$, we give $x'_k$ the exponent $2K$ minus the exponent of $y'_k$. Then every new variable has exponent at least $K$, and the exponents of $x'_k$ and $y'_k$ add up to $2K$. Together with $\bar U'$ and $\bar V'$, these exponents define the encoding matrices $U'$ and $V'$ of the new identity, which is therefore $\eps$-homogeneous. We set its decoding coefficients to $C'_{w_0i}=1$ for all $i\in[r]$, and to $C'_{wi}=\eps^{2K-h}C_{wi}$ for all other outputs $w$.

By the equivalence of~\eqref{enl:central} and~\eqref{enl:inner} above, with $d^*$ and $2K$ in place of $d$ and $h$, the sum of all the products of the new identity is $\eps^{2K}\sum_{k=1}^{d^*}x'_ky'_k$, so $w_0$ is a central output of length $d^*$, computed at degree $2K$. Now let $w\ne w_0$ be another output. In the linear combination $\sum_iC_{wi}(U'x)_i(V'y)_i$, every product of two variables that we kept has the same coefficient as in~\eqref{enl:identity}, since these variables keep their columns and exponents. As the deleted variables do not occur in $q_w$, setting them to zero in~\eqref{enl:identity} shows that these products together give $\eps^hq_w+O(\eps^{h+1})$. Every other product involves a new variable, so its coefficient is divisible by $\eps^K$, and hence by $\eps^{h+1}$. Multiplying by $\eps^{2K-h}$, we get $\sum_iC'_{wi}(U'x)_i(V'y)_i=\eps^{2K}q_w+O(\eps^{2K+1})$, so the new identity computes the same bilinear form $q_w$ at $w$, at degree $2K$.

\emph{Blocks and relevant products.}
Recall from \cref{def:fw-block-tensor} that in a block tensor, every left variable has a row and a middle index, and every right variable has a middle index and a column. The central block has one row $i_0$ and one column $j_0$, and its middle indices are those of the right variables of $w_0$. In the new identity, we give this block the middle indices $m_1,\dots,m_{d^*}$ instead, where $m_k$ is the middle index of $y'_k$ if $y'_k$ is shared, and a new middle index, which no other block uses, if $y'_k$ is new. Then $x'_k=x_{i_0m_k}$ and $y'_k=y_{m_kj_0}$, and no other block changes, since the deleted variables occur only in $w_0$. Hence the new identity computes a block tensor with the same outputs and blocks as the given identity, and it has a central block. Finally, by our choice of $C'$, every output has the same relevant products as in the given identity, and, as required in \cref{subsec:fw-base}, all the relevant products of an output still have the same decoding coefficient. Since private maps and compatible strict weight functions only depend on the relevant products and the blocks, and the new identity has as many outputs as products, this proves the lemma.
\end{proof}

\paragraph{Enlarging a Tensor Square.}
We now apply \cref{enl:lemma} to the tensor square of our identity. First, we check that the tensor square satisfies the assumptions of the lemma, using its description at the beginning of \cref{sec:enlarge}. We write $(i,i')$ for its products, and $x_ux_{u'}$ and $y_vy_{v'}$ for its left and right variables, where each of $x_ux_{u'}$ and $y_vy_{v'}$ denotes a single variable. Since its encoding matrices are $U\otimes U$ and $V\otimes V$, the column of $x_ux_{u'}$ is $U_{\cdot u}\otimes U_{\cdot u'}=\eps^{g_u+g_{u'}}\,\bar U_{\cdot u}\otimes\bar U_{\cdot u'}$, and similarly for the right variables. Thus, the tensor square is $\eps$-homogeneous, with the rational matrices $\bar U\otimes\bar U$ and $\bar V\otimes\bar V$. The exponent of $x_ux_{u'}$ is $g_u+g_{u'}$, and the exponent of $y_vy_{v'}$ is $g'_v+g'_{v'}$. As noted in \cref{enl:idea-section}, $(w_0,w_0)$ is a central output of the tensor square, of length $d^2$. Indeed, its decoding coefficients are all one, since the decoding matrix of the tensor square is $C\otimes C$, and the sum of all the products of the tensor square is $\eps^{2h}\sum_{k,l=1}^d(x_{u_k}x_{u_l})(y_{v_k}y_{v_l})$, with no error term, since~\eqref{enl:central} has none. Its block is the pair of central blocks, which has no other output, so the tensor square has a central block. The tensor square is also bijective, with the private map $(w,w')\mapsto(\privatemap(w),\privatemap(w'))$, where $\privatemap$ is the private map of our identity. Finally, if $\wt$ is a strict weight function compatible with $\privatemap$ (as defined in \cref{subsec:fw-powering}), then $(i,i')\mapsto\wt(i)+\wt(i')$ is a strict weight function compatible with the private map of the tensor square, since every relevant product $(i,i')$ of an output $(w,w')$ other than $(\privatemap(w),\privatemap(w'))$ is strictly lighter than it, and the weight $\wt(\privatemap(w))+\wt(\privatemap(w'))$ only depends on the pair of blocks of $w$ and $w'$.

We can therefore apply \cref{enl:lemma} to the tensor square, which has $r^2$ products, $n_A^2$ left variables, $n_B^2$ right variables, and the central output $(w_0,w_0)$ of length $d^2$. This keeps all the other outputs, and lengthens $(w_0,w_0)$ to
\begin{equation}\label{enl:count}
 d'=r^2-(n_A^2-d^2)-(n_B^2-d^2),
\end{equation}
which is $d^2+2ab$, as computed in~\eqref{enl:gain}, if our identity has equality in~\eqref{enl:room}. By the computation of the score of the tensor square at the beginning of \cref{sec:enlarge}, if our identity has score $\sigma$, then the new identity has score
\begin{equation}\label{enl:score}
 \sigma'=\sigma+\frac{\log(d'/d^2)}{r^2\log r} .
\end{equation}
By \cref{enl:lemma} and the remark after it, the new identity is again a bijective identity for a block tensor, which is $\eps$-homogeneous, has a central block, and has equality in~\eqref{enl:room}, and $(i,i')\mapsto\wt(i)+\wt(i')$ is a strict weight function compatible with its private map. So \cref{thm:fw-ds}\ref{item:fw-ds-score} applies to it, with the score $\sigma'$, and we can repeat.

\subsection{The New Identities}\label{enl:family-section}

\Cref{enl:lemma} is quite general, and applies to every bijective identity for a block tensor which is $\eps$-homogeneous and has a central block. Starting from such an identity, we can repeatedly take the tensor square and apply the lemma, as at the end of \cref{enl:five-section}, and by~\eqref{enl:score}, each repetition increases the score if $d'>d^2$. In this subsection, we start from the five-term identity, since it has the largest score among the identities that we know to be $\eps$-homogeneous and to have a central block, and we obtain the identities that we use in our data structures. At the end of the subsection, we briefly discuss Sch\"onhage's identities, which give smaller scores.

\paragraph{The Five-Term Identity.}
By \cref{item:T5-blocks}, the central output $z_0$ of the five-term identity~\eqref{eq:fw-five-identity} is the only output of its block, so the identity has a central block, and by \cref{item:T5-private,item:T5-weight}, it is bijective and has a strict weight function. Its score is $2\log2/(5\log5)=0.1723$, as computed in the examples in \cref{subsec:fw-score}. If we order the products as $P_{11},P_{21},P_{12},P_{22},P_0$, the left variables as $x_1,x_2,p_1,p_2$, and the right variables as $y_2,y_1,q$, so that the variables of $z_0=p_1y_1+p_2q$ come last, then
\begin{equation}\label{enl:five-vectors}
 \bar U=\begin{pmatrix}1&0&1&0\\0&1&0&0\\1&0&0&-1\\0&1&0&1\\-1&-1&0&0\end{pmatrix},\quad
 \bar V=\begin{pmatrix}0&1&0\\0&1&-1\\1&0&0\\1&0&1\\1&1&0\end{pmatrix},\quad
 U=\bar U\operatorname{diag}(1,1,\eps^2,\eps),\quad V=\bar V\operatorname{diag}(1,1,\eps).
\end{equation}
Thus, the five-term identity is $\eps$-homogeneous, and by \cref{item:T5-decoding}, it computes its outputs at degree $h=2$. One can also check that
\[
 \bar U^{\T}\bar V=\begin{pmatrix}0&0&0\\0&0&0\\0&1&0\\0&0&1\end{pmatrix},
\]
which is~\eqref{enl:inner} for $z_0$.

In the tensor square of the five-term identity, a right variable $y_vy_{v'}$ occurs in an output $(w,w')$ if and only if $y_v$ occurs in $w$ and $y_{v'}$ occurs in $w'$. Since $q$ occurs only in $z_0$, but $y_1$ also occurs in $z_{11}$ and $z_{21}$, the right variables $y_1y_1$, $y_1q$, and $qy_1$ of $(z_0,z_0)$ are shared (for example, $y_1q$ occurs in $(z_{11},z_0)$), and $qq$ is not. When we apply \cref{enl:lemma} to the tensor square, its proof keeps the shared variables, deletes the left variables $p_ip_j$ for $i,j\in\{1,2\}$ and the right variable $qq$, and adds $8$ new left and $5$ new right variables, as in \cref{fig:enlarge}. The central output $(z_0,z_0)$ then has length $d'=8$, and by~\eqref{enl:score}, the score increases from $0.1723$ to $0.1723+\log2/(25\log5)=0.1895$.

\paragraph{The Enlarged Identities.}
Repeating this twice more gives the following identities.

\begin{theorem}[The Enlarged Identities]\label{enl:identities}
Applying \cref{enl:lemma} to the tensor square of the five-term identity, and then twice more, each time to the tensor square of the identity just obtained, gives bijective identities for block tensors with $5^2$, $5^4$, and $5^8$ products, which have strict weight functions. Each of them has the same outputs, with the same lengths, as the tensor square of the previous one, except that its central output has the length $d'$ of~\eqref{enl:gain} instead of $d^2$. The lengths of their central outputs and their scores, and those of the five-term identity, are
\begin{equation}\label{enl:scores}
\begin{array}{r|r|l}
 \text{products} & \text{central length} & \text{score}\\\hline
 5 & 2 & 0.1722706\\
 5^2 & 8 & 0.1894977\\
 5^4 & 184 & 0.1900226\\
 5^8 & 104416 & 0.1900231
\end{array}
\end{equation}
\end{theorem}

We write $\Cstar=0.19002306\ldots$ for the score of the identity with $5^8$ products. By \cref{thm:fw-ds}\ref{item:fw-ds-score}, it gives data structures with truly subquadratic preprocessing time, and query time $O(D^{q_0})$ for any constant $q_0>0$, for all inner dimensions $D=N^\delta$ with $\delta<\Cstar$. Further enlargements would not help much, since a fourth application of \cref{enl:lemma} would increase the score by less than $10^{-12}$.

\paragraph{Sch\"onhage's Identities.}
We could also apply our construction to Sch\"onhage's identities~\cite{Sch81}, which are $\eps$-homogeneous and have a central block, as we noted at the beginning of \cref{enl:five-section}. However, the resulting scores are all smaller than $0.1723$, the score of the five-term identity before any enlargement. For instance, repeatedly enlarging the identity with $k_1=k_2=3$ used in~\cite{AV26} only increases its score from $0.1204$ to $0.1237$, and the other identities of Sch\"onhage give even smaller scores.

\section{Putting Everything Together}
\label{sec:together}

We now combine the results of the previous sections.
\Cref{thm:fw-ds} turns an identity, together with a distribution on its outputs, a weight function, a threshold, and the size of the tiles, into data structures whose costs are given by four rates, and \cref{sec:enlarge} gives identities with larger scores.
In this section, we choose the identity and the parameters.
We use the enlarged identity with $5^4$ products of \cref{enl:identities}.
Its score is only about $4.5\cdot10^{-7}$ smaller than that of the identity with $5^8$ products, and its rates are easier to compute, since it has only $16$ blocks.
We first describe its blocks and compute its rates in \cref{subsec:together-identity}.
In \cref{subsec:together-bounds}, we lift the data structures that it gives below its score to prove \cref{thm:mmult-ds} (\cref{thm:together-alpha}).
We then choose two parameter sets that give the explicit bounds of \cref{cor:intro-explicit} at the square root (\cref{mp:certified}) and beyond it (\cref{mp:frontier}), and we combine one middle block below the score, the lifting of \cref{lem:quantitative-boost-template} up to the square root, and the second parameter set beyond it into one data structure for every inner dimension up to $N^{0.5012}$ (\cref{thm:together-main}).
Finally, \cref{subsec:together-ram} transfers these data structures to the word RAM and to the transposed problem, which gives the interface of \cref{def:interface} that \cref{sec:applications} uses.

Throughout this section, $\F$ is a field of characteristic zero, and except in \cref{thm:together-alpha}, we use the bound on rectangular matrix multiplication from \cref{prop:rectangular-mmult-example}, that is, $\omega(1,s,1)\le2+\rho(s)$ with $\rho(s) = 0$ for $s\le\frac12$ and $\rho(s) = (s-\frac12)^2/s$ for $s>\frac12$.

\subsection{The Identity with \texorpdfstring{$5^4$}{5\^{}4} Products}
\label{subsec:together-identity}

    Let $T_5^{(4)}$ denote the identity with $5^4$ products of \cref{enl:identities}, obtained from the five-term identity~\eqref{eq:fw-five-identity} by squaring, enlarging, squaring again, and enlarging again.
    We collect the facts about it that we need.

    \paragraph{Outputs, Products, and Blocks.}
    Enlargement changes the linear forms of the products, but by \cref{enl:lemma}, it keeps the outputs, the blocks, the private map, and the relevant products of every output, if we index the products of the new identity like those of the tensor square.
    So the outputs of $T_5^{(4)}$ are the strings $w = (w_1,w_2,w_3,w_4)$ of four outputs of the five-term identity, and we index its products by the strings $R = (R_1,R_2,R_3,R_4)$ of four of the products $P_{11},P_{21},P_{12},P_{22},P_0$ of the five-term identity.
    The \emph{type} of an output $w$ is the set $\tau(w)\sub[4]$ of positions $\ell$ with $w_\ell = z_0$.
    The block of $w$ is the string of the blocks of its entries, so the blocks of $T_5^{(4)}$ are indexed by the types: the block of type $\tau$ consists of the $4^{4-|\tau|}$ outputs of type $\tau$.
    The relevant products of an output are the same as in the fourth tensor power of the five-term identity, so by \cref{item:T5-decoding}, a product $R$ is relevant to an output $w$ of type $\tau$ exactly when $R_\ell = P_{ij}$ for every position $\ell\notin\tau$ with $w_\ell = z_{ij}$, while $R_\ell$ is arbitrary for $\ell\in\tau$.
    The \emph{default set} $S(R)\sub[4]$ of a product $R$ is the set of positions $\ell$ with $R_\ell = P_0$; so every product relevant to an output of type $\tau$ has $S(R)\sub\tau$.
    By \cref{item:T5-private}, the map that sends $w$ to the product with $P_0$ at the positions of $\tau(w)$ and $P_{ij}$ at the positions $\ell$ with $w_\ell = z_{ij}$ is a private map, and since it is a bijection, $T_5^{(4)}$ is bijective.

    \paragraph{Lengths.}
    Each entry $w_\ell$ of an output $w=(w_1,w_2,w_3,w_4)$ is an output of the five-term identity, so it is either one of the four short outputs $z_{11},z_{21},z_{12},z_{22}$, which have length $1$, or the central output $z_0$, which has length $2$.
    We follow the lengths through the four steps of \cref{enl:identities}.
    \begin{itemize}
        \item The tensor square of the five-term identity has the $25$ outputs $(w_1,w_2)$, of length $\iplength(w_1)\iplength(w_2)$.
        The first enlargement keeps all these lengths except that of its central output $(z_0,z_0)$, which it raises from $2\cdot2=4$ to $8$.
        So in the identity with $25$ products, an output $(w_1,w_2)$ has length
            \[
            \iplength(w_1,w_2)=\begin{cases}
                1 & \text{if neither $w_1$ nor $w_2$ is $z_0$ ($16$ outputs)},\\
                2 & \text{if exactly one of $w_1$ and $w_2$ is $z_0$ ($8$ outputs)},\\
                8 & \text{if $w_1=w_2=z_0$ (the central output)}.
            \end{cases}
            \]
        \item The tensor square of this identity has the $5^4$ outputs $\bigl((w_1,w_2),(w_3,w_4)\bigr)$, which we write as $w=(w_1,w_2,w_3,w_4)$, of length $\iplength(w_1,w_2)\,\iplength(w_3,w_4)$.
        The second enlargement keeps all these lengths except that of its central output $(z_0,z_0,z_0,z_0)$, which it raises from $8\cdot8=64$ to $184$.
    \end{itemize}
    Hence every output $w$ of type $\tau$ is an inner product of length
        \begin{equation}
        \label{eq:together-lengths}
        d_\tau = \begin{cases}
            2^{|\tau|+1} & \text{if $\tau\ne[4]$ contains $\set{1,2}$ or $\set{3,4}$},\\
            2^{|\tau|} & \text{if $\tau$ contains neither $\set{1,2}$ nor $\set{3,4}$},\\
            184 & \text{if $\tau=[4]$}.
        \end{cases}
        \end{equation}
    Indeed, for $\tau\ne[4]$, $d_\tau$ is the product $\iplength(w_1,w_2)\,\iplength(w_3,w_4)$.
    In this product, every position $\ell\in\tau$, that is, every entry $w_\ell=z_0$, contributes a factor of $2$, which gives $2^{|\tau|}$.
    The first enlargement contributes one more factor of $2$ if $w_1=w_2=z_0$ or $w_3=w_4=z_0$, that is, if $\set{1,2}\sub\tau$ or $\set{3,4}\sub\tau$; for $\tau\ne[4]$, at most one of these holds, since $[4]$ is the only type that contains both pairs.
    In particular, $d_\tau\le2^{3+1}=16$ for every $\tau\ne[4]$.
    Only the output of type $[4]$ is longer, since \cref{enl:lemma} lengthens only the central output and keeps the bilinear forms, and hence the lengths, of all other outputs.
    Its length is the bound~\eqref{enl:gain}: by \cref{enl:lemma}, the identity with $25$ products has $16-4+8=20$ left and $9-4+8=13$ right variables, and equality in~\eqref{enl:room}, so $a=20-8=12$ of its left and $b=13-8=5$ of its right variables do not occur in its central output, of length $d=8$, and $d^2+2ab=64+120=184$.

    \paragraph{Symmetries.}
    The types fall into six classes, on which the lengths are constant: the empty type ($1$ type, length $1$), the types of size one ($4$ types, length $2$), the two types $\set{1,2}$ and $\set{3,4}$ (length $8$), the other four types of size two (length $4$), the types of size three ($4$ types, length $16$), and the full type $[4]$ (length $184$).
    We only use parameters that are constant on these classes.

    \begin{proposition}[Rates of the Identity with $5^4$ Products]
    \label{prop:together-rates}
        Let $p$ be a distribution on the types $\tau\sub[4]$ with rational values, and let $\pi$ be the distribution on the outputs of $T_5^{(4)}$ that gives every output of type $\tau$ the probability $p_\tau/4^{4-|\tau|}$.
        Let $\mathsf{w}$ be a nonnegative function on the subsets of $[4]$ that is monotone, that is, $\mathsf{w}(S)\le \mathsf{w}(\tau)$ for $S\sub\tau$, and give every product $R$ the weight $\wt(R) = \mathsf{w}(S(R))$.
        Then $\pi$ has rational values and is uniform within each block, the weight function is compatible with the private map above, and it is strict if $\mathsf{w}(S) = |S|$.
        Moreover, for every threshold $\threshold$ and every $\theta\ge0$, the quantities of \cref{eq:fw-moments,eq:fw-rates} are given by
            \begin{align}
            H(\pi) &= H(p) + \sum_{\tau}p_\tau\,(4-|\tau|)\log4, \qquad \avglogiplength = \sum_\tau p_\tau\log d_\tau, \qquad \log\baseproducts = 4\log5, \qquad \mu = \sum_\tau p_\tau\,\mathsf{w}(\tau), \notag\\
            f &= \log\sum_{S\sub[4]}4^{4-|S|}e^{-\theta\,\mathsf{w}(S)} + \theta\threshold, \qquad
            \xi = \sum_\tau p_\tau\log\sum_{S\sub\tau}4^{|\tau|-|S|}e^{-(\mathsf{w}(\tau)-\mathsf{w}(S))} + \mu - \threshold. \label{eq:together-rates}
            \end{align}
    \end{proposition}

    \begin{proof}
        The distribution $\pi$ gives the same probability to all outputs of a block, and its values are rational.
        Every product $R$ relevant to an output $w$ of type $\tau$ has $S(R)\sub\tau$, so $\wt(R) = \mathsf{w}(S(R))\le \mathsf{w}(\tau) = \wt(\privatemap(w))$ by monotonicity, and the weight $\mathsf{w}(\tau)$ of the private product only depends on the block of $w$; so the weight function is compatible.
        If $\mathsf{w}(S) = |S|$, the weights are integers, and every relevant product other than the private product has $S(R)\subsetneq\tau$, and hence a smaller weight; so the weight function is strict.
        For the formulas, there are $4^{4-|S|}$ products with default set $S$, and an output of type $\tau$ has $4^{|\tau|-|S|}$ relevant products with default set $S$, for every $S\sub\tau$, since such a product has $P_0$ at the positions of $S$, one of the four products $P_{ij}$ at the positions of $\tau\setminus S$, and the private product of $w_\ell$ at the positions $\ell\notin\tau$.
        Substituting this into \cref{eq:fw-moments}, and using that each block of type $\tau$ consists of $4^{4-|\tau|}$ outputs of length $d_\tau$, gives \cref{eq:together-rates}.
    \end{proof}

    For the uniform distribution on the outputs, $p_\tau = 4^{4-|\tau|}/5^4$, and \cref{def:fw-score} gives the score
        \[\sigma = \frac{2}{4\log5}\cdot\frac{544\log2 + \log184}{625} = 0.1900226\ldots\]
    of \cref{enl:scores}, since $544 = 4\cdot64 + 2\cdot16\cdot3 + 4\cdot16\cdot2 + 4\cdot4\cdot4$ counts the factors of $2$ in the lengths of the outputs of all types other than $[4]$.
    With one middle block, this gives the following.

    \begin{corollary}[Below the Score]
    \label{cor:together-score}
        For all constants $0<\kappa<0.1900226$ and $q_0>0$ there is a constant $\gamma>0$ such that arbitrary $A\in\F^{N\times D}$ and $B\in\F^{D\times N}$ with $D\le N^{\kappa}$ admit a deterministic bilinear data structure with preprocessing time and space $O(N^{2-\gamma})$ and worst-case query time $O(N^{\kappa q_0})$ for adaptive queries, without using any bound on rectangular matrix multiplication.
    \end{corollary}

    \begin{proof}
        After padding, we may assume that $D = \lceil N^{\kappa}\rceil$, and we apply \cref{thm:fw-ds}\ref{item:fw-ds-score} to $T_5^{(4)}$, which is bijective and has the strict compatible weight function $\wt(R) = |S(R)|$ by \cref{prop:together-rates}.
    \end{proof}

\subsection{The Main Bounds}
\label{subsec:together-bounds}

    We first prove the main theorem of the introduction, \cref{thm:mmult-ds}, in the following form, which holds for every $0<\alpha<1$ at which the bound on rectangular matrix multiplication leaves $2$ with slope zero, by lifting the data structures of \cref{cor:together-score} with \cref{lem:quantitative-boost-template}.

    \begin{theorem}[At and Beyond a Smooth Dual Exponent]
    \label{thm:together-alpha}
        Let $0<\alpha<1$,\footnote{As in \cref{lem:quantitative-boost-template}, $\alpha$ is any value that satisfies the hypotheses, such as the $\alpha'$ of \cref{sec:intro}, and not necessarily the dual exponent.} and suppose that $\omega(1,s,1)\le2+\rho(s)$ for all $s\ge0$, for a nonnegative differentiable function $\rho$ with $\rho(\alpha)=\rho'(\alpha)=0$.
        Then there are constants $\delta,\gamma>0$ such that arbitrary $A\in\F^{N\times D}$ and $B\in\F^{D\times N}$ with $D\le N^{\alpha+\delta}$ admit a deterministic bilinear data structure with preprocessing time and space $O(N^{2-\gamma})$ and worst-case query time $O(N^{\alpha-\gamma})$ for adaptive queries.
        In particular, this holds for $D\le N^{\alpha}$, and then any $N^{2-\alpha}$ entries of $AB$, chosen adaptively, are computed in $O(N^{2-\gamma})$ time.
    \end{theorem}

    \begin{proof}
        Let $\eps = \min\set{\alpha, 0.09}$.
        By \cref{cor:together-score} with $\kappa = \eps$ and $q_0 = \frac12$, for $\Dthin = \Nthin^{\eps}$ there is a bilinear data structure with preprocessing time $O(\Nthin^{2-\prodimp})$ for a constant $\prodimp>0$ and query time $O(\Nthin^{\eps/2}) = O(\Nthin^{\eps-\queryimp})$ with $\queryimp = \eps/2$.
        Since $\omega(1,s,1)\ge2$ for all $s$ and $\rho(\alpha) = 0$, we have $\omega(1,\alpha,1) = 2$, so \cref{lem:quantitative-boost-template} applies with this thin data structure, and gives constants $\dimimp,\prodnewimp,\querynewimp>0$ and a bilinear data structure for inner dimension $N^{\alpha+\dimimp}$ with preprocessing time $O(N^{2-\prodnewimp})$ and query time $O(N^{\alpha-\querynewimp})$.
        We take $\delta = \dimimp$ and $\gamma = \min\set{\prodnewimp,\querynewimp}$, and pad $D$ to $\lceil N^{\alpha+\delta}\rceil$.
        The data structure is deterministic and bilinear, allows adaptive queries, and its space is at most its preprocessing time.
        Finally, $N^{2-\alpha}$ queries take $O(N^{2-\alpha}\cdot N^{\alpha-\gamma}) = O(N^{2-\gamma})$ time.
    \end{proof}

    \Cref{thm:together-alpha} proves \cref{thm:mmult-ds}.
    Indeed, since $\omega(1,s,1)$ is convex in $s$~\cite{LR83}, condition~\eqref{intro:smooth} at some $0<\alpha'<1$ gives a function $\rho$ as in \cref{thm:together-alpha}, with $\alpha'$ in place of $\alpha$.
    This condition holds at every $\alpha'<\alpha$, since $\omega(1,s,1)=2$ for all $s\le\alpha$, which gives the first part of \cref{thm:mmult-ds}, and it holds at $\alpha$ under the assumption of its second part.
    For the bounds of \cref{prop:rectangular-mmult-example}, with $\alpha=\frac12$, we now make the savings and the range explicit.

    At and beyond the square root, we use many middle blocks (\cref{thm:fw-ds}\ref{item:fw-ds-many-blocks}), with type distributions and weights that differ from the uniform ones.
    \Cref{tab:together-params} gives two parameter sets, which we found by numerical optimization.
    The first one is chosen for $D = \sqrt N$, where the applications need a saving in both the preprocessing and the queries, and the second one maximizes the inner dimension for which the preprocessing stays truly subquadratic and the queries take $O(N^{1/2-\Omega(1)})$ time.
    Both put even less probability on the long outputs than the uniform distribution. This makes $\nu$ and $E$ larger, but the encodings are far from the bottleneck ($p_{\textup{enc}}\approx1.53$ below), and it lowers the query exponent $Q$; for a given $Q$, it also gives a much larger table saving $\Gamma$ than the uniform distribution.

    \begin{table}[t]
    \centering
    \renewcommand{\arraystretch}{1.15}
    \setlength{\tabcolsep}{4.5pt}
    \begin{tabular}{@{}lccccc@{}}
    \toprule
    & & \multicolumn{2}{c}{set 1 (\cref{mp:certified})} & \multicolumn{2}{c}{set 2 (\cref{mp:frontier})}\\
    \cmidrule(lr){3-4}\cmidrule(lr){5-6}
    class of $\tau$ & \#types, $d_\tau$ & probability & weight $\mathsf{w}$ & probability & weight $\mathsf{w}$\\
    \midrule
    $\tau = \varnothing$ & $1$, $1$ & $0.623045788235$ & $0$ & $0.540835107651$ & $0$\\
    $|\tau| = 1$ & $4$, $2$ & $0.306173171052$ & $3.037396952308$ & $0.354067290473$ & $3.556530889947$\\
    $\tau\in\set{\set{1,2},\set{3,4}}$ & $2$, $8$ & $0.026221133692$ & $5.606924070102$ & $0.034922491991$ & $6.680625831738$\\
    other $|\tau| = 2$ & $4$, $4$ & $0.037657718632$ & $6.069275510344$ & $0.057987616385$ & $7.107657121293$\\
    $|\tau| = 3$ & $4$, $16$ & $0.006484360210$ & $8.604055786330$ & $0.011472698656$ & $10.202700223774$\\
    $\tau = [4]$ & $1$, $184$ & $0.000417828179$ & $10.773520215588$ & $0.000714794844$ & $12.985018992011$\\
    \midrule
    $\theta$, $\threshold$ & & \multicolumn{2}{c}{$0.292514386925$, $\ 1.137781912167$} & \multicolumn{2}{c}{$0.151039240214$, $\ 1.812191155860$}\\
    $\nu$, $E$ & & \multicolumn{2}{c}{$9.33355\ldots$, $\ 9.65067\ldots$} & \multicolumn{2}{c}{$7.36827\ldots$, $\ 7.46646\ldots$}\\
    $\Gamma$, $Q$ & & \multicolumn{2}{c}{$0.17128\ldots$, $\ 0.92498\ldots$} & \multicolumn{2}{c}{$0.06568\ldots$, $\ 0.65981\ldots$}\\
    \bottomrule
    \end{tabular}
    \caption{Two parameter sets for the identity with $5^4$ products. The probability column gives the total probability of each class of types, which is split evenly among the types of the class; the weight of a product $R$ is $\mathsf{w}(S(R))$, where $\mathsf{w}$ is constant on each class. The last two rows give the rates of \cref{thm:fw-ds}, that is, $\nu$ of \cref{subsec:fw-powering} and $E$, $\Gamma$, $Q$ of \cref{eq:fw-rates}, computed with \cref{eq:together-rates}.}
    \label{tab:together-params}
    \end{table}

    Both parameter sets have rational probabilities that sum to one, monotone weights (one can check $\mathsf{w}(S)\le \mathsf{w}(\tau)$ for all $S\sub\tau$ directly from the table), and a threshold $\threshold$ below $\mu$, which is $1.36583\ldots$ for the first set and $2.03104\ldots$ for the second.
    So by \cref{prop:together-rates}, they satisfy the hypotheses of \cref{thm:fw-ds}.
    All numbers below were computed from the exact decimal parameters of \cref{tab:together-params} in $60$-digit decimal arithmetic, whose rounding errors are far below the margins we use.

    For the function $\rho$ of \cref{prop:rectangular-mmult-example}, the overhead term in \cref{eq:fw-exponents} is
        \begin{equation}
        \label{eq:together-overhead}
        g(\delta,\delta_0) = (1-\nu\delta_0)\cdot\rho\grp{\frac{\delta-\delta_0}{1-\nu\delta_0}} = \frac{\max\set{0,\ 2\delta-1+(\nu-2)\delta_0}^2}{4(\delta-\delta_0)},
        \end{equation}
    since $(s-\frac12)^2/s = (2s-1)^2/(4s)$.

    \begin{theorem}[The Square Root]
    \label{mp:certified}
        Arbitrary $A\in\F^{N\times D}$ and $B\in\F^{D\times N}$ with $D\le\lceil\sqrt N\rceil$ admit a deterministic bilinear data structure with preprocessing time and space $O(N^{1.9997334})$ and worst-case query time $O(N^{0.4997334})$ for adaptive queries.
        In particular, any $N^{3/2}$ entries of $AB$, chosen adaptively, are computed in $O(N^{1.9997334})$ time.
        Together with \cref{lem:together-ram,cor:together-transpose}, this shows that $\beta = 0.0002666$ is an admissible saving (\cref{def:interface}).
    \end{theorem}

    \begin{proof}
        After padding with zeros, we may assume that $D = \lceil\sqrt N\rceil$.
        We apply \cref{thm:fw-ds}\ref{item:fw-ds-many-blocks} to $T_5^{(4)}$ with the first parameter set, with $\delta = \frac12$ and $\delta_0 = 0.003554686853$.
        Then $\nu\delta_0 < 0.034$, so $\nu\delta_0<1$, and \cref{eq:fw-exponents} gives
            \[p_{\textup{enc}} = 1.5307\ldots,\qquad p_{\textup{tab}} = 1.99973333658\ldots,\qquad q_{\textup{query}} = 0.49973333658\ldots.\]
        Since $p_{\textup{tab}}<1.9997334$ and $q_{\textup{query}}<0.4997334$ by fixed margins, these margins absorb the factors $N^{o(1)}$ of \cref{thm:fw-ds}\ref{item:fw-ds-many-blocks}.
        The data structure of \cref{thm:fw-ds} is bilinear, deterministic, and allows adaptive queries, and its space is at most its preprocessing time.
        Finally, $N^{3/2}$ queries take $O(N^{3/2}\cdot N^{0.4997334}) = O(N^{1.9997334})$ time, and $2 - 1.9997334 = \frac12 - 0.4997334 = 0.0002666$.
    \end{proof}

    The value of $\delta_0$ above makes the two savings equal, $2-p_{\textup{tab}} = \frac12-q_{\textup{query}} = 0.00026666\ldots$. The query saving $\delta_0(1-Q)$ grows with $\delta_0$, while the table saving $\delta_0\Gamma - g(\frac12,\delta_0)$ is largest at $\delta_0\approx0.0032$ and then decreases, since a larger tile saves more in the table ($\delta_0\Gamma$) but makes the rectangular products of the lifting thicker, which costs $g(\frac12,\delta_0) = ((\nu-2)\delta_0)^2/(2(1-2\delta_0))$.
    This is why the tiles have inner dimension only about $N^{0.0036}$.

    Beyond the square root, the largest inner dimension for a parameter set is determined by its rates as follows.
    For given rates, let
        \begin{equation}
        \label{eq:together-frontier}
        \delta_0^* = \frac{2\Gamma}{(\nu-2Q)^2 + 4\Gamma Q}\qquad\text{and}\qquad\delta_* = \frac12 + \delta_0^*(1-Q).
        \end{equation}
    For the second parameter set, a direct computation gives $\delta_0^* = 0.0035738687\ldots$ and $\delta_* = 0.5012157755649\ldots$.

    \begin{theorem}[Beyond the Square Root]
    \label{mp:frontier}
        Let $\delta_* = 0.5012157755649\ldots$ be as above.
        For every fixed $\frac12<\delta<\delta_*$, in particular for every $\frac12<\delta\le\frac12+0.0012157$, there is a constant $\gamma>0$ such that arbitrary $A\in\F^{N\times D}$ and $B\in\F^{D\times N}$ with $D\le N^{\delta}$ admit a deterministic bilinear data structure with preprocessing time and space $O(N^{2-\gamma})$ and worst-case query time $O(N^{1/2-\gamma})$ for adaptive queries.
        In particular, any $N^{3/2}$ entries of $AB$, chosen adaptively, are computed in $O(N^{2-\gamma})$ time.
    \end{theorem}

    \begin{proof}
        After padding, we may assume that $D = \lceil N^{\delta}\rceil$.
        We apply \cref{thm:fw-ds}\ref{item:fw-ds-many-blocks} to $T_5^{(4)}$ with the second parameter set and $\delta_0 = \delta_0^*$, so that $\nu\delta_0 < 0.027$.
        Then
            \[q_{\textup{query}} = \delta - \delta_0^*(1-Q) = \tfrac12 - (\delta_*-\delta) < \tfrac12\qquad\text{and}\qquad p_{\textup{enc}} = 1 + \delta + \delta_0^*(E-1) < 1 + 0.5013 + 0.024 < 2.\]
        For the table, write $g(\delta) = g(\delta,\delta_0^*)$ as in \cref{eq:together-overhead}, so that $p_{\textup{tab}} = 2 - \delta_0^*\Gamma + g(\delta)$.
        One can check that $\delta_0^*$ is exactly the value for which $g(\delta_*) = \delta_0^*\Gamma$, that is, for which $p_{\textup{tab}} = 2$ at $\delta = \delta_*$; indeed, $2\delta_*-1+(\nu-2)\delta_0^* = \delta_0^*(\nu-2Q)$ and $\delta_*-\delta_0^* = \frac12-\delta_0^*Q$, so $g(\delta_*) = \delta_0^{*2}(\nu-2Q)^2/(2-4\delta_0^*Q)$, which equals $\delta_0^*\Gamma$ by \cref{eq:together-frontier}.
        On the range $\frac12\le\delta\le\delta_*$, the numerator of $g$ is positive, and the derivative of $g$ has the sign of $(2\delta - 1 + (\nu-2)\delta_0^*)(2\delta + 1 - (\nu+2)\delta_0^*) > 0$, so $g$ is increasing.
        Hence $g(\delta) < g(\delta_*) = \delta_0^*\Gamma$, and $p_{\textup{tab}} < 2$, for every $\frac12<\delta<\delta_*$.
        Taking $\gamma$ smaller than $2-\max\set{p_{\textup{enc}},p_{\textup{tab}}}$ and $\frac12 - q_{\textup{query}}$, so that the margins absorb the factors $N^{o(1)}$, proves the claim, and $N^{3/2}$ queries take $O(N^{3/2}\cdot N^{1/2-\gamma})$ time.
        Finally, $\delta_* - \frac12 = 0.00121577\ldots > 0.0012157$.
    \end{proof}

    The frontier $\delta_*$ is the supremum of the exponents $\delta$ for which the method of \cref{thm:fw-ds}\ref{item:fw-ds-many-blocks}, with the given rates and the bound of \cref{prop:rectangular-mmult-example}, keeps both the table and $N^{3/2}$ queries truly subquadratic: maximizing $\delta$ subject to $p_{\textup{tab}}\le2$ and $q_{\textup{query}}\le\frac12$ over $\delta_0$ gives \cref{eq:together-frontier}.
    Indeed, $q_{\textup{query}}\le\frac12$ means $\delta\le\frac12+\delta_0(1-Q)$, which increases with $\delta_0$, and by \cref{eq:together-overhead}, $p_{\textup{tab}}\le2$ means $\delta\le\frac12+\frac12\bigl(\sqrt{\Gamma\delta_0(2-(2\nu-\Gamma)\delta_0)}-(\nu-2-\Gamma)\delta_0\bigr)$, a concave function of $\delta_0$ that, for both parameter sets, is decreasing at $\delta_0^*$; the two bounds are equal at $\delta_0 = \delta_0^*$, as in the proof of \cref{mp:frontier}, so $\delta_0^*$ is the best choice.
    The first parameter set has the frontier $0.5004537\ldots$ only, while the second one saves only $0.0000745$ at $D=\sqrt N$, even with the best choice of $\delta_0$; this is why we use two sets.

    Together with one middle block below the score and the lifting of \cref{lem:quantitative-boost-template} up to the square root, we get a data structure for every inner dimension below $N^{\delta_*}$.

    \begin{theorem}[Every Inner Dimension up to $N^{0.5012}$]
    \label{thm:together-main}
        For every fixed $0 < \delta < \delta_*$ there is a constant $\gamma > 0$ such that arbitrary $A\in\F^{N\times D}$ and $B\in\F^{D\times N}$ with $D\le N^{\delta}$ admit a deterministic bilinear data structure with preprocessing time and space $O(N^{2-\gamma})$ which returns any entry of $AB$, chosen adaptively, in $O(N^{\delta-\gamma})$ time.
        Consequently, any $M\le N^{2-\delta+\gamma/2}$ prescribed entries of $AB$ are computed in $O(N^{2-\gamma/2})$ time.
        The bound of \cref{prop:rectangular-mmult-example} on rectangular matrix multiplication is only used for $\delta\ge0.1900226$.
    \end{theorem}

    \begin{proof}
        After padding, we may assume that $D = \lceil N^{\delta}\rceil$.
        We distinguish three ranges of $\delta$.

        If $\delta < 0.1900226$, the score of $T_5^{(4)}$, we use \cref{cor:together-score} with $\kappa = \delta$ and $q_0 = \frac12$, which gives preprocessing time $O(N^{2-\gamma'})$ and query time $O(N^{\delta/2})$ for some $\gamma'>0$, without any bound on rectangular matrix multiplication.

        If $0.1900226\le\delta\le\frac12$, we apply \cref{lem:quantitative-boost-template} with $\alpha = \delta$ and the function $\rho$ of \cref{prop:rectangular-mmult-example}.
        Since $\rho$ vanishes on $[0,\frac12]$ and $\rho'(\frac12) = 0$, we have $\omega(1,\alpha,1) = 2$ and $\rho(\alpha) = \rho'(\alpha) = 0$.
        As the thin data structure, we take the data structures of \cref{cor:together-score} with $\kappa = \eps = 0.09\le\alpha$ and $q_0 = \frac12$, which have preprocessing time $O(\Nthin^{2-\prodimp})$ for some $\prodimp > 0$ and query time $O(\Dthin^{1/2}) = O(\Nthin^{\eps-\eps/2})$, so $\queryimp = \eps/2$.
        \Cref{lem:quantitative-boost-template} then gives a bilinear data structure for inner dimension $N^{\delta+\dimimp}\ge D$ with preprocessing time $O(N^{2-\prodnewimp})$ and query time $O(N^{\delta-\querynewimp})$, which we use for $D$ after padding.

        If $\frac12 < \delta < \delta_*$, we use \cref{mp:frontier}, whose query time $O(N^{1/2-\gamma'})$ is also $O(N^{\delta-\gamma'})$.

        In each case, the data structure is deterministic and bilinear, allows adaptive queries, and its space is at most its preprocessing time.
        Taking $\gamma$ to be the smallest of the savings proves the first claim, and $M\le N^{2-\delta+\gamma/2}$ queries cost $O(N^{2-\delta+\gamma/2}\cdot N^{\delta-\gamma}) = O(N^{2-\gamma/2})$ time in total.
    \end{proof}

\subsection{The Word RAM and the Transposed Product}
\label{subsec:together-ram}

    The applications of \cref{sec:applications} also need our data structures on the word RAM, for Boolean matrices and for integer matrices with polynomially bounded entries (\cref{def:interface}\ref{it:interface-ram}), and for the transposed problem of multiplying a thin dense matrix by a sparse matrix (\cref{def:interface}\ref{it:interface-transposed}).
    Both follow from the fact that our data structures are bilinear, and that all constants in them are rational numbers of a simple form.

    \begin{lemma}[The Word RAM]
    \label{lem:together-ram}
        Let $c\ge1$ be a constant.
        Every data structure of \cref{mp:certified,mp:frontier,thm:together-main} also works on a word RAM with $O(\log N)$-bit words, for matrices $A$ and $B$ with integer entries of absolute value at most $N^{c}$, with the same preprocessing and query times up to factors $O_c(1)$.
        In particular, it also works for Boolean matrices, where a query returns $\bigvee_{t}A_{It}\wedge B_{tJ}$.
    \end{lemma}

    \begin{proof}
        Every constant used by these data structures is a rational number, and we first bound its denominators.
        The data structures consist of the encodings, products, and decodings of the identity $T_5^{(4)}$ and of its tensor powers, evaluated at $r = O(\log N)$ values $\eps_1,\dots,\eps_r$ of $\eps$ and combined by interpolation (\cref{thm:ds-from-base-identity}); of the bilinear algorithms for rectangular matrix multiplication that realize \cref{prop:rectangular-mmult-example}, each of which applies one fixed bilinear scheme recursively (\cref{sec:prelim}); and of selections and sums, whose coefficients are $0$ and $\pm1$.
        The coefficients of $T_5^{(4)}$ are polynomials in $\eps$ with rational coefficients, since it is obtained from the five-term identity, whose coefficients are integers, by tensor squares and by the linear algebra over $\Q$ in the proof of \cref{enl:lemma}.
        The fixed schemes for rectangular matrix multiplication can also be taken with rational coefficients, since the exponents of rectangular matrix multiplication only depend on the characteristic of the field~\cite[Chapter~15]{BCS97}, and we only use finitely many of them, one for each shape and each of the finitely many margins in our exponents.
        We choose $\eps_i = i$ for $i\in[r]$.
        Then every constant is a sum of products of factors, each of which is a coefficient of one of these finitely many fixed rational schemes evaluated at an integer, or an interpolation coefficient, whose denominator divides $\prod_{i\ne j}(i-j)$.
        So there is a constant $C$ such that every prime factor of a denominator is at most $\max\set{C,r}$.

        Now let $p$ be a prime with $N^{1/10}\le p\le 2N^{1/10}$, which we can find by trial division in $O(N^{1/20}\cdot N^{1/10})$ time.
        For large $N$, it does not divide any denominator, so all constants are defined modulo $p$, and $\F_p$ has more than $r$ elements.
        A query program of our data structure computes $(AB)[I,J]$ as a polynomial identity in the entries of $A$ and $B$ with rational coefficients, since it is correct over the infinite field $\Q$; reducing all constants modulo $p$ gives a program over $\F_p$ that computes $(AB)[I,J]\bmod p$.
        We run the data structure modulo $k = \lceil 10(2c+1)\rceil + 1$ such primes $p_1,\dots,p_k$, found in the same way, each operation taking $O(1)$ time on the word RAM, and recover $(AB)[I,J]$, whose absolute value is at most $DN^{2c}\le N^{2c+1}$, from its residues by Chinese remaindering~\cite{vzGG13} in $O_c(1)$ time.
        For Boolean matrices, we compute the integer product and return whether it is nonzero.
    \end{proof}

    \begin{corollary}[A Thin Dense Matrix times a Sparse Matrix]
    \label{cor:together-transpose}
        Let $\beta>0$ be such that some bilinear data structure for $N\times D$ and $D\times N$ matrices with $D\le\lceil\sqrt N\rceil$ has preprocessing time $O(N^{2-\beta})$ and query time $O(N^{1/2-\beta})$, for instance that of \cref{mp:certified} with $\beta = 0.0002666$.
        Then the product of a dense $D\times n$ matrix with $D\le\lceil\sqrt n\rceil$ and an $n\times n$ matrix with $m$ nonzero entries, given as a list, can be computed with $O(n^{2-\beta} + mn^{1/2-\beta})$ field operations.
        For the data structure of \cref{mp:certified} itself, with $\beta = 0.0002666$, the same holds on the word RAM up to a constant factor, for integer matrices with entries of absolute value at most $n^{O(1)}$ and for Boolean matrices.
        In particular, for $m\le n^{3/2}$ this takes $O(n^{1.9997334})$ time.
    \end{corollary}

    \begin{proof}
        Let $C$ be the dense $D\times n$ matrix, let $W$ be the sparse $n\times n$ matrix, and let $\mathcal{W}$ be the set of positions of the nonzero entries of $W$.
        Set $N = n$ and $A = C^{\top}\in\F^{N\times D}$, and consider this bilinear data structure for $A$ and an indeterminate matrix $B\in\F^{D\times N}$, followed by the queries at the $m$ positions in $\mathcal{W}$.

        Once $A$ and $\mathcal{W}$ are fixed, this computation is a linear straight-line program in the entries of $B$ that maps $B$ to $(AB)|_{\mathcal{W}}$.
        Indeed, the encodings $\Phi(A)$ are fixed values, so every precomputed product, every output of $\Cbox$ and $\Crel$, and every new product of a query is a fixed multiple of a linear form in $\Psi(B)$, or a linear combination of these; and the rectangular products of \cref{lem:thin-to-fat-generic-reduction} use bilinear algorithms, which are linear in either factor once the other one is fixed.
        The values that depend only on $A$ are computed once, within the same time bound.
        So this program has $O(n^{2-\beta} + mn^{1/2-\beta})$ operations.

        For every matrix $W$ supported on $\mathcal{W}$, we have $\sum_{(I,J)\in\mathcal{W}}W[I,J]\cdot(AB)[I,J] = \sum_{t,J}B[t,J]\cdot(A^{\top}W)[t,J]$, so the transpose of the linear map $B\mapsto(AB)|_{\mathcal{W}}$ is the map $W\mapsto A^{\top}W = CW$.
        By the transposition principle~\cite[Theorem~13.20]{BCS97}, the transposed map is computed by a linear straight-line program with the same number of operations, up to a constant factor.
        For the data structure of \cref{mp:certified}, the word-RAM version follows by running this program modulo the primes of \cref{lem:together-ram}, since transposition does not change the constants of the program.
    \end{proof}

    Computing the product of \cref{cor:together-transpose} entry by entry, or by fast rectangular matrix multiplication with the bounds of~\cite{Uzn26,ABZ26}, takes $n^{2+o(1)}$ time for $D = \sqrt n$ and $m = n^{3/2}$.
    Together, \cref{mp:certified}, \cref{lem:together-ram}, and \cref{cor:together-transpose} provide the interface of \cref{def:interface} with the admissible saving $\beta = 0.0002666$, which \cref{sec:applications} uses.

\section{Applications}
\label{sec:applications}

As anticipated, our main results have consequences for many problems: several longstanding
barriers fall, and a few conjectures with them. The highlights, which also use
the bounds~\eqref{eq:U} of~\cite{Uzn26}, are: a dynamic matrix inverse with
$O(n^{3/2-\Omega(1)})$ worst-case update time (\cref{thm:dynamic-inverse}), a $5/3$-approximation of
the girth in truly subquadratic time (\cref{thm:girth}), the minimum witness product in
$O(n^{5/2-\Omega(1)})$ time (\cref{thm:minwitness}), fully sparse matrix multiplication below
the exponent~$4/3$ (\cref{thm:fully-sparse}), many dynamic reachability and distance problems
with $O(n^{3/2-\Omega(1)})$ update time (\cref{cor:inverse-applications,thm:incremental-paths,thm:dynamic-approx-mssp}), distances and reachability
from $\sqrt n$ sources in graphs with $n^{3/2}$ edges in truly
subquadratic time (\cref{thm:mssp-sqrt,thm:weighted-mssp,thm:directed-reachability}), and many others.
We have not optimized the savings: our aim is a polynomial improvement
over each barrier, and the exponents below are the ones that the
simplest arguments give.

To make the applications more general, we state them using the following interface.

\begin{definition}[Admissible Saving]
\label{def:interface}
A real $\beta>0$ is an \emph{admissible saving} if the following hold.
\begin{enumerate}[label=\textup{(\roman*)},ref=\textup{(\roman*)}]
\item\label{it:interface-ds} \emph{Data structure.} There is a
deterministic algorithm that, given $A\in\mathbb F^{N\times D}$ and
$B\in\mathbb F^{D\times N}$ with $D\le\lceil\sqrt N\rceil$ over every
field $\mathbb F$ of characteristic zero, preprocesses them with
$O(N^{2-\beta})$ field operations and then returns any entry of $AB$,
chosen adaptively, with $O(N^{1/2-\beta})$ field operations.
\item\label{it:interface-transposed} \emph{Transposed product.} There
is a deterministic algorithm that, given $A\in\mathbb F^{D\times n}$
with $D\le\lceil\sqrt n\rceil$ in dense and $B\in\mathbb F^{n\times n}$
with $m$ nonzero entries in sparse representation over every field $\mathbb F$ of characteristic zero,\footnote{A matrix is in
\emph{sparse representation} if it is given as the list of its nonzero
entries, or of its finite entries for a matrix over
$\mathbb Z\cup\{\infty\}$, with their positions, and in \emph{dense
representation} if it is given as a full array; $\nnz(A)$ is the number
of nonzero entries of $A$.} computes $AB$
with $O(n^{2-\beta}+mn^{1/2-\beta})$ field operations.
\item\label{it:interface-ram} \emph{Word RAM.} The bounds of~\ref{it:interface-ds} and~\ref{it:interface-transposed} also hold
on the word RAM, with $\tO$ in place of $O$, for Boolean matrices and
for integer matrices with entries bounded in absolute value by $N^{O(1)}$
in~\ref{it:interface-ds} and by $n^{O(1)}$ in~\ref{it:interface-transposed}.
\end{enumerate}
\end{definition}
\begin{remark}
\label{rem:transposed}
The transposed product of \cref{def:interface}\ref{it:interface-transposed} computes the transpose of
the masked products of the data structure of \cref{def:interface}\ref{it:interface-ds}, in the sense of the transposition
principle~\cite{BCS97}: for a fixed $A\in\mathbb F^{N\times D}$ and a set
$\mathcal W$ of positions, the transpose of the linear map
$B\mapsto\bigl((AB)_{IJ}\bigr)_{(I,J)\in\mathcal W}$ maps a matrix $W$
supported on $\mathcal W$ to $A^{\mathsf T}W$, the product of a dense
$D\times N$ and a sparse $N\times N$ matrix. If the data structure is
bilinear (\cref{def:bilinear-ds}), the transposition principle gives the
bound of the transposed product in field operations, as in the proof of
\cref{cor:together-transpose}, but not, in general, its bound on the word RAM.
For our data structures, both bounds hold (\cref{cor:together-transpose}).
\end{remark}

The saving $\beta=0.0002666$ is admissible, by
\cref{mp:certified,lem:together-ram,cor:together-transpose}, and the numerical exponents in our statements are
for this value; it satisfies the upper bounds on $\beta$ that some of
the statements require. Lowering an admissible saving keeps it
admissible, and every admissible saving satisfies $\beta\le1/2$, as
the $N^2$ entries of $AB$ cannot all be returned with $o(N^2)$ field
operations.

\paragraph{Girth.}
The \emph{girth} $g$ of an undirected graph, the length of a shortest
cycle in it, with $g=\infty$ if there is none, is one of the most basic
graph parameters. Already Itai and Rodeh~\cite{IR78} computed it in
$O(mn)$ or $n^{\omega+o(1)}$ time and showed that one cannot hope for
much more: computing the girth is as hard as detecting a triangle, so
that a truly subcubic combinatorial algorithm for it would give one for
Boolean matrix multiplication~\cite{VW18}. The answer is a single
number, however, so an approximation need not even take quadratic
time, and this started a long line of work. Itai and Rodeh themselves
gave an additive $1$-approximation in $O(n^2)$ time~\cite{IR78},
Lingas and Lundell an $8/3$-approximation in $\tO(n^{3/2})$
time~\cite{LL09}, and Roditty and Vassilevska Williams a
$2$-approximation in $\tO(n^{5/3})$ time~\cite{RV12}, followed by many
further trade-offs between time and
approximation~\cite{RT13,DKS17,KRSVZ22,RT26}, also for directed
graphs~\cite{PRSTV18,CLRS20,CL21}.

The factor~$2$, however, remained a barrier: below it, only
approximations with an additive error were known, such as a cycle of
length at most $5g/3+4$ for $g\le\log n$ in $\tO(n^{8/5})$
time~\cite[Theorem~1.5]{KRSVZ22}. Roditty and Vassilevska
Williams~\cite{RV12} broke it only for triangle-free graphs and showed
why: a $(2-\varepsilon)$-approximation must detect a triangle in a graph
without cycles of lengths~$4$ and~$5$, which they conjectured to require
$n^{2-o(1)}$ time~\cite[Conjecture~1]{RV12}, see
also~\cite[Open Problem~4]{Dag16}. They also reduced the case of graphs with a triangle, which their approach leaves open,
to detecting a triangle in tripartite graphs with parts of sizes
$\lceil\sqrt n\rceil$, $n$, and~$n$ and $O(n^{3/2})$
edges~\cite[Section~6 and Lemma~6.1]{RV12}. Such an instance is decided
by one Boolean product of the shape of
\cref{rem:transposed}, for which, as~\cite[Section~6]{RV12}
notes, no truly subquadratic algorithm was known even with fast matrix
multiplication, and so now takes $\tO(n^{2-\beta})$ time. Balancing
this against the rest of their algorithm, and with~\cite[Theorem~1.4]{RV12}
for triangle-free graphs, we obtain the following theorem, which
refutes the conjecture.

\begin{theorem}
\label{thm:girth}
Let $\beta\le1/125$ be an admissible saving, and set
$\xi=\beta/2$.
There is a randomized algorithm that, given an
undirected unweighted graph $G$ with $n$ vertices and girth
$g<\infty$, returns a cycle of length at most $5g/3$, and runs in
$n^{2-\xi+o(1)}=n^{1.9998667+o(1)}$ time with high probability.
\end{theorem}

\begin{proof}
We output the shorter of two cycles of $G$.
The first is returned by the deterministic $O(n^{1.996})$-time algorithm of~\cite[Theorem~1.4]{RV12}, and has length at most $8g/5$ if $g\ge4$.
The second is returned by the case analysis of~\cite[Section~6]{RV12} for graphs with a triangle, which we run with the degree thresholds $n^{1/2\pm\varepsilon}$ for $\varepsilon=\beta/2$, and it has length at most $5$ if $g=3$.
In this case analysis, a graph with $m\ge202n^{3/2}$ edges contains a $C_4$, which repeating the expected $O(n)$-time search of~\cite{RV12} finds in $O(n\log n)$ time with high probability.
Otherwise, BFS-cycle~\cite[Lemma~2.1]{RV12}, run in $O(n)$ time from each of the $O(n^{1-\varepsilon})$ vertices of degree at least $n^{1/2+\varepsilon}$, returns a cycle of length at most $4$ from every such vertex on a triangle, after which these vertices are deleted; then the vertices of degree less than $n^{1/2-\varepsilon}$ are deleted one by one, after checking their neighborhoods for an edge, in $O(n^{2-2\varepsilon})$ time in total.
In the remaining graph, all degrees are between $n^{1/2-\varepsilon}$ and $n^{1/2+\varepsilon}$, so a random set $S$ of $O(n^{1/2+\varepsilon}\log n)$ vertices hits all neighborhoods with high probability, and a search to depth two from every $s\in S$, in $\tO(n^{3/2+3\varepsilon})$ time, either finds a $C_3$ or $C_4$ through $s$ or computes the second neighborhood $N_2(s)$ of $s$.
Then every edge inside some $N_2(s)$ closes a cycle of length $3$ or $5$, and for every remaining triangle $abc$ and every $s\in S$ adjacent to $a$, either the search from $s$ finds a $C_3$ or $C_4$, or $bc$ is an edge inside $N_2(s)$.
To find such an edge, we split $S$ into $O(n^{\varepsilon}\log n)$ groups of at most $\lceil\sqrt n\rceil$ vertices.
For each group, the construction in the proof of~\cite[Lemma~6.1]{RV12} gives a tripartite graph with parts of sizes $n$, at most $\lceil\sqrt n\rceil$, and $n$ and $O(n^{3/2})$ edges, in which an edge between the two large parts lies in a triangle if and only if it is a copy of an edge inside $N_2(s)$ for some $s$ in the group.
The data structure of \cref{def:interface}\ref{it:interface-ds}, on the word RAM by \cref{def:interface}\ref{it:interface-ram}, queried at these $O(n^{3/2})$ edges, finds all of them in $\tO(n^{2-\beta})$ time per group, and a vertex $s$ for a found edge is found by scanning its group.
As $\varepsilon=\beta/2\le1/250$, we have $3/2+3\varepsilon\le2-\varepsilon$ and $1.996\le2-\varepsilon$, so the total time is $\tO(n^{2-\varepsilon}+n^{3/2+3\varepsilon}+n^{2-\beta+\varepsilon})+O(n^{1.996})=n^{2-\xi+o(1)}$ with high probability, and the output has length at most $5=5g/3$ if $g=3$ and at most $8g/5<5g/3$ if $g\ge4$.
\end{proof}

\paragraph{Fully Sparse Matrix Multiplication.}
Products of sparse matrices arise whenever matrix multiplication meets
sparse data, from join-project queries in
databases~\cite{AP09,VGWWZ15,DHK20} to transitive closures of
graphs~\cite{VGWWZ15,ABFK24}, and how much sparsity helps has been
studied for
decades~\cite{Gus78,YZ05,AP09,Lin11,Pag13,Kut13,JS15,VGWWZ15,Roc18b}. In
\emph{fully sparse} matrix multiplication, the inputs and the product are
all sparse, and the time is measured in their total number
$\mu=\nnz(A)+\nnz(B)+\nnz(AB)$ of nonzero entries. For Boolean
matrices, Amossen and Pagh~\cite{AP09} obtained
$\mu^{2\omega/(\omega+1)+o(1)}$ time, which matches the longstanding
bound for triangles in sparse graphs~\cite{AYZ97} and seemed a natural
barrier, until Abboud, Bringmann, Fischer, and K\"unnemann~\cite{ABFK24}
beat it by first reducing to products with a dense output. With the bounds of~\cite{Uzn26,ABZ26},
their algorithms take $\mu^{4/3+o(1)}$ time, deterministically for
Boolean matrices~\cite[Theorems~1.1 and~1.4]{ABFK24}.

The exponent~$4/3$, however, again looked like a barrier:
by~\cite[Theorem~1.10]{ABFK24}, an $O(\mu^{4/3-\varepsilon})$-time
algorithm for Boolean matrices, for a fixed $\varepsilon>0$, refutes
their partially sparse all-edges triangle
hypothesis~\cite[Hypothesis~1.9]{ABFK24}. They expected
this barrier to persist even if $\omega=2$~\cite[Sections~1.2
and~6]{ABFK24}, and singled out the all-edges triangle problem on
tripartite graphs with parts of sizes $\sqrt n$, $n$, and $n$ and
$n^{3/2}$ edges, the all-edges form of the triangle problem of the
girth, as the case to focus on~\cite[Section~6]{ABFK24}: as~\eqref{eq:U}
gives $\omega(1/2,1,1)=2$, by~\cite[Theorem~1.3]{ABFK24} the barrier
falls exactly when this case takes truly subquadratic time.
Since the transposed product of \cref{def:interface}\ref{it:interface-transposed} solves it in $\tO(n^{2-\beta})$
time, we refute~\cite[Hypothesis~1.9]{ABFK24} at
$(a,b,c)=(1/3,2/3,2/3)$, where the hypothesized exponent is
$\min\{4/3,\omega(1/3,2/3,2/3)\}=4/3$.

In this case of~\cite[Theorem~1.3]{ABFK24}, the queried edges join the
small part to a large part, while the introduction states the same
barrier for the masked product, which queries the edges between the two
large parts. The two are transposes of each other. In the notation of the
introduction, let the small part be $Y$, let the large parts be $X$ and $Z$, let $B$ be the $Y\times Z$
adjacency matrix, and let $M$ be the set of edges between $X$ and $Z$.
The masked product $A\mapsto\bigl((AB)_{xz}\bigr)_{(x,z)\in M}$ is
linear in the $X\times Y$ matrix $A$, and its transpose maps a matrix
$W$ supported on $M$ to $WB^{\mathsf T}$; for the adjacency matrix $W$
of $M$, the entry of $WB^{\mathsf T}$ at an edge $(x,y)$ is nonzero
exactly when $(x,y)$ is in a triangle. So for bilinear algorithms, the two problems
have the same complexity up to the sizes of their inputs and outputs,
which, with the roles of the two factors exchanged, is how \cref{cor:together-transpose} derives
the transposed product of \cref{def:interface}\ref{it:interface-transposed} from our data structure.

\begin{restatable}{theorem}{fullysparse}
\label{thm:fully-sparse}
Let $\beta\le1/50$ be an admissible saving, and set
$\xi=2\beta/(9+25\beta)$. 
There is a deterministic algorithm that, given
matrices $A$ and $B$ with entries in $\{0,\ldots,\mu^{O(1)}\}$ in
sparse representation, computes $AB$ in sparse representation in
$O(\mu^{4/3-\xi})=O(\mu^{1.3332742})$ time, where
$\mu=\nnz(A)+\nnz(B)+\nnz(AB)$.
\end{restatable}

For Boolean $A$ and $B$, the support of $AB$ is $A\odot B$, so
\cref{thm:fully-sparse} computes Boolean products in the same time. We
prove \cref{thm:fully-sparse} in \cref{sec:fully-sparse}.\footnote{For entries in
$\{0,\ldots,n^{O(1)}\}$, as in \cref{lem:weighted-products}, write
$A=\sum_i2^iA_i$ and $B=\sum_j2^jB_j$ with $O(\log n)$ Boolean
matrices $A_i$ and $B_j$. Then $\nnz(A_i)\le\nnz(A)$,
$\nnz(B_j)\le\nnz(B)$, and, as all entries are nonnegative, $A_iB_j$ is
zero wherever $AB$ is, so \cref{thm:fully-sparse} computes
$AB=\sum_{i,j}2^{i+j}A_iB_j$ in $O(\mu^{4/3-\xi}\log^2n)$ time.}
By repeated squaring, as in~\cite[Theorem~1.11]{ABFK24},
\cref{thm:fully-sparse} also computes the transitive closure of a directed
graph with $n$ vertices whose closure has $m$ edges deterministically in
$O((n+m)^{4/3-\xi}\log n)$ time, and join-project queries of two
relations~\cite{AP09,VGWWZ15,DHK20}, whose complexity was considered
conditionally resolved~\cite[Section~1.5]{ABFK24}, in
$O(\mu^{4/3-\xi})$ time for input and output size~$\mu$.

\paragraph{Minimum Witness and Other ``Intermediate'' Products.}

Many algorithms need not only the Boolean product of two matrices but,
for each nonzero entry, a \emph{witness}.\footnote{
Formally, for Boolean matrices $A\in\{0,1\}^{a\times b}$ and
$B\in\{0,1\}^{b\times c}$, an index $k\in[b]$ with $A_{ik}=B_{kj}=1$ is
a \emph{witness} of $(i,j)$.} 
Alon, Galil, Margalit, and
Naor~\cite{AGMN92} showed how to find one witness per entry in almost
the time of the product and used them to recover shortest paths.
Finding the \emph{minimum}
witness is harder.\footnote{The \emph{minimum witness product} of
$A$ and $B$ is the matrix with entries
$\min\{k\in[b]:A_{ik}=B_{kj}=1\}$, where $\min\varnothing=\infty$.}
This problem arose in the context of finding lowest common ancestors in directed
acyclic graphs~\cite{CKL07}, which have since been computed without
it~\cite{GILPU21}, it is equivalent to all-pairs bottleneck paths in
vertex-weighted graphs~\cite[Theorem~1.2]{SYZ07}, and has been studied
further~\cite{CY14}, but
Czumaj, Kowaluk, and Lingas~\cite{CKL07} computed it in
$n^{5/2+o(1)}$ time with the bounds of~\cite{Uzn26,ABZ26}, and no faster algorithm was known.
It is among the simplest
\emph{intermediate products} (see also~\cite[Section~6.6]{Fis26}), and for vertex-weighted
bottleneck paths, as for several other problems, all known algorithms
took $n^{5/2}$ time even if $\omega=2$~\cite[Section~1]{GILPU21}. With
\cref{def:interface}, we break this barrier (\cref{thm:minwitness}, proven
in \cref{sec:minwitness}).

\begin{restatable}{theorem}{minwitness}
\label{thm:minwitness}
Let $\beta$ be an admissible saving, and set
$\xi=\beta(1-\beta)/2$. 
There is a
deterministic algorithm that, given $A,B\in\{0,1\}^{n\times n}$ in
dense representation, computes their minimum witness product in
$O(n^{5/2-\xi})=O(n^{2.4998668})$ time.
\end{restatable}

Since maximum witnesses are equivalent to all-pairs bottleneck paths in
vertex-weighted graphs~\cite[Theorem~1.2]{SYZ07}, whose previous bound
is $n^{5/2+o(1)}$~\cite[Theorem~1.1]{SYZ07} with the bounds of~\cite{Uzn26,ABZ26}, we get
the following corollary by using \cref{thm:minwitness} in the reduction
of~\cite[Lemma~3.3]{SYZ07}.\footnote{For
$A,B\in\{0,1\}^{n\times n}$, the maximum witnesses
$\max\{k:A_{ik}=B_{kj}=1\}$ are $n+1$ minus the minimum witnesses of
$A$ and $B$ with the order of the middle index reversed. The reduction
of~\cite[Lemma~3.3]{SYZ07}, which is given in the proof
of~\cite[Theorem~1.1]{SYZ07}, sorts $V$ by weight
and recurses on both halves of $V$. For a subproblem with $n'$ vertices
it computes $O(1)$ maximum witness products of Boolean matrices of
order $O(n')$ and spends $n'^{\omega+o(1)}$ further time, which sums to
$O(n^{5/2-\xi})$.}

\begin{corollary}
\label{cor:vertex-bottleneck}
Let $\beta$ be an admissible saving, and set
$\xi=\beta(1-\beta)/2$. 
There is a deterministic algorithm that, given a
directed graph $G=(V,E)$ with $n$ vertices and vertex weights
$\operatorname{wt}\colon V\to\mathbb R$ that can be compared in constant time,
computes
$b(u,v)=\max_P\min_{x\in P}\operatorname{wt}(x)$
for all $u,v\in V$ in $O(n^{5/2-\xi})=O(n^{2.4998668})$ time, where $P$
ranges over the paths from $u$ to $v$, including the path $(u)$ if
$u=v$, and $\max\varnothing=-\infty$.
\end{corollary}

\emph{Intermediate} products, such as the min-max, dominance, and
equality products, were classically placed between the Boolean product,
in $n^{\omega+o(1)}$ time, and the min-plus product, then believed to
need cubic time. The min-plus product is now truly
subcubic~\cite{AV26}, so the upper end of this scale has moved, but the
standard reductions~\cite{Mat91,VWY07,DP09,LPV20} still compute the
intermediate products from a few integer products and some naive work. We expect the same reductions to carry over to
the shape of \cref{rem:transposed}. For the approximate min-plus product,\footnote{For matrices
$A\in(\mathbb Z\cup\{\infty\})^{a\times b}$ and
$B\in(\mathbb Z\cup\{\infty\})^{b\times c}$, the min-plus product is
$(A\otimes B)_{ij}=\min_{k=1}^{b}(A_{ik}+B_{kj})$.} which we need later,
this holds since the encoding of~\cite{AGM97} and the scaling of~\cite{Zwi02}
reduce it to integer products.

\begin{lemma}
\label{lem:weighted-products}
Let $\beta$ be an admissible saving, with $\beta\le1/50$
in~\ref{it:wp-fully-sparse}, set
$\xi=2\beta/(9+25\beta)$, let $\varepsilon\in(0,1]$ be a rational with
numerator and denominator at most $n^{O(1)}$, let
$A\in(\mathbb Z_{\ge0}\cup\{\infty\})^{a\times b}$ and
$B\in(\mathbb Z_{\ge0}\cup\{\infty\})^{b\times c}$ have finite entries at most
$n^{O(1)}$, where $n=a+b+c$ in~\ref{it:wp-fully-sparse}, and for a matrix $M$
let $\hat M=\{(i,j,M_{ij}):M_{ij}<\infty\}$ be the set of its finite
entries. 
There are deterministic algorithms that compute a
$(1+\varepsilon)$-approximation\footnote{For $\rho\ge1$ and $\sigma\ge0$,
a $(\rho,\sigma)$-approximation of $x\in\mathbb R_{\ge0}\cup\{\infty\}$ is
any $\widetilde x$ with $x\le\widetilde x\le\rho x+\sigma$, and of a
matrix, an entrywise one; for $\varepsilon>0$, a
$(1+\varepsilon)$-approximation is a $(1+\varepsilon,0)$-approximation.}
$C$ of $A\otimes B$
\begin{enumerate}[label=\textup{(\alph*)},ref=\textup{(\alph*)}]
\item\label{it:wp-transposed} from $A$ and $\hat B$ in
$\tO(\varepsilon^{-1}n^{2-\beta})=\tO(\varepsilon^{-1}n^{1.9997334})$ time if $a\le\lceil\sqrt n\rceil$,
$b=c=n$, and $|\hat B|=O(n^{3/2})$;
\item\label{it:wp-fully-sparse} as $\hat C$ from $\hat A$ and $\hat B$
in $\tO(\varepsilon^{-1}(|\hat A|+|\hat B|+|\hat C|)^{4/3-\xi})=\tO(\varepsilon^{-1}(|\hat A|+|\hat B|+|\hat C|)^{1.3332742})$ time.
\end{enumerate}
If all finite entries of $A$ and $B$ are at most $W$, this holds for
$C=A\otimes B$ with $W+1$ in place of $\varepsilon^{-1}$.
\end{lemma}

\Cref{lem:weighted-products} follows from
\cref{def:interface}\ref{it:interface-transposed} and \cref{thm:fully-sparse}
by the polynomial encoding of~\cite{AGM97} and the scaling
of~\cite{Zwi02}, see~\cite[Theorem~1]{EN21}.\footnote{The encoding of~\cite{AGM97} replaces each entry $w$ by
$x^w$ for an integer $x>n$, so that one integer product, whose entries
have $\Theta(W\log n)$ bits for entries at most $W$, determines the
min-plus product; \cref{def:interface}\ref{it:interface-ram} and \cref{thm:fully-sparse}, however, take
polynomially bounded entries. We therefore treat $x$ as a variable, compute the
product at $2W+1$ small values of $x$ modulo a prime $p$ with
$\max\{n,2W+1\}<p\le n^{O(1)}$, so that these values are distinct in
$\mathbb F_p$ and the coefficients, which count indices $k\in[b]$ and
so are at most $b\le n$, are recovered exactly.
These are $2W+1$ products with polynomially bounded entries, and we
recover the needed polynomial coefficients by fast interpolation~\cite{vzGG13}. Moreover,
\cref{thm:fully-sparse} is output-sensitive; all
these products, also for the $O(\log n)$ scaled instances, vanish
wherever $A\otimes B$ is infinite, so
$\mu\le|\hat A|+|\hat B|+|\hat C|$ in~\ref{it:wp-fully-sparse}.}

\paragraph{Dynamic Matrix Inverse.}
Maintaining the inverse of a matrix whose entries change is a basic tool
of dynamic algorithms: Sankowski~\cite{San04} introduced it for dynamic
transitive closure, and it underlies dynamic algorithms for
reachability, strongly connected components, and transitive
reduction~\cite{BNS19,KS23,GKMP25}, as well as iterative methods in
optimization such as the simplex method~\cite{Brand21}. Sankowski's
algorithm applies Sherman--Morrison corrections~\cite{SM50} lazily and recomputes
the inverse after every $B$ updates by a rectangular matrix product;
van den Brand, Nanongkai, and Saranurak~\cite{BNS19} refined it and
conjectured this trade-off optimal: under their Mv-hinted Mv
conjecture~\cite[Conjecture~5.7]{BNS19}, no algorithm has
$O(n^{\omega(1,1,\tau)-\tau-\varepsilon})$ update and
$O(n^{\tau-\varepsilon})$ element query time~\cite[Corollary~5.9]{BNS19},
and the resulting bound for single-source
reachability~\cite[Corollary~5.10]{BNS19} was taken to make the
algorithms of~\cite{KS23,GKMP25} optimal~\cite[Section~1.1]{KS23}. With the bounds of~\cite{Uzn26,ABZ26}, with queries in
about $\sqrt n$ time, these algorithms take $n^{3/2+o(1)}$ worst-case
time per update, at $B\approx\sqrt n$,
where updates and queries read the pending corrections, entries of a
product $UV^{\mathsf T}$ of two $n\times\sqrt n$ matrices. Reading them
from the data structure of \cref{def:interface} breaks this
barrier.

\begin{restatable}{theorem}{dynamicinverse}
\label{thm:dynamic-inverse}
Let $\beta$ be an admissible saving, set
$\xi=\beta(1-2\beta)/2$ and $\xi'=\beta(1-\beta)/2$, and let
$A\in\mathbb F^{n\times n}$ be a nonsingular matrix
over a field $\mathbb F$ of characteristic zero that undergoes updates to its entries that keep it nonsingular. Then, 
there is a deterministic exact data structure supporting
\begin{enumerate*}[label=\textup{(\alph*)},ref=\textup{(\alph*)}]
\item a change to one entry of $A$ in $O(n^{3/2-\xi})=O(n^{1.4998668})$ time;
\item a query for one entry of $A^{-1}$ in $O(n^{1/2-\xi'})=O(n^{0.4998668})$ time;
\item $n^{\omega+o(1)}$ initialization time.
\end{enumerate*}
All operation bounds are worst-case numbers of field operations. Over
$\mathbb F_p$ for a prime $p\le n^{O(1)}$, the same holds on the word
RAM with $\tO$ in place of $O$.
\end{restatable}

From \cref{thm:dynamic-inverse} follows almost immediately \cref{cor:dynamic-inverse-mask}.

\begin{restatable}{corollary}{dynamicinversemask}
\label{cor:dynamic-inverse-mask}
Under the assumptions of \cref{thm:dynamic-inverse}, a prescribed
mask $\mathcal W\subseteq[n]\times[n]$ of inverse entries can be
maintained explicitly with worst-case update time
$O(n^{3/2-\xi}+|\mathcal W|)=O(n^{1.4998668}+|\mathcal W|)$ and constant query time on
$\mathcal W$, with the same initialization bound; a pair is added to
$\mathcal W$ in the time of one query and removed in $O(1)$ time.
Queries outside $\mathcal W$ retain the bound of
\cref{thm:dynamic-inverse}.
\end{restatable}

As $\omega(1,1,1/2)=2$ by~\eqref{eq:U}, \cref{thm:dynamic-inverse} beats
both bounds of~\cite[Corollary~5.9]{BNS19} for $\tau=1/2$, so
the Mv-hinted Mv conjecture~\cite[Conjecture~5.7]{BNS19}
is false. Directly, for an admissible saving $\beta$,
\cref{def:interface} solves the Mv-hinted Mv
problem~\cite[Definition~5.6]{BNS19} with $t\le\lceil\sqrt n\rceil$ in
$\tO(n^{2-\beta})$ time in its second phase and, by $n$ entry queries,
$\tO(n^{3/2-\beta})$ in its third. We prove \cref{thm:dynamic-inverse,cor:dynamic-inverse-mask} in
\cref{sec:dynamic-inverse}.

Applications that read only $O(1)$ inverse entries per update, such as
$s$--$t$ reachability, are faster with~\cite[Theorem~4.2]{BNS19}; the
following ones read up to about $n$ entries per update, and
\cref{thm:dynamic-inverse,cor:dynamic-inverse-mask} have the following
direct implications.

\begin{corollary}
\label{cor:inverse-applications}
Let $\beta\le1/4$ be an admissible saving, and set
$\xi=\beta(1-2\beta)/2$ and $\xi'=\beta(1-\beta)/2$. Then,
the following hold.
\begin{enumerate}[label=\textup{(\alph*)},ref=\textup{(\alph*)}]
\item\label{it:inverse-graphs} Let $G$ be a directed graph with $n$
vertices that undergoes edge insertions and deletions. Then there are
randomized data structures on the word RAM with $n^{\omega+o(1)}$
initialization time that maintain explicitly the vertices reachable
from a fixed source, or the strongly connected components and their
number, in $\tO(n^{3/2-\xi})=\tO(n^{1.4998668})$ time per update, or, while $G$ is acyclic, its
transitive reduction\footnote{The \emph{transitive reduction} of an
acyclic graph is its subgraph of the edges $ab$ for which every
$a\leadsto b$ path is the edge $ab$; it is the unique minimal subgraph
with the same reachability relation.} in $\tO(n^{3/2-\xi}+m)$ time per update, where $m$ is the
current number of edges. They are correct with high probability
throughout any polynomial-length, possibly adaptive, sequence of
updates.
\item\label{it:inverse-dag} Let $G$ be a directed graph with $n$
vertices that undergoes edge insertions and deletions preserving
acyclicity. Then there are randomized data structures on the word RAM
with polynomial initialization time that maintain a topological order
of $G$ in $\tO(n^{3/2-\xi})$ time per update and report a path between any
queried pair of vertices, or that none exists, in $\tO(n^{3/2-\xi})$ time, or
that report a reachability tree\footnote{A \emph{reachability tree} of a
graph from a vertex $s$ is an out-tree rooted at $s$, with edges of the
graph, whose vertices are the vertices reachable from $s$.} from any queried source with update
and query time $\tO(n^{7/4-\xi/2})=\tO(n^{1.7499334})$. They are correct
with high probability throughout any polynomial-length, possibly
adaptive, sequence of updates and queries.
\item\label{it:inverse-batch} There is a randomized data structure on
the word RAM that preprocesses a directed graph with $n$ vertices in
$n^{\omega+o(1)}$ time, then processes one batch of at most
$\lceil\sqrt n\rceil$ edge insertions, edge deletions, and vertex
deletions in $\tO(n^{2-\beta})=\tO(n^{1.9997334})$ time, and then
answers whether a surviving vertex reaches another in the resulting
graph in $\tO(n^{1/2-\beta})=\tO(n^{0.4997334})$ time. For any fixed
batch, all answers are correct with high probability.

\item\label{it:inverse-electrical} Let $G=(V,E)$ be a connected
undirected graph with $n$ vertices and positive real edge
conductances.\footnote{For conductances $w_{ab}>0$ on the edges $ab\in E$,
the \emph{Laplacian} of $G$ is
$L_G=\sum_{ab\in E}w_{ab}(e_a-e_b)(e_a-e_b)^{\mathsf T}$. For $s,t\in V$,
the potentials $\varphi\in\mathbb R^V$ of a unit current from $s$ to
$t$ are the solutions of $L_G\varphi=e_s-e_t$, which exist and differ
only by constant vectors as $G$ is connected; the \emph{effective
resistance} is $R_G(s,t)=\varphi_s-\varphi_t$, and the \emph{current} on
$ab\in E$ from $a$ to $b$ is $w_{ab}(\varphi_a-\varphi_b)$.} Then there is a deterministic data structure that, after
$n^{\omega+o(1)}$ initialization, supports an edge insertion with a positive conductance, an edge deletion,
or a conductance change to a new positive value, each preserving connectivity, in $O(n^{3/2-\xi})$ time,
maintains explicitly the vertex resistance sums
$C_s=\sum_{t\in V}R_G(s,t)$, and returns the effective resistance
$R_G(s,t)$ of any queried pair, or the current on a queried edge under
a unit current from $s$ to $t$, in $O(n^{1/2-\xi'})$ time.
\item\label{it:inverse-regression} Let $A\in\mathbb R^{m\times d}$,
$b\in\mathbb R^m$, let $W\in\mathbb R^{m\times m}$ be a diagonal matrix
with positive diagonal, fix $\lambda>0$, and put $N=m+d$,
$H=A^{\mathsf T}WA+\lambda I$, and
$x=H^{-1}A^{\mathsf T}Wb=\arg\min_y\bigl(\|W^{1/2}(Ay-b)\|_2^2+\lambda\|y\|_2^2\bigr)$.
Then there is a deterministic data structure that, after
$N^{\omega+o(1)}$ initialization, supports a change to one entry of
$A$, one coordinate of $b$, or one diagonal entry of $W$ to a new positive value in $O(N^{3/2-\xi})$
time, and maintains explicitly the coefficient vector $x$, the fitted
values $Ax$, the residuals $b-Ax$, and the regularized leverage scores
$\ell_i=W_{ii}(AH^{-1}A^{\mathsf T})_{ii}$ for $i\in[m]$.
\item\label{it:inverse-lp} Let a linear program in standard form over
$\mathbb R$ have $n$ variables and at most $n$ linearly independent
equality constraints. Then there are deterministic algorithms that,
after $n^{\omega+o(1)}$ initialization, perform a simplex pivot from a
feasible basis, with Dantzig's rule and a fixed tie rule or with
Bland's rule, including pricing and the ratio test, in
$O(n^{3/2-\xi})$ time, and that find from a feasible
solution a basic feasible solution, optimal if the given one is, in
$O(n^{5/2-\xi})=O(n^{2.4998668})$ time.\footnote{A linear program in \emph{standard form}
is $\min\{c^{\mathsf T}x:Mx=b,\ x\ge0\}$ for $M\in\mathbb R^{d\times n}$
of rank $d$, $b\in\mathbb R^d$, and $c\in\mathbb R^n$. A \emph{basis}
is a set $S$ of $d$ column indices with $M_{*,S}$ nonsingular; its
\emph{basic solution} $x$ has $x_S=M_{*,S}^{-1}b$ and $x_j=0$ for
$j\notin S$, and $S$ is \emph{feasible} if $x\ge0$. A \emph{simplex
pivot} replaces one index of a feasible basis by another so that the
basis stays feasible: \emph{pricing} selects the entering index among
those with negative reduced cost $c_j-c_S^{\mathsf T}M_{*,S}^{-1}M_{*,j}$,
by the most negative one (\emph{Dantzig's rule}) or the smallest index
(\emph{Bland's rule}), and the \emph{ratio test} selects the leaving
index. A \emph{basic feasible solution} is the basic solution of a
feasible basis.}
\end{enumerate}
All time bounds are worst-case; in~\ref{it:inverse-electrical},
\ref{it:inverse-regression}, and~\ref{it:inverse-lp}, they count
arithmetic operations and comparisons over $\mathbb R$.
\end{corollary}

Parts~\ref{it:inverse-graphs}, \ref{it:inverse-dag},
and~\ref{it:inverse-lp} follow by substituting
\cref{thm:dynamic-inverse,cor:dynamic-inverse-mask} into existing
algorithms, part~\ref{it:inverse-batch} by one Woodbury correction~\cite{Woo50}
indexed with \cref{def:interface}, and parts~\ref{it:inverse-electrical}
and~\ref{it:inverse-regression} need a short proof. We give more
context on these problems and their previous bounds, together with the
proofs, in \cref{sec:inverse-applications,sec:dynamic-quantities}.

\paragraph{Multiple Source Distances and Reachability.}
Computing distances or reachability from a set $S$ of sources is among
the most basic graph problems. The two classical approaches are a search
from every source, in $O(|S|m)$ time, and fast matrix multiplication,
which recent algorithms bring down to $n^{o(1)}\MM(|S|,n,n)$ time for
distances~\cite{SXY26}, reachability~\cite{KP26,SXY26}, and
$(1+\varepsilon)$-approximate weighted distances~\cite{EN21}, see
also~\cite{Zwi02}. The next three results compute these on
$S\times V$ for a graph $G=(V,E)$. For $|S|=\lceil\sqrt n\rceil$ and
$m=n^{3/2}$, all three were stuck at quadratic time: a search from every
source takes $\Theta(|S|m)=\Theta(n^2)$ time, and dense rectangular
matrix multiplication takes $\Omega(n^2)$ time, as it reads an
$n\times n$ matrix.

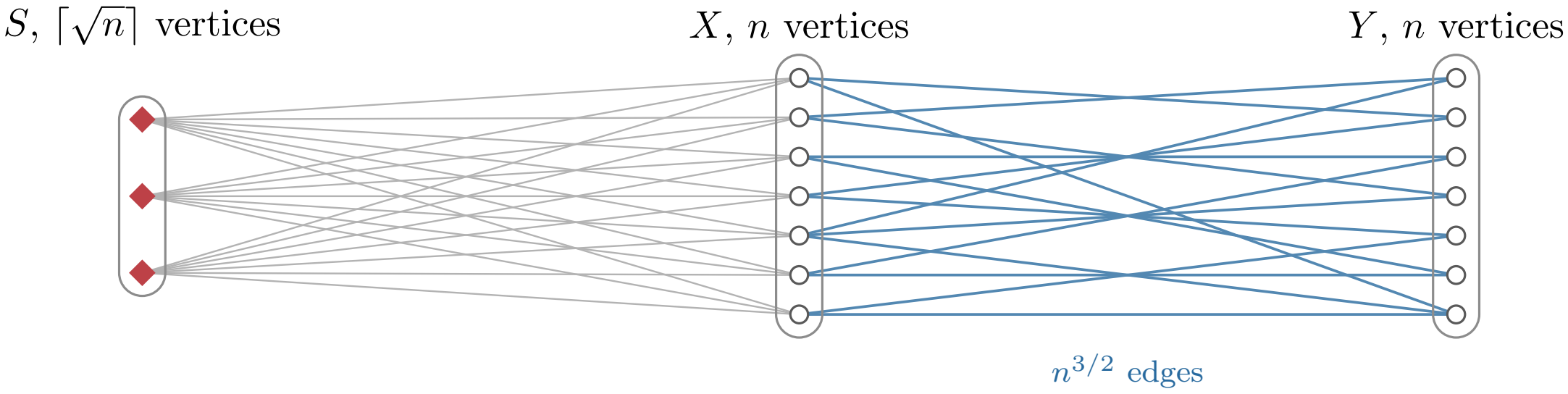
\begin{figure}[t]
\centering
\begingroup
\definecolor{TriBlue}{HTML}{286A9F}
\definecolor{TriRed}{HTML}{BD4147}
\tikzset{
  tri vertex/.style={circle,draw=black!65,fill=white,
    inner sep=0pt,minimum size=4.6pt,line width=.6pt},
  tri source/.style={diamond,draw=TriRed,fill=TriRed,
    inner sep=0pt,minimum size=6.5pt},
  tri dense/.style={draw=black!30,line width=.45pt},
  tri sparse/.style={draw=TriBlue!80,line width=.7pt},
  tri part/.style={draw=black!45,rounded corners=6pt,line width=.6pt},
  tri label/.style={font=\small,inner sep=2pt},
  tri note/.style={font=\scriptsize,align=center}
}
\begin{tikzpicture}
\foreach \i in {1,2,3} \coordinate (s\i) at (0,{0.7*(\i-2)});
\foreach \i in {1,...,7} \coordinate (x\i) at (6,{0.36*(\i-4)});
\foreach \i in {1,...,7} \coordinate (y\i) at (12,{0.36*(\i-4)});
\foreach \i in {1,2,3} \foreach \j in {1,...,7}
  \draw[tri dense] (s\i) -- (x\j);
\foreach \j/\k in {1/1,1/3,2/2,2/5,3/1,3/4,3/7,4/3,4/6,5/2,5/5,6/4,6/7,7/1,7/6}
  \draw[tri sparse] (x\j) -- (y\k);
\foreach \i in {1,2,3} \node[tri source] at (s\i) {};
\foreach \i in {1,...,7} \node[tri vertex] at (x\i) {};
\foreach \i in {1,...,7} \node[tri vertex] at (y\i) {};
\node[tri part,fit=(s1)(s3),inner sep=6pt] (S) {};
\node[tri part,fit=(x1)(x7),inner sep=6pt] (X) {};
\node[tri part,fit=(y1)(y7),inner sep=6pt] (Y) {};
\node[tri label,above] at (S.north |- X.north) {$S$, $\lceil\sqrt n\rceil$ vertices};
\node[tri label,above] at (X.north) {$X$, $n$ vertices};
\node[tri label,above] at (Y.north) {$Y$, $n$ vertices};
\node[tri note,below,text=TriBlue] at ($(X.south)!.5!(Y.south)$) {$n^{3/2}$ edges};
\end{tikzpicture}
\endgroup
\caption{The tripartite instance: sources $S$ and parts $X$ and $Y$ of
sizes $\lceil\sqrt n\rceil$, $n$, and $n$, arbitrary edges between $S$
and $X$, $n^{3/2}$ edges between $X$ and $Y$, and no edges between $S$
and $Y$.}
\label{fig:tripartite}
\end{figure}

The tripartite graph $G$ of \cref{fig:tripartite}, with $O(n)$ vertices
and $O(n^{3/2})$ edges, shows where this barrier lies; it is the
reduction by which~\cite[Footnote~4]{SXY26} and~\cite[Section~1]{KP26}
show their bounds optimal for dense graphs, and in our regime it yields
a dense-by-sparse product. Let $A_G\in\{0,1\}^{V\times V}$ be the
adjacency matrix of $G$, with $(A_G)_{uv}=1$ exactly when $(u,v)\in E$,
and let $P=(A_G)_{S,X}\odot(A_G)_{X,Y}$, the product of a dense
$\lceil\sqrt n\rceil\times n$ and a sparse $n\times n$ matrix with
$n^{3/2}$ nonzero entries. On this instance, each of the three problems
computes $P$; for $s\in S$ and $y\in Y$:
\begin{itemize}
\item \emph{Distances} (\cref{thm:mssp-sqrt}): $d_G(s,y)=2$ exactly
when $P_{sy}=1$.
\item \emph{Approximate weighted distances} (\cref{thm:weighted-mssp}):
give the edges weights in $[c,2c)$ for an integer $c\ge1$. As $G$ is
bipartite with sides $S\cup Y$ and $X$, an $s$--$y$ path with more than
two edges has at least four, so it is longer than every $s$--$y$ path
with two edges. Hence $d_G(s,y)=(M_{S,X}\otimes M_{X,Y})_{sy}$ whenever
the right-hand side is finite, where $M$ is the \emph{weighted
adjacency matrix} of $G$, with the weight of $(u,v)$ as entry $(u,v)$
for $(u,v)\in E$, $0$ on the diagonal, and $\infty$ elsewhere.
As an $s$--$y$ path with two edges has length at most $4c-2$, and every
other $s$--$y$ path has length at least $4c$, a
$(1+\varepsilon)$-approximation of $d_G(s,y)$ with
$\varepsilon<1/(2c-1)$ is less than $4c$ exactly when $P_{sy}=1$.
\item \emph{Reachability} (\cref{thm:directed-reachability}): direct
every edge from $S$ to $X$ and from $X$ to $Y$; then $y$ is reachable
from $s$ exactly when $P_{sy}=1$.
\end{itemize}
So a truly subquadratic algorithm for any of the three problems needs a
truly subquadratic algorithm for this product, and no such algorithm was
known: in this shape, computing the entries one by one and dense
multiplication both take quadratic time.
Our new tool breaks this barrier: the three
theorems below take $O(n^{2-\Omega(1)})$ time on every graph with
$|S|\le\lceil\sqrt n\rceil$ and $m\le n^{3/2}$.

\begin{restatable}{theorem}{msspsqrt}
\label{thm:mssp-sqrt}
Let $\beta\le1/50$ be an admissible saving, and set
$\xi=3\beta/10-\beta^2$. Using the bounds~\eqref{eq:U} of~\cite{Uzn26}, there is a randomized algorithm that,
given an undirected unweighted graph $G=(V,E)$ with $n\ge2$ vertices and
$m\le n^{3/2}$ edges and a set $S\subseteq V$, always returns $d_G(s,v)$
for all $(s,v)\in S\times V$, and that runs in
$O(n^{2-\xi})=O(n^{1.9999201})$ time with high probability if
$|S|\le\lceil\sqrt n\rceil$.
\end{restatable}

We prove \cref{thm:mssp-sqrt} in \cref{sec:mssp}. Saha, Xu, and Ye
introduced for their algorithm a
decomposition of the vertices into cells of low diameter whose closed
neighborhoods have small total size, with subpolynomial bounds on both
quantities, and asked whether polylogarithmic bounds and near-linear
construction time are possible~\cite[Section~1.5, Questions~2
and~3]{SXY26}. We observe that a well-known decomposition already has
these properties: the exponential-shift clustering of~\cite{MPX13,MPVX15}
with $R=2$, \cref{thm:fast-decomposition}, gives the desired properties for connected graphs, where $m\ge n-1$, in $O(m\log^2n)$ time with high probability. This removes the
subpolynomial factors and answers the weaker form of their Question~2,
with $d$ and $\phi$ polylogarithmic, and their Question~3, which
asks for $m^{1+o(1)}$ time.
For integer weights, exact distances from $S$ are as hard as min-plus
products with entries up to the weights~\cite[Theorem~1.3]{SXY26}, so
for polynomial weights we approximate: \cite[Section~3]{EN21} takes
$\varepsilon^{-O(1)}$ min-plus products with the weighted adjacency
matrix of $G$ and a hopset~\cite{EN19b}, whose finite entries are few in
our regime.

\begin{theorem}
\label{thm:weighted-mssp}
Let $\beta\le1/4$ be an admissible saving, and fix
$0<\varepsilon\le1$. Using the bounds~\eqref{eq:U} of~\cite{Uzn26}, there is a randomized
algorithm that, given an undirected weighted graph $G=(V,E)$ with $n\ge2$
vertices, $m\le n^{3/2}$ edges, and positive integer weights at most
$n^{O(1)}$, and a
set $S\subseteq V$ of size at most $\lceil\sqrt n\rceil$, always
returns a $(1+\varepsilon)$-approximation of $d_G(s,v)$ for all
$(s,v)\in S\times V$ and runs in
$\tO_\varepsilon(n^{2-\beta})=\tO_\varepsilon(n^{1.9997334})$ time
with high probability.
\end{theorem}

\Cref{thm:weighted-mssp} follows from the hopset-based algorithm
of~\cite[Section~3]{EN21}, with
\cref{lem:weighted-products}\ref{it:wp-transposed} in place of its
min-plus products and $O(n|S|)=O(n^{3/2})$ further work per product.\footnote{The hopset $H$ of~\cite{EN19b},
see~\cite[Theorem~2]{EN21}, is taken with $O(n^{5/4})$ edges and
stretch $1+\varepsilon/4$, so that the right factor of every product,
the weighted adjacency matrix of $G\cup H$, has $O(n^{3/2})$ finite
entries; its hop bound $h=\varepsilon^{-O(1)}$ holds for every outcome,
and restarting every run that exceeds four times its expected size or
time gives $H$ in $\tO(n^{7/4})$ time with high probability, within
the stated time as $\beta\le1/4$. The $h$
products are computed with precision $\eta=1/\lceil12h/\varepsilon\rceil$,
after multiplying all weights by $\lceil2/\eta\rceil$, and every
product is rounded up to the next integer, as
\cref{lem:weighted-products} takes integer matrices; every positive
entry is then at least $2/\eta$, so the rounding turns a
$(1+\eta)$-approximation into a $(1+3\eta/2)$-approximation,
so that, by~\cite[Claim~1]{EN21}, the result is a
$(1+\varepsilon/4)(1+3\eta/2)^h$-approximation, and
$(1+\varepsilon/4)(1+3\eta/2)^h\le(1+\varepsilon/4)e^{\varepsilon/8}\le1+\varepsilon$.}

For reachability, the recursion of~\cite[Section~2]{KP26}
and~\cite[Section~6]{SXY26} along a topological order multiplies only
fully sparse matrices, so \cref{thm:fully-sparse} applies to every
graph. The previous algorithms~\cite{ET24,KP26,SXY26} take quadratic time for
$m=n^{3/2}$ and $|S|=\lceil\sqrt n\rceil$, also with the bounds of~\cite{Uzn26,ABZ26}.

\begin{restatable}{theorem}{directedreachability}
\label{thm:directed-reachability}
Let $\beta\le1/50$ be an admissible saving, and set
$\xi=2\beta/(9+25\beta)$. Using the bounds~\eqref{eq:U} of~\cite{Uzn26}, there is a deterministic algorithm that, given a
directed graph $G=(V,E)$ with $n$ vertices and $m$ edges and a
nonempty set $S\subseteq V$, decides whether $v$ is reachable from $s$
for all $(s,v)\in S\times V$ in $O((m+n|S|)^{4/3-\xi})=O((m+n|S|)^{1.3332742})$ time.
\end{restatable}

The algorithm is that of~\cite[Section~2]{KP26}
and~\cite[Section~6]{SXY26}; only the analysis changes: its Boolean
products are bounded by \cref{thm:fully-sparse}. We give the proof in
\cref{sec:directed-reachability}. For $m\le n^{3/2}$ and
$|S|\le\lceil\sqrt n\rceil$, the bound is $O(n^{2-3\xi/2})$.

\begin{remark}
\label{rem:beyond-sqrt}
Like \cref{thm:directed-reachability}, \cref{thm:mssp-sqrt,thm:weighted-mssp}
extend to all $m$ and $S$: if the theorem takes $O(n^{2-\theta})$ time,
then, combined with a search from every source for few sources and with
dense rectangular products for many, it takes
$\tO_\varepsilon((m+n|S|)^{4/3-\theta/6})$ time with high
probability.\footnote{Put
$\bar m=m+n|S|$ and write $|S|=\bar m^u$, so that $u\le1/2$, as
$|S|^2\le n|S|\le\bar m$, and $n\le\bar m^{1-u}$. If $|S|\le\bar m^{1/3-\theta/6}$, run breadth-first
search, respectively Dijkstra's algorithm, from every source; if
$|S|\ge\bar m^{1/3+\theta/6}$, run the $n^{o(1)}\MM(|S|,n,n)$-time
algorithm of~\cite[Theorem~1.2]{SXY26}, respectively~\cite[Theorem~3]{EN21},
in $\bar m^{\omega(u,1-u,1-u)+o(1)}$ time,
and use $\omega(u,1-u,1-u)\le1+(1-u)^2/(4u)\le4/3-\frac54(u-\frac13)$
for $1/3\le u\le1/2$, by~\eqref{eq:U} with $(x,y,z)=(1-u,1-u,u)$ and
convexity; otherwise pad $G$ to $N=\lceil\bar m^{2/3+\theta/6}\rceil$
vertices and apply the theorem to groups of at most
$\lceil\sqrt N\rceil$ sources.}
\end{remark}

\paragraph{Dynamic Paths and Reachability.}
Dynamic reachability in directed graphs is among the most studied
dynamic graph problems. Combinatorial algorithms have good amortized
bounds in the incremental~\cite{Ita86} and fully
dynamic~\cite{Kin99,DI08,Rod08,RZ16} settings, but none takes
$O(n^{2-\varepsilon})$ worst-case time per update and query on dense
graphs, and~\cite{AW14} gives evidence that this needs fast matrix
multiplication. Algebraic algorithms, based on path
counting~\cite{KS02,DI05} and on the dynamic matrix
inverse~\cite{San04,BNS19}, take $n^{3/2+o(1)}$ worst-case time per
update and $n^{1/2+o(1)}$ per query~\cite{DI05,San04} with the bounds
of~\cite{Uzn26,ABZ26}. They are Monte Carlo,
however, and only decide reachability.

This is why~\cite[Section~7]{BNS19} asked for the paths themselves and
for derandomization, and others started to answer: Karczmarz,
Mukherjee, and Sankowski~\cite{KMS22} did both within these bounds,
reporting paths against an adaptive adversary in fully dynamic acyclic
graphs~\cite[Theorem~1.1]{KMS22} and deterministically in incremental
graphs~\cite[Theorem~1.5]{KMS22}; earlier path reporting assumed an
oblivious adversary~\cite{BHGWW21}, see~\cite{AB24} for shortest paths.
Their incremental bounds match a conditional lower bound: under the
Mv-hinted Mv conjecture~\cite[Conjecture~5.7]{BNS19}, no incremental
algorithm has $O(n^{3/2-\varepsilon})$ insertion and
$O(n^{1/2-\varepsilon})$ query time~\cite[Corollary~5.10]{BNS19},
whose proof only inserts edges after the preprocessing, and
with the bounds of~\cite{Uzn26,ABZ26} alone their algorithm takes exactly $n^{3/2+o(1)}$
and $O(\sqrt n)+O(|P|)$ time for a reported path $P$. The conjecture is
false, and we beat both the update and the query bound: the scan of the
pending insertions in their query is a minimum-witness search in a
product of the shape of \cref{def:interface}.

\begin{restatable}{theorem}{incrementalpaths}
\label{thm:incremental-paths}
Let $\beta$ be an admissible saving, and set
$\xi=\beta(1-2\beta)/2$ and $\xi'=\beta(1-\beta)/2$. Using the bounds~\eqref{eq:U} of~\cite{Uzn26}, there is a deterministic data structure for a
directed graph with $n$ vertices that, after $n^{\omega+o(1)}$
initialization time, supports edge insertions in
$\tO(n^{3/2-\xi})=\tO(n^{1.4998668})$ time and reports
a simple path $P$ between any queried pair of vertices, or reports
that none exists, in
$\tO(n^{1/2-\xi'})+O(|P|)
=\tO(n^{0.4998668})+O(|P|)$ time.
The bounds are worst-case on the word RAM.
\end{restatable}

We prove \cref{thm:incremental-paths} in \cref{sec:dynamic-paths}, with
the path representations of~\cite[Section~8.2]{KMS22} by the purely
functional deques of~\cite{KT99}, the recomputation of reachability
trees of~\cite[Lemma~8.1]{KMS22}, and blocks of insertions indexed as
in \cref{sec:dynamic-inverse}. As its bounds are worst-case, the
offline transformation of~\cite[Lemma~1.4]{KMS22}, which goes back
to~\cite[Theorem~1]{LS13}, extends it to known sequences of insertions
and deletions.

\begin{corollary}
\label{cor:offline-paths}
Let $\beta$ be an admissible saving, and set
$\xi=\beta(1-2\beta)/2$ and $\xi'=\beta(1-\beta)/2$. Using the bounds~\eqref{eq:U} of~\cite{Uzn26}, a known sequence of $T$ edge insertions and
deletions in a directed graph with $n$ vertices can be preprocessed
deterministically in
$n^{\omega+o(1)}+\tO(Tn^{3/2-\xi})$ time, after which
a simple path $P$ between any pair of vertices in any specified
version is reported in
$\tO(n^{1/2-\xi'})+O(|P|)$ worst-case time.
\end{corollary}

For the proof, substitute \cref{thm:incremental-paths} into that
transformation.\footnote{Apply~\cite[Lemma~1.4]{KMS22} with
\cref{thm:incremental-paths} as the incremental data structure, made
fully persistent as in~\cite[Section~1.1.2]{KMS22}; its polylogarithmic
factors in $T$ are included in $\tO$. The path representations are
purely functional and need no persistence, so listing $P$ still takes
$O(|P|)$ time.}

\paragraph{Dynamic Shortest Paths.}

Maintaining distances from a source while edges are inserted and
deleted is also a central dynamic problem; recomputing them after every
update takes quadratic time, and conditional lower bounds rule out much
faster combinatorial algorithms~\cite{RZ11,AW14}. Distances from several
sources matter here as well: the results below maintain distances from
a set $S$ of sources, the dynamic counterpart of \cref{thm:mssp-sqrt},
and improve the previous bounds. Sankowski~\cite{San04,San05}
instead maintained $h$-bounded distances through the inverse of the
polynomial matrix $I-xA$. With the dynamic inverse of~\cite{BNS19},
this gave worst-case update times for $(1+\varepsilon)$-approximate
single-source distances~\cite{BN19,BHGWW21}, deterministically in
undirected graphs via near-additive emulators~\cite{BFN22}, for exact
single-source distances in directed graphs~\cite{BK23}, and for dynamic
$k$-center~\cite{CFGNS24}. In these algorithms the algebraic part
dominates: with the bounds of~\cite{Uzn26,ABZ26}, maintaining bounded distances on a
changing set of pairs costs $n^{3/2+o(1)}$, plus the number of
pairs, per
update~\cite[Theorem~2.2]{BFN22}, \cite[Theorem~3.1]{BK23}, the time to
read the pending corrections of the inverse. For approximate
single-source distances, this matches for every $\omega$ a conditional
lower bound of~\cite{BNS19} under the Mv-hinted Mv
conjecture~\cite[Section~1.1]{BFN22}, which is false
(see \emph{Dynamic Matrix Inverse}). Reading the corrections with
\cref{thm:dynamic-inverse,cor:dynamic-inverse-mask} gives
\cref{lem:dynamic-bounded-distances}, which improves all of these
algorithms.

\begin{theorem}
\label{thm:dynamic-approx-mssp}
Let $\beta$ be an admissible saving, set
$\xi=\beta(1-2\beta)/2$, and fix $\varepsilon\in(0,1)$. Using the bounds~\eqref{eq:U} of~\cite{Uzn26}, for an undirected
unweighted graph $G=(V,E)$ with $n$ vertices and a fixed set $S\subseteq V$,
there is a deterministic data structure that maintains explicitly
$(1+\varepsilon)$-approximations to all distances on $S\times V$
under edge insertions and deletions, with $n^{\omega+o(1)}$
initialization time and worst-case update time
\[
 \bigl(n^{3/2-\xi}+|S|n\bigr)n^{o(1)}
 =\bigl(n^{1.4998668}+|S|n\bigr)n^{o(1)}.
\]
A stored distance is returned in constant time on the word RAM.
\end{theorem}

\Cref{thm:dynamic-approx-mssp} is~\cite[Theorem~1.5]{BFN22} with one
ingredient replaced: the exact distances on $S\times V$ up to a cutoff
$h=n^{o(1)}$, which it needs after reducing the graph to a sparse
emulator, come from \cref{lem:dynamic-bounded-distances} instead
of~\cite[Theorem~2.2]{BFN22}. So what we have to prove is that lemma,
which we do in \cref{sec:dynamic-shortest-paths}; the emulator costs
$(n^{4/3}+|S|n)n^{o(1)}$ time per update with the bounds of~\cite{Uzn26,ABZ26} and is
unchanged. With these bounds alone, \cite[Theorem~1.5]{BFN22} gives
$(n^{3/2}+|S|n)n^{o(1)}$.

Single-source distance structures are in turn the base of other
dynamic algorithms, for instance for clustering.
For $k\ge1$, the graph $k$-center problem asks for a set $C\subseteq V$
of at most $k$ centers minimizing $\max_{v\in V}\min_{c\in C}d_G(c,v)$;
approximating it within $2-\varepsilon$ is NP-hard~\cite{HN79}.
Cruciani, Forster, Goranci, Nazari, and Skarlatos~\cite[Theorem~7.4]{CFGNS24} maintained a
$(2+\varepsilon)$-approximation with one single-source structure, in
$kn^{3/2+o(1)}$ time per update by~\cite[Theorem~1.1]{CFGNS24} with the bounds of~\cite{Uzn26,ABZ26},
and the case $k=1$ approximates the diameter
$\diam(G)=\max_{u,v\in V}d_G(u,v)$ and the radius
$\rad(G)=\min_{u\in V}\max_{v\in V}d_G(u,v)$.

\begin{corollary}
\label{cor:dynamic-distance-applications}
Let $\beta$ be an admissible saving, set
$\xi=\beta(1-2\beta)/2$, and fix $\varepsilon\in(0,1)$. Using the bounds~\eqref{eq:U} of~\cite{Uzn26}, there are
deterministic data structures for undirected unweighted graphs with
$n$ vertices
under edge insertions and deletions, with polynomial initialization
time, that maintain:
\begin{enumerate}[label=\textup{(\alph*)},ref=\textup{(\alph*)}]
\item\label{it:dynamic-kcenter} a $(2+\varepsilon)$-approximate
$k$-center solution, for $1\le k\le n$, with worst-case update time
\[
 k n^{3/2-\xi+o(1)}=k n^{1.4998668+o(1)};
\]
\item\label{it:dynamic-diameter-radius} $(2+\varepsilon)$-approximations
to the diameter and radius, while the graph stays connected, with
worst-case update time
$n^{3/2-\xi+o(1)}=n^{1.4998668+o(1)}$.
\end{enumerate}
The maintained centers are reported in $O(k)$ time, and the diameter
and radius estimates in constant time.
\end{corollary}

Part~\ref{it:dynamic-kcenter} is~\cite[Theorem~7.4]{CFGNS24} with
\cref{thm:dynamic-approx-mssp} as its single-source structure, and
part~\ref{it:dynamic-diameter-radius} is the case $k=1$, as the
eccentricity of any vertex is within a factor two of the diameter and
of the radius.

Finally, we mention that van den Brand and
Karczmarz~\cite[Theorems~6.3 and~9.3]{BK23} answered
distance queries from any source in directed unweighted graphs on top
of~\cite[Theorem~3.1]{BK23}, with worst-case update and query times
$n^{59/30+o(1)}$ deterministically and $n^{27/14+o(1)}$ with
randomization with the bounds of~\cite{Uzn26,ABZ26}. Replacing~\cite[Theorem~3.1]{BK23} by
\cref{lem:dynamic-bounded-distances} in their proofs should lower these
exponents to $59/30-\beta(1-2\beta)/30$ and $27/14-\beta(1-2\beta)/14$;
we do not state this as a theorem, since exponents of this shape arise
from the trade-offs in their analysis and are unlikely to be barriers.

\paragraph{Spanners.}
Spanners are an obvious application of sparse products: a spanner is a
sparse subgraph that approximately preserves distances, and building
one means computing distances from many sources. We have only touched
this area and are sure that it holds more applications; we focus on the
classical result, additive-two spanners\footnote{A subgraph $H$ of $G$
with $d_H\le d_G+2$.} with $O(n^{3/2})$ edges~\cite{ACIM99,Knu17},
which is optimal up to a constant factor~\cite[Table~2]{Knu17} and so
matters only for $m=\omega(n^{3/2})$. Their
constructions~\cite{ACIM99,DHZ00,Knu17} are built around searches from
about $\sqrt n$ centers and take $O(n^2)$ time, still the fastest
known~\cite[Sections~2 and~5]{Qi25}; with the transposed product of \cref{def:interface}\ref{it:interface-transposed} we
break this quadratic barrier for all but the densest graphs.

\begin{restatable}{theorem}{fullspanner}
\label{thm:full-spanner}
Let $\beta$ be an admissible saving, fix
$0<\varepsilon<3/10$, and set $\xi=\beta\varepsilon/16$. Using the bounds~\eqref{eq:U} of~\cite{Uzn26}, there is a randomized
algorithm that, given a connected undirected unweighted graph $G=(V,E)$ with
$n\ge2$ vertices and $m\le n^{9/5-\varepsilon}$ edges, always returns
a subgraph $H$ of $G$ with $O(n^{3/2})$ edges such that $d_H(u,v)$ is a
$(1,2)$-approximation of $d_G(u,v)$ for all $u,v\in V$, and runs in
$O_\varepsilon(n^{2-\xi})=O_\varepsilon(n^{2-0.0000166\varepsilon})$ time with high probability.
\end{restatable}

We prove \cref{thm:full-spanner} in \cref{sec:spanners}. To our
knowledge, it is the first truly subquadratic construction for
$n^{3/2}\ll m\le n^{9/5-\varepsilon}$; such a spanner is also the first
step of the $\tO(n^2)$-time diameter approximations
of~\cite[Section~7.2]{BRSVW21}.

\paragraph{Diameter, Radius, and Eccentricities.}

The diameter, the radius, and the eccentricities summarize how far
apart the vertices of a graph are. No algorithm is known to compute
them exactly faster than all-pairs distances in general, and Roditty
and Vassilevska Williams~\cite{RV13} showed that a
$(3/2-\varepsilon)$-approximation of the diameter of a sparse graph
requires $m^{2-o(1)}$ time under the strong exponential time
hypothesis (SETH). SETH has since been refuted, since even the
exponential time hypothesis has been~\cite{OpenAIETH26}, but the lower
bound also holds under the Orthogonal Vectors (OV) hypothesis, which
remains open, as does the $k$-OV hypothesis, under which~\cite{BRSVW21}
proved the lower bounds of their time-approximation trade-offs. A long line of work, starting with
Aingworth, Chekuri, Indyk, and Motwani~\cite{ACIM99}, approximates
them~\cite{RV13,CLRSTV14,CGR16,DVVW19,BRSVW21,KRQVW26}. For the factors
$3/2$ for the diameter and radius and $5/3$ for the eccentricities, the
best known algorithms take $\tO(m\sqrt n)$ time~\cite{RV13,CGR16},
quadratic for $m\ge n^{3/2}$, and consist of searches from
$\tO(\sqrt n)$ vertices; \cref{thm:mssp-sqrt,thm:weighted-mssp} break
this barrier directly.

The \emph{eccentricity} of $v\in V$ is $e_G(v)=\max_{u\in V}d_G(u,v)$;
the diameter of $G$ is $\diam(G)=\max_{v\in V}e_G(v)$, and its radius
is $\rad(G)=\min_{v\in V}e_G(v)$. For $v\in V$ and nonempty $S,T\subseteq V$,
$e_G(v,T)=\max_{t\in T}d_G(v,t)$, $\diam(S,T)=\max_{s\in S}e_G(s,T)$,
and $\rad(S,T)=\min_{s\in S}e_G(s,T)$.

\begin{theorem}
\label{thm:distance-parameters}
Let $\beta\le1/50$ be an admissible saving, and set
$\xi=3\beta/10-\beta^2$. Using the bounds~\eqref{eq:U} of~\cite{Uzn26}, there is a randomized algorithm that, given a
connected undirected unweighted graph $G=(V,E)$ with $n\ge2$ vertices and
$m\le n^{3/2}$ edges, always returns a $(3/2,1/2)$-approximation of
$\diam(G)$, a $(5/3,2/3)$-approximation of $e_G(v)$ for every $v\in V$,
and a vertex $z$ such that $e_G(z)$ is a $(3/2,1/2)$-approximation of
$\rad(G)$, and runs in $\tO(n^{2-\xi})=\tO(n^{1.9999201})$ time with high
probability.
\end{theorem}

With weights, the same algorithms run Dijkstra's algorithm from
$\tO(\sqrt n)$ vertices~\cite[Lemmas~4.4 and~4.5]{CGR16};
\cref{thm:weighted-mssp} replaces the searches that enter the
estimates at the cost of a factor
$1+\varepsilon$, while the few searches that select vertices stay
exact (see after \cref{thm:st-distance-parameters}).

\begin{theorem}
\label{thm:weighted-distance-parameters}
Let $\beta\le1/4$ be an admissible saving, and fix
$0<\varepsilon\le1$. Using the bounds~\eqref{eq:U} of~\cite{Uzn26}, there is a randomized
algorithm that, given a connected undirected graph $G=(V,E)$ with $n\ge2$
vertices, $m\le n^{3/2}$ edges, and positive integer weights at most
$W\le n^{O(1)}$,
always returns a $(3/2+\varepsilon,W)$-approximation of $\diam(G)$ and a
vertex $z$ such that $e_G(z)$ is a $(3/2+\varepsilon,W)$-approximation
of $\rad(G)$, and runs in $\tO_\varepsilon(n^{2-\beta})=\tO_\varepsilon(n^{1.9997334})$ time with high
probability.
\end{theorem}

The $S$--$T$ variants~\cite{BRSVW21} and the bichromatic
variants~\cite{DVVW19} have algorithms of the same form, with factors
$2$ and $5/3$.

\begin{theorem}
\label{thm:st-distance-parameters}
Let $\beta\le1/50$ be an admissible saving, set
$\xi=3\beta/10-\beta^2$, and fix $0<\varepsilon\le1$. Using the bounds~\eqref{eq:U} of~\cite{Uzn26}, there are randomized
algorithms that, given a connected undirected graph $G=(V,E)$ with $n\ge2$
vertices and $m\le n^{3/2}$ edges, compute the following with high
probability. In~\ref{it:dp-wst-diam}, $G$ has positive integer weights
at most $W\le n^{O(1)}$ and the time is $\tO_\varepsilon(n^{2-\beta})=\tO_\varepsilon(n^{1.9997334})$; in the
other items, $G$ is unweighted and the time is
$\tO(n^{2-\xi})=\tO(n^{1.9999201})$. The time bounds hold with high
probability.
\begin{enumerate}[label=\textup{(\alph*)},ref=\textup{(\alph*)}]
\item\label{it:dp-st-diam} Given nonempty $S,T\subseteq V$, a
$(2,3)$-approximation of $\diam(S,T)$.
\item\label{it:dp-wst-diam} Given nonempty $S,T\subseteq V$, a
$(2+\varepsilon,4W)$-approximation of $\diam(S,T)$.
\item\label{it:dp-st-ecc} Given $S,T\subseteq V$ with $S\ne\varnothing$
and $\varnothing\ne T\ne V$, a $(2,5)$-approximation of $e_G(v,T)$ for
every $v\in S$.
\item\label{it:dp-st-rad} Given $S,T\subseteq V$ with $S\ne\varnothing$
and $\varnothing\ne T\ne V$, a vertex $z\in S$ such that $e_G(z,T)$ is a
$(2,5)$-approximation of $r$, where $r=\rad(S,T)$.
\item\label{it:dp-bichromatic} Given $S\subseteq V$ with
$\varnothing\ne S\ne V$, a $(5/3,2)$-approximation of
$\diam(S,V\setminus S)$.
\item\label{it:dp-bichromatic-rad} Given $S\subseteq V$ with
$\varnothing\ne S\ne V$, a vertex $z\in S$ such that
$e_G(z,V\setminus S)$ is a $(5/3,5/3)$-approximation of $r$, where
$r=\rad(S,V\setminus S)$.
\end{enumerate}
\end{theorem}

\Cref{thm:distance-parameters,thm:weighted-distance-parameters} follow,
with \cref{thm:mssp-sqrt} and \cref{thm:weighted-mssp} on $O(\log n)$
groups of sources in place of the searches from $\tO(\sqrt n)$ vertices,
from the diameter and radius algorithms of~\cite{RV13}, extended to
weights in~\cite[Lemmas~4.4 and~4.5]{CGR16}, and from the eccentricity
algorithm of~\cite[Lemma~4.6]{CGR16} in the corrected form of
\cref{prop:krqvw};\footnote{\cite[Lemma~4.6]{CGR16} states the bound
$(3e_G(v)-W)/5$ for this estimator, restated for $W=1$
in~\cite[Theorem~39]{BRSVW21}; the last step of its proof drops a
factor~$2$ in the additive term. The bound fails: for the path
$v_1v_2v_3v_4v_5$ with a leaf $y$ at $v_4$, $A=\{v_3,v_5\}$, $w=y$, and
$v=v_5$, we have $e_G(v)=4$ and $\widetilde e(v)=2<11/5$, and replacing
$v_3$ and $v_5$ by large cliques gives the same for the algorithms
of~\cite{CGR16,BRSVW21} under suitable tie-breaking.
\cite[Theorem~6.1]{KRQVW26} states the correct bound
$(3e_G(v)-2W)/5$, but the last paragraph of the proof
of~\cite[Lemma~6.6]{KRQVW26} repeats the radius argument
of~\cite[Lemma~6.2]{KRQVW26}; we prove it in \cref{prop:krqvw}.} \cref{thm:st-distance-parameters} follows in the
same way, with no further changes, from~\cite[Theorems~25
and~26]{BRSVW21} and~\cite[Theorems~3.1, 3.4, and~4.1, and
Section~4.2]{DVVW19}.

In all of these algorithms, the vertices selected by distances,
such as $w$ and $B$ in \cref{prop:krqvw}, are found exactly by
single-source searches, and only the searches from the selected
$O(\sqrt n\log n)$ vertices use \cref{thm:mssp-sqrt,thm:weighted-mssp};
with weights, their factor $1+\varepsilon$ becomes the $\varepsilon$ of
the stated bounds.\footnote{The searched vertices of the algorithms
of~\cite{RV13,CGR16,BRSVW21,DVVW19} behind
\cref{thm:distance-parameters,thm:weighted-distance-parameters,thm:st-distance-parameters}
are a sample $A$ of $\lceil3\sqrt n\ln n\rceil$ independent uniformly
random vertices (the set $X$ of~\cite{BRSVW21,DVVW19}) and vertices
selected by distances: a vertex farthest from the sample, such as $w$
in \cref{prop:krqvw}, the $\lceil\sqrt n\rceil$ vertices nearest to
it, such as $B$, and the vertex of a given set nearest to a vertex,
such as $t_x$ and $s_y$ in~\cite[Algorithm~1]{BRSVW21}. Each selection
takes one breadth-first search, or one run of Dijkstra's algorithm
with weights, from the vertex or from a super-source joined to the
set, in $\tO(m)$ time, and is exact. For \cref{prop:krqvw}, $A$ is
resampled until $|B|<\lceil\sqrt n\rceil$, which a sample achieves
with probability at least $1-n^{-2}$, as in the proof of
\cref{thm:dense-distance-parameters}; so $|X|=O(\sqrt n\log n)$, and
the estimates of \cref{prop:krqvw} are valid for every outcome. With
weights, the estimate $E$ formed from the $(1+\varepsilon)$-approximate
distances satisfies $E_0\le E\le(1+\varepsilon)E_0$ for the estimate
$E_0$ of the exact algorithm, which has $D/\alpha-\gamma\le E_0\le D$
for the estimated quantity $D$ with the cited factor $\alpha$ and
additive term $\gamma$; so $\alpha E+\alpha\gamma$ is an
$(\alpha(1+\varepsilon),\alpha\gamma)$-approximation of $D$, the vertex
$z$ minimizing its approximate eccentricity has
$e_G(z)\le(1+\varepsilon)\min_{x\in X}e_G(x)\le(1+\varepsilon)(\alpha\rad(G)+\alpha\gamma)$,
and replacing $\varepsilon$ by $\varepsilon/\alpha$, with
$(1+\varepsilon)\alpha\gamma\le W$ for the radius, where
$\alpha\gamma=W/2$, gives the stated bounds.}

Backurs, Roditty, Segal, Vassilevska Williams, and Wein~\cite{BRSVW21} obtained the same approximations for every
graph in $\tO(n^2)$ time, by running the estimators on an additive-two
spanner with $O(n^{3/2})$ edges~\cite[Section~7.2]{BRSVW21}. To go
below quadratic time for every subquadratic number of edges, the spanner
itself has to be built in subquadratic time and the searches have to be
cut at a distance threshold, which requires a new proof; with the
spanner of \cref{lem:truncated-spanner} and a slightly larger additive
error, we obtain the approximations of \cref{thm:distance-parameters}
in this generality.

\begin{restatable}{theorem}{densedistanceparameters}
\label{thm:dense-distance-parameters}
Let $\beta\le1/50$ be an admissible saving, fix
$0<\gamma\le1$, and set $\xi=\gamma\beta/20$. Using the bounds~\eqref{eq:U} of~\cite{Uzn26}, there is a randomized
algorithm that, given a connected undirected unweighted graph $G=(V,E)$ with
$n\ge2$ vertices and $m\le n^{2-\gamma}$ edges, returns, with high
probability, a $(3/2,7/2)$-approximation of $\diam(G)$, a
$(5/3,4)$-approximation of $e_G(v)$ for every $v\in V$, and a vertex
$z$ such that $e_G(z)$ is a $(3/2,5/2)$-approximation of $\rad(G)$,
and runs in $O_\gamma(n^{2-\xi})=O_\gamma(n^{2-0.0000133\gamma})$ time with high
probability.
\end{restatable}

We prove \cref{thm:dense-distance-parameters} in \cref{sec:diameter}.

\paragraph{Dynamic Spanners and Approximate Paths.}

We also found applications in dynamic spanners. Bergamaschi, Henzinger, Probst Gutenberg, Vassilevska Williams,
and Wein~\cite[Theorem~6.1]{BHGWW21} maintain, under edge insertions and
deletions, a $(1+\varepsilon,n^{o(1)})$-spanner with $n^{1+o(1)}$ edges,
that is, a sparse subgraph whose distances exceed those of $G$ by at
most a factor $1+\varepsilon$ and an additive $n^{o(1)}$, in
$n^{3/2+o(1)}$ worst-case update time with the bounds of~\cite{Uzn26,ABZ26}. Replacing
their algebraic short-path structure by \cref{thm:dynamic-inverse} and
rebalancing their searches breaks this barrier.

\begin{restatable}{theorem}{dynamicnearadditivespanner}
\label{thm:dynamic-near-additive-spanner}
Let $\beta$ be an admissible saving, set $\xi=\beta(1-2\beta)/8$, and fix
$\varepsilon\in(0,1)$. Using the bounds~\eqref{eq:U} of~\cite{Uzn26}, there is a
randomized data structure for an
undirected unweighted graph $G$ with $n$ vertices that maintains a
subgraph $H$ with $n^{1+o(1)}$ edges and
\[
 d_G(s,t)\le d_H(s,t)\le(1+\varepsilon)d_G(s,t)+n^{o(1)}
 \qquad(s,t\in V).
\]
Initialization takes $n^{\omega+o(1)}$ time and each edge insertion
or deletion takes $O(n^{3/2-\xi})=O(n^{1.4999667})$ worst-case time on the word
RAM. The guarantees hold with high probability throughout any
polynomial-length sequence of updates against an oblivious adversary.
\end{restatable}

We prove \cref{thm:dynamic-near-additive-spanner} in
\cref{sec:dynamic-spanners}. The applications of~\cite[Section~7]{BHGWW21}
then require only replacing their spanner and short-path structures,
the latter by a separate instance of \cref{lem:dynamic-short-paths}
with cutoff $n^{o(1)}$.\footnote{In~\cite[Theorems~7.1
and~7.3]{BHGWW21}, which give the two parts of
\cref{cor:dynamic-approx-paths-steiner}, the spanner is that of
\cref{thm:dynamic-near-additive-spanner}, run with $\varepsilon/2$,
respectively $\varepsilon/4$, in place of $\varepsilon$, and the
short-path structure~\cite[Theorem~5.1]{BHGWW21} is queried only for
pairs at distance at most $2a/\varepsilon$, respectively
$4a/\varepsilon$, where $a=n^{o(1)}$ is the additive error of the
spanner. \Cref{lem:dynamic-short-paths} with cutoff
$h=\lceil4a/\varepsilon\rceil=n^{o(1)}$ provides it, with update time
$\tO(hn^{3/2-\beta(1-2\beta)/2})$ and path query time
$\tO(h^2n^{1/2})$, within the bounds of the corollary; the instance
inside the proof of \cref{thm:dynamic-near-additive-spanner} has a
smaller cutoff and is not reused.}

\begin{corollary}
\label{cor:dynamic-approx-paths-steiner}
Under the assumptions of \cref{thm:dynamic-near-additive-spanner},
there are randomized data structures with
$n^{\omega+o(1)}$ initialization time and the following worst-case
bounds on the word RAM, with high probability against an oblivious
adversary, for the constant $\xi>0$ of that theorem.
\begin{enumerate}[label=\textup{(\alph*)},ref=\textup{(\alph*)}]
\item\label{it:dynamic-approx-pair-paths} An edge update takes
$O(n^{3/2-\xi})$ time, and a query returns a
$(1+\varepsilon)$-approximate path between any pair of vertices,
or reports that none exists, in $n^{1+o(1)}$ time.
\item\label{it:dynamic-steiner} While $G$ is connected, they maintain a
$(2+\varepsilon)$-approximate Steiner tree for a changing terminal
set $S$. For $s=|S|$, an edge update takes
$O(n^{3/2-\xi})+s^2n^{1+o(1)}$ time, and adding or removing a
terminal takes $\max\{1,s\}n^{1+o(1)}$ time. The tree is stored
explicitly.
\end{enumerate}
\end{corollary}

We remark again that these update times were $n^{3/2+o(1)}$ with the bounds
of~\cite{Uzn26,ABZ26} alone~\cite[Theorems~7.1 and~7.3]{BHGWW21}.

\paragraph{Other Results.}

We believe that there are many more applications, some of them perhaps
quite consequential. A candidate is every algorithm whose running time
is dominated by a product of an $n\times\lceil\sqrt n\rceil$ by an
$\lceil\sqrt n\rceil\times n$ matrix of which only $O(n^{3/2})$
entries are needed, or by a transposed product as in
\cref{def:interface}\ref{it:interface-transposed}: there, \cref{def:interface} can be substituted
for the product.

\setcounter{secnumdepth}{3}

\section*{AI Methodology}
The authors used GPT-6.0 Astra and GPT-6.1 Sol extensively to explore ideas and prove the theorems in this paper. The results were the outcome of many long discussions and searches for enlargement. At the same time, the actual exponents of the obtained results were not fully optimized, except for the numbers in Table~\ref{tab:together-params} in Section~\ref{sec:together}. The authors also used Claude Opus 5.5 to help with the paper's writing and figure generation. The authors take full responsibility for the writing and correctness of this manuscript.
\section*{Acknowledgments} The authors are indebted to Shyan Akmal who was immensely helpful in discussions and in the preparation of parts of this manuscript.
\appendix
\addtocontents{toc}{\protect\setcounter{tocdepth}{1}}
\crefalias{section}{appendix}\crefalias{subsection}{subappendix}

\providecommand{\sub}{\subseteq}
\providecommand{\set}[1]{\left\{#1\right\}}
\providecommand{\grp}[1]{\left(#1\right)}
\providecommand{\Tbase}{T_{\textup{base}}}
\providecommand{\Trev}{T_{\textup{rev}}}
\providecommand{\Tbig}{T_{\textup{big}}}
\providecommand{\outputset}{\mathcal{O}}
\providecommand{\bigoutput}{\mathfrak{o}}
\providecommand{\bigmid}{\boldsymbol{k}}
\providecommand{\bigproduct}{\mathfrak{p}}
\providecommand{\baseproducts}{P_{\textup{base}}}
\providecommand{\productset}{\mathcal{P}}
\providecommand{\privatemap}{\rho_{\textup{pri}}}
\providecommand{\iplength}{\textup{len}}
\providecommand{\avglogiplength}{\overline{\textup{len}}(\pi)}
\providecommand{\relproductset}{\mathcal{P}_{\textup{rel}}}
\providecommand{\baseleftvars}{\mathcal{I}}
\providecommand{\baserightvars}{\mathcal{J}}
\providecommand{\basemidvars}{\mathcal{K}}
\providecommand{\wt}{\textup{wt}}
\providecommand{\threshold}{\eta_{\textup{pre}}}
\providecommand{\Nthin}{N_{\textup{thin}}}
\providecommand{\Dthin}{D_{\textup{thin}}}
\providecommand{\PreProduct}{\mathcal{C}_{\textup{pre}}}
\providecommand{\Tenc}{T_{\textup{enc}}}
\providecommand{\Ppre}{P_{\textup{pre}}}
\providecommand{\Tbox}{T_{\textup{box}}}
\providecommand{\Pnew}{P_{\textup{new}}}
\providecommand{\Trel}{T_{\textup{rel}}}
\providecommand{\Tquery}{T_{\textup{query}}}
\providecommand{\scaleout}{\lambda_{\textup{out}}}
\providecommand{\scalein}{\lambda_{\textup{in}}}
\providecommand{\Cbox}{\mathcal{C}_{\textup{box}}}
\providecommand{\CnewA}{\mathcal{C}_{\textup{new}}^A}
\providecommand{\CnewB}{\mathcal{C}_{\textup{new}}^B}
\providecommand{\Crel}{\mathcal{C}_{\textup{rel}}}
\providecommand{\blockset}{\mathfrak{B}}
\providecommand{\keyset}{\mathcal{K}_{\textup{key}}}
\providecommand{\midlabel}{\chi_{\textup{mid}}}
\providecommand{\collabel}{\chi_{\textup{col}}}
\providecommand{\F}{\mathbb{F}}
\providecommand{\poly}{\textup{poly}}
\providecommand{\OO}{\widetilde{O}}
\providecommand{\MM}{\textup{MM}}
\providecommand{\eps}{\varepsilon}
\providecommand{\bs}{\boldsymbol}

\section{Building Matrix Multiplication Data Structures}
\label{sec:building-ds}

In this section, we describe a general way of building and analyzing data structures for matrix multiplication that start from fairly generic approximate bilinear identities.
Our framework encompasses the previous data structures for matrix multiplication, and assigns a single parameter, the \emph{score}, to describe how effective a given identity is.

The construction follows the algorithm discovered by Anthropic and presented by Alman and Vassilevska Williams~\cite{AV26}, which was later applied to other identities by Majdoddin~\cite{Maj26} and by Karingula and Lovett~\cite{KL26}.
At a high level, it works as follows.
We start with a small identity for a fixed tensor, and raise it to a large tensor power.
We then only use the outputs of the powered tensor whose ``profile'' matches a fixed distribution, chosen so that these outputs simulate a large matrix product.
In the preprocessing phase, we precompute the products of the powered identity that many of these outputs share, together with some linear combinations of them.
When we get a query for an entry of the product, we compute the few remaining products that this entry needs.
All of this fits the framework of bilinear data structures from \cref{subsec:bilinear-data-structures}, so \cref{lem:thin-to-fat-generic-reduction} lets us lift the result to much thicker matrix products.

As in \cref{sec:ds-from-identities}, our running example is the five-term identity, which we stated in \cref{subsec:five-term-identity} together with the facts about it that we use.
We introduce the base identity and the properties we need from it in \cref{subsec:base-tensor-identity}, raise it to a large power and embed matrix multiplication into it in \cref{subsec:powering-up}, build the data structure in \cref{subsec:building-ds-from-identity}, lift it in \cref{subsec:boosting-many-blocks}, and optimize its parameters and introduce the score in \cref{subsec:score-function}.

\subsection{The Base Identity}
\label{subsec:base-tensor-identity}

    In this subsection, we introduce notation for the base identity we will use to build our data structure for matrix multiplication.

    Let $\Tbase$ be a fixed ``base tensor.''
    Since our ultimate goal is to use $\Tbase$ to multiply matrices, we assume that the outputs of $\Tbase$ can be indexed into like matrices.
    Concretely, we assume that the outputs of $\Tbase$ are split into \emph{blocks}, each of which is itself a matrix multiplication.

    \begin{definition}[Block Tensor]
    \label{def:block-tensor}
        Let $\baseleftvars, \basemidvars, \baserightvars$ be finite sets, and let $\blockset$ be a finite set of blocks.
        Each block $\beta\in\blockset$ comes with nonempty sets of rows $\baseleftvars_\beta\sub\baseleftvars$, middle indices $\basemidvars_\beta\sub\basemidvars$, and columns $\baserightvars_\beta\sub\baserightvars$.
        We further assume that the row sets of different blocks are disjoint.
        The \emph{block tensor} defined by this data is
            \[\Tbase = \sum_{\beta\in\blockset}\ \sum_{i\in\baseleftvars_\beta}\ \sum_{k\in\basemidvars_\beta}\ \sum_{j\in\baserightvars_\beta} x_{ik}\,y_{kj}\,z_{ij}.\]
        We write $\mathcal{X}$ for its set of left variables $x_{ik}$, and $\mathcal{Y}$ for its set of right variables $y_{kj}$.
    \end{definition}

    The set of output variables $z_{ij}$ of $\Tbase$ can be identified with the set
        \[\outputset = \bigsqcup_{\beta\in\blockset}\baseleftvars_\beta\times\baserightvars_\beta \sub \baseleftvars\times\baserightvars.\]
    The outputs of $\Tbase$ are inner products of the left and right variables of $\Tbase$ (i.e., when the tensor is viewed as a trilinear polynomial, its coefficients lie in $\set{0,1}$), and for each $o\in\outputset$ we let $\iplength(o)$ denote the length, or number of summands, of its inner product.
    If $o$ lies in block $\beta(o)$, then $\iplength(o) = |\basemidvars_{\beta(o)}|$.

    Intuitively, the outputs of a single block $\beta$ are exactly the entries of the product of a $|\baseleftvars_\beta|\times|\basemidvars_\beta|$ matrix with a $|\basemidvars_\beta|\times|\baserightvars_\beta|$ matrix.
    Since the row sets are disjoint, every left variable belongs to exactly one block.
    However, a right variable $y_{kj}$ may belong to several blocks.
    This sharing of right variables between blocks makes embedding matrix multiplication into powers of $\Tbase$ slightly tricky, but it is also what makes some identities, like the five-term identity of \cref{subsec:five-term-identity}, useful.

    For example, if we work with the base tensor $\Tbase = T_5$ from \cref{fw:T5}, then we have output set
        \[\outputset = \set{z_0}\sqcup\set{z_{ij}\mid i,j\in [2]}\]
    with each output variable $z_{ij}$ corresponding to the inner product $x_iy_j$ of length one, and $z_{0}$ corresponding to the inner product $p_1y_1 + p_2q$ of length two.
    Since this identity corresponds to computing a partial $3\times 2\times 2$ matrix multiplication, we can set $\baseleftvars = [3]$, $\basemidvars = [2]$, $\baserightvars = [2]$, and identify $x_i = x_{i1}$, $p_1 = x_{31}$, $p_2 = x_{32}$, $y_j = y_{1j}$, and $q = y_{21}$.
    Then $T_5$ has the two blocks of \cref{item:T5-blocks}:
    a \emph{short} block with rows $\set{1,2}$, middle index $\set{1}$, and columns $\set{1,2}$, whose outputs are the $z_{ij}$, and a \emph{central} block with row $\set{3}$, middle indices $\set{1,2}$, and column $\set{1}$, whose only output $z_0$ we associate with $(3,1)$.
    The right variable $y_1 = y_{11}$ belongs to both blocks.

    Now suppose we have an approximate bilinear identity that computes $\Tbase$ using a collection $\productset$ of products.
    Let $\baseproducts = |\productset|$ be the number of products computed by the identity.
    Formally, each element of $\productset$ is a product of a linear combination of the left variables in $\Tbase$ with a linear combination of the right variables in $\Tbase$, and each output of the tensor is a linear combination of products from $\productset$.
    The identity consists of $\productset$ together with the linear combinations of the products in $\productset$ that compute $\Tbase$.

    More generally, we allow the identity to take linear combinations whose coefficients are polynomials in an indeterminate $\eps$ with rational coefficients.
    In this setting, we say the identity computes $\Tbase$ provided there exists a fixed integer $h\ge 0$ such that the outputs of $\Tbase$ are equal to the coefficient of $\eps^h$ in the linear combinations of products, and each such linear combination vanishes as a polynomial modulo $\eps^{h}$.

    For example, if $\Tbase = T_5$ we can compute the base tensor using the identity described in \cref{eq:fw-five-identity}.
    The set of products in the identity is
        \[\productset = \set{P_0}\sqcup\set{P_{ij}\mid i,j\in [2]}\]
    so we compute $\baseproducts = 5$ products.
    Moreover, by \cref{item:T5-decoding}, the linear combinations vanish modulo $\eps^2$, and we can recover the tensor by looking at the coefficients of $\eps^2$ in these combinations.

    For each $o\in\outputset$, we let $\relproductset(o)$ be its set of \emph{relevant products}, the products from $\productset$ that appear with nonzero coefficient in the linear combination used to compute the output at $o$.
    If $\Tbase = T_5$, then
        \[\relproductset(z_0) = \productset, \; \text{ and } \; \relproductset(z_{ij}) = \set{P_{ij}}\text{ for all }i,j\in [2].\]
    In all the identities we consider, the relevant products of an output $o$ all appear with the same coefficient $\eps^{e(o)}$ in its linear combination; for $T_5$, this coefficient is $1$ for $z_0$ and $\eps^2$ for each $z_{ij}$.
    We assume this property throughout for convenience, since it simplifies the notation. 

    So far, we have considered fairly general tensors.
    We now introduce the last piece of structure we need: we fix an injective function $\privatemap\colon \outputset\to\productset$ with the property that for any output $o\in\outputset$, the product $\privatemap(o)$ belongs to $\relproductset(o)$.
    That is, $\privatemap$ assigns to each output a relevant product of its own, which we call its \emph{private product}.
    We call a function satisfying these properties a \emph{private map}.
    This map generalizes the ``private leaf'' property from \cite[Section 2.4.3]{AV26}.

    For example, $\Tbase = T_5$ has the private map of \cref{item:T5-private},
        \[\privatemap(z_0) = P_0, \; \text{ and } \; \privatemap(z_{ij}) = P_{ij}\text{ for all }i,j\in [2],\]
    since $P_0\in\relproductset(z_0)$ and $P_{ij}\in\relproductset(z_{ij})$.
    If $|\outputset| = \baseproducts$, so that $\privatemap$ is a bijection and every product of the identity is the private product of exactly one output, we say the identity is \emph{bijective}.
    The identity for $T_5$ is bijective.

    Once we ``tensor up'' our identity for $\Tbase$, the existence of $\privatemap$ will help us bound the time complexity of our algorithms.
    This is because $\privatemap$ can also be ``tensored up'' to induce an injective map from outputs of the larger tensored identity to its products, and ultimately this mapping will help upper bound the total number of linear combinations of products we precompute in our data structure.
    The following lemma shows that private maps always exist, so the real constraint will be how $\privatemap$ interacts with the products we decide to precompute.
    It also records that the identity cannot be smaller than $\Tbase$ in any direction: it has at least as many products as $\Tbase$ has left variables, right variables, and outputs.

    \begin{lemma}[Sizes of the Identity]
    \label{lem:base-identity-sizes}
        We have 
        $|\mathcal{X}|,|\mathcal{Y}|,|\outputset| \le \baseproducts$.
        Every output $o$ has at least $\iplength(o)$ relevant products.
        Moreover, the identity has a private map.
    \end{lemma}
    
    The proof is straightforward but involves a technical digression into tensors, so we defer it to \Cref{sec:deferred}.

\subsection{Powering Up the Base Identity}
\label{subsec:powering-up}

    The tensor $\Tbase$ has constant size.
    To use its identity to multiply large matrices, we need to first raise it to a large tensor power.

    Let $L\ge 1$ be an integer parameter.
    Let $\Trev$ denote the transposed tensor obtained by taking $\Tbase$ and swapping the roles of its left and right variables (i.e., $\baseleftvars$ and $\baserightvars$ switch roles).
    So the left variables of $\Trev$ are the right variables $y'_{jk}$ of $\Tbase$, its right variables are the left variables $x'_{ki}$ of $\Tbase$, its outputs $z'_{ji}$ are indexed by a column and a row, and its identity is the identity for $\Tbase$ with the two linear forms of every product swapped.
    We identify the outputs and products of $\Trev$ with those of $\Tbase$ (the output $z'_{ji}$ with $z_{ij}$), so that blocks, inner product lengths, relevant products, the private map, and the weights introduced below carry over to $\Trev$.
    We consider the powered-up tensor
        \[\Tbig = (\Tbase^{\otimes L})\otimes(\Trev^{\otimes L}).\]

    By definition of the Kronecker product, the left variables of $\Tbig$ are of the form $x_{\bs{i}\bs{k}}\otimes y'_{\bs{j}'\bs{k}'}$.
    Here $\bs{i} = i_1\cdots i_L$ and $\bs{k} = k_1\cdots k_L$ are the concatenations of the indices of the left variables $x_{i_\ell k_\ell}$ in the $L$ factors of $\Tbase^{\otimes L}$, the first half of $\Tbig$, and $\bs{j}' = j_1'\cdots j_L'$ and $\bs{k}' = k_1'\cdots k_L'$ are the concatenations of the indices of the left variables $y'_{j'_\ell k'_\ell}$ in the $L$ factors of $\Trev^{\otimes L}$, the second half of $\Tbig$.
    Similarly, the right variables of $\Tbig$ are of the form $y_{\bs{k}\bs{j}}\otimes x'_{\bs{k}'\bs{i}'}$.

    Similarly, an output in $\Tbig$ has an index of the form $\bigoutput = o_1o_2\dots o_{2L}$, a sequence of $L$ outputs of $\Tbase$ and $L$ outputs of $\Trev$, and computes an inner product on
        \begin{equation}
        \label{eq:ip-length-powered}
        \iplength(\bigoutput) = \prod_{\ell=1}^{2L} \iplength(o_\ell)
        \end{equation}
    many terms.
    An output variable can also be written in the form $ z_{\bs{i}\bs{j}}\otimes z_{\bs{j}'\bs{i}'}'$, where $z_{\bs{i}\bs{j}}$ corresponds to the first $L$ elements and $z_{\bs{j}'\bs{i}'}'$ corresponds to the last $L$ elements of $\bigoutput$.

    We introduce $\Trev$ and work with $\Tbig$ instead of just using $\Tbase^{\otimes L}$ to symmetrize the outer dimensions of the tensor.
    This is because we want to use this tensor to multiply $N\times D$ and $D\times N$ matrices, whose output will be a square $N\times N$ matrix.

    The identity for $\Tbase$ also tensors up in a natural way to become an identity for $\Tbig$.
    The products we need to compute in this identity can now be indexed by sequences of $2L$ products from $\productset$, and a given product $\bigproduct = p_1p_2\dots p_{2L}$ contributes to a given output $\bigoutput = o_1o_2\dots o_{2L}$ precisely when $p_\ell\in\relproductset(o_\ell)$ for each $\ell$.
    Multiplying out the $2L$ linear combinations, we see that all products relevant to $\bigoutput$ appear with the same coefficient $\eps^{e(\bigoutput)}$, where $e(\bigoutput) = \sum_\ell e(o_\ell)$, and that
        \begin{equation}
        \label{eq:big-identity-coefficient}
        \sum_{\bigproduct \text{ relevant to } \bigoutput} \bigproduct \text{ vanishes modulo } \eps^{2Lh - e(\bigoutput)}, \; \text{ and its coefficient of } \eps^{2Lh-e(\bigoutput)} \text{ is } \bigoutput.
        \end{equation}
    This is an identity of polynomials in $\eps$ and in the left and right variables of $\Tbig$, so it holds when we plug in arbitrary arrays for these variables.
    Similarly, the private map tensors up: the product $\privatemap(o_1)\privatemap(o_2)\cdots\privatemap(o_{2L})$ is relevant to $\bigoutput$, and different outputs get different products.

    \subsubsection*{Parameterizing Which Outputs to Use}

        To get an efficient data structure, we will not use all outputs of $\Tbig$, but instead only compute a specially chosen subset of them.
        We will pick this subset to be small enough to compute efficiently with a data structure, yet contain outputs with large enough inner products that they can simulate large matrix multiplications.

        To that end, let $\pi$ be a probability distribution on $\outputset$ we will set later.
        We require that $\pi$ takes rational values, and is uniform within each block (i.e., for any fixed $\beta\in\blockset$,  the value of $\pi(o)$ is the same for all $o\in\beta$).        
        We write 
        \[\pi(\beta) = \sum_{o\in\beta} \pi(o)\] for the total probability that $\pi$ assigns to a block $\beta$.
        Call $L$ \emph{admissible} if $L\pi(\beta)$ is an integer for every block $\beta$. 
        Since the $\pi(\beta)$ are rational, the admissible $L$ are exactly the multiples of a fixed positive integer.
        We will only compute outputs of $\Tbig$ whose block profile matches $\pi$ in each half.
        That is, we restrict our attention to outputs $\bigoutput = o_1\dots o_{2L}$ of $\Tbig$ such that among $o_1,\dots,o_L$, and also among $o_{L+1},\dots,o_{2L}$, exactly $L\pi(\beta)$ outputs lie in block $\beta$, for every $\beta\in\blockset$.
        We call these outputs \emph{selected}.
        The entries of the matrix product that we simulate will be selected outputs, so the data structure only answers queries for selected outputs.

        We use all outputs within a block because the outputs of a fixed sequence of blocks form a single matrix product, and we constrain the two halves separately because the first half will index the rows of the matrix product we simulate, while the second half will index its columns.

        Define
            \begin{equation}
            \label{eq:avg-log-length}
            \avglogiplength = \sum_{o\in\outputset} \pi(o)\cdot \log(\iplength(o)) = \sum_{\beta\in\blockset}\pi(\beta)\log|\basemidvars_\beta|
            \end{equation}
        to be the expected log-length of the inner product computed by a random output $o$ drawn from $\pi$.
        The second equality above follows from the assumption that $\pi$ is uniform on blocks.
        We will pick $\pi$ to ensure that $\avglogiplength>0$.
        We also let $H(\pi)$ denote the entropy of $\pi$.

        We will express the running times of our data structure in terms of $\avglogiplength$ and $H(\pi)$. 

    \subsubsection*{Embedding Matrix Multiplication into the Identity}

        The choice of $\pi$ determines how many entries of $\Tbig$ we plan to compute, and thus how large a matrix multiplication we can simulate using it.
        Indeed, a first half $o_1\cdots o_L$ of a selected output is determined by choosing which $L\pi(\beta)$ positions lie in each block $\beta$, and then one of the $|\baseleftvars_\beta||\baserightvars_\beta|$ outputs of block $\beta$ at each of these positions; the same holds for the second half.
        So the number of selected outputs is
            \[
            \grp{\frac{L!}{\prod_{\beta\in\blockset} (L\pi(\beta))!}\cdot\prod_{\beta\in\blockset}\grp{|\baseleftvars_\beta||\baserightvars_\beta|}^{L\pi(\beta)}}^2.
            \]
        Since $\pi$ is uniform within each block, we have $H(\pi) = H\grp{(\pi(\beta))_{\beta\in\blockset}} + \sum_{\beta\in\blockset}\pi(\beta)\log\grp{|\baseleftvars_\beta||\baserightvars_\beta|}$, so by the standard entropy bounds for multinomial coefficients, this number is at least
        \begin{equation}
            \label{eq:intuitive-N-bound}
                e^{L\cdot 2H(\pi) - o(L)}.
        \end{equation}
        Moreover, by \cref{eq:ip-length-powered}, the size of the inner product computed by each of these outputs is 
            \begin{equation}
            \label{eq:intuitive-D-bound}
            \prod_{\ell=1}^{2L} \iplength(o_\ell) = \grp{\prod_{o\in\mathcal{O}} (\iplength(o))^{L\pi(o)}}^2 = e^{L\cdot 2\avglogiplength}.
            \end{equation}

        Now, in an $N\times D$ and $D\times N$ matrix multiplication, we have $N^2$ outputs, each computing  an inner product of length $D$. 
        So at least at a very intuitive, conceptual level, it seems reasonable to hope that our chosen subset of outputs from $\Tbig$ should be expressive enough to evaluate such a matrix multiplication when $N^2$ is comparable to \cref{eq:intuitive-N-bound} and $D$ is comparable to \cref{eq:intuitive-D-bound}.
        In other words, we should be able to multiply $N\times D$ and $D\times N$ matrices for 
            \begin{equation}
            \label{eq:intuitive-N-D-param}
            N = e^{L\cdot H(\pi)\pm o(L)}\quad\text{ and }\quad
              D = e^{L\cdot 2\avglogiplength}.
            \end{equation}              

        One naive attempt to do this would be to index the input $N\times D$ and $D\times N$ matrices $A$ and $B$ in the same way as $\Tbig$, and then set the left and right variables
           \begin{equation}
               \label{eq:matrix-assignment-intuitive}
               \begin{cases}
                x_{\bs{i}\bs{k}}\otimes y'_{\bs{j}'\bs{k}'} = A[(\bs{i},\bs{j}'), (\bs{k},\bs{k}')] \\
                y_{\bs{k}\bs{j}}\otimes x'_{\bs{k}'\bs{i}'} = B[(\bs{k}, \bs{k}'), (\bs{j}, \bs{i}')]
               \end{cases}
           \end{equation}
        and hope that the resulting outputs of $\Tbig$ correctly compute the entries of the product $AB$.

        If each output we used in $\Tbig$ computed inner products on disjoint sets of variables, then this naive attempt actually works as written.
        Unfortunately, general approximate bilinear identities may compute inner products that overlap across many different variables, and even the tensors we use in our applications have overlaps, so this approach fails. 

        However, it turns out that some slight variation of this argument does work, and we can essentially achieve the parameters from \cref{eq:intuitive-N-D-param}, up to subexponential losses in $L$. 
        To get a successful embedding of matrix multiplication into our identity, we will use the block structure of the base tensor.

        From now on, $L$ is admissible and sufficiently large.

        Call a sequence $\boldsymbol{\beta} = (\beta_1,\dots,\beta_L)$ of blocks a \emph{block sequence} if each block $\beta$ appears in it exactly $L\pi(\beta)$ times.
        By definition, there are
            \begin{equation}
            \label{eq:mid-block-counting}
            K_{\textup{block}}(\pi) = 
            \displaystyle \frac{L!}{\prod_{\beta\in\blockset}(L\pi(\beta))!}
            \end{equation}
        block sequences.

        We say 
        a block sequence $\boldsymbol{\beta}$ has 
        \[\text{row set }
            \baseleftvars_{\boldsymbol{\beta}} = \prod_{\ell=1}^{L}\baseleftvars_{\beta_\ell}, \;
        \text{  middle set }
            \basemidvars_{\boldsymbol{\beta}} = \prod_{\ell=1}^L\basemidvars_{\beta_\ell}, \;
        \text{ and column set }
            \baserightvars_{\boldsymbol{\beta}} = \prod_{\ell=1}^L\baserightvars_{\beta_\ell}.\]
        We say a row $\bs{i}\in\baseleftvars_{\bs{\beta}}$ belongs to the block sequence $\bs{\beta}$,
        and that $\bs{\beta}$ is a block sequence of $\bs{i}$.
        We use the same terminology for $\bs{k}\in\basemidvars_{\bs{\beta}}$ and $\bs{j}\in\baserightvars_{\bs{\beta}}$.
            
        The above sets have respective sizes
            \begin{equation}
            \label{eq:row-mid-col-block-sizes}
            \textup{Row}(\pi) = \prod_{\beta}|\baseleftvars_\beta|^{L\pi(\beta)}, \qquad 
            \textup{Mid}(\pi) = \prod_{\beta}|\basemidvars_\beta|^{L\pi(\beta)}, \qquad 
            \textup{Col}(\pi) = \prod_{\beta}|\baserightvars_\beta|^{L\pi(\beta)}.
            \end{equation}

        One can view the outputs of $\Tbase^{\otimes L}$ with block sequence $\boldsymbol{\beta}$ as the entries of the product of a certain $\textup{Row}(\pi)\times \textup{Mid}(\pi)$ matrix with a $\textup{Mid}(\pi)\times \textup{Col}(\pi)$ matrix, which explains the names of these quantities. 

        Recall that we assumed that distinct blocks have disjoint row sets. 
        This means that row sets of different block sequences are also disjoint,
        so intuitively the assignment from \cref{eq:matrix-assignment-intuitive} proposed by the naive attempt should work with respect to the dependence on $\bs{i}, \bs{i}'$ indices.
        However, different block sequences may have overlaps between their middle and column sets. 
        Because of this, we will need to replace the dependence on $\bs{k},\bs{k}',\bs{j},\bs{j}'$ indices in the assignment rule of \cref{eq:matrix-assignment-intuitive} with a more complicated procedure.
        
        The following lemma provides a simple way of doing this.

        \begin{lemma}[Consistent Labeling]
        \label{lem:common-labels}
            Let $\tilde{L}\ge 1$ be a parameter.
            Let $U$ be a fixed ground set, and let $\mathcal{F}$ be a family of subsets of $U$, containing $|\mathcal{F}| \le e^{O(\tilde{L})}$ sets, each of size $s = e^{\Theta(\tilde{L})}$.
            Then for all sufficiently large $\tilde{L}$, we can pick an integer parameter $\tilde{s} = \Theta(s/\tilde{L}^2)$, such that in $|\mathcal{F}|s^2\cdot\poly(\tilde{L})$ time we can construct a function $\chi\colon U\to [\tilde{s}]$ such that $\chi$ maps each set in $\mathcal{F}$ surjectively onto $[\tilde{s}]$.
            In the same time bound, for every set $S\in\mathcal{F}$ and $i\in[\tilde{s}]$ we can find a 
            \emph{representative} $\textup{rep}_S(i)$ which is an element of $S$ mapped to $i$.  
        \end{lemma}
        With high probability, a random function $\chi$ has the desired properties from \Cref{lem:common-labels}.
        This construction can be derandomized using standard techniques, so we defer the proof of \Cref{lem:common-labels} to \Cref{sec:deferred}.

        Apply \Cref{lem:common-labels} with parameter $\tilde{L} = \log \grp{\textup{Mid}(\pi)}$ to the family $\mathcal{F}$ containing the sets $\basemidvars_{\boldsymbol{\beta}}$ as $\bs{\beta}$ ranges over all block sequences.
        Let $\chi_{\textup{mid}}$ be the function returned by the lemma, and let $\widetilde{\textup{Mid}}(\pi)$ be the value of $\tilde{s}$ returned by the lemma.
        Let $\textup{midrep}_{\bs{\beta}}(k)$ denote the representative element of  $\basemidvars_{\boldsymbol{\beta}}$ assigned to $k\in [\widetilde{\textup{Mid}}(\pi)]$.

        In an analogous fashion, apply \Cref{lem:common-labels} with parameter $\tilde{L} = \log\grp{\textup{Col}(\pi)}$ to the family $\mathcal{F}$ containing the sets $\baserightvars_{\boldsymbol{\beta}}$ as $\bs{\beta}$ ranges over all block sequences.
        Let $\chi_{\textup{col}}$ be the function returned by the lemma, and let $\widetilde{\textup{Col}}(\pi)$ be the value of $\tilde{s}$ returned by the lemma.
            Let $\textup{colrep}_{\bs{\beta}}(j)$ denote the representative element of  $\baserightvars_{\boldsymbol{\beta}}$ assigned to $j\in [\widetilde{\textup{Col}}(\pi)]$.
        These applications of the lemma are valid: each family has $K_{\textup{block}}(\pi)\le|\blockset|^L$ sets, each of size $\textup{Mid}(\pi) = e^{L\avglogiplength}$, respectively $\textup{Col}(\pi)$, and $\log\grp{\textup{Mid}(\pi)} = L\avglogiplength = \Theta(L)$, since $\avglogiplength>0$, while $\log\grp{\textup{Col}(\pi)} = \Theta(L)$ unless $\textup{Col}(\pi)=1$.
        If $\textup{Col}(\pi)=1$, that is, if every block $\beta$ with $\pi(\beta)>0$ has a single column, then every set $\baserightvars_{\boldsymbol{\beta}}$ has a single element, and instead of applying the lemma, we set $\widetilde{\textup{Col}}(\pi)=1$, let $\chi_{\textup{col}}$ be constant, and let $\textup{colrep}_{\bs{\beta}}(1)$ be the element of $\baserightvars_{\boldsymbol{\beta}}$.

        Note that by \Cref{lem:common-labels} and our choice of parameters, 
        \begin{equation}
            \label{eq:poly-L-loss}
            \widetilde{\textup{Mid}}(\pi) = \textup{Mid}(\pi)/\poly(L) \quad\text{ and }\quad
            \widetilde{\textup{Col}}(\pi) = \textup{Col}(\pi)/\poly(L).
        \end{equation}

        We will use the labeling functions $\chi_{\textup{mid}}$ and $\chi_{\textup{col}}$ to help embed a matrix multiplication, almost matching the parameters of \cref{eq:intuitive-N-D-param}, into selected outputs of our identity for $\Tbig$.
        At a high level, the idea is that we will index into the input matrices with respect to our block sequences, and then we will assign matrix entries only to input and output variables that are ``uniquely isolated'' by the labeling functions (this is where the representative elements from \cref{lem:common-labels} come into play).
        This isolation property lets us avoid the collision issue of overlapping variables that arises with the naive attempt of \cref{eq:matrix-assignment-intuitive}.

        \begin{lemma}[Embedding Matrix Multiplication]
        \label{lem:tile-embedding}
            Let 
                \[N_0 = 
                \textup{Row}(\pi)K_{\textup{block}}(\pi)\widetilde{\textup{Col}}(\pi)
                \quad\text{ and }\quad 
                D_0 = \grp{\widetilde{\textup{Mid}}(\pi)}^2.\]
            
            Index the rows of an $N_0\times D_0$ matrix 
            $A$
            by triples $(\boldsymbol{\beta},\boldsymbol{i},c')$ where 
            $\bs{\beta}$ is a block sequence, 
            $\boldsymbol{i}\in\baseleftvars_{\boldsymbol{\beta}}$, and $c'\in [\widetilde{\textup{Col}}(\pi)]$, 
            and
            its columns by pairs in $[\widetilde{\textup{Mid}}(\pi)]^2$.
            Symmetrically, index the rows of a $D_0\times N_0$ matrix $B$ by pairs in $[\widetilde{\textup{Mid}}(\pi)]^2$ and its columns by triples $(c,\boldsymbol{\beta}',\boldsymbol{i}')$ where   $c\in[\widetilde{\textup{Col}}(\pi)]$,
            $\bs{\beta}'$ is a block sequence,
            and $\boldsymbol{i}'\in\baseleftvars_{\boldsymbol{\beta}'}$.
            
            Now set the left and right inputs of $\Tbig$ to be
                \begin{align*}
                x_{\boldsymbol{i}\bigmid}\otimes y'_{\boldsymbol{j}'\bigmid'} &= A\left[(\boldsymbol{\beta},\boldsymbol{i},\collabel(\boldsymbol{j}')),\ (\midlabel(\bigmid),\midlabel(\bigmid'))\right] \quad\text{if } \bigmid = \textup{midrep}_{\boldsymbol{\beta}}(\midlabel(\bigmid)), \text{ and } 0 \text{ otherwise},\\
                y_{\bigmid\boldsymbol{j}}\otimes x'_{\bigmid'\boldsymbol{i}'} &= B\left[(\midlabel(\bigmid),\midlabel(\bigmid')),\ (\collabel(\boldsymbol{j}),\boldsymbol{\beta}',\boldsymbol{i}')\right] \quad\text{if } \bigmid' = \textup{midrep}_{\boldsymbol{\beta}'}(\midlabel(\bigmid')), \text{ and } 0 \text{ otherwise},
                \end{align*}
            whenever $\boldsymbol{\beta}$ and $\boldsymbol{\beta}'$ are the block sequences of $\boldsymbol{i}$ and $\boldsymbol{i}'$, 
            and set all other variables of $\Tbig$ to zero.
            
            Then for this setting of variables, the matrix product entry
                \begin{equation}
                \label{eq:tile-entry-is-output}(AB)[(\boldsymbol{\beta},\boldsymbol{i},c'),\ (c,\boldsymbol{\beta}',\boldsymbol{i}')] = \text{the  output of } \Tbig \text{ computed at } z_{\bs{i}\bs{j}}\otimes z_{\bs{j}'\bs{i}'}',
                \end{equation}
            where $\bs{j} = \textup{colrep}_{\bs{\beta}}(c)$ and $\bs{j}' = \textup{colrep}_{\bs{\beta}'}(c')$.
            
            The matrix dimensions satisfy
                \begin{equation}
                \label{eq:tile-dimensions}
                N_0 = e^{L\cdot H(\pi)}/\poly(L)
                \qquad\text{and}\qquad D_0 = e^{2L\cdot\avglogiplength}/\poly(L).
                \end{equation}
            
            Moreover, the functions $\midlabel,\collabel$, as well as the representatives $\textup{midrep}_{\bs{\beta}}$ and $\textup{colrep}_{\bs{\beta}}$, can all be computed in an initial preprocessing step in  $\baseproducts^{2L}\cdot\poly(L)$ time.
        \end{lemma}

        \begin{proof}
            First, note that the assignment of matrix entries to variables is well-defined.
            This is because the choices of $\bs{i}$ and $\bs{i}'$ uniquely determine the block sequences $\bs{\beta}$ and $\bs{\beta}'$ (since different block sequences have disjoint row sets, as observed in the paragraphs following \cref{eq:row-mid-col-block-sizes}),
             the choices of $\bs{k}$ and $\bs{k}'$ uniquely determine the values of $\chi_{\textup{mid}}(\bs{k})$ and $\chi_{\textup{mid}}(\bs{k}')$, and the choices of
              $\bs{j}$ and $\bs{j}'$ uniquely determine the values of $\chi_{\textup{col}}(\bs{j})$ and $\chi_{\textup{col}}(\bs{j}')$.

            Next, let us see why this assignment computes entries of the matrix product correctly as in \cref{eq:tile-entry-is-output}.
            Set $\bs{j} = \textup{colrep}_{\bs{\beta}}(c)$ and $\bs{j}' = \textup{colrep}_{\bs{\beta}'}(c')$.
            From the definition of $\Tbig$, the output computed at $z_{\bs{i}\bs{j}}\otimes z_{\bs{j}'\bs{i}'}'$ for this tensor will be the value 

                \[\sum_{\bigmid\in\basemidvars_{\boldsymbol{\beta}}}\ \sum_{\bigmid'\in\basemidvars_{\boldsymbol{\beta}'}} \grp{x_{\boldsymbol{i}\bigmid}\otimes y'_{\bs{j}'\bigmid'}}\cdot \grp{y_{\bigmid \bs{j}}\otimes x'_{\bigmid'\boldsymbol{i}'}}.\]
            
            From our choice of variable assignment, we see that the only nonzero contributions in the above sum come from 
            representatives $\bs{k} = \textup{midrep}_{\bs{\beta}}(m)$ and $\bs{k}' = \textup{midrep}_{\bs{\beta}'}(m')$
            as we range over all possible $m,m'\in[\widetilde{\textup{Mid}}(\pi)]$.
            Since by definition $\chi_{\textup{col}}(\bs{j}) = c$ and $\chi_{\textup{col}}(\bs{j}') = c'$, under our variable assignment, the above sum simplifies to

                \[\sum_{(m,m')\in[\widetilde{\textup{Mid}}(\pi)]^2} A\left[(\boldsymbol{\beta},\boldsymbol{i},c'),\ (m,m')\right]\cdot 
                B\left[(m,m'),\ (c,\boldsymbol{\beta}',\boldsymbol{i}')\right],\]
            which is precisely the desired entry of the product $AB$.
            
            Moreover, the output $z_{\bs{i}\bs{j}}\otimes z_{\bs{j}'\bs{i}'}'$ discussed above is indeed one of the selected outputs.
            This is because $\bs{i},\bs{i}'$ belong to block sequences $\bs{\beta},\bs{\beta}'$ respectively by definition of our variable assignment, and $\bs{j},\bs{j}'$  belong to those same respective block sequences by our choice of $\bs{j} = \textup{colrep}_{\bs{\beta}}(c)$ and $\bs{j}' = \textup{colrep}_{\bs{\beta}'}(c')$.

            So our embedding of matrix multiplication into the selected outputs of $\Tbig$ is correct.
            It remains to bound the dimensions of the matrix multiplication, and verify the runtime of the procedure.

        To bound the outer dimension of the product, note that by \cref{eq:poly-L-loss} we have
        
                \begin{equation}
                \label{eq:N0-life}
                N_0 = 
                \textup{Row}(\pi)K_{\textup{block}}(\pi)\textup{Col}(\pi)/\poly(L).
                \end{equation}

            Applying the standard entropy bound for multinomial coefficients to \cref{eq:mid-block-counting}, we get that 
                \[K_{\textup{block}}(\pi) = \exp\left(L\cdot H\grp{(\pi(\beta))_{\beta\in\blockset}}\right)/\poly(L).\]
            
            Multiplying the first and third identities in  
            \cref{eq:row-mid-col-block-sizes}, we get that
                \[\textup{Row}(\pi)\textup{Col}(\pi) = \exp\left(L\cdot \sum_{\beta\in\blockset}\pi(\beta)\log\grp{|\baseleftvars_\beta||\baserightvars_\beta|}\right).\]

            Multiplying these last two equations together and substituting into \cref{eq:N0-life} yields 
                \begin{equation}
                \label{eq:N0-life-for-real}
                N_0 = \exp\left(L\cdot\grp{H\grp{(\pi(\beta))_{\beta\in\blockset}} + \sum_{\beta\in\blockset}\pi(\beta)\log\grp{|\baseleftvars_\beta||\baserightvars_\beta|}} \right)/\poly(L).
                \end{equation}

            Since the distribution $\pi$ is uniform on blocks, its entropy equals
                \[H(\pi) = H\grp{(\pi(\beta))_{\beta\in\blockset}} + \sum_{\beta\in\blockset}\pi(\beta)\log\grp{|\baseleftvars_\beta||\baserightvars_\beta|}.\]

            Substituting the above equality into \cref{eq:N0-life-for-real} yields 
                \[N_0 = e^{L\cdot H(\pi)}/\poly(L)\]
            as desired.

            To bound the inner dimension of the product, note that by \cref{eq:poly-L-loss} we have 
                \[D_0 = \grp{\textup{Mid}(\pi)}^2/\poly(L).\]

            By substituting the middle identity of \cref{eq:row-mid-col-block-sizes} into the above equation and then applying \cref{eq:avg-log-length}, we immediately deduce that 
                \[D_0 = e^{2L\cdot\avglogiplength}/\poly(L).\]

            To conclude, we check the runtime of constructing the relevant functions and representatives.
            Since we run the algorithm from \cref{lem:common-labels} on the $\basemidvars_{\bs{\beta}}$ and $\baserightvars_{\bs{\beta}}$ sets, the runtime is bounded above by 
                \begin{equation}
                \label{eq:initial-labeling-runtime}
                K_{\textup{block}}(\pi)\grp{\grp{\textup{Mid}(\pi)}^2 + \grp{\textup{Col}(\pi)}^2}\poly(L).
                \end{equation}

            From the definition of block sequences, we can upper bound
                \[K_{\textup{block}}(\pi)\cdot \textup{Mid}(\pi) \le \grp{\sum_{\beta\in\blockset} |\basemidvars_{\beta}|}^L \le |\mathcal{X}|^L\]
            where the last inequality follows from the fact that blocks must have rows, and the row sets are disjoint for distinct blocks.
            We can also just directly bound
                \[\textup{Mid}(\pi) \le \grp{\max_{o\in\outputset} \iplength(o)}^L \le |\mathcal{Y}|^L\]
            using the definition of $\Tbase$.

            Similarly, since every block has a row and the outputs of different blocks are distinct, we can also upper bound
                \[K_{\textup{block}}(\pi)\cdot \textup{Col}(\pi) \le |\mathcal{O}|^L\]
            and
                \[\textup{Col}(\pi)\le |\mathcal{O}|^L.\]

            Substituting all of these inequalities back into \cref{eq:initial-labeling-runtime}, we get that the runtime is at most 
                \[\grp{|\mathcal{X}|^L|\mathcal{Y}|^L + |\mathcal{O}|^{2L}}\poly(L).\]

            Then applying \cref{lem:base-identity-sizes}, we deduce that the runtime is at most $\baseproducts^{2L}\cdot\poly(L)$ as desired.
        \end{proof}

        We call the matrix product of \cref{lem:tile-embedding} the \emph{tile}.
        Note that the tile essentially achieves the idealized parameters from \cref{eq:intuitive-N-D-param}, only losing $\poly(L)$ factors.

        We define the \emph{tile exponent} to be
            \[\nu = \frac{H(\pi)}{2\avglogiplength},\]
        so that $N_0 = D_0^{\nu + o(1)}$.

    \subsubsection*{Parameterizing Which Products to Precompute}

        To keep the preprocessing time of our data structure low, we will not evaluate all products in the identity for $\Tbig$.
        Instead, we will compute a specially chosen subset of the possible products, small enough to keep our preprocessing time low, yet expressive enough that when we get a query for a particular entry of the final matrix product, we can compute that entry by looking at only a small number of new products.

        To that end, let $\wt(\cdot)$ be a function that assigns each product $p\in\productset$ a nonnegative weight $\wt(p)$.
        We will optimize the choice of weight function later.
        We require the weights to be compatible with the private map, in the following sense:
        \begin{enumerate}[label=(W\arabic*)]
            \item\label{item:W1} for every output $o$ and every $p\in\relproductset(o)$, we have $\wt(p)\le\wt(\privatemap(o))$, that is, the private product of an output is one of its heaviest relevant products, and
            \item\label{item:W2} $\wt(\privatemap(o))$ only depends on the block $\beta$ of $o$; we denote it by $\wt(\beta)$.
        \end{enumerate}
        We say the weight function is \emph{strict} if its values are integers and the inequality in \cref{item:W1} is strict for all $p\neq\privatemap(o)$.

        Let 
        \[\mu = \sum_{\beta\in\blockset}\pi(\beta)\wt(\beta)\] 
        be the expected weight of the private product of a random output drawn from $\pi$.
        Let $\threshold$ be a threshold parameter with $0\le\threshold\le\mu$, whose value will also be determined later.
        We will only precompute products $\bigproduct = p_1p_2\cdots p_{2L}$ in the identity whose average weight
            \[\frac{\wt(p_1) + \wt(p_2) + \dots + \wt(p_{2L})}{2L} \le \threshold\]
        is bounded above by $\threshold$.
        We call such products \emph{light}.

        Intuitively, we will assign lower weights to products that are relevant for many outputs in $\Tbase$, which will then let us only precompute the products that are most useful for computing outputs in $\Tbig$.
        In prior work \cite{AV26,Maj26}, the corresponding decision rule amounted to singling out the private product of the central output, which is relevant only to that output, and only precomputing products $\bigproduct$ in which it shows up few times.
        For $T_5$, this product is $P_0$, and the rule is captured by our framework just by setting $\wt(P_0) = 1$ and assigning all other products in $\productset$ weight $0$.
        By \cref{item:T5-weight}, this weight function is strict and compatible with the private map of $T_5$ above.

        The compatibility conditions make the following quantity well behaved.
        For a selected output $\bigoutput$ and a product $\bigproduct$ relevant to it, define the \emph{order}
            \begin{equation}
            \label{eq:order-def}
            \textup{ord}_{\bigoutput}(\bigproduct) = \sum_{\ell=1}^{2L} a_\ell, \qquad\text{where}\qquad a_\ell = \wt(\privatemap(o_\ell)) - \wt(p_\ell).
            \end{equation}
        By \cref{item:W1}, each $a_\ell$ is nonnegative.
        By \cref{item:W2} and since each half of $\bigoutput$ has exactly $L\pi(\beta)$ outputs in block $\beta$, the order equals $2L\mu - \wt(\bigproduct)$.
        So a product relevant to $\bigoutput$ is light precisely when its order is at least
            \[t = 2L(\mu - \threshold),\]
        and the private product of $\bigoutput$ has order zero.

\subsection{Building the Data Structure}
\label{subsec:building-ds-from-identity}

    We now build a bilinear data structure, in the sense of \cref{subsec:bilinear-data-structures}, for the tile of \cref{lem:tile-embedding}.
    Throughout, we fix a private map and a compatible weight function, a distribution $\pi$ as above, a threshold $\threshold$, and a sufficiently large admissible $L$, and we assign entries of two input matrices $A$ and $B$ to the left and right variables of $\Tbig$ as in \cref{lem:tile-embedding}.

    \subsubsection*{Intuition}

        At each product $\bigproduct$, the identity for $\Tbig$ multiplies two numbers: the value $\Phi_{\bigproduct}$ of the Kronecker product of the left linear forms of $p_1,\dots,p_{2L}$ on the assignments to the left variables, and the value $\Psi_{\bigproduct}$ of the Kronecker product of their right linear forms on the assignments to the right variables.
        By \cref{eq:big-identity-coefficient}, each entry of $AB$ can be read off from the \emph{leaf sum}
            \[\mathcal{S}_{\bigoutput} = \sum_{\bigproduct \text{ relevant to } \bigoutput}\Phi_{\bigproduct}\Psi_{\bigproduct}\]
        of the corresponding selected output $\bigoutput$.
        Evaluating this sum directly would be far too slow, since it has 
        \[\prod_{\ell=1}^{2L}|\relproductset(o_\ell)|\] 
        terms, typically much more than the length of the inner product $\bigoutput$ computes.
        Instead, we split the sum into a part that involves light products, which are shared by many outputs and that we aggregate during preprocessing, and a part that involves the few remaining products, which we compute at query time.

    \subsubsection*{Boxes}

        We aggregate light products by grouping them into ``boxes.''
        For outputs $o_1,\dots,o_k$ of $\Tbase$ or $\Trev$ and products $p_{k+1},\dots,p_{2L}$, let
            \[\mathfrak{b} = (\ast_{o_1},\dots,\ast_{o_k}, p_{k+1},\dots,p_{2L})\]
        denote the set of products obtained by replacing each symbol $\ast_{o_\ell}$ by a product relevant to $o_\ell$.
        We call $\mathfrak{b}$ a \emph{box}, and define its \emph{value} to be
            \[\textup{val}(\mathfrak{b}) = \sum_{\bigproduct\in\mathfrak{b}}\Phi_{\bigproduct}\Psi_{\bigproduct}.\]
        We name the box $\mathfrak{b}$ by its \emph{key} $(\kappa,k)$, where $\kappa$ is the string obtained by replacing each symbol $\ast_{o_\ell}$ by the private product $\privatemap(o_\ell)$.
        Since $\privatemap$ is injective, the key determines the box.
        This is where the private map is used.

        Our data structure will store the values of all boxes whose keys lie in the set
            \[\keyset = \set{(\kappa,k) \;:\; \kappa\in\productset^{2L} \text{ is light, } 0\le k\le 2L, \text{ and } \kappa_\ell\in\privatemap(\outputset) \text{ for all } \ell\le k}.\]

        To use these values at query time, we assign a box to each light product relevant to a selected output.
        Let $\bigproduct$ be a light product relevant to a selected output $\bigoutput$, and let $j\in\set{1,\dots,2L+1}$ be the largest index such that $\sum_{\ell\ge j}a_\ell\ge t$, with $a_\ell$ as in \cref{eq:order-def}; it exists because $\bigproduct$ is light, and the sum is empty for $j = 2L+1$.
        Define
            \[\mathfrak{b}_{\bigoutput}(\bigproduct) = (\ast_{o_1},\dots,\ast_{o_{j-1}}, p_j,\dots,p_{2L}).\]
        In words, we read $\bigproduct$ from the right until the order of the suffix we have read reaches $t$, keep this suffix, and replace the remaining prefix by the symbols $\ast$ for the corresponding outputs of $\bigoutput$.
        Let $\mathcal{B}_{\bigoutput}$ denote the set of all boxes $\mathfrak{b}_{\bigoutput}(\bigproduct)$ obtained in this way.

        \begin{lemma}[Decomposing a Query]
        \label{lem:query-decomposition}
            The following hold.
            \begin{enumerate}[label=(\roman*)]
                \item\label{item:query-sum} For every selected output $\bigoutput$, the boxes in $\mathcal{B}_{\bigoutput}$ partition the light products relevant to $\bigoutput$, so that
                    \begin{equation}
                    \label{eq:query-decomposition}
                    \mathcal{S}_{\bigoutput} = \sum_{\substack{\bigproduct \text{ relevant to } \bigoutput\\ \textup{ord}_{\bigoutput}(\bigproduct) < t}}\Phi_{\bigproduct}\Psi_{\bigproduct} + \sum_{\mathfrak{b}\in\mathcal{B}_{\bigoutput}}\textup{val}(\mathfrak{b}).
                    \end{equation}
                Moreover, the keys of all boxes in $\mathcal{B}_{\bigoutput}$ lie in $\keyset$.
                \item\label{item:box-recurrence} For $(\kappa,k)\in\keyset$ with $k\ge 1$, let $o = \privatemap^{-1}(\kappa_k)$, and for $p\in\relproductset(o)$ let $\kappa^{(p)}$ be the string obtained from $\kappa$ by replacing $\kappa_k$ with $p$.
                Then the box with key $(\kappa,k)$ is the disjoint union of the boxes with keys $(\kappa^{(p)},k-1)$ for $p\in\relproductset(o)$, and all these keys lie in $\keyset$.
                In particular, all stored values can be computed from the products $\Phi_\kappa\Psi_\kappa$ at light strings $\kappa$ using at most $\baseproducts$ additions per box.
            \end{enumerate}
        \end{lemma}

        \begin{proof}
            For \cref{item:query-sum}, let $\bigproduct'$ be any product in the box $\mathfrak{b}_{\bigoutput}(\bigproduct)$.
            Then $\bigproduct'$ is relevant to $\bigoutput$, and it agrees with $\bigproduct$ in all coordinates $\ell\ge j$.
            So its suffix sums $\sum_{\ell\ge j'}a_\ell$ agree with those of $\bigproduct$ for all $j'\ge j$, which means $\bigproduct'$ has the same index $j$, has order at least $t$, and is assigned the same box.
            Hence the boxes in $\mathcal{B}_{\bigoutput}$ partition the light products relevant to $\bigoutput$, and splitting $\mathcal{S}_{\bigoutput}$ into light and non-light products gives \cref{eq:query-decomposition}.
            The key of $\mathfrak{b}_{\bigoutput}(\bigproduct)$ replaces the prefix by private products, for which $a_\ell = 0$, so its weight is $2L\mu - \sum_{\ell\ge j}a_\ell \le 2L\mu - t = 2L\threshold$.
            So the key is light, and its first $j-1$ entries are private products, as required.

            For \cref{item:box-recurrence}, the decomposition follows directly from the definition of a box.
            By \cref{item:W1}, we have $\wt(p)\le\wt(\kappa_k)$, so $\kappa^{(p)}$ is light, and its first $k-1$ entries are those of $\kappa$.
            Computing the boxes in increasing order of $k$ then gives the claimed recurrence.
        \end{proof}

    \subsubsection*{Counting}

        It remains to count the stored values and the terms in \cref{eq:query-decomposition}.
        Both counts use the same simple estimate: if $\varphi(\bigproduct) = \sum_\ell\varphi_\ell(p_\ell)$ is a nonnegative additive function on strings $\bigproduct\in\productset_1\times\dots\times\productset_{2L}$, then for every $\theta\ge 0$, the number of strings with $\varphi(\bigproduct)\le T$ is at most
            \[e^{\theta T}\prod_{\ell=1}^{2L}\ \sum_{p\in\productset_\ell}e^{-\theta\varphi_\ell(p)},\]
        since each of these strings has $e^{\theta(T - \varphi(\bigproduct))}\ge 1$.
        For a parameter $\theta\ge 0$, define
            \begin{equation}
            \label{eq:moment-f-xi}
            f = \log\sum_{p\in\productset}e^{-\theta\cdot\wt(p)} + \theta\threshold \qquad\text{and}\qquad \xi = \sum_{\beta\in\blockset}\pi(\beta)\log Z_\beta + \mu - \threshold,
            \end{equation}
        where $Z_\beta = \max_{o\in\beta}\sum_{p\in\relproductset(o)}e^{-(\wt(\privatemap(o)) - \wt(p))}$.

        \begin{lemma}[Counting Stored Values and Query Terms]
        \label{lem:stored-value-counts}
            The following hold.
            \begin{enumerate}[label=(\roman*)]
                \item\label{item:count-stored} We have $|\keyset|\le(2L+1)e^{2Lf}$, and the set $\keyset$ and all stored values can be computed in $e^{2Lf}\cdot\poly(L)$ time.
                \item\label{item:count-query} For every selected output $\bigoutput$, the right-hand side of \cref{eq:query-decomposition} has at most $e^{2L\xi}\cdot\poly(L)$ terms, and these terms can be found in the same time.
            \end{enumerate}
        \end{lemma}

        \begin{proof}
            For \cref{item:count-stored}, applying the estimate with $\varphi = \wt$ and $T = 2L\threshold$ shows that there are at most $e^{2Lf}$ light strings.
            Subtracting the smallest weight from all weights and from $\threshold$ changes neither the set of light strings nor $f$, so we may assume some product $p_0$ has weight zero.
            Then every prefix of weight at most $2L\threshold$ extends to a light string by appending copies of $p_0$, so a search over prefixes that discards the heavier ones visits at most $(2L+1)e^{2Lf}$ prefixes.
            The stored values then follow from \cref{lem:query-decomposition}\ref{item:box-recurrence}.

            For \cref{item:count-query}, replacing the symbols $\ast$ of a box in $\mathcal{B}_{\bigoutput}$ by private products gives a product relevant to $\bigoutput$, whose order equals the order of the suffix of the box.
            By the choice of $j$, this order is at most $t + \max_p\wt(p)$, and different boxes give different products.
            So all terms on the right-hand side of \cref{eq:query-decomposition} correspond to distinct products relevant to $\bigoutput$ of order at most $t + O(1)$.
            Applying the estimate with $\productset_\ell = \relproductset(o_\ell)$, $\varphi = \textup{ord}_{\bigoutput}$, and $\theta = 1$ bounds their number by
                \[e^{t + O(1)}\prod_{\ell=1}^{2L}Z_{\beta(o_\ell)} = e^{2L\xi + O(1)},\]
            where we used that each block $\beta$ appears exactly $2L\pi(\beta)$ times among $o_1,\dots,o_{2L}$.
            To find the terms, we search over suffixes from the right and stop when the order of the suffix reaches $t$.
            Every suffix we visit extends by private products to a product relevant to $\bigoutput$ of order less than $t$, so the search visits at most $2L+1$ times as many suffixes as there are terms.
        \end{proof}

    \subsubsection*{The Data Structure}

        By \cref{eq:tile-dimensions}, the counts above are powers of the dimensions of the tile: we have $\baseproducts^{2L} = N_0D_0^{E + o(1)}$, $e^{2Lf} = N_0^2D_0^{-\Gamma + o(1)}$, and $e^{2L\xi} = D_0^{Q + o(1)}$, where
            \begin{equation}
            \label{eq:ds-rates}
            \nu = \frac{H(\pi)}{2\avglogiplength}, \qquad E = \frac{2\log\baseproducts - H(\pi)}{2\avglogiplength}, \qquad \Gamma = \frac{H(\pi) - f}{\avglogiplength}, \qquad Q = \frac{\xi}{\avglogiplength}.
            \end{equation}
        Here $\nu$ is the tile exponent defined after \cref{lem:tile-embedding}, and we call $E$ the \emph{encoding rate}, $\Gamma$ the \emph{table saving}, and $Q$ the \emph{query exponent}. Together with $\nu$, these are the four \emph{rates} of our data structures.

        \begin{theorem}[Bilinear Data Structures from a Base Identity]
        \label{thm:ds-from-base-identity}
            Fix a block tensor $\Tbase$ with an identity, a private map, and a compatible weight function.
            Also fix a distribution $\pi$ on $\outputset$ with rational values that is uniform within each block and has $\avglogiplength > 0$, a threshold $0\le\threshold\le\mu$, and a parameter $\theta\ge 0$, and let $\nu, E, \Gamma, Q$ be as in \cref{eq:ds-rates}.
            \begin{enumerate}[label=(\roman*)]
                \item\label{item:ds-one-tile} (One tile.) For every sufficiently large admissible $L$, there is a bilinear data structure for multiplying $N_0\times D_0$ and $D_0\times N_0$ matrices with
                    \[\Tenc \le \OO(N_0D_0^{E}),\qquad \Ppre + \Tbox \le \OO(N_0^2D_0^{-\Gamma}),\qquad \Tquery\le\OO(D_0^{Q}),\]
                whose query circuits can be constructed in $\OO(D_0^{Q})$ time.
                \item\label{item:ds-one-block} (One middle block.) For every fixed $\Delta < 1/\nu$ and $2\le D\le N^{\Delta}$, there is a bilinear data structure for multiplying $N\times D$ and $D\times N$ matrices with
                    \[\Tenc \le \OO(ND^{E}),\qquad \Ppre + \Tbox \le \OO(N^2D^{-\Gamma}),\qquad \Tquery\le\OO(D^{Q}).\]
                Consequently, arbitrary $A\in\F^{N\times D}$ and $B\in\F^{D\times N}$ admit a deterministic data structure with preprocessing time and space $\OO(ND^E + N^2D^{-\Gamma})$ and worst-case query time $\OO(D^Q)$ for adaptive queries, and any $M$ entries of $AB$ can be computed in $\OO(ND^E + N^2D^{-\Gamma} + MD^Q)$ time.
            \end{enumerate}
            Above, the $\OO$ notation hides factors polynomial in $L = O(\log D)$.
        \end{theorem}

        \begin{proof}
            We first prove \cref{item:ds-one-tile}.
            Our goal is to construct the circuits of a bilinear data structure for the tile.
            Since the leaf sums are polynomials in $\eps$, we will work with several values of $\eps$ at once and recover the desired coefficient by interpolation.

            Each leaf sum is a polynomial in $\eps$ of degree $O(L)$, since every coefficient in the identity is a polynomial of constant degree.
            Fix $r = O(L)$ distinct field elements $\eps_1,\dots,\eps_r$, more than the degree of any leaf sum.
            For each selected output $\bigoutput$, let $\Lambda_1(\bigoutput),\dots,\Lambda_r(\bigoutput)$ be the interpolation coefficients that extract the coefficient of $\eps^{2Lh - e(\bigoutput)}$ of a polynomial of this degree from its values at $\eps_1,\dots,\eps_r$.
            By \cref{eq:big-identity-coefficient}, applying them to the values of $\mathcal{S}_{\bigoutput}$ gives the entry of $AB$ at $\bigoutput$.
            This only requires that the coefficients of the identity are defined over the field, and that the field has $r$ distinct elements.

            \paragraph*{Encode.}
                The circuits $\Phi$ and $\Psi$ compute the values $\Phi_{\bigproduct}$ and $\Psi_{\bigproduct}$ for all $\bigproduct\in\productset^{2L}$ at each of $\eps_1,\dots,\eps_r$.
                The values that \cref{lem:tile-embedding} assigns to the left and right variables of $\Tbig$ are linear in $A$ and $B$, and the encodings are obtained from them by applying a Kronecker product of $2L$ coefficient matrices of sizes $\baseproducts\times|\mathcal{X}|$ and $\baseproducts\times|\mathcal{Y}|$.
                Applying these matrices one coordinate at a time (Yates' algorithm \cite{Yat37}) takes $\baseproducts^{2L}\cdot\poly(L)$ operations per value of $\eps$, since $|\mathcal{X}|,|\mathcal{Y}|\le\baseproducts$ by \cref{lem:base-identity-sizes}.
                So this step contributes
                    \[\Tenc \le r\cdot\baseproducts^{2L}\cdot\poly(L) = \OO(N_0D_0^{E}).\]

            \paragraph*{Products.}
                The precomputed products $\PreProduct$ are the products $\Phi_\kappa\Psi_\kappa$ at all light strings $\kappa$ and all values $\eps_1,\dots,\eps_r$.
                The circuit $\Cbox$ computes the values of all boxes with keys in $\keyset$ at each $\eps_i$, using the recurrence of \cref{lem:query-decomposition}\ref{item:box-recurrence}.
                By \cref{lem:stored-value-counts}\ref{item:count-stored}, this step contributes
                    \[\Ppre + \Tbox \le r\cdot e^{2Lf}\cdot\poly(L) = \OO(N_0^2D_0^{-\Gamma}).\]

            \paragraph*{Decode and Correctness.}
                Suppose we get a query for the entry of $AB$ corresponding to the selected output $\bigoutput$.
                The circuit $\Crel$ computes
                    \[\sum_{i=1}^r\Lambda_i(\bigoutput)\sum_{\mathfrak{b}\in\mathcal{B}_{\bigoutput}}\textup{val}(\mathfrak{b})\big|_{\eps = \eps_i},\]
                which is a linear combination of outputs of $\Cbox$ by \cref{lem:query-decomposition}\ref{item:query-sum}.
                The circuits $\CnewA$ and $\CnewB$ output the values $\Lambda_i(\bigoutput)\Phi_{\bigproduct}$ and $\Psi_{\bigproduct}$ at $\eps_i$, for all $i\in[r]$ and all products $\bigproduct$ relevant to $\bigoutput$ of order less than $t$.
                By \cref{eq:query-decomposition} and the choice of the $\Lambda_i(\bigoutput)$, the output of $\Crel$ plus the inner product of the outputs of $\CnewA$ and $\CnewB$ is exactly the desired entry, which is the correctness condition \cref{eq:query-bilinear}.
                By \cref{lem:stored-value-counts}\ref{item:count-query}, we have
                    \[\Tquery = \Pnew + \Trel \le r\cdot e^{2L\xi}\cdot\poly(L) = \OO(D_0^Q),\]
                and these circuits can be found in the same time.
            This proves \cref{item:ds-one-tile}.

            We now prove \cref{item:ds-one-block}.
            Successive admissible values of $L$ change $D_0$ by at most a constant factor, so we can choose the smallest admissible $L$ with $D_0\ge D$ and pad the middle dimension with zeros.
            Then $D_0 = O(D)$ and $L = O(\log D)$, and since $\Delta < 1/\nu$ we have $N_0 = D_0^{\nu + o(1)}\le N$ for large $N$.
            Split the rows of $A$ and the columns of $B$ into strips of size $N_0$, padding the last strip, so that each pair of strips gives one copy of the tile.
            We encode each strip once using the circuits of \cref{item:ds-one-tile}, which takes $\OO((N/N_0)\cdot N_0D_0^{E}) = \OO(ND^E)$ time, and for each of the $O((N/N_0)^2)$ pairs of strips we compute the precomputed products and stored values of \cref{item:ds-one-tile}, which takes $\OO(N^2D^{-\Gamma})$ time.
            A query is answered by the structure for its pair of strips.
            The preprocessing does not depend on the queries, so the queries can be adaptive, and computing $M$ entries takes $M$ queries.
        \end{proof}

\subsection{Lifting to Many Middle Blocks}
\label{subsec:boosting-many-blocks}

    \Cref{thm:ds-from-base-identity} can only handle inner dimensions up to $N^{1/\max(\nu, E)}$ while keeping the encoding time at most quadratic.
    To handle larger inner dimensions, we apply \cref{lem:thin-to-fat-generic-reduction} to the data structure for a single tile.

    \begin{corollary}[Many Middle Blocks]
    \label{cor:ds-many-middle-blocks}
        With the parameters of \cref{thm:ds-from-base-identity}, let $N_0\le N$ and $D_0\le D$ be the dimensions of a tile, and let $\scaleout = \lceil N/N_0\rceil$ and $\scalein = \lceil D/D_0\rceil$; after padding $A$ and $B$ with zeros, we may assume that $N = \scaleout N_0$ and $D = \scalein D_0$.
        Then arbitrary $A\in\F^{N\times D}$ and $B\in\F^{D\times N}$ admit a bilinear data structure with preprocessing time
            \[\OO\grp{ND\cdot D_0^{E-1} + D_0^{2\nu-\Gamma}\cdot\MM(\scaleout,\scalein,\scaleout)}\]
        and query time $\OO(D\cdot D_0^{Q-1})$, and any $M$ entries of $AB$ can be computed in
            \[\OO\grp{ND\cdot D_0^{E-1} + D_0^{2\nu-\Gamma}\cdot\MM(\scaleout,\scalein,\scaleout) + MD\cdot D_0^{Q-1}}\]
        time.
        In particular, suppose that $\omega(1,s,1)\le 2 + \rho(s)$ for all $s\ge 0$.
        If $D = N^\delta$, $D_0 = N^{\delta_0 + o(1)}$ with $0 < \delta_0\le\delta$ and $\nu\delta_0 < 1$, and $M = N^\zeta$, then the preprocessing time is $N^{\max\set{p_{\textup{enc}},p_{\textup{tab}}}+o(1)}$, the query time is $N^{\delta - \delta_0(1-Q) + o(1)}$, and the $M$ entries take $N^{\max\set{p_{\textup{enc}},p_{\textup{tab}},\zeta+\delta-\delta_0(1-Q)}+o(1)}$ time, where
            \begin{equation}
            \label{eq:many-block-exponents}
            p_{\textup{enc}} = 1 + \delta + \delta_0(E - 1) \qquad\text{and}\qquad p_{\textup{tab}} = 2 - \delta_0\Gamma + (1 - \nu\delta_0)\cdot\rho\grp{\frac{\delta - \delta_0}{1 - \nu\delta_0}}.
            \end{equation}
    \end{corollary}

    \begin{proof}
        We apply \cref{lem:thin-to-fat-generic-reduction} to the data structure of \cref{thm:ds-from-base-identity}\ref{item:ds-one-tile}, with $\Nthin = N_0$ and $\Dthin = D_0$.
        By \cref{eq:new-preprocessing-time}, the new data structure has preprocessing time
            \[\scaleout\scalein\cdot\OO(N_0D_0^{E}) + \MM(\scaleout,\scalein,\scaleout)\cdot\OO(N_0^2D_0^{-\Gamma}) + \scaleout^2\cdot\OO(N_0^2D_0^{-\Gamma}).\]
        The first term is $\OO(ND\cdot D_0^{E-1})$.
        Since $N_0^2D_0^{-\Gamma} = D_0^{2\nu - \Gamma + o(1)}$ and $\MM(\scaleout,\scalein,\scaleout)\ge\scaleout^2$, the last term is dominated by the second.
        By \cref{eq:new-query-time}, the query time is at most $\scalein\cdot\OO(D_0^Q) = \OO(D\cdot D_0^{Q-1})$, and computing $M$ entries takes $M$ queries after preprocessing.

        For the exponents, we have $\scaleout = N^{1-\nu\delta_0+o(1)}$ and $\scalein = N^{\delta-\delta_0+o(1)}$.
        Let $s^* = (\delta-\delta_0)/(1-\nu\delta_0)$, and fix $\epsilon > 0$.
        For large $N$ we have $\scalein\le\scaleout^{s^*+\epsilon}$.
        Moreover, $\omega(1,s,1)$ is nondecreasing in $s$, and $\omega(1,s+\epsilon,1)\le\omega(1,s,1)+\epsilon$, by splitting the inner dimension into $n^{\epsilon}$ parts.
        So
            \[\MM(\scaleout,\scalein,\scaleout) \le \MM\grp{\scaleout,\lceil\scaleout^{s^*+\epsilon}\rceil,\scaleout} \le \scaleout^{2 + \rho(s^*) + \epsilon + o(1)},\]
        and since $\epsilon$ is arbitrary, $\MM(\scaleout,\scalein,\scaleout)\le\scaleout^{2+\rho(s^*)+o(1)} = N^{(1-\nu\delta_0)(2+\rho(s^*))+o(1)}$; no continuity of $\rho$ is needed.
        Multiplying by $D_0^{2\nu-\Gamma} = N^{\delta_0(2\nu-\Gamma)+o(1)}$ gives $N^{p_{\textup{tab}}+o(1)}$.
        The encoding term is $ND\cdot D_0^{E-1} = N^{p_{\textup{enc}}+o(1)}$, and the query time is $D\cdot D_0^{Q-1} = N^{\delta-\delta_0(1-Q)+o(1)}$, as claimed.
    \end{proof}

\subsection{Choosing the Parameters and the Score Function}
\label{subsec:score-function}

    \Cref{thm:ds-from-base-identity} and \cref{cor:ds-many-middle-blocks} reduce the analysis of our data structures to the four rates in \cref{eq:ds-rates}.
    These rates depend on the identity only through the number $\baseproducts$ of its products, the sizes of its blocks, and the weights of the relevant products of its outputs, and they depend on the inner product lengths only through the denominator $\avglogiplength$.
    We now discuss how to choose the parameters.

    The counting parameter $\theta$ only appears in $f$, so we choose it to minimize $f$.
    Lowering the threshold $\threshold$ makes fewer products light, which decreases the number of stored values but increases the number of products we compute at query time; so it raises both the table saving $\Gamma$ and the query exponent $Q$.
    Scaling the weights and the threshold by a common factor does not change which products are light, but it does change $\xi$, and hence $Q$.
    Finally, the distribution $\pi$ trades off the tile exponent $\nu$ against the encoding rate $E$ and the counts.
    For given exponents $\delta$ and $\zeta$, we can then minimize the exponents of \cref{cor:ds-many-middle-blocks} over $\pi$, the weights, $\threshold$, $\theta$, and $\delta_0$; when $\rho$ is continuous, restricting to rational $\pi$ loses nothing, since the rates are continuous in $\pi$.

    It turns out that a single parameter captures how good an identity is for this method.

    \begin{definition}[Score]
    \label{def:score}
        Let $U$ be the uniform distribution on $\outputset$, which is uniform within each block and takes rational values.
        The \emph{score} of the identity is the reciprocal of the encoding rate $E$ for $\pi = U$, namely
            \[\sigma = \frac{2\cdot\overline{\iplength}(U)}{2\log\baseproducts - \log|\outputset|},\qquad\text{where}\qquad \overline{\iplength}(U) = \frac{1}{|\outputset|}\sum_{o\in\outputset}\log\grp{\iplength(o)}.\]
        For a bijective identity, this simplifies to $\sigma = 2\cdot\overline{\iplength}(U)/\log\baseproducts$.
    \end{definition}

    The following proposition explains why this is the right quantity to look at.

    \begin{proposition}[What the Score Measures]
    \label{prop:score-meaning}
        The following hold.
        \begin{enumerate}[label=(\roman*)]
            \item\label{item:score-balance} For every $\pi$, we have $H(\pi)\le\log|\outputset|\le\log\baseproducts$, so $E\ge\nu$.
            Equality holds exactly when the identity is bijective and $\pi = U$, in which case $\nu = E = 1/\sigma$.
            \item\label{item:score-encoding} In \cref{thm:ds-from-base-identity}\ref{item:ds-one-block}, the encodings consist of $\widetilde{\Theta}(ND^{E})$ values, so for $D = N^\delta$ they have size $O(N^{2-\gamma})$ for a constant $\gamma > 0$ only if $\delta < 1/E$, and for $\pi = U$ only if $\delta < \sigma$.
            \item\label{item:score-achievable} Suppose the identity is bijective, $\sigma > 0$, and it has a strict weight function.
            Then for $\pi = U$ and all fixed constants $0 < \delta < \sigma$ and $q_0 > 0$, there is a constant $\gamma > 0$ such that for $D = N^\delta$, arbitrary $A\in\F^{N\times D}$ and $B\in\F^{D\times N}$ admit a bilinear data structure with preprocessing time $O(N^{2-\gamma})$ and query time $O(D^{q_0})$, without using any bound on rectangular matrix multiplication.
        \end{enumerate}
    \end{proposition}

    \begin{proof}
        For \cref{item:score-balance}, the entropy of a distribution on $\outputset$ is at most $\log|\outputset|$, with equality only for the uniform distribution, and $|\outputset|\le\baseproducts$ by \cref{lem:base-identity-sizes}.
        The inequality $E\ge\nu$ is equivalent to $2\log\baseproducts - H(\pi)\ge H(\pi)$.
        For \cref{item:score-encoding}, the encodings in the proof of \cref{thm:ds-from-base-identity} consist of the values $\Phi_{\bigproduct}$ and $\Psi_{\bigproduct}$ for all $\bigproduct\in\productset^{2L}$, at each value of $\eps$, for each of the $\lceil N/N_0\rceil$ strips; these are $\widetilde{\Theta}(N\cdot D_0^{E}) = \widetilde{\Theta}(ND^{E})$ values, and $ND^E = N^{1+\delta E}$.

        For \cref{item:score-achievable}, let $w$ be a strict weight function, and let $\bar{w}$ be the average of $w$ over $\productset$.
        Since $\privatemap$ is a bijection, $\bar{w}$ is also the expected weight of the private product of a uniformly random output.
        We take weights $\wt = \lambda w$ and threshold $\threshold = \lambda(\bar{w} - \tau)$, for parameters $\lambda > 0$ and $0 < \tau < \bar{w}$ chosen below.
        Some output has length at least two, since $\overline{\iplength}(U) > 0$, so by \cref{lem:base-identity-sizes} it has at least two relevant products; as $w$ is strict, $w$ is not constant, and $\bar{w} > 0$.

        First, we show that $\Gamma > 0$.
        Substituting $\theta = \vartheta/\lambda$ in \cref{eq:moment-f-xi}, we get
            \[f = \log\sum_{p}e^{-\vartheta w(p)} + \vartheta(\bar{w} - \tau),\]
        which does not depend on $\lambda$.
        At $\vartheta = 0$ it equals $\log\baseproducts$, and its derivative there is $-\tau < 0$, so for a suitable $\vartheta > 0$ we get $f < \log\baseproducts = H(U)$, and hence $\Gamma > 0$.

        Next, we show that $Q$ can be made small.
        Every relevant product other than the private one has $w$ smaller by at least one, so $Z_\beta\le 1 + \baseproducts e^{-\lambda}$ and
            \[\xi\le\baseproducts e^{-\lambda} + \lambda\tau.\]
        Choosing first $\lambda$ large and then $\tau$ small makes $\xi < q_0\cdot\overline{\iplength}(U)$, that is, $Q < q_0$.

        Since $\nu = E = 1/\sigma$ by \cref{item:score-balance}, \cref{thm:ds-from-base-identity}\ref{item:ds-one-block} applies for $\delta < \sigma$, and gives preprocessing time $N^{\max\set{1+\delta E, 2-\delta\Gamma}+o(1)}$ with $\max\set{1+\delta E, 2-\delta\Gamma} < 2$, and query time $\OO(D^Q)$.
    \end{proof}

    In other words, the score is the thinness at which, for the distribution that makes the encodings exactly as cheap as the tile, the encodings alone reach the size $N^2$ of the product.
    Below this thinness, a bijective identity with a strict weight function gives subquadratic preprocessing with queries as fast as desired.
    The score does not change under tensor powers, since $\overline{\iplength}(U)$, $\log\baseproducts$, and $\log|\outputset|$ all scale by the same factor, and it increases if the same products compute longer outputs, which is the idea behind the enlargement of \cref{sec:enlarge}.

    However, the score does not limit the method as a whole.
    Other distributions and weights trade the range against the savings, and with many middle blocks, \cref{cor:ds-many-middle-blocks} reaches inner dimensions beyond $N^{\sigma}$.
    In fact, for a bijective identity with a strict weight function, a positive score is all we need to go beyond the square root.

    \begin{corollary}[Score Beyond the Square Root]
    \label{cor:score-beyond-sqrt}
        Suppose the identity is bijective, has a strict weight function, and has positive score $\sigma > 0$.
        Then with the bound on rectangular matrix multiplication from \cref{prop:rectangular-mmult-example}, there are constants $\delta_1, \gamma_1 > 0$ such that arbitrary $A\in\F^{N\times D}$ and $B\in\F^{D\times N}$ with $D = N^{1/2 + \delta_1}$ admit a bilinear data structure with preprocessing time $O(N^{2-\gamma_1})$ and query time $O(N^{1/2-\gamma_1})$.
    \end{corollary}

    \begin{proof}
        Fix constants $0 < \delta\le 1/2$ with $\delta < \sigma$, and $0 < q_0 < 1$.
        By \cref{prop:score-meaning}\ref{item:score-achievable}, there is a bilinear data structure for multiplying $N\times N^\delta$ and $N^\delta\times N$ matrices with preprocessing time $O(N^{2-\gamma})$ and query time $O(N^{\delta q_0}) = O(N^{\delta - \delta(1-q_0)})$.
        These are exactly the hypotheses of \cref{lem:quantitative-boost-template} with $\alpha = 1/2$, with $\delta$ in place of its exponent $\varepsilon$, and with the function $\rho$ from \cref{prop:rectangular-mmult-example}, which satisfies $\rho(1/2) = \rho'(1/2) = 0$, and hence $\omega(1,1/2,1) = 2$.
        So \cref{lem:quantitative-boost-template} gives the claim.
    \end{proof}

    \subsubsection*{Examples}

        We now compute the score of the identities discussed in this paper.

        Sch\"onhage's identity \cite{Sch81} with parameters $k_1,k_2\ge 2$ has two blocks that share no variables: an outer product with $k_1$ rows, one middle index, and $k_2$ columns, and an inner product of length $(k_1-1)(k_2-1)$.
        It uses $k_1k_2 + 1$ products.
        Each output of the outer product has one product of its own as its only relevant product, and all products are relevant to the inner product.
        If we send every output to its own product, and give weight $1$ to the product assigned to the inner product and weight $0$ to all other products, we get a bijective identity with a strict weight function, and
            \[\sigma = \frac{2\log((k_1-1)(k_2-1))}{(k_1k_2+1)\log(k_1k_2+1)}.\]
        This is $0.1204$ for the $3\times 3$ identity of \cite{AV26}, and $0.1018$ for the $2\times 3$ identity whose powers \cite{KL26} use.

        The five-term identity looks like Sch\"onhage's identity for $k_1 = k_2 = 2$, which also has five products and an outer product with four outputs, but its two blocks share the right variable $y_1$, which lets its inner product have length two instead of one: its score is $\sigma = 2\log 2/(5\log 5) = 0.1723$, while Sch\"onhage's identity for $k_1 = k_2 = 2$ has score zero.

        The tensor powers of the five-term identity are bijective and have strict weight functions as well.
        In the $b^{\text{th}}$ tensor power, the outputs and the products are strings of $b$ outputs and $b$ products of $T_5$, a product is relevant to an output exactly when each of its entries is relevant to the corresponding entry of the output, and the block of an output is the string of the blocks of its entries.
        So sending each output to the string of the private products of its entries is a private map, and by \cref{item:T5-weight}, the weight that counts the entries equal to $P_0$ is strict and compatible with it: the private product of an output has $P_0$ exactly at the entries where the output has $z_0$, whose number is determined by the block of the output, while every other relevant product has $P_0$ at fewer entries.
        Since the score does not change under tensor powers, the tensor powers also have score $0.1723$.
        Finally, by \cref{enl:identities}, the enlarged identities of \cref{sec:enlarge} are bijective and have strict weight functions, and their scores are $0.1894977$, $0.1900226$, and $0.1900231$.

        By contrast, the identity that \cite{KL26} actually use, namely the restriction of the $g^{\text{th}}$ power of Sch\"onhage's $2\times 3$ identity to the outputs that use the inner product in exactly one of the factors, is not bijective: its $g\cdot 6^{g-1}$ outputs have $(6+g)\cdot 6^{g-1}$ relevant products.
        So even for $\pi = U$, its encodings cost more than its tiles.

\subsection{Deferred Proofs}
    \label{sec:deferred}

    In this subsection, we prove two simple technical observations that are relevant to our framework for building matrix multiplication data structures from approximate bilinear identities.

    First, we prove \Cref{lem:base-identity-sizes}, a simple observation about properties of base tensors.
    Recall the definitions and notation from \Cref{subsec:base-tensor-identity}, and let $\Tbase$ be a fixed tensor computed by an approximate bilinear identity.
    In \Cref{subsec:base-tensor-identity}, we used that this base identity has a private map, and that its numbers of left variables, right variables, and outputs are at most its number of products.
    Below, we prove these facts.

    \begin{proof}[Proof of \Cref{lem:base-identity-sizes}]
        For a subset  of outputs $S\sub\outputset$, let $T_S$ be the restriction of $\Tbase$ to the outputs in $S$.
        If we only keep the linear combinations for the outputs in $S$, the identity computes $T_S$ using only the products in $\bigcup_{o\in S}\relproductset(o)$.
        So the number of these products is at least the border rank~\cite{BCS97} of $T_S$, which in turn is at least the rank of any flattening of $T_S$ (a limit of matrices of rank at most $k$ has rank at most $k$).

        Two different outputs either differ in their row, in which case their inner products use disjoint sets of left variables, or have the same row and differ in their column, in which case they use disjoint sets of right variables.
        Similarly, two different left variables $x_{ik}$ and $x_{i'k'}$ either differ in their row, in which case they appear in disjoint sets of outputs, or have the same row and differ in their middle index, in which case they are multiplied by disjoint sets of right variables; the same holds for two different right variables $y_{kj}$ and $y_{k'j'}$, with columns in place of rows and left variables in place of right variables.
        So in each of the three directions, the slices of $\Tbase$ are nonzero and have pairwise disjoint supports, and hence they are linearly independent.
        Taking $S = \outputset$, this gives $|\outputset|, |\mathcal{X}|, |\mathcal{Y}|\le\baseproducts$.
        Taking $S = \set{o}$, the slices of $T_S$ along its $\iplength(o)$ left variables are linearly independent, so $o$ has at least $\iplength(o)$ relevant products.
        Finally, for general $S$ we get $\left|\bigcup_{o\in S}\relproductset(o)\right|\ge |S|$.
        By Hall's theorem~\cite{Hal35}, this implies there exists an injective map $\privatemap$ with $\privatemap(o)\in\relproductset(o)$.
    \end{proof}

    Second, we establish \Cref{lem:common-labels}, a simple labeling scheme for families of sets.
    In \Cref{subsec:powering-up}, this scheme was applied to help embed matrix multiplication into a large tensor power. 

    \begin{proof}[Proof Outline of \Cref{lem:common-labels}]
        Suppose we assign every element of $U$ an independent, uniform random label from $[\tilde{s}]$.
        Then the probability that a fixed label is not covered by any of the elements of a fixed set of $\mathcal{F}$ is 
        at most 
            \[(1-1/\tilde{s})^s \le e^{-s/\tilde{s}} \le (1/e)^{\Omega(\tilde{L}^2)}.\]
        Moreover, the implicit constant in the exponent $\Omega(\tilde{L}^2)$ can be made arbitrarily large by setting the implicit constant in $\tilde{s} = \Theta(s/\tilde{L}^2)$ sufficiently small.  
        By linearity, this means that the expected number of sets $S\in\mathcal{F}$ and labels $i\in[\tilde{s}]$ such that $i$ is not covered by applying the random function to $S$ is at most 
            \[|\mathcal{F}|\tilde{s}\cdot (1/e)^{\Omega(\tilde{L}^2)} \le e^{O(\tilde{L})}\cdot (1/e)^{\Omega(\tilde{L}^2)}\]
        which is an arbitrarily small constant for sufficiently large $\tilde{L}$.

        This random assignment can be derandomized in a standard way using the method of conditional expectations.
        We assign labels to the elements of $U$ one by one.
        If during this process a subset still has $u$ elements not assigned a label, then each label that is so far absent from it contributes $(1-1/\tilde{s})^u$ to the conditional expectation of the number of pairs of sets and labels that have not been successfully covered.
        
        We assign the next element the label that minimizes the new conditional expectation, so that throughout the conditional expectation never increases.
        Since the initial value of the expectation is an arbitrarily small constant (in particular, less than $1$), this ensures that at the end of the procedure we will have assigned labels in such a way that the final assignment $\chi$ is surjective on each set of $\mathcal{F}$.
        
        Evaluating the $\tilde{s}$ choices for an element only requires scanning the subsets that contain it, which takes $|\mathcal{F}|s\tilde{s} \le O(|\mathcal{F}|s^2/\tilde{L}^2)$ operations in total over all elements.
        It suffices to compute with $O(\tilde{L})$ bits of accuracy and to choose a label whose value is within $1/(8|U|)$ of the best, which increases the final value by at most $1/8$, and adds $\poly(\tilde{L})$ overhead to each operation, which explains the final runtime of 
            \[|\mathcal{F}|s^2\cdot\poly(\tilde{L}).\]
        Provided we pick the initial expectation to be less than $7/8$ (by taking $\tilde{s}$ small enough or assuming $\tilde{L}$ is large enough), this ensures that the final number of ``failures'' is less than one, and thus zero as desired.
    \end{proof}

\section{Proofs for Fully Sparse Matrix Multiplication}
\label{sec:fully-sparse}

This and the following appendices prove the results of \cref{sec:applications}.
Throughout, $\beta$ is an admissible saving, subject to the upper bound in the statement being proved, and we use the algorithms of \cref{def:interface} as black boxes.
The deterministic \emph{data structure} of \cref{def:interface}\ref{it:interface-ds} preprocesses $A\in\mathbb F^{N\times D}$ and $B\in\mathbb F^{D\times N}$ over a field $\mathbb F$ of characteristic zero, with $D\le\lceil\sqrt N\rceil$, using $O(N^{2-\beta})$ field operations, and then returns any entry of $AB$, chosen adaptively, using $O(N^{1/2-\beta})$ field operations.
The deterministic \emph{transposed product} of \cref{def:interface}\ref{it:interface-transposed} multiplies, over a field of characteristic zero, a dense $D\times n$ matrix, $D\le\lceil\sqrt n\rceil$, by a sparse $n\times n$ matrix with $m$ nonzero entries, using $O(n^{2-\beta}+mn^{1/2-\beta})$ field operations.
By \cref{def:interface}\ref{it:interface-ram}, both also run on the word RAM, with $\tO$ in place of $O$, for Boolean matrices and for integer matrices with polynomially bounded entries.

We derive \cref{thm:fully-sparse} from
the transposed product of \cref{def:interface}\ref{it:interface-transposed} and the algorithm of Abboud,
Bringmann, Fischer, and K\"unnemann~\cite{ABFK24}. Its densification~\cite[Lemma~3.11]{ABFK24}
reduces the problem to products with a dense output
(\cref{lem:densification}), and its degree
split~\cite[Lemma~4.2]{ABFK24}, as in~\cite{AYZ97,YZ05}, multiplies
the middle indices of low degree naively and those of high degree by
dense rectangular matrix multiplication. With the bounds of~\cite{Uzn26,ABZ26}, the dense
products are too slow only for outputs with about $m^{1/3}$ rows, where
$m$ bounds the number of nonzero entries of the inputs; there they split into
products of the shape of \cref{rem:transposed} with
$n$ about $m^{2/3}$, which we compute by \cref{def:interface}\ref{it:interface-transposed}.

\begin{lemma}
\label{lem:densification}
Fix $c\ge1$, and suppose a deterministic algorithm, given an integer
$m\ge1$ and matrices $A\in\{0,\ldots,m^{O(1)}\}^{x\times y}$ and
$B\in\{0,\ldots,m^{O(1)}\}^{y\times z}$ in sparse representation with
$\nnz(A)+\nnz(B)\le m$ and $xz\le8m$, computes $AB$ in dense
representation in $O(m^{c})$ time. Then there is a deterministic
algorithm that, given matrices $A$ and $B$ with entries in
$\{0,\ldots,\mu^{O(1)}\}$ in sparse representation, computes $AB$ in
sparse representation in $\tO(\mu^{c})$ time, where
$\mu=\nnz(A)+\nnz(B)+\nnz(AB)$.
\end{lemma}

\begin{proof}
This is~\cite[Lemma~3.11]{ABFK24}, whose algorithm calls the given one
as a black box and whose proof we use unchanged, with three additions.
First, its statement only says that the calls have inputs with at most
$m_0=\nnz(A)+\nnz(B)$ nonzero entries and outer dimensions $x'$ and $z'$
with $x'z'\le8\nnz(AB)$; by~\cite[Algorithms~1 and~3]{ABFK24},
their entries are sums of at most $\mu$ entries of $A$ or of $B$, hence
in $\{0,\ldots,\mu^{O(1)}\}$. Second, the given algorithm needs the
parameter $m$, and $\nnz(AB)$ is unknown during the calls; we call it
with $m=\max\{m_0,\lceil x'z'/8\rceil\}\le\mu$, which satisfies its
hypotheses, and $\mu^{O(1)}=m^{O(1)}$ as $\mu\le m_0+m_0^2$. Third,
the algorithm makes $O(\log^3\mu)$ calls, as the recursion
of~\cite[Algorithm~3]{ABFK24} has depth $O(\log\mu)$ and each of its
levels runs~\cite[Algorithm~1]{ABFK24} with $O(\log\mu)$ degree
classes and $O(\log\mu)$ hash functions
each~\cite[Lemma~3.5]{ABFK24}, so the
bound of the lemma is the maximum of the times of the calls,
$O(m^{c})=O(\mu^{c})$, times a polylogarithmic factor.
\end{proof}

\fullysparse*

\begin{proof}
Put $\rho=2\beta/(9+24\beta)$ and $u_0=2\rho+25\rho^2$. As
$\xi=2\beta/(9+25\beta)$ and $\beta\le1/50$, we have
$\xi<\rho\le2\beta/9\le1/225$. By \cref{lem:densification}
with $c=4/3-\rho$, as the margin
$\rho-\xi>0$ absorbs its polylogarithmic factor, it suffices to give
a deterministic algorithm that, given an integer $m\ge1$ and
$A\in\{0,\ldots,m^{O(1)}\}^{x\times y}$ and
$B\in\{0,\ldots,m^{O(1)}\}^{y\times z}$ in sparse representation with
$\nnz(A)+\nnz(B)\le m$ and $xz\le8m$, computes $AB$ in dense
representation in $O(m^{4/3-\rho})$ time.
As in the proof of~\cite[Lemma~4.2]{ABFK24}, we assume $x\le z$, by
computing $(B^{\mathsf T}A^{\mathsf T})^{\mathsf T}$ otherwise, so
that $x\le\sqrt{8m}$. Let $T=\lceil m^{1/3-\rho}\rceil$, and let
$H\subseteq[y]$ be the set of indices $k$ such that column $k$ of $A$
has more than $T$ nonzero entries, so that $|H|\le m/T$.

\proofparagraph{Algorithm}
The algorithm runs the following steps.
\begin{enumerate}[label=\arabic*.,ref=\arabic*]
\item\label[step]{it:fs-light} Find $H$, initialize
$C\in\mathbb Z^{x\times z}$ in dense representation to zero, and add
$A_{ik}B_{kj}$ to $C_{ij}$ for all $k\notin H$ and all nonzero entries
$A_{ik}$ and $B_{kj}$.
\item\label[step]{it:fs-masked} If $H\ne\varnothing$ and
$x<m^{1/3+u_0}$, put $N=\lceil8m/x\rceil$. Split $[x]$ into sets $I$
of at most $\lceil\sqrt N\rceil$ rows and $H$ into sets $J$ of at most
$N$ indices, and split the nonzero entries of each $B_{J,*}$ into sets
of at most $N^{3/2}$ entries; for such a set, let $B'$ be the matrix
that agrees with $B_{J,*}$ on it and is zero elsewhere. For every set
$I$ and every such matrix $B'$, add $A_{I,J}B'$ to $C_{I,*}$, computed
by \cref{def:interface}\ref{it:interface-transposed} after padding $A_{I,J}$
to $\lceil\sqrt N\rceil\times N$ and $B'$ to $N\times N$ with zeros.
\item\label[step]{it:fs-dense} If $H\ne\varnothing$ and
$x\ge m^{1/3+u_0}$, add $A_{*,H}B_{H,*}$ to $C$, computed in dense
representation by a bilinear algorithm.
\item Return $C$.
\end{enumerate}

\proofparagraph{Correctness}
\Cref{it:fs-light} adds $A_{*,[y]\setminus H}B_{[y]\setminus H,*}$ to
$C$, and \cref{it:fs-masked}, respectively \cref{it:fs-dense}, adds
$A_{*,H}B_{H,*}$, as $A_{*,H}B_{H,*}=\sum_JA_{*,J}B_{J,*}$ and each
$B_{J,*}$ is the sum of its matrices $B'$. Hence $C=AB$. In \cref{it:fs-masked}, the padding is
possible, as $|I|\le\lceil\sqrt N\rceil$, $|J|\le N$, and $z\le8m/x\le N$,
and $\nnz(B')\le N^{3/2}$.

\proofparagraph{Running time}
Write $x=m^a$ and $t=2/3+\rho$. All entries are at most $m^{O(1)}$, so
\cref{def:interface}\ref{it:interface-transposed} with $n=N\ge\sqrt{8m}$, by \cref{def:interface}\ref{it:interface-ram}, and
the bilinear algorithm apply on the word RAM.
\begin{itemize}
\item \emph{\Cref{it:fs-light}.} Sorting the entries of $A$ by column
finds $H$ in $O(m\log m)$ time. As column $k$ of $A$ has at most $T$
nonzero entries for every $k\notin H$, there are at most $mT$ products
$A_{ik}B_{kj}$ of nonzero entries with $k\notin H$, so the step
takes $O(m\log m+mT+xz)=O(m^{4/3-\rho})$ time.
\end{itemize}
If $H\ne\varnothing$, then $x>T$, so $a>1/3-\rho$, and $|H|\le m^t$.
\begin{itemize}
\item \emph{\Cref{it:fs-masked}.} Here $N=\Theta(m^{1-a})$. There are
at most $x/\sqrt N+1=O(m^{[3a-1]_+/2})$ sets $I$ and at most
$|H|/N+1+m/N^{3/2}=O(m^{\max\{a-1/3+\rho,\,(3a-1)/2\}})$ matrices $B'$,
as $|H|/N\le x/(8T)$, $m/N^{3/2}\le x^{3/2}/(8m)^{1/2}$, and
$a-1/3+\rho>0$. Each product takes $\tO(N^{2-\beta})$ time, including
forming $A_{I,J}$ and $B'$ and adding to $C_{I,*}$. So the step takes
$m^{f(a)+o(1)}$ time, where
\[
 f(a)=\frac{[3a-1]_+}2+\max\Bigl\{a-\frac13+\rho,\frac{3a-1}2\Bigr\}
 +(1-a)(2-\beta).
\]
Here $f$ decreases on $(1/3-\rho,1/3]$, with slope $\beta-1$, and
increases on $[1/3,1/3+u_0]$, with slope at least $1/2+\beta$. So, as
$u_0\ge2\rho$, for $1/3-\rho<a<1/3+u_0$,
\[
 f(a)\le\max\Bigl\{\Bigl(\frac23+\rho\Bigr)(2-\beta),\
 \frac43+u_0-\Bigl(\frac23-u_0\Bigr)\beta\Bigr\}
 =\frac43-\rho-\rho\min\{9\beta,\,6\beta-25\rho(1+\beta)\},
\]
as $2\beta/3=(3+8\beta)\rho$, and $25\rho(1+\beta)\le51\beta/9<6\beta$.
\item \emph{\Cref{it:fs-dense}.} Here $1/3+u_0\le a\le1/2+o(1)$, and
the step takes $\tO(\MM(x,|H|,z))$ time, that is, $m^{g(a)+o(1)}$ time
for $g(a)=\omega(a,t,1-a)$, as $z\le8m/x$. For $1/3-\rho\le a\le1/2$, we
have $t\ge1-a\ge a$, so~\eqref{eq:U} gives $g(a)\le G(a)$, where
$G(a)=t+1-a$ if $a\le t(1-a)/(t+1-a)$ and
\[
 G(a)=\frac{t+1}2+\frac14\Bigl(\frac{t(1-a)}a+\frac{ta}{1-a}+\frac{a(1-a)}t\Bigr)
 =t+1-a+\frac{(a(t+1-a)-t(1-a))^2}{4at(1-a)}
\]
otherwise. As $t(1-a)/(t+1-a)$ decreases in $a$, the first case holds
exactly for $a$ up to a threshold. The first expression decreases, and
the derivative of the second is
$(1-2a)(1/t-t/(a(1-a))^2)/4\le0$, as $t\ge a(1-a)$; so the continuous
function $G$ is nonincreasing. For $a=1/3+u_0$, we have
$t+1-a=4/3-\rho-25\rho^2$,
$0<a(t+1-a)-t(1-a)\le3\rho+42\rho^2$, and $4at(1-a)\ge4/9$, so, as
$\rho\le1/225$,
\[
 G(1/3+u_0)\le\frac43-\rho-25\rho^2+\frac{81}4\rho^2(1+14\rho)^2
 <\frac43-\rho-2\rho^2.
\]
As $g(a)=g(1-a)$, we get $g(a)\le G(1/3+u_0)$ for
$1/3+u_0\le a\le2/3-u_0$. To make the factor $m^{o(1)}$ uniform in
$a$, bound $x$ and $z$ by $m^{a_+}$ and $8m^{1-a_-}$ for consecutive
points $a_-\le a\le a_+$ of a fixed grid on $[1/3+u_0,2/3-u_0]$ with
spacing $h=\rho^2$; then $\omega(a_+,t,1-a_-)\le g(a_-)+h$, as
$\MM(m^hp,q,r)\le\lceil m^h\rceil\MM(p,q,r)$.
\end{itemize}
The exponents of \cref{it:fs-masked,it:fs-dense} are below $4/3-\rho$
by fixed margins, which absorb the factors $m^{o(1)}$, so the total
time is $O(m^{4/3-\rho})$.
\end{proof}

\section{Proofs for the Minimum Witness Product}
\label{sec:minwitness}

Recall that the minimum witness product of $A\in\{0,1\}^{a\times b}$
and $B\in\{0,1\}^{b\times c}$ is the matrix with entries
$\min\{k\in[b]:A_{ik}=B_{kj}=1\}$, where $\min\varnothing=\infty$.

We derive \cref{thm:minwitness} from the following theorem, which
combines the consecutive-block search of~\cite{CKL07} with the data
structure of \cref{def:interface}.
For every pair $(i,j)$ with a witness, its algorithm first finds the block of $2^\lambda$ consecutive indices that contains the minimum witness, using about $n/2^\lambda$ dense Boolean products ($T_{\mathrm{coarse}}$).
It then halves this block $\lambda-\nu$ times; each time, it tests whether the left half contains a witness by queries to the data structure of \cref{def:interface} ($T_{\mathrm{refine}}$).
Finally, it scans the remaining $2^\nu$ indices ($T_{\mathrm{scan}}$).

\begin{restatable}{theorem}{minwitnessfromqueries}
\label{thm:minwitness-from-queries}
Let $\beta$ be an admissible saving. There is a deterministic
algorithm that, given $A,B\in\{0,1\}^{n\times n}$ in dense representation and integers
$0\le\nu\le\lambda$ with $2^\lambda\le n$, computes the minimum witness
product of $A$ and $B$ and runs in time
$\tO(T_{\mathrm{coarse}}+T_{\mathrm{refine}}+T_{\mathrm{scan}})$,
where:
\begin{itemize}
  \item $T_{\mathrm{coarse}}=(n/2^\lambda)\,\MM(n,2^\lambda,n)$.
  \item $T_{\mathrm{refine}}=(n/2^\nu+\sqrt n)\,n^{2-\beta}
  +(1+2^\lambda/\sqrt n)\,n^{5/2-\beta}$.
  \item $T_{\mathrm{scan}}=n^2\,2^\nu$.
\end{itemize}
\end{restatable}

\begin{proof}
Append zero columns to $A$ and zero rows to $B$ until the inner
dimension $n'$ is a multiple of $2^\lambda$, so that $n'\le2n$ as
$2^\lambda\le n$; this changes neither the product nor its witnesses.
For $(i,j)\in[n]\times[n]$, an index $k\in[n']$ with $A_{ik}=B_{kj}=1$
is a \emph{witness} of $(i,j)$, and
\[
 \operatorname{Wit}_{ij}=\{k\in[n']:A_{ik}=B_{kj}=1\}
\]
is the set of witnesses of $(i,j)$. Then, the minimum witness product has
entries $\min\operatorname{Wit}_{ij}$. For $I\subseteq[n']$,
${(A_{*,I}\odot B_{I,*})_{ij}}=1$ exactly when
$\operatorname{Wit}_{ij}\cap I\ne\varnothing$. Write $Y$ for the matrix
that the algorithm outputs. Put $L=\lceil\sqrt n\rceil$. The
data structure of \cref{def:interface} applies to an $n\times L$ and an
$L\times n$ Boolean matrix, with $N=n$ and $D=L$: it is built in
$\tO(n^{2-\beta})$ time and returns any entry of their integer product
in $\tO(n^{1/2-\beta})$ time, and the entry of their Boolean product is $1$ exactly when this
entry is positive.

\proofparagraph{Algorithm}
The algorithm maintains a set $\Pi\subseteq[n]\times[n]$ of
\emph{assigned} pairs and an index $r_{ij}$ for every $(i,j)\in\Pi$.
It runs the following steps.
\begin{enumerate}[label=\arabic*.,ref=\arabic*]
\item\label[step]{it:mw-step-coarse} For every integer $p$ with
$\nu\le p\le\lambda$ and every $r\in[n'/2^p]$, call
\[
 I_{p,r}=\{(r-1)2^p+1,\ldots,r2^p\}
\]
the $r$-th \emph{block of level $p$}; the $n'/2^p$ blocks of level $p$
partition $[n']$ into sets of $2^p$ consecutive indices. We start by computing
$C_r=A_{*,I_{\lambda,r}}\odot B_{I_{\lambda,r},*}$ for every
$r\in[n'/2^\lambda]$. For every $(i,j)\in[n]\times[n]$, if
$(C_r)_{ij}=1$ for some $r$, add $(i,j)$ to $\Pi$ with $r_{ij}$ the
least such $r$; otherwise set $Y_{ij}=\infty$.
\item\label[step]{it:mw-step-refine} For $p=\lambda,\lambda-1,\ldots,
\nu+1$, in this order, run the following \emph{round for level
$p$}. For every $r\in[n'/2^p]$ with
$\Pi_r=\{(i,j)\in\Pi:r_{ij}=r\}\ne\varnothing$, the block $I_{p,r}$ is
the disjoint union of its \emph{left half} $I_{p-1,2r-1}$ and its
\emph{right half} $I_{p-1,2r}$. Partition the left half into
$c_p=\lceil2^{p-1}/L\rceil$ sets $J_{r,1},\ldots,J_{r,c_p}$ of at most
$L$ consecutive indices, let $A^{(r,\ell)}\in\{0,1\}^{n\times L}$ and
$B^{(r,\ell)}\in\{0,1\}^{L\times n}$ be $A_{*,J_{r,\ell}}$ and
$B_{J_{r,\ell},*}$ padded with zero columns and zero rows, and compute
$(A^{(r,\ell)}\odot B^{(r,\ell)})_{ij}$ for all $\ell\in[c_p]$ and
$(i,j)\in\Pi_r$ by the data structure of \cref{def:interface} built for
$A^{(r,\ell)}$ and $B^{(r,\ell)}$. Set $r_{ij}=2r-1$
if $(A^{(r,\ell)}\odot B^{(r,\ell)})_{ij}=1$ for some $\ell\in[c_p]$, and
$r_{ij}=2r$ otherwise.
\item\label[step]{it:mw-step-scan} For every $(i,j)\in\Pi$, set
$Y_{ij}=\min(\operatorname{Wit}_{ij}\cap I_{\nu,r_{ij}})$, by
testing the $2^\nu$ indices of $I_{\nu,r_{ij}}$ in increasing
order.
\end{enumerate}

\proofparagraph{Correctness}
We show that after \cref{it:mw-step-coarse}, with $q=\lambda$, and
after the round for level $p$ of \cref{it:mw-step-refine}, with
$q=p-1$,
\begin{equation}\label{eq:mw-invariant}
 \operatorname{Wit}_{ij}=\varnothing\ \text{for all }(i,j)\notin\Pi,
 \qquad
 \min\operatorname{Wit}_{ij}\in I_{q,r_{ij}}\ \text{for all }(i,j)\in\Pi.
\end{equation}
For every level $q$, every index of $I_{q,r}$ is smaller than every
index of $I_{q,r'}$ for $r<r'$. After \cref{it:mw-step-coarse},
$(C_r)_{ij}=1$ exactly when
$\operatorname{Wit}_{ij}\cap I_{\lambda,r}\ne\varnothing$, so
$\operatorname{Wit}_{ij}=\varnothing$ for $(i,j)\notin\Pi$, and
$\min\operatorname{Wit}_{ij}\in I_{\lambda,r_{ij}}$ for
$(i,j)\in\Pi$. In the round for level $p$, let $(i,j)\in\Pi_r$, so
that $\min\operatorname{Wit}_{ij}\in I_{p,r}=I_{p-1,2r-1}\cup I_{p-1,2r}$
by~\eqref{eq:mw-invariant} at level $p$. As the padding adds no
witnesses, $(A^{(r,\ell)}\odot B^{(r,\ell)})_{ij}=1$ exactly when
$\operatorname{Wit}_{ij}\cap J_{r,\ell}\ne\varnothing$, so this holds for
some $\ell\in[c_p]$ exactly when
$\operatorname{Wit}_{ij}\cap I_{p-1,2r-1}\ne\varnothing$, and then $\min\operatorname{Wit}_{ij}\in I_{p-1,2r-1}$, as the left
half precedes the right half; otherwise
$\min\operatorname{Wit}_{ij}\in I_{p-1,2r}$. This
proves~\eqref{eq:mw-invariant}. Before \cref{it:mw-step-scan} it holds
with $q=\nu$, so \cref{it:mw-step-scan} sets
$Y_{ij}=\min\operatorname{Wit}_{ij}$ for every $(i,j)\in\Pi$, and
\cref{it:mw-step-coarse} set
$Y_{ij}=\infty=\min\operatorname{Wit}_{ij}$ for every
$(i,j)\notin\Pi$.

\proofparagraph{Running time}
\begin{itemize}
\item \emph{\Cref{it:mw-step-coarse}.} The $n'/2^\lambda\le2n/2^\lambda$
products $C_r$ take $\tO(\MM(n,2^\lambda,n))$ time each, and reading
them takes $O(n^3/2^\lambda)$ time, which is within
$T_{\mathrm{coarse}}$ since $\MM(n,2^\lambda,n)\ge n^2$.
\item \emph{\Cref{it:mw-step-refine}.} In the round for level $p$
there are $n'/2^p\le2n/2^p$ blocks, and $\sum_r|\Pi_r|\le n^2$ as the
sets $\Pi_r$ are disjoint. For each block $I_{p,r}$ and each of the
$c_p\le1+2^{p-1}/L$ sets $J_{r,\ell}$, forming $A^{(r,\ell)}$ and
$B^{(r,\ell)}$ costs $O(nL)=O(n^{3/2})$, building the data structure
costs $\tO(n^{2-\beta})$, the $|\Pi_r|$ queries cost
$\tO(|\Pi_r|n^{1/2-\beta})$, and combining the answers costs
$O(|\Pi_r|)$. As $n/L\le\sqrt n$ and $\beta\le1/2$, the round costs
$\tO((n/2^p+\sqrt n)\,n^{2-\beta}+(1+2^p/\sqrt n)\,n^{5/2-\beta})$,
plus $O(n^2)$ for updating the indices $r_{ij}$. Summing over the
$\lambda-\nu\le\log_2n$ rounds, with $\sum_{p>\nu}2^{-p}\le2^{-\nu}$
and $\sum_{p\le\lambda}2^p<2^{\lambda+1}$, gives
$\tO(T_{\mathrm{refine}})$.
\item \emph{\Cref{it:mw-step-scan}.} Each block of level $\nu$ has
$2^\nu$ indices, so the tests cost
$O(n^2\,2^\nu)=O(T_{\mathrm{scan}})$; padding $A$ and $B$ and
writing $Y$ cost $O(n^2)$, which is within this bound.
\end{itemize}
This concludes the proof of the theorem.
\end{proof}

With blocks of about $n^{1/2+\beta/2}$ and $n^{1/2-\beta/2}$ indices
at the coarsest and the finest level, all three terms of
\cref{thm:minwitness-from-queries} are polynomially below $n^{5/2}$.

\minwitness*

\begin{proof}
Put $\eta=\beta/2$. For $n$ below a suitable constant,
scanning all witnesses takes $O(1)$ time; otherwise allow $n^{o(1)}$
factors in all bounds below. Apply \cref{thm:minwitness-from-queries}
with $\nu=\lceil(1/2-\eta)\log_2n\rceil$ and
$\lambda=\lceil(1/2+\eta)\log_2n\rceil$, so that
$n^{1/2-\eta}\le2^\nu\le2^\lambda<2n^{1/2+\eta}\le n$, and bound its
terms as follows.
\begin{itemize}
\item \emph{Coarse step.} $T_{\mathrm{coarse}}$ bounds
\cref{it:mw-step-coarse}, the $n'/2^\lambda$ dense products of an
$n\times2^\lambda$ and a $2^\lambda\times n$ matrix, one for each block
of level $\lambda$. With $a=1/2+\eta$,
\eqref{eq:U} gives\footnote{By~\eqref{eq:U} with $(x,y,z)=(1,1,a)$, as
$a>1/2$: $\omega(1,1,a)\le(2+a)/2+(1/a+2a)/4=1+a+1/(4a)$.}
$\omega(1,1,a)\le1+a+1/(4a)$, so
\[
 T_{\mathrm{coarse}}
 =\frac n{2^\lambda}\,\MM(n,2^\lambda,n)
 \le n^{2+1/(4a)+o(1)}
 =n^{5/2-\eta/(1+2\eta)+o(1)}.
\]
\item \emph{Refinement.} $T_{\mathrm{refine}}$ bounds
\cref{it:mw-step-refine}: its first term the data structures built for
the sets $J_{r,\ell}$, and its second term the queries, as every
assigned pair queries every set of the left half of its block. Since
$n/2^\nu\le n^{1/2+\eta}$ and $2^\lambda/\sqrt n\le2n^{\eta}$,
\[
 T_{\mathrm{refine}}
 =\tO\bigl(n^{1/2+\eta}\cdot n^{2-\beta}+n^{\eta}\cdot n^{5/2-\beta}\bigr)
 =\tO(n^{5/2+\eta-\beta})
 =\tO(n^{5/2-\eta}).
\]
\item \emph{Scans.} $T_{\mathrm{scan}}$ bounds \cref{it:mw-step-scan},
the tests of the $2^\nu$ indices of the final block of every pair:
$T_{\mathrm{scan}}=n^2\,2^\nu\le2n^{5/2-\eta}$.
\end{itemize}
As $\eta>\eta/(1+2\eta)=\beta/(2+2\beta)$, which exceeds
$\beta(1-\beta)/2$ by $\beta^3/(2+2\beta)$, the total time is
$O(n^{5/2-\xi})$, which concludes the proof.
\end{proof}

\section{Proofs for the Dynamic Matrix Inverse}
\label{sec:dynamic-inverse}

We derive \cref{thm:dynamic-inverse} from the following lemma, which
maintains $A^{-1}$ by the Sherman--Morrison formula and reads the
corrections of complete blocks of $L$ updates from the data structure
of \cref{def:interface} for the entries of products $UV^{\mathsf T}$.
For $1\le L\le\sqrt n$ and $U,V\in\mathbb F^{n\times L}$, cutting $U$
and $V$ into bands of at most $L^2$ rows gives $\lceil n/L^2\rceil^2$
instances of \cref{def:interface} with $N=L^2$ and
$D=L\le\lceil\sqrt N\rceil$, so such a data structure is built with
$O(n^2L^{-2\beta})$ field operations and returns any entry of
$UV^{\mathsf T}$ with $O(L^{1-2\beta})$ field operations.

Maintaining $A^{-1}$ by Sherman--Morrison corrections that are applied
lazily, together with a periodic recomputation by a rectangular matrix
product, is the approach of~\cite[Theorem~3]{San04}, which evaluates
the pending corrections one by one; see also~\cite{BNS19,Brand21}. An update queries $2n$ entries of the inverse, so with about
$\sqrt n$ pending corrections per query this takes $n^{3/2+o(1)}$ time
per update with the bounds of~\cite{Uzn26,ABZ26}. \Cref{lem:inverse-transfer} differs
only in that it reads the corrections of complete blocks of $L$
updates from this data structure, with $O(L^{1-2\beta})$ field
operations per entry.

\begin{lemma}
\label{lem:inverse-transfer}
Let $\beta$ be an admissible saving, let $\mathbb F$ be a field of
characteristic zero, and let $1\le L\le\sqrt n$ and $B\ge1$ be integers
such that $L$ divides $B$. There is a deterministic data structure that
maintains a nonsingular matrix $A\in\mathbb F^{n\times n}$, with
initialization time $n^{\omega+o(1)}$, worst-case time
$O(T_{\mathrm{qry}})$ per query of an entry of $A^{-1}$, and worst-case
time $O(T_{\mathrm{upd}})$ per change of an entry of $A$, where
$T_{\mathrm{qry}}=L+BL^{-2\beta}$ and
$T_{\mathrm{upd}}=nT_{\mathrm{qry}}+n^2L^{-1-2\beta}+\MM(n,B,n)/B$.
\end{lemma}

\begin{proof}
Let $A_t$ be the matrix after $t$ updates and $X_t=A_t^{-1}$, and for
integers $a\le b$ let $(a,b]=\{a+1,\ldots,b\}$. As the algorithm stores
$A_{t-1}$, we may view update $t$ as adding some $\lambda\in\mathbb F$
to an entry $(i,j)$. So, by the Sherman--Morrison
formula~\cite{SM50},\footnote{For nonsingular $M\in\mathbb F^{n\times n}$
and $x,y\in\mathbb F^n$ with $1+y^{\mathsf T}M^{-1}x\ne0$,
$(M+xy^{\mathsf T})^{-1}=M^{-1}-M^{-1}xy^{\mathsf T}M^{-1}/(1+y^{\mathsf T}M^{-1}x)$;
here $M=A_{t-1}$, $x=\lambda e_i$, and $y=e_j$.}
\begin{equation}\label{eq:inverse-correction}
 X_t=X_{t-1}+u_tv_t^{\mathsf T},\qquad
 u_t=\frac{-\lambda}{1+\lambda(X_{t-1})_{ji}}\,(X_{t-1})_{*,i},\qquad
 v_t^{\mathsf T}=(X_{t-1})_{j,*},
\end{equation}
where $1+\lambda(X_{t-1})_{ji}=\det A_t/\det A_{t-1}\ne0$. Hence
\begin{equation}\label{eq:inverse-telescoping}
 X_t=X_s+\sum_{h\in(s,t]}u_hv_h^{\mathsf T}\qquad(0\le s\le t).
\end{equation}
Let $\mathcal D$ be the data structure of \cref{def:interface} for the
products $UV^{\mathsf T}$ of matrices $U,V\in\mathbb F^{n\times L}$
described before the lemma, built with $P=O(n^2L^{-2\beta})$ field
operations and returning any entry with $q=O(L^{1-2\beta})$ field
operations, so that $T_{\mathrm{qry}}=L+(B/L)q$ and
$T_{\mathrm{upd}}=nT_{\mathrm{qry}}+P/L+\MM(n,B,n)/B$ up to constant
factors. We first give an amortized algorithm and then deamortize it.
It stores a \emph{base} $X_s$ explicitly and evaluates the corrections
in~\eqref{eq:inverse-telescoping} through $\mathcal D$ for complete
blocks of $L$ updates and one by one otherwise. For $k\ge1$, let
$U_k,V_k\in\mathbb F^{n\times L}$ have the columns $u_h$ and $v_h$,
$h\in((k-1)L,kL]$, so that
$U_kV_k^{\mathsf T}=\sum_{h\in((k-1)L,kL]}u_hv_h^{\mathsf T}$, and let
$\mathcal I_k$ be $\mathcal D$ built for $U_k$ and $V_k$.

\proofparagraph{Amortized algorithm}
After update $t$, the algorithm stores $A_t$, the base $X_s$ for
$s=B\lfloor t/B\rfloor$, the vectors $u_h,v_h$ for $h\in(s,t]$, and
$\mathcal I_k$ for $s<kL\le t$. As $s$ is a multiple of $L$, the blocks
$((k-1)L,kL]$ with $s<kL\le t$ partition $(s,L\lfloor t/L\rfloor]$,
and~\eqref{eq:inverse-telescoping} gives
\begin{equation}\label{eq:inverse-sum}
 X_t=X_s+\sum_{k:\,s<kL\le t}U_kV_k^{\mathsf T}
 +\sum_{h\in(L\lfloor t/L\rfloor,t]}u_hv_h^{\mathsf T}.
\end{equation}
The algorithm runs the following steps.
\begin{enumerate}[label=\arabic*.,ref=\arabic*]
\item\label[step]{it:di-init} \emph{Initialization.} Compute
$X_0=A_0^{-1}$.
\item\label[step]{it:di-query} \emph{Query of $(X_t)_{rc}$.} Return
$(X_s)_{rc}+\sum_{k:\,s<kL\le t}(U_kV_k^{\mathsf T})_{rc}
+\sum_{h\in(L\lfloor t/L\rfloor,t]}(u_h)_r(v_h)_c$, the entry $(r,c)$
of~\eqref{eq:inverse-sum}: $(X_s)_{rc}$ is read from the stored base,
each $(U_kV_k^{\mathsf T})_{rc}$ is returned by a query to
$\mathcal I_k$, and each $(u_h)_r(v_h)_c$ is computed from the stored
vectors $u_h$ and $v_h$.
\item\label[step]{it:di-update} \emph{Update $t$}, which adds
$\lambda$ to the entry $(i,j)$.
\begin{enumerate}[label=\textup{(\alph*)},ref=\theenumi(\alph*)]
\item\label[step]{it:di-vectors} Query column $i$ and row $j$ of
$X_{t-1}$ by \cref{it:di-query}, compute $u_t$ and $v_t$
by~\eqref{eq:inverse-correction}, and add $\lambda$ to the entry
$(i,j)$ of $A_{t-1}$ to obtain $A_t$.
\item\label[step]{it:di-index} If $L$ divides $t$, build
$\mathcal I_{t/L}$.
\item\label[step]{it:di-refresh} If $B$ divides $t$, compute
$X_t=X_{t-B}+U'V'^{\mathsf T}$, where
$U',V'\in\mathbb F^{n\times B}$ have the columns $u_h$ and $v_h$,
$h\in(t-B,t]$, make it the base, and discard all vectors $u_h,v_h$ and
structures $\mathcal I_k$.
\end{enumerate}
\end{enumerate}
After every update the stored data are as stated, so \cref{it:di-query}
returns $(X_t)_{rc}$ by~\eqref{eq:inverse-sum}, and
\cref{it:di-vectors} computes $u_t,v_t$
by~\eqref{eq:inverse-correction}. Inverting $A_0$, for example by
recursive LUP decomposition~\cite{BH74}, takes $n^{\omega+o(1)}$ time. A query
reads at most $B/L$ structures, in time $q$ each, and fewer than $L$
vectors, in time $O(T_{\mathrm{qry}})$. An update makes $2n$ queries
and $O(n)$ further operations, and builds one structure, in time $P$,
every $L$ updates and one base, with $\MM(n,B,n)+n^2\le2\MM(n,B,n)$
operations, every $B$ updates, in $O(T_{\mathrm{upd}})$ amortized
time.

\proofparagraph{Deamortization}
The algorithm instead builds $\mathcal I_k$ during updates
$kL+1,\ldots,(k+1)L$, with $\lceil P/L\rceil$ operations each, and
computes $X_{\ell B}$, $\ell\ge1$, during updates
$\ell B+1,\ldots,(\ell+1)B$, with $\lceil2\MM(n,B,n)/B\rceil$
operations each, makes it the base in update $(\ell+1)B$, and then
discards $u_h,v_h$ for $h\le\ell B$ and $\mathcal I_k$ for
$kL\le\ell B$. So, after update $t$, the base is $X_{s(t)}$ for
$s(t)=B\max\{0,\lfloor t/B\rfloor-1\}$, the completed structures are
the $\mathcal I_k$ with $k\in K_t=\{k:s(t)<kL\le t-L\}$, and, with
$R_t=(\max\{s(t),L\lfloor t/L\rfloor-L\},t]$,
\eqref{eq:inverse-telescoping} gives
$X_t=X_{s(t)}+\sum_{k\in K_t}U_kV_k^{\mathsf T}+\sum_{h\in R_t}u_hv_h^{\mathsf T}$,
which a query evaluates as in \cref{it:di-query}. The inputs of a
running computation are still stored, as only vectors $u_h,v_h$ with
$h\le s(t)$ are discarded. As $t-s(t)<2B$, $|K_t|<2B/L$ and
$|R_t|<2L$, so queries take $O(T_{\mathrm{qry}})$ and updates
$O(T_{\mathrm{upd}})$ worst-case time.
\end{proof}

We apply \cref{lem:inverse-transfer} with $L$ slightly below and $B$
slightly above $\sqrt n$: then each of the $B/L$ queries to the data
structure of \cref{def:interface} costs polynomially less than $L$, and,
with the bounds of~\cite{Uzn26,ABZ26},
the recomputation every $B$ updates costs $\MM(n,B,n)/B=n^{3/2-\Omega(1)}$
per update.

\dynamicinverse*

\begin{proof}
Put $b=(1+2\beta)/(2+2\beta)=1/2+\beta/(2+2\beta)$. For $n$ below a suitable
constant, recomputing $A^{-1}$ after every update takes $O(1)$ time;
otherwise let $L$ and $B$ be the powers of two with
$n^{1-b}/2<L\le n^{1-b}$ and $n^{b}\le B<2n^{b}$, so that $L$ divides
$B$ and $L\le\sqrt n$. Apply \cref{lem:inverse-transfer} with these $L$
and $B$; in its bounds, $BL^{-2\beta}=O(n^{b-2\beta(1-b)})$ and
$n^2L^{-1-2\beta}=O(n^{2-(1-b)(1+2\beta)})$.
By~\eqref{eq:U},\footnote{By~\eqref{eq:U} with $(x,y,z)=(1,1,b)$, as
$b>1/2$: $\omega(1,1,b)\le(2+b)/2+(1/b+2b)/4=1+b+1/(4b)$.}
$\MM(n,B,n)\le n^{\omega(1,1,b)+o(1)}$ with
$\omega(1,1,b)\le1+b+1/(4b)$. We bound the terms of the lemma as
follows.
\begin{itemize}
\item \emph{Query.} As $b-2\beta(1-b)=1-b$,
$T_{\mathrm{qry}}=L+BL^{-2\beta}=O(n^{1-b})$.
\item \emph{Update.} As $(1-b)(1+2\beta)=b$ and $B\ge n^b$,
$T_{\mathrm{upd}}=O(nT_{\mathrm{qry}}+n^2L^{-1-2\beta})+\MM(n,B,n)/B
=O(n^{2-b})+n^{1+1/(4b)+o(1)}$.
\end{itemize}
Here $1-b=1/2-\beta/(2+2\beta)\le1/2-\beta(1-\beta)/2$, and
$2-b=3/2-\beta/(2+2\beta)$ and $1+1/(4b)=3/2-\beta/(2+4\beta)$ are below
$3/2-\beta(1-2\beta)/2$ by at least $2\beta^3/(1+2\beta)$, a fixed
margin that absorbs the $n^{o(1)}$ factor, so
$T_{\mathrm{qry}}=O(n^{1/2-\xi'})$ and
$T_{\mathrm{upd}}=O(n^{3/2-\xi})$. The claim over
$\mathbb F_p$ is proved after \cref{cor:inverse-ring}.
\end{proof}

The graph algorithms of
\cref{cor:inverse-applications}\ref{it:inverse-graphs}, following~\cite{BNS19,KS23,GKMP25},
read a set of inverse entries after every update, which may gain or
lose a pair per update; these are maintained explicitly by applying
every correction~\eqref{eq:inverse-correction} to them, and a new pair is
initialized by one query.

\dynamicinversemask*

\begin{proof}
Store $(X_t)_{rc}$ for $(r,c)\in\mathcal W$, read from $X_0$ in
\cref{it:di-init}, and in \cref{it:di-vectors} of update $t$ set
$(X_t)_{rc}=(X_{t-1})_{rc}+(u_t)_r(v_t)_c$ for all
$(r,c)\in\mathcal W$; this is correct
by~\eqref{eq:inverse-correction} and takes $O(|\mathcal W|)$ time. A
pair added to $\mathcal W$ after update $t$ is initialized by one query
for $(X_t)_{rc}$, and a removed pair is discarded.
\end{proof}

We will also use updates that change constantly many entries at once.
The same argument applies without requiring the intermediate matrices
of a sequence of single-entry changes to be nonsingular.

\begin{lemma}
\label{lem:inverse-constant-update}
The bounds of \cref{thm:dynamic-inverse,cor:dynamic-inverse-mask} also
hold for an update $A\leftarrow A+UV^{\mathsf T}$, where
$U,V\in\mathbb F^{n\times r}$ have $r=O(1)$ and
$\nnz(U)+\nnz(V)=O(1)$, provided $A$ is nonsingular before and after
the update. In particular, an update may change $O(1)$ entries
simultaneously.
\end{lemma}

\begin{proof}
For $X=A^{-1}$, the Sherman--Morrison--Woodbury identity~\cite{SM50,Woo50} gives
\[
 (A+UV^{\mathsf T})^{-1}
 =X-XU(I+V^{\mathsf T}XU)^{-1}V^{\mathsf T}X.
\]
The middle inverse exists by the determinant identity. Querying the
constantly many required rows and columns of $X$ takes
$O(n^{3/2-\beta(1-\beta)/2})$ operations, within the update bound.
The correction is a sum of $O(1)$ explicit outer products
$u'_i{v'_i}^{\mathsf T}$, which the algorithm of \cref{lem:inverse-transfer}
appends as $O(1)$ consecutive pairs $(u_h,v_h)$ to its sequence of
corrections, so that~\eqref{eq:inverse-telescoping} holds with these
pairs in place of those of~\eqref{eq:inverse-correction}; its blocks,
structures $\mathcal I_k$, bases, and deamortization are unchanged,
with the pairs counted in place of the updates, and the mask of
\cref{cor:dynamic-inverse-mask} receives every pair as above. An
update therefore costs $O(1)$ times the bounds of
\cref{thm:dynamic-inverse,cor:dynamic-inverse-mask}.
\end{proof}

\Cref{sec:dynamic-shortest-paths,sec:dynamic-spanners} will need
\cref{thm:dynamic-inverse,cor:dynamic-inverse-mask} over rings of
truncated polynomials. For integers $1\le h\le n$ and a prime $p$, let
$R_p=\mathbb F_p[x]/(x^{h+1})$, where $f\in R_p$ is represented by its
coefficients $f_0,\ldots,f_h\in\{0,\ldots,p-1\}$, so that
$f=\sum_{e=0}^hf_ex^e$. The following lemma provides fast matrix
multiplication and the data structure of \cref{def:interface} over $R_p$, by
Kronecker substitution and multimodular
arithmetic~\cite[Chapters~8 and~10]{vzGG13}.

\begin{lemma}
\label{lem:truncated-arithmetic}
Let $1\le h\le n$ be integers and $p\le n^{O(1)}$ a prime, and
in~\ref{it:dsp-index} let $\beta$ be an admissible saving.
\begin{enumerate}[label=\textup{(\alph*)},ref=\textup{(\alph*)}]
\item\label{it:dsp-products} Given $F\in R_p^{a\times d}$ and
$H\in R_p^{d\times c}$ with $d\le n$, $FH$ is computed in
$\tO(h\MM(a,d,c))$ time. A product in $R_p$, and the inverse of an
$f\in R_p$ with $f_0\ne0$, are computed in $\tO(h)$ time.
\item\label{it:dsp-index} Let
$n^{1/3}\le L\le\lceil\sqrt n\rceil$. Using the bounds~\eqref{eq:U} of~\cite{Uzn26}, there is a deterministic data
structure $\mathcal D_p$ that, for $U,V\in R_p^{n\times L}$, is built
in $\tO(hn^2L^{-2\beta})$ time and returns any entry of
$UV^{\mathsf T}$, chosen adaptively, in $\tO(hL^{1-2\beta})$ time.
\end{enumerate}
\end{lemma}

\begin{proof}
Put $k=\lceil\log_2(n(h+1)p^2)\rceil$, and encode $f\in R_p$ by the
integer $\langle f\rangle=\sum_{e=0}^hf_e2^{ke}$, and a matrix over
$R_p$ entrywise; this is Kronecker substitution~\cite[Section~8.4]{vzGG13}.
For $F$ and $H$ as in~\ref{it:dsp-products} and $(i,j)\in[a]\times[c]$,
the polynomial
$g=\sum_{\ell=1}^d\bigl(\sum_eF_{i\ell,e}x^e\bigr)\bigl(\sum_eH_{\ell j,e}x^e\bigr)\in\mathbb Z[x]$,
where $F_{i\ell,e}$ is coefficient $e$ of $F_{i\ell}$, has coefficients
$g_0,\ldots,g_{2h}$ in $[0,d(h+1)(p-1)^2]\subseteq[0,2^k)$, and
$(\langle F\rangle\langle H\rangle)_{ij}=g(2^k)$; so the base-$2^k$
digits of this entry are $g_0,\ldots,g_{2h}$, and
$(FH)_{ij}=\sum_{e=0}^h(g_e\bmod p)\,x^e$.

\proofparagraph{Products}
Part~\ref{it:dsp-products} is standard. The entries of
$\langle F\rangle$ and $\langle H\rangle$ have $(h+1)k=\tO(h)$ bits, so
a bilinear algorithm computes $\langle F\rangle\langle H\rangle$ with
$\MM(a,d,c)$ operations on integers of $\tO(h)$ bits, each in $\tO(h)$
time~\cite[Section~8.3]{vzGG13}, and decoding the $ac$ entries takes
$\tO(hac)$ time. For $a=d=c=1$ this is a product in $R_p$, and the
inverse of $f$ with $f_0\ne0$ is computed by the Newton iteration
$y\leftarrow y(2-fy)\bmod x^{2\ell}$, starting from $y=f_0^{-1}$ and
$\ell=1$ and doubling $\ell$, with $O(\log h)$
products~\cite[Theorem~9.4]{vzGG13}.

\proofparagraph{Index}
Part~\ref{it:dsp-index} needs an argument because \cref{def:interface}\ref{it:interface-ram}
handles integer entries bounded by $N^{O(1)}$ only, while the encoded
entries have $\tO(h)$ bits; we split them by multimodular
arithmetic~\cite[Chapter~10]{vzGG13}. Let $p'_1,\ldots,p'_m$ be the
first $m=(2h+1)k$ primes. Their product is at least $2^m$, so an
integer in $[0,2^{(2h+1)k})$ is determined by its residues modulo
$p'_1,\ldots,p'_m$, and $p'_m=O(m\log m)$; reducing an integer of at
most $(2h+1)k$ bits modulo $p'_1,\ldots,p'_m$, and recovering it from
these residues by the Chinese remainder theorem, take $\tO(h)$ time.
For every $\nu\in[m]$, $\mathcal D_p$ builds the data structure of
\cref{def:interface} for the integer matrices
$\langle U\rangle\bmod p'_\nu$ and $\langle V\rangle\bmod p'_\nu$, cut
into bands as at the beginning of \cref{sec:dynamic-inverse}; their
entries, and those of their product, are bounded by
$n^{O(1)}=(L^2)^{O(1)}$, as $L\ge n^{1/3}$. A query asks each of these
$m=O(h\log n)$ data structures for the entry, reduces the answers
modulo $p'_1,\ldots,p'_m$, and recovers and decodes the entry of
$\langle U\rangle\langle V\rangle^{\mathsf T}$. So a query takes
$\tO(hL^{1-2\beta})$ time, and the build takes $\tO(hn^2L^{-2\beta})$
time, including $\tO(hnL)$ time for forming the residues, as
$L^{1+2\beta}\le n$.
\end{proof}

\begin{corollary}
\label{cor:inverse-ring}
Let $\beta$ be an admissible saving, let
$1\le h\le n$ be an integer and $p\le n^{O(1)}$ a prime,
and let $A\in R_p^{n\times n}$ be given with its inverse and undergo
entry changes for which $1+\lambda(X_{t-1})_{ji}$
in~\eqref{eq:inverse-correction} is a unit of $R_p$. Then, using the bounds~\eqref{eq:U} of~\cite{Uzn26}, \cref{thm:dynamic-inverse,cor:dynamic-inverse-mask} hold for $A$ on the
word RAM, for this saving, with the given inverse in place of the
initialization and every other bound multiplied by $\tO(h)$.
\end{corollary}

\begin{proof}
The proofs of \cref{thm:dynamic-inverse,cor:dynamic-inverse-mask} use
the field only for ring operations and for the division by
$1+\lambda(X_{t-1})_{ji}$ in~\eqref{eq:inverse-correction}, and the
Sherman--Morrison formula holds over every commutative ring in which
this element is a unit. Over $R_p$, take $\mathcal D_p$ of
\cref{lem:truncated-arithmetic}\ref{it:dsp-index} as the data structure
$\mathcal D$ in the proof of \cref{lem:inverse-transfer}, which applies
as $n^{1/3}\le L\le\sqrt n$ in the proof of \cref{thm:dynamic-inverse}
for $n$ above a constant, since there $L>n^{1-b}/2$ with $1-b>1/3$; for
smaller $n$, apply~\eqref{eq:inverse-correction} to the whole inverse
at every update, with $O(1)$ ring operations,
\cref{lem:truncated-arithmetic}\ref{it:dsp-products} for the product in
\cref{it:di-refresh}, and the given inverse in \cref{it:di-init}; every
count in the proofs is multiplied by $\tO(h)$.
\end{proof}

With $h=1$, \cref{cor:inverse-ring} gives the statements of \cref{thm:dynamic-inverse,cor:dynamic-inverse-mask} over $\mathbb F_p$: a matrix over $\mathbb F_p$ is a matrix over $R_p$ with constant entries, and so is its inverse; since the matrix stays nonsingular, every $1+\lambda(X_{t-1})_{ji}$ is a nonzero element of $\mathbb F_p$ and hence a unit of $R_p$; and the initial inverse is computed over $\mathbb F_p$ in $n^{\omega+o(1)}$ time~\cite{BH74}.

\subsection{Applications}
\label{sec:inverse-applications}

We give context for the parts of \cref{cor:inverse-applications} and
derive parts~\ref{it:inverse-graphs}, \ref{it:inverse-dag},
\ref{it:inverse-batch}, and~\ref{it:inverse-lp} in footnotes; we prove
parts~\ref{it:inverse-electrical} and~\ref{it:inverse-regression} in
\cref{sec:dynamic-quantities}. Put $u=3/2-\beta(1-2\beta)/2$ and
$q=1/2-\beta(1-\beta)/2$, so that \cref{thm:dynamic-inverse} changes an
entry in $O(n^u)$ time and queries an entry in $O(n^q)$ time, with
$\tO$ over $\mathbb F_p$ for a prime $p\le n^{O(1)}$.
\begin{enumerate}[label=\textup{(\alph*)},ref=\textup{(\alph*)}]
\item \emph{Reachability and strongly connected components.}
Reachability is where the dynamic inverse began: Sankowski~\cite{San04}
encoded it in the inverse of a symbolic adjacency matrix evaluated at
random elements of $\mathbb F_p$~\cite[Theorem~C.16]{BNS19}.
With the bounds of~\cite{Uzn26,ABZ26}, his data structure changes an edge in $n^{3/2+o(1)}$
and answers a pair query in $O(n^{1/2})$ worst-case time, and it
maintains the vertices reachable from a source explicitly in
$n^{3/2+o(1)}$ worst-case time per update~\cite[Lemma~5.1]{KMS22}.
Under the Mv-hinted Mv conjecture, which is false,
no algorithm takes $O(n^{3/2-\varepsilon})$ worst-case time for both
edge updates and source queries~\cite[Corollary~5.10]{BNS19}, which
Karczmarz and Smulewicz read as an $\Omega(n^{3/2-\varepsilon})$ bound
per update for a fixed source if $\omega=2$~\cite[Section~1,
footnote~2]{KS23}. Their algorithm for strongly connected components,
the first with a subquadratic worst-case bound, takes $\tO(U+nQ)$ time
per update from a pair-reachability data structure with update time
$U$ and query time $Q$, which they call the final answer unless that
conjecture fails~\cite[Theorem~1 and Section~1.1]{KS23}. For the
transitive reduction of an acyclic graph, \cite[Theorem~6.4]{GKMP25}
takes $n^{3/2+o(1)}+O(m)$ worst-case time with the bounds of~\cite{Uzn26,ABZ26}, a bound
that ``meets a fairly natural barrier''~\cite[Section~3.1.1]{GKMP25},
while $O(m)$ amortized time is known~\cite[Theorem~1.1]{GKMP25}.
Combinatorial algorithms were thought to be limited: under SETH, no
fully dynamic algorithm counts the vertices reachable from a source
with $O(m^{1-\varepsilon})$ amortized update and query
time~\cite[Theorem~5.1]{AW14}; SETH has since been
refuted~\cite{OpenAIETH26}, but the same reduction works from the
Orthogonal Vectors hypothesis, which remains open, so this limit still
holds under it.
Part~\ref{it:inverse-graphs} breaks the
$n^{3/2}$ barrier for all three problems in worst-case time; for the
transitive reduction, the gain is polynomial when
$m\le n^{3/2-\varepsilon}$ for a fixed $\varepsilon>0$.\footnote{Apply~\cite[Theorem~C.16]{BNS19},
combined with~\cite[Theorem~1]{KS23},
and~\cite[Lemma~4.1 and Theorem~6.4]{GKMP25}, with
\cref{thm:dynamic-inverse} over $\mathbb F_p$ in place of the dynamic
inverse of~\cite{San04}, and with \cref{cor:dynamic-inverse-mask} in
place of~\cite[Theorem~6.2]{GKMP25}.}
\item \emph{Acyclic graphs.} Karczmarz, Mukherjee, and Sankowski reduce
topological order, path reporting, and reachability trees in fully
dynamic acyclic graphs to reachability queries against an adaptive
adversary~\cite[Section~3]{KMS22}, with worst-case times $n^{3/2+o(1)}$
and $n^{7/4+o(1)}$ with the bounds of~\cite{Uzn26,ABZ26}, by~\cite[Theorem~1.1]{KMS22}; the
topological order had been studied mostly
incrementally~\cite{BFGT16,BC18,BK20,CKLMP24}.\footnote{Use
\cref{thm:dynamic-inverse} over $\mathbb F_p$ with the reduction
of~\cite{San04}, see~\cite[Theorem~C.16]{BNS19}, in place
of~\cite[Theorem~3.1]{KMS22}; it changes an edge in
$T_{\mathrm u}=\tO(n^u)$ time and answers a reachability query in
$T_{\mathrm q}=\tO(n^q)$ time. The proofs of~\cite[Lemmas~3.3
and~3.5]{KMS22} make one edge update and $O(n)$ reachability queries
per update, and $O(n)$ queries per path query, in
$\tO(n^u+n^{1+q})=\tO(n^u)$ time, as $1+q\le u$. The proof
of~\cite[Lemma~3.8]{KMS22} keeps $n/\Delta$ such structures on graphs
with $3n$ vertices and spends
$O((n/\Delta)(T_{\mathrm u}+nT_{\mathrm q})+n\Delta)$ time per
operation, which is $\tO(n^{(2+u)/2})$ for
$\Delta=\lceil n^{u/2}\rceil$. The constructions and deterministic tie
choices are unchanged, so answers depend only on the current graph,
and the adaptive-adversary argument of~\cite[Lemmas~3.5
and~3.8]{KMS22} applies.}
\item \emph{Batch reachability.} Van den Brand and Saranurak gave the
first sensitive reachability oracle for batches of $f\ge\log n$
changes: after $O(n^\omega)$ preprocessing, it processes $f$ edge
insertions, edge deletions, and vertex deletions in $O(f^\omega)$ time
and then answers a reachability query in $O(f^2)$
time~\cite[Theorem~1.2]{vdBS19}; before, constant query time was known
only for at most two edge deletions~\cite[Section~1]{vdBS19}. For
$f=\lceil\sqrt n\rceil$, precomputing one factor of their inverse
correction gives $n^{25/16+o(1)}$ batch and $O(\sqrt n)$ query time
with the bounds of~\cite{Uzn26,ABZ26}, and queries faster than $\sqrt n$ needed the whole
correction, a product of an $n\times\sqrt n$ and a $\sqrt n\times n$
matrix, in $n^{2+o(1)}$ time; part~\ref{it:inverse-batch} is the first
to combine truly subquadratic batch time with queries polynomially
faster than $\sqrt n$.\footnote{Split every vertex
$v$ into $v_{\mathrm{in}}$ and $v_{\mathrm{out}}$ joined by an edge, so
that a vertex deletion becomes an edge deletion, as in~\cite{vdBS19},
and let $M=I-A\in\mathbb F_p^{n'\times n'}$, $n'=2n$, be the encoding
of~\cite[Theorem~C.16]{BNS19}: $A$ has an independent uniformly random
entry of $\mathbb F_p$ at every edge and zeros elsewhere, for a prime
$p\le n^{O(1)}$ large enough that, for every fixed graph on $n'$
vertices, with high probability $M$ is nonsingular and
$(M^{-1})_{st}\ne0$ exactly when $s\leadsto t$. Preprocess $X=M^{-1}$
in $n^{\omega+o(1)}$ time. A batch of $f\le\lceil\sqrt n\rceil$
changes gives $M'=M+UV^{\mathsf T}$ with $U,V\in\mathbb F_p^{n'\times f}$
that have one nonzero entry per column, inserted edges receiving fresh
random entries, so $M'$ is the encoding of the resulting graph.
Condition on $M$ and $M'$ being nonsingular, which holds with high
probability for the fixed batch; then $K=I_f+V^{\mathsf T}XU$ is
nonsingular, as $\det M'=\det M\det K$, and by the Woodbury identity
$(M')^{-1}=X-HJ$ with $H=XUK^{-1}$ and $J=V^{\mathsf T}X$. Form $XU$,
$J$, and $K$ in $O(nf)$ time, as $U$ and $V$ have $f$ nonzero entries
each, $K^{-1}$ in $f^{\omega+o(1)}\le n^{9/8+o(1)}$ time, as
$\omega\le9/4$ by~\eqref{eq:U}, and $H$ in
$\MM(n',f,f)\le n^{25/16+o(1)}$ time, as~\eqref{eq:U} with
$(x,y,z)=(1,1/2,1/2)$ gives $\omega(1,1/2,1/2)\le1+9/16$; then build
the data structure of \cref{def:interface} for $HJ$, with $N=n'$ and
$D=\lceil\sqrt n\rceil\le\lceil\sqrt N\rceil$ after padding $H$ and
$J$ with zeros, treating them as integer matrices with entries in
$[0,p)$ and reducing the returned entries modulo $p$, in
$\tO(n^{2-\beta})$ time, which absorbs $n^{25/16+o(1)}$ as
$\beta\le1/4$. A query reads $X_{st}$ and one entry of $HJ$ in
$\tO(n^{1/2-\beta})$ time, and is answered correctly whenever
$(M')^{-1}$ encodes the reachability of the resulting graph, which
holds with high probability.}

\item \emph{Electrical quantities.} The effective resistance $R_G$ is a
metric on the vertices, the resistance distance of~\cite{KR93}, and
electrical flows are a basic primitive of graph
algorithms~\cite[Section~1]{GHP18}; $C_s$ determines the current-flow
closeness centrality $(n-1)/C_s$ of~$s$~\cite[Definition~3]{BF05},
which equals information centrality~\cite[Theorem~1]{BF05}. For exact
values, the dynamic inverse was the only known
approach~\cite[Section~1]{GHP18}: with the bounds of~\cite{Uzn26,ABZ26}, it takes
$n^{3/2+o(1)}$ update and $O(n^{1/2})$ pair-query time, or
$n^{3/2+o(1)}$ time per update to maintain all
$C_s$~\cite{San04,BNS19}, and sub-$n^{3/2}$ updates with slower scalar
queries were known~\cite[Theorem~4.2]{BNS19}. Approximations within a
factor $1+\varepsilon$ are maintained in $\tO(\sqrt n/\varepsilon^2)$
worst-case time on $\sqrt n$-separable graphs~\cite[Theorem~1.1]{GHP18},
and on general graphs in $\tO(m^{3/4}\varepsilon^{-4})$ expected
amortized time for unweighted graphs~\cite[Theorem~1.3]{DGGP19} and
$n^{2/3+o(1)}\varepsilon^{-O(1)}$ amortized
time~\cite[Theorem~8.1]{CGHPS20}, against an oblivious adversary. Under
the OMv conjecture, no partially dynamic algorithm maintains
$R_G(s,t)$ for fixed $s,t$ with $O(n^{1-\delta})$ worst-case update and
$O(n^{2-\delta})$ query time~\cite[Theorem~1.4]{GHP18}, which is
consistent with part~\ref{it:inverse-electrical} as $u>1$.
\item \emph{Least squares.} Under row updates, recursive least
squares~\cite{Pla50} maintains $x$ in $O(d^2)$ time per row insertion
or deletion by the Woodbury identity~\cite[Section~1]{JPW23}, and
Jiang, Peng, and Weinstein showed this optimal even for
$0.01$-approximate solutions: under the OMv conjecture, every fully
dynamic algorithm needs $\Omega(d^{2-\gamma})$ amortized time per row
insertion or deletion, for every constant
$\gamma>0$~\cite[Theorem~4.1]{JPW23}. Part~\ref{it:inverse-regression}
is consistent with this, as its updates change single entries: a row
update changes $d$ entries of $A$ and one of $b$ and takes $O(dN^u)$
time, above $d^2$ as $N\ge d$ and $u>1$. With the dynamic inverse
of~\cite{San04,BNS19}, applied to an augmented system as in the
matrix-formula construction of~\cite[Theorem~3.1]{Brand21}, an entry
change took $N^{3/2+o(1)}$ time with the bounds of~\cite{Uzn26,ABZ26}. For $W=I$, the
$\ell_i$ are the ridge leverage scores of $AA^{\mathsf T}$ with
parameter $\lambda/m$~\cite[Definition~1]{AM15}, and their analogues
for $\lambda=0$ are the diagonal entries of the projection matrix
$W^{1/2}A(A^{\mathsf T}WA)^{-1}A^{\mathsf T}W^{1/2}$, which interior
point methods maintain under changes of $W$~\cite[Section~4.3]{Brand21}.
\item \emph{Linear programming.} The simplex method is observed to take
$O(n)$ pivots on practical instances, so the time per pivot matters;
implementations that update $M_{*,S}^{-1}$ after each basis exchange
take $O(n^2)$ time per pivot~\cite[Sections~1 and~4.2]{Brand21}. Van
den Brand reached $n^{3/2+o(1)}$ time per pivot with the bounds of~\cite{Uzn26,ABZ26}
with the dynamic inverse of~\cite{San04}, and $n^{5/2+o(1)}$ time for a
basic solution, matching Beling and Megiddo~\cite{BM98} with the simple
pivoting algorithm~\cite[Sections~1 and~4.2]{Brand21}.\footnote{Apply~\cite[Theorem~4.1
and Section~4.2]{Brand21} with \cref{thm:dynamic-inverse} in place
of~\cite[Theorem~3]{San04}. A basis exchange changes $O(1)$ entries of
the maintained matrix, which is nonsingular before and after the
exchange, so by \cref{lem:inverse-constant-update} it is a single update.}
\end{enumerate}

\subsection{Electrical Quantities and Least Squares}
\label{sec:dynamic-quantities}

We prove parts~\ref{it:inverse-electrical}
and~\ref{it:inverse-regression} of \cref{cor:inverse-applications} from
\cref{thm:dynamic-inverse}, \cref{cor:dynamic-inverse-mask}, and
\cref{lem:inverse-constant-update},
by writing the maintained quantities as entries of the inverse of a
matrix of which every update changes at most four entries. This is
the principle of van den Brand~\cite[Theorem~3.1]{Brand21}: every
formula built from sums, products, and inverses of matrices is a
submatrix of the inverse of a block matrix whose blocks are the inputs
and constant matrices, for all inputs on which the formula is defined,
so that maintaining the formula under entry updates of its inputs
reduces to maintaining one inverse under entry updates; for instance,
$Q^{-1}v$ is the upper right block of the inverse of
$\bigl(\begin{smallmatrix}Q&v\\0&-1\end{smallmatrix}\bigr)$~\cite[Section~3]{Brand21}.
We do not reprove this. \Cref{lem:dq-blocks} applies it to our two
formulas and writes the block matrices down explicitly, the grounded
Laplacian bordered by the all-ones vector for the electrical quantities
and the augmented system for regularized weighted least squares; the
explicit inverses give the quantities of the corollary as single
entries, including the resistance sums and the leverage scores, and the
hypotheses of the corollary make the matrices nonsingular.

Let $G$ be an undirected graph with vertex set $[n]$ and edge set $E$,
with a conductance $w_{ab}>0$ on every edge $ab\in E$. Write
$e_v\in\mathbb R^n$ for the $v$-th unit vector, $\mathbf1$ for an
all-ones vector, and $\chi_{ab}=e_a-e_b$. The \emph{Laplacian} of $G$
is $L_G=\sum_{ab\in E}w_{ab}\chi_{ab}\chi_{ab}^{\mathsf T}$, and the
\emph{grounded Laplacian}
$\bar L_G\in\mathbb R^{(n-1)\times(n-1)}$ is $L_G$ without its row and
column $n$. For $s,t\in[n]$, the \emph{potentials} of a unit current
from $s$ to $t$ are the solutions $\varphi\in\mathbb R^n$ of
$L_G\varphi=\chi_{st}$. If $G$ is connected, they exist and differ only
by multiples of $\mathbf1$, as shown in the proof of
\cref{lem:dq-blocks}; then the \emph{effective resistance} is
$R_G(s,t)=\varphi_s-\varphi_t$, and the \emph{current} on $ab\in E$
from $a$ to $b$ is $w_{ab}(\varphi_a-\varphi_b)$, for any potential
vector $\varphi$.

\begin{lemma}
\label{lem:dq-blocks}
\begin{enumerate}[label=\textup{(\alph*)},ref=\textup{(\alph*)}]
\item\label{it:dq-blocks-electrical} Let $G$ be a connected undirected
graph with vertex set $[n]$, $n\ge2$, and positive edge conductances.
Then $\bar L_G$ is nonsingular, and
\[
 M_G=\begin{pmatrix}\bar L_G&\mathbf1\\0&-1\end{pmatrix}\in\mathbb R^{n\times n},
 \qquad
 M_G^{-1}=\begin{pmatrix}\bar L_G^{-1}&\bar L_G^{-1}\mathbf1\\0&-1\end{pmatrix}.
\]
Let $K\in\mathbb R^{n\times n}$ be $\bar L_G^{-1}$ extended by a zero row
and column $n$. Then, for all $s,t\in[n]$ and $ab\in E$,
$R_G(s,t)=K_{ss}+K_{tt}-2K_{st}$, the current on $ab$ from $a$ to $b$
under a unit current from $s$ to $t$ is
$w_{ab}(K_{as}-K_{at}-K_{bs}+K_{bt})$, and
$C_s=\sum_{t\in[n]}R_G(s,t)=nK_{ss}+\operatorname{tr}K-2(K\mathbf1)_s$.
\item\label{it:dq-blocks-regression} Let $A\in\mathbb R^{m\times d}$,
$b\in\mathbb R^m$, $W\in\mathbb R^{m\times m}$ be diagonal with
positive diagonal, $\lambda>0$, $N=m+d$,
$H=A^{\mathsf T}WA+\lambda I$, and $\ell_i=W_{ii}(AH^{-1}A^{\mathsf T})_{ii}$
for $i\in[m]$. Then $H$ is positive definite,
$x=H^{-1}A^{\mathsf T}Wb$ is the unique minimizer of
$\|W^{1/2}(Ay-b)\|_2^2+\lambda\|y\|_2^2$ over $y\in\mathbb R^d$, and,
with block rows and columns indexed by $[m]$, $\{m+1,\ldots,N\}$, and
$\{N+1\}$,
\[
 S=\begin{pmatrix}W^{-1}&A&b\\A^{\mathsf T}&-\lambda I&0\\0&0&-1\end{pmatrix},
 \qquad
 S^{-1}=\begin{pmatrix}W-WAH^{-1}A^{\mathsf T}W&WAH^{-1}&W(b-Ax)\\
 H^{-1}A^{\mathsf T}W&-H^{-1}&x\\0&0&-1\end{pmatrix}.
\]
In particular, for $i\in[m]$ and $j\in[d]$,
$x_j=(S^{-1})_{m+j,N+1}$, $(b-Ax)_i=(S^{-1})_{i,N+1}/W_{ii}$, and
$\ell_i=1-(S^{-1})_{ii}/W_{ii}$.
\end{enumerate}
\end{lemma}

\begin{proof}
\ref{it:dq-blocks-electrical} For $z\in\mathbb R^n$,
$z^{\mathsf T}L_Gz=\sum_{ab\in E}w_{ab}(z_a-z_b)^2\ge0$, with equality
exactly when $z$ is constant, as $G$ is connected. So the symmetric
positive semidefinite matrix $L_G$ has kernel spanned by $\mathbf1$,
and $\bar L_G$, which satisfies $y^{\mathsf T}\bar L_Gy=z^{\mathsf T}L_Gz$
for $z=(y,0)$, is positive definite and hence nonsingular. Block
multiplication gives $M_GM_G^{-1}=I$. For $s,t\in[n]$, let
$\varphi=K\chi_{st}$. Then $\varphi_n=0$, so the first $n-1$
coordinates of $L_G\varphi$ are
$\bar L_G\bar L_G^{-1}(\chi_{st})_{[n-1]}=(\chi_{st})_{[n-1]}$, and as
$\mathbf1^{\mathsf T}L_G=0$ and $\mathbf1^{\mathsf T}\chi_{st}=0$, the
last coordinates agree as well. So $\varphi$ is a potential vector, and
$R_G(s,t)=\chi_{st}^{\mathsf T}K\chi_{st}$ and
$w_{ab}(\varphi_a-\varphi_b)=w_{ab}\chi_{ab}^{\mathsf T}K\chi_{st}$,
which are the claimed expressions, as $K$ is symmetric. Summing
$R_G(s,t)$ over $t\in[n]$ gives $C_s$, as $\sum_tK_{tt}=\operatorname{tr}K$
and $\sum_tK_{st}=(K\mathbf1)_s$.

\ref{it:dq-blocks-regression} For $y\ne0$,
$y^{\mathsf T}Hy=\|W^{1/2}Ay\|_2^2+\lambda\|y\|_2^2>0$. As $Hx=A^{\mathsf T}Wb$,
the objective equals
$(y-x)^{\mathsf T}H(y-x)+b^{\mathsf T}Wb-x^{\mathsf T}Hx$, which is
uniquely minimized at $y=x$. Block multiplication, using
$A^{\mathsf T}WA+\lambda I=H$ and $Hx=A^{\mathsf T}Wb$, shows that $S$
times the claimed inverse is the identity. As $W$ is diagonal,
$(WAH^{-1}A^{\mathsf T}W)_{ii}=W_{ii}\ell_i$, which gives the last
claims.
\end{proof}

\begin{proof}[Proof of \cref{cor:inverse-applications}\ref{it:inverse-electrical} and~\ref{it:inverse-regression}]
We start with \ref{it:inverse-electrical}. If $n=1$, then every $R_G(s,t)$ and $C_s$
is zero; so let $n\ge2$ and $V=[n]$, and let $K$ be as in
\cref{lem:dq-blocks}\ref{it:dq-blocks-electrical}. Then
$K_{yz}=(M_G^{-1})_{yz}$ and $(K\mathbf1)_y=(M_G^{-1})_{yn}$ for
$y,z\in[n-1]$, $K_{yz}=0$ if $n\in\{y,z\}$, and $(K\mathbf1)_n=0$. We store
the conductances and maintain $M_G$ in the data structure of
\cref{cor:dynamic-inverse-mask} with the mask
$\mathcal W_G=\{(s,s),(s,n):s\in[n-1]\}$. Writing $w_{ab}=0$ for
$ab\notin E$, an update adds some $\gamma$ to one $w_{ab}$, hence
$\gamma\chi_{ab}\chi_{ab}^{\mathsf T}$ to $L_G$, so it changes only the
at most four entries of $M_G$ in $\{a,b\}^2\cap[n-1]^2$; as $G$ stays
connected, $M_G$ is nonsingular before and after it by
\cref{lem:dq-blocks}\ref{it:dq-blocks-electrical}. After the
initialization and every update, we compute $\operatorname{tr}K$ and all
$C_s$ by \cref{lem:dq-blocks}\ref{it:dq-blocks-electrical} from the
entries on $\mathcal W_G$ in $O(n)$ time. A query for $R_G(s,t)$ or for
the current on $ab\in E$ evaluates its formula in
\cref{lem:dq-blocks}\ref{it:dq-blocks-electrical} from $w_{ab}$, the
entries on $\mathcal W_G$, and at most four entries $K_{yz}$ with
$y\ne z$ in $[n-1]$, each read by one query.

We proceed to prove \ref{it:inverse-regression}. We store $b$ and $W$ and maintain $S$ in
the data structure of \cref{cor:dynamic-inverse-mask} with the mask $\mathcal W_S=\{(i,i):i\in[m]\}\cup\{(k,N+1):k\in[N]\}$. By
\cref{lem:dq-blocks}\ref{it:dq-blocks-regression}, $S$ is nonsingular
for all inputs, and changing $A_{ij}$, $b_i$, or $W_{ii}$ changes only
the entries $(i,m+j)$ and $(m+j,i)$, the entry $(i,N+1)$, or the entry
$(i,i)$ of $S$, respectively. After the initialization and every
update, we compute $x$, $b-Ax$, $Ax=b-(b-Ax)$, and $\ell$ by
\cref{lem:dq-blocks}\ref{it:dq-blocks-regression} from the entries on
$\mathcal W_S$ in $O(N)$ time.

We keep $C_s$, $x$, $Ax$, $b-Ax$, and $\ell$ in arrays. Building $M_G$
and $S$ takes $O(n^2)$ and $O(N^2)$ time, $S$ has dimension
$N+1\le2N$, $|\mathcal W_G|<2n$, $|\mathcal W_S|\le2N$, and $u>1$,
with $u$ and $q$ as in \cref{sec:inverse-applications}. So, by
\cref{cor:dynamic-inverse-mask,lem:inverse-constant-update} over
$\mathbb R$, the initialization takes $n^{\omega+o(1)}$ and
$N^{\omega+o(1)}$ time, an update $O(n^u)$ and $O(N^u)$ time, and a
query $O(n^q)$ time.
\end{proof}

\section{Proofs for Multiple Source Distances}
\label{sec:mssp}

This section proves \cref{thm:mssp-sqrt}: in an undirected unweighted graph with $m\le n^{3/2}$ edges, the distances from $|S|\le\lceil\sqrt n\rceil$ sources are always computed correctly, in truly subquadratic time with high probability.
We first recall the algorithm of Saha, Xu, and Ye~\cite{SXY26} and explain why it does not directly benefit from \cref{def:interface}.

\subparagraph*{Comparison with \cite{SXY26}.}
In~\cite[Theorem~1.2]{SXY26}, Saha, Xu, and Ye show that the distances
from a set $S$ of sources can be computed in $n^{o(1)}\MM(|S|,n,n)$
time. Their algorithm has two ingredients.
\begin{itemize}
\item A \emph{decomposition}~\cite[Definition~4.1]{SXY26}: a partition
of $V$ into \emph{cells} $C_1,\ldots,C_t$ of \emph{weak diameter} at
most $d$, that is, $\max_{u,v\in C_i}d_G(u,v)\le d$ for all $i$, whose
(closed) neighborhoods have total size $\sum_i|N[C_i]|\le\phi n$, where
$d,\phi=n^{o(1)}$.
\item A \emph{schedule} that runs the breadth-first searches from all
sources at once and batches them. When the search from a source reaches
vertices of a cell $C_i$, it cannot go on before the edges incident to
these vertices are scanned. Instead of scanning them for every source
separately, the schedule lets the searches wait at $C_i$ until about
$a=|S||N[C_i]|/n$ of them are waiting, and then advances them by one
product of an $a\times|C_i|$ matrix, which records the vertices of
$C_i$ that each of these searches has reached, with the
$|C_i|\times|N[C_i]|$ block of the adjacency matrix. As the cells have
weak diameter at most $d$, the distances from a source to the vertices
of a cell lie in a window of $d+1$ consecutive values, so a search
waits at every cell only $O(d)$ times.
\end{itemize}

Could one simply run their algorithm with the products of
\cref{def:interface}? In our regime, $m\le n^{3/2}$ and
$|S|\le\lceil\sqrt n\rceil$, the dense bound $\MM(|S|,n,n)\ge n^2$ hides
three quadratic costs that then come to the surface.
\begin{enumerate}[label=\textup{(\roman*)},ref=(\roman*)]
\item Their decomposition is computed in $n^{2+o(1)}$
time~\cite[Theorems~1.4 and~4.2]{SXY26}, and it bounds only the weak
diameter of a cell.
\item The cells whose neighborhoods have fewer than about $n/|S|$
vertices receive one source at a time. The schedule expands such cells
by scanning their edges for every source separately, which takes $|S|$
times the number of edges incident to these cells, so up to $|S|m\approx n^2$
time~\cite[Theorem~5.1]{SXY26}; \cref{def:interface} does not help
here, as a product with one source is a set of inner products.
\item The products of the other cells, of an $a\times|C_i|$ by a
$|C_i|\times|N[C_i]|$ matrix, are thin and sparse, but the transposed product of \cref{def:interface}\ref{it:interface-transposed} applies to
a dense $D\times n$ by a sparse $n\times n$ matrix with
$D\le\lceil\sqrt n\rceil$, so they have to be cut into pieces of this
shape, and the pieces must be large for the saving to show.
\end{enumerate}
We prove \cref{thm:mssp-sqrt} along the lines of~\cite{SXY26} with the
following changes, which address these three points in turn.
\begin{enumerate}[label=\textup{(\roman*)},ref=(\roman*)]
\item We decompose $G$ by the exponential-shift clustering
of~\cite{MPX13,MPVX15} (\cref{def:ldsnd,thm:fast-decomposition}). For
every $2\le R\le n$, it has the properties of~\cite[Definition~4.1]{SXY26}
with $d=O(R\log n)$ and $\phi=1+O(1/R)$, so for $R=2$ it removes the
$n^{o(1)}$ factors from both, and it is computed in near-linear time.
It has one more property, which the next step needs: every cell has
\emph{strong diameter} at most $d$, that is,
$\diam(G[C_i])=\max_{u,v\in C_i}d_{G[C_i]}(u,v)\le d$.
\item We remove the cells with small neighborhoods from the schedule
(\cref{def:compression}): we compute the distances inside such a cell
by Seidel's algorithm~\cite{Sei95} on $G[C_i]$ alone, and replace the
cell by its boundary vertices and the sources in it, joined pairwise by
edges weighted by their distances in $G[C_i]$. The resulting graph has
two kinds of edges: those at the large cells, of weight one, and those
among the boundary vertices and sources, about $n/R+|S|$ vertices, of
weights up to $d$. Our batching schedule (\cref{lem:weighted-batching})
relaxes the former by thin sparse products and the latter by dense
min-plus products of small dimension, and gives each set of edges that
it relaxes at once its own share of the sources, so that the two kinds of products are charged
differently. As the cost of a min-plus product grows with the range of
its entries (\cref{prop:MP}), the edges among boundary vertices and
sources are split into classes of similar weight, and each class is
decomposed once more (\cref{def:triples}). At the end, the distances to
the removed vertices are recovered by min-plus products whose entries
lie in windows of length at most $d$~\cite{AGM97}.
\item We tile the products of the large cells into products of the
shape of \cref{rem:transposed} (\cref{lem:wide-tiling}); the share of
sources that a large cell receives makes the tiles large enough to
gain.
\end{enumerate}

\subparagraph*{Some Further Preliminaries.}
For a graph $G=(V,E)$ and $C\subseteq V$, $\vol(C)=\sum_{u\in C}\deg(u)$
is the volume of $C$; a subscript names the graph, as in $\vol_H(C)$, and
$\vol(\cdot)$ without a subscript refers to $G$. For a partition
$\mathcal C$ of $V$ into \emph{cells}, the \emph{boundary}
$\partial\mathcal C=\bigcup_{C\in\mathcal C}\{u\in C:N[u]\not\subseteq C\}$
is the set of vertices that have a neighbor in a different cell. For integers $a,b,c,w\ge1$ and $m\ge0$, let
$\MinPlus(a,b,c\mid m,w)$ be the time needed to compute the min-plus
product $A\otimes B$ of $A\in(\mathbb Z\cup\{\infty\})^{a\times b}$ and
$B\in(\{w,\ldots,2w-1\}\cup\{\infty\})^{b\times c}$ with at most $m$
finite entries in total, given in sparse representation, where the
finite entries in each row of $A$ lie in an interval of length less
than $w$; the product is written in dense representation. For $w=1$,
the finite entries of $B$ equal $1$ and those of each row $i$ of $A$
equal some $c_i$, so $(A\otimes B)_{ij}$ is $c_i+1$ if the Boolean
product of the supports of $A$ and $B$ is $1$ at $(i,j)$, and $\infty$
otherwise; thus $\MinPlus(a,b,c\mid m,1)$ is the time of a Boolean
product. We use the following consequence of fast matrix
multiplication.

\begin{proposition}[{\cite{AGM97}, see~\cite[Lemma~5.9]{SXY26}}]
\label{prop:MP}
Let $W\ge1$ be an integer that is polynomially bounded in $n$, and let
$A\in(\mathbb Z\cup\{\infty\})^{a\times b}$ and
$B\in(\mathbb Z\cup\{\infty\})^{b\times c}$ be such that the finite
entries of $B$, and those of each row of $A$, lie in an interval of
length $W$. Then $A\otimes B$ can be computed deterministically in
$\tO(W\MM(a,b,c))$ time. In particular,
$\MinPlus(a,b,c\mid m,W)=\tO(W\MM(a,b,c))$.
\end{proposition}

This is~\cite{AGM97} after subtracting from every row of $A$, and from
$B$, its smallest finite entry, which moves all finite entries into
$\{0,\ldots,W\}$, and adding these shifts back to the product; rows of
$A$ without finite entries give rows of $\infty$. The products of the large cells of our
decomposition are thin and sparse, and the following lemma bounds them
by tiling them into products of the shape of \cref{rem:transposed}.

\begin{lemma}
\label{lem:wide-tiling}
Let $\beta$ be an admissible saving, and let $q\ge1$,
$1\le a\le\sqrt q$, $1\le k\le q$, and $\nu\ge0$ be integers. The
Boolean product $A\odot B$ of $A\in\{0,1\}^{a\times k}$ and
$B\in\{0,1\}^{k\times q}$ with $\nnz(B)\le ak+\nu$, given in sparse
representation, can be computed deterministically in
$\tO(q^2a^{-2\beta}+\nu a^{1-2\beta})$ time. In particular,
$\MinPlus(a,k,q\mid ak+\nu,1)=\tO(q^2a^{-2\beta}+\nu a^{1-2\beta})$.
\end{lemma}

\begin{proof}
Partition the rows and the columns of $B$ into intervals of at most
$a^2$ indices; this splits $B$ into at most
$\lceil k/a^2\rceil\lceil q/a^2\rceil\le4q^2/a^4$ \emph{blocks}, as
$k\le q$ and $a^2\le q$. Write every block with $z$ nonzero entries as
the sum of at most $1+z/a^3$ \emph{pieces}, matrices of the shape of
the block with disjoint supports of at most $a^3$ nonzero entries each;
there are at most $4q^2/a^4+(ak+\nu)/a^3$ pieces. For a piece with rows
$I$ and columns $J$, \cref{def:interface}\ref{it:interface-transposed} with $n=a^2$, $D=a$, and
$m\le a^3$ multiplies $A_{*,I}$ by the piece, both padded with
zeros to $a^2$ columns and rows, in
$\tO(a^{4-2\beta}+a^3a^{1-2\beta})=\tO(a^{4-2\beta})$ time. The columns
$J$ of $A\odot B$ are the entrywise OR of these products over
the pieces with columns $J$, and adding a product to this OR takes no
longer than computing it. The total is
$\tO((q^2a^{-4}+(ak+\nu)a^{-3})a^{4-2\beta})
=\tO(q^2a^{-2\beta}+(ak+\nu)a^{1-2\beta})$, and
$ak\cdot a^{1-2\beta}=ka^{2-2\beta}\le q^2a^{-2\beta}$, as $k\le q$ and
$a^2\le q$.
\end{proof}

\subparagraph*{Overview of the Proof.}
The rest of this section introduces the ingredients for \cref{thm:mssp-sqrt} in the order in
which they build on each other. We start with the decomposition.

\begin{restatable}[{strong-diameter variant of~\cite[Definition~4.1]{SXY26}}]{definition}{ldsnd}
\label{def:ldsnd}
Let $G=(V,E)$ be an undirected unweighted graph with $n$ vertices and let
$d,\phi\ge1$. A partition
$\mathcal C=\{C_1,\ldots,C_t\}$ of $V$ into nonempty sets, its
\emph{cells}, is a \emph{strong $(d,\phi)$-low diameter small
neighborhood decomposition}, or strong $(d,\phi)$-LDSND, of
$G$ if
\begin{enumerate}[label=\textup{(\roman*)},ref=(\roman*)]
\item \textup{(Low diameter)} $\diam(G[C_i])\le d$ for all $i$;
\item \textup{(Small neighborhoods)} $\sum_{i=1}^{t}|N[C_i]|\le\phi n$.
\end{enumerate}
\end{restatable}

The decomposition of~\cite[Definition~4.1]{SXY26} has the weak diameter
bound $\max_{u,v\in C_i}d_G(u,v)\le d$ in place of~(i). We compute
strong decompositions by the exponential-shift clustering of Miller,
Peng, and Xu~\cite{MPX13}, with the analysis of Miller, Peng, Vladu,
and Xu~\cite{MPVX15}; its parameter $R$ trades the diameter against the
overlap of the neighborhoods.

\begin{restatable}{theorem}{fastdecomposition}
\label{thm:fast-decomposition}
Let $G$ be an undirected unweighted graph with $n\ge2$ vertices and $m$ edges,
and let $2\le R\le n$. There is a randomized algorithm that always
returns a strong
$(2\lceil6R\ln n\rceil,1+56/R)$-LDSND $\mathcal C$ of $G$
and that runs in $O((m+nR)\log^2n)$ time with high probability.
\end{restatable}

The next theorem is the core of the proof. Its algorithm decomposes $G$
by \cref{thm:fast-decomposition} with $R=\lceil n^r\rceil$, so that the
cells have diameter $\tO(n^r)$ and there are $O(n^{1-r})$ boundary
vertices and sources, and it calls a cell \emph{small} if its closed
neighborhood has at most $Q$ vertices, for a threshold $Q$ to be chosen
later, and \emph{large} otherwise. The
terms $T_{\mathrm{small}}$, $T_{\mathrm{large}}$, and $T_\partial$ bound
the work for the small cells, for the large cells, and for the edges
among boundary vertices and sources.

\begin{restatable}{theorem}{msspfromdecomposition}
\label{thm:mssp-from-decomposition}
Let $\beta$ be an admissible saving, and fix
$0<r<1/2$ and $\delta>0$. Using the bounds~\eqref{eq:U} of~\cite{Uzn26}, there is a randomized algorithm that, given an
undirected unweighted graph $G=(V,E)$ with $n\ge2$ vertices and $m$ edges, a set
$S\subseteq V$ with $2\le|S|\le\lceil\sqrt n\rceil$, and a threshold
$Q\ge n^{1+\delta}/|S|$, always returns $d_G(s,v)$ for all
$(s,v)\in S\times V$ and runs with high probability in time
$n^{o(1)}(m+T_{\mathrm{small}}+T_{\mathrm{large}}+T_\partial)$, where
\[
 T_{\mathrm{small}}=n^{1+r}Q^{5/4},\qquad
 T_{\mathrm{large}}=n^{r}\bigl(n^2+m|S|\bigr)\Bigl(\frac{|S|Q}{n}\Bigr)^{-2\beta},\qquad
 T_\partial=n^{2-r+r^2/2}.
\]
\end{restatable}

With this theorem, \cref{thm:mssp-sqrt} reduces to a choice of
parameters.

\msspsqrt*

\begin{proof}
If $|S|>\lceil\sqrt n\rceil$, run breadth-first search from every
source. Otherwise add arbitrary vertices to $S$ until
$|S|=\lceil\sqrt n\rceil$, and apply \cref{thm:mssp-from-decomposition}
with $r=\eta$, $Q=n^\tau$, and $\delta=\tau-1/2$, where
$\eta=3\beta/10-\beta^2/2$ and $\tau=4/5-2\eta$, so that
$0<\eta<3\beta/10\le3/500$, as $\beta\le1/50$, and $Q\ge n^{1+\delta}/|S|$,
as $|S|\ge\sqrt n$. As $m\le n^{3/2}$ and $\sqrt n\le|S|\le2\sqrt n$, the
running time is $n^{o(1)}$ times
\[
 n^{3/2}+n^{1+\eta+5\tau/4}+3n^{2+\eta-2\beta(\tau-1/2)}+n^{2-\eta+\eta^2/2},
\]
and we have $1+\eta+5\tau/4=2-3\eta/2<2-3\beta/10$,
$2+\eta-2\beta(\tau-1/2)=2-3\beta/10+7\beta^2/10-2\beta^3$, and
$2-\eta+\eta^2/2<2-3\beta/10+\beta^2/2+9\beta^2/200$, so all exponents
are below $2-3\beta/10+\beta^2$ by a fixed positive margin, which
absorbs the $n^{o(1)}$ factors.
\end{proof}

\subsection{Proof of \texorpdfstring{\cref{thm:mssp-from-decomposition}}{the theorem on distances from a decomposition}}
\label{sec:proof-main}

The proof has three steps. First, we replace every small cell by its
boundary vertices and the sources in it, joined by weighted edges
(\cref{def:compression}). Then we cover the edges of the resulting graph
by sets of edges that will be relaxed together, each consisting of
edges of similar weight incident to a region of low diameter
(\cref{def:triples}). Finally, we run the searches from all sources in
this graph and relax each of these sets for many sources at once by
min-plus products (\cref{lem:weighted-batching}). The
proof of \cref{thm:mssp-from-decomposition} at the end of this
subsection puts the three steps together.

\begin{definition}
\label{def:compression}
Let $G=(V,E)$ be an undirected unweighted graph with $n\ge2$ vertices and $m$
edges, let $S\subseteq V$, let $\mathcal C=\{C_1,\ldots,C_t\}$ be a
partition of $V$ with $\diam(G[C_i])\le d$ for all $i\in[t]$, let
$\mathcal A\subseteq[t]$, and put $V'=\partial\mathcal C\cup S$. The
\emph{compression} of $\mathcal A$ is the weighted graph $H$ with
\begin{itemize}
\item $V(H)=V'\cup\bigcup_{i\in[t]\setminus\mathcal A}C_i$, that is,
every $C_i$ with $i\in\mathcal A$ is shrunk to $V'\cap C_i$ and
every other $C_i$ is kept;
\item $E(H)=\{e\in E:e\subseteq V(H)\}\cup\{\{u,v\}:i\in\mathcal A,\
u,v\in V'\cap C_i,\ d_{G[C_i]}(u,v)\ge2\}$, where the edges in the first
set have weight one and $\{u,v\}$ in the second set has weight
$d_{G[C_i]}(u,v)$.
\end{itemize}
\end{definition}

In the setting of \cref{def:compression}, $S\subseteq V'\subseteq V(H)$,
and the compression has the following properties that are all easy to
verify:
\begin{enumerate*}[label=\textup{(\roman*)},ref=(\roman*)]
\item\label[property]{it:comp-preserve} $d_H(u,v)=d_G(u,v)$ for all
$u,v\in V(H)$;
\item\label[property]{it:comp-size} $H$ has at most $n$ vertices,
weights in $[1,d]$, and at most
$m+\sum_{i\in\mathcal A}|C_i|^2$ edges;
\item\label[property]{it:comp-recover} for all $i\in\mathcal A$,
$v\in C_i$, and $x\in V(H)$,
$d_G(x,v)=\min_{u\in V'\cap C_i}\bigl(d_G(x,u)+d_{G[C_i]}(u,v)\bigr)$,
where the minimum over the empty set is $\infty$;
\item\label[property]{it:comp-time} given the distance matrices of the
graphs $G[C_i]$, $i\in\mathcal A$, the graph $H$ is constructed in
$O(m+n+\sum_{i\in\mathcal A}|C_i|^2)$ time.
\end{enumerate*}

For the second step, we now define these sets of edges, which we call
triples. The low diameter of the region bounds how often the search
from a source has to relax a triple, and the similar weights keep the
entries of its min-plus products in a short range, which is what
\cref{prop:MP} charges for.

\begin{definition}
\label{def:triples}
In the setting of \cref{def:compression}, let $H$ be the compression
of $\mathcal A$ and put $\mathcal B=[t]\setminus\mathcal A$. The set
of \emph{triples} $\{(H_j,T_j,w_j):j\in[J]\}$, where $J$ is their
number, consists of all triples for which one of the following holds:
\begin{itemize}
\item $(H_j,T_j,w_j)=(H_{\mathcal B},C_i,1)$ for some $i\in\mathcal B$,
where $H_{\mathcal B}$ is the unweighted graph on $V(H)$ formed by the
edges of $G$ with an endpoint in $\bigcup_{i\in\mathcal B}C_i$;
\item $(H_j,T_j,w_j)=(H_p,T,2^p)$ for some integer $p\ge0$ with
$2^p\le d$ and some $T\in\mathcal C_p$, where $H_p$ is the
unweighted graph on $V'$ formed by the edges of $H[V']$ with weights in
$[2^p,2^{p+1})$, and $\mathcal C_p$ is a strong
$(d_p,\phi_p)$-LDSND of $H_p$, for parameters
$d_p,\phi_p\ge1$ to be determined later.
\end{itemize}
Triples of the first kind are called \emph{large}, and triples of the
second kind are called \emph{boundary triples} of class $p$.
\end{definition}

The first entry $H_j$ of a triple only specifies which edges the triple
is responsible for, namely the edges of $H_j$ incident to $T_j$: a
vertex of $V'$ lies in one set $T_j$ for every class, and in one more
for $H_{\mathcal B}$ if it lies in a large cell, and the edges of these
graphs incident to the vertex differ in general.

\begin{figure}[htbp]
\centering
\begingroup
\definecolor{CompBlue}{HTML}{286A9F}
\definecolor{CompTeal}{HTML}{41877D}
\definecolor{CompOrange}{HTML}{B66A18}
\definecolor{CompPurple}{HTML}{8556A5}
\definecolor{CompRed}{HTML}{BD4147}
\tikzset{
  comp edge/.style={draw=black!55,line width=.65pt},
  comp vertex/.style={circle,draw=black!65,fill=white,
    inner sep=0pt,minimum size=4.6pt,line width=.6pt},
  comp boundary/.style={comp vertex,draw=CompOrange,
    minimum size=6pt,line width=1.1pt},
  comp source/.style={diamond,draw=CompRed,fill=CompRed,
    inner sep=0pt,minimum size=6.5pt},
  comp small/.style={draw=CompTeal!65,fill=CompTeal!6,
    rounded corners=7pt,line width=.65pt},
  comp large/.style={draw=CompBlue!65,fill=CompBlue!6,
    rounded corners=7pt,line width=.65pt},
  comp shortcut/.style={draw=CompPurple,line width=1.15pt,dashed},
  comp label/.style={font=\scriptsize,inner sep=1.3pt},
  comp weight/.style={font=\scriptsize,fill=white,
    text=CompPurple,inner sep=1.1pt},
  comp title/.style={font=\small\bfseries,anchor=base},
  comp note/.style={font=\scriptsize,align=center}
}
\newcommand{\compcoordinates}{%
  \coordinate (p) at (.45,2.85);
  \coordinate (x) at (.45,3.60);
  \coordinate (s) at (1.55,3.60);
  \coordinate (q) at (1.55,2.85);
  \coordinate (r) at (3.05,2.85);
  \coordinate (y) at (3.05,3.60);
  \coordinate (z) at (4.15,3.60);
  \coordinate (t) at (4.15,2.85);
  \coordinate (u) at (.45,1.80);
  \coordinate (v) at (1.55,1.45);
  \coordinate (h) at (2.40,.85);
  \coordinate (w) at (3.05,1.45);
  \coordinate (ell) at (4.15,1.80);
}
\newcommand{\compcellbackgrounds}[1]{%
  \draw[comp small,#1] (.10,2.43) rectangle (2.10,4.12);
  \draw[comp small,#1] (2.70,2.43) rectangle (4.70,4.12);
  \draw[comp large] (.10,.43) rectangle (4.70,2.15);
}
\newcommand{\complargeedges}[1]{%
  \foreach \a/\b in {p/u,q/v,r/w,t/ell,u/v,v/h,h/w,w/ell,v/w}
    \draw[#1] (\a)--(\b);
}
\newcommand{\compshortcuts}{%
  \draw[comp shortcut] (p)--node[comp weight,above left] {$2$} (s);
  \draw[comp shortcut] (p) to[bend right=24]
    node[comp weight,below] {$3$} (q);
  \draw[comp shortcut] (r)--node[comp weight,above] {$3$} (t);
}
\newcommand{\compkeptvertices}{%
  \foreach \a in {p,q,r,t,u,v,w}
    \node[comp boundary,label={[comp label]below left:$\a$}] at (\a) {};
  \node[comp boundary,label={[comp label]below right:$\ell$}] at (ell) {};
  \node[comp vertex,label={[comp label]below:$h$}] at (h) {};
  \node[comp source,label={[comp label]right:$s$}] at (s) {};
}
\begin{tikzpicture}[x=1cm,y=1cm]
  \path[use as bounding box] (0,.30) rectangle (15.5,4.75);
  \begin{scope}
    \compcoordinates
    \node[comp title] at (2.40,4.48) {(a) Graph and partition};
    \compcellbackgrounds{}
    \node[comp note,text=CompTeal] at (1.10,3.94) {$C_1$};
    \node[comp note,text=CompTeal] at (3.70,3.94) {$C_2$};
    \node[comp note,text=CompBlue] at (2.40,1.96) {$C_3$};
    \complargeedges{comp edge}
    \draw[comp edge] (p)--(x)--(s)--(q);
    \draw[comp edge] (r)--(y)--(z)--(t);
    \draw[comp edge] (q) to[bend left=30] (r);
    \compkeptvertices
    \foreach \a in {x,y,z}
      \node[comp vertex,fill=black!18,
        label={[comp label]above left:$\a$}] at (\a) {};
  \end{scope}
  \begin{scope}[xshift=5.35cm]
    \compcoordinates
    \node[comp title] at (2.40,4.48) {(b) Compression $H$};
    \compcellbackgrounds{dashed}
    \node[comp note,text=CompTeal] at (1.10,3.94) {$C_1\cap V'$};
    \node[comp note,text=CompTeal] at (3.70,3.94) {$C_2\cap V'$};
    \node[comp note,text=CompBlue] at (2.40,1.96) {$C_3$};
    \complargeedges{comp edge}
    \draw[comp edge] (s)--(q);
    \draw[comp edge] (q) to[bend left=30] (r);
    \compshortcuts
    \compkeptvertices
  \end{scope}
  \begin{scope}[xshift=10.70cm]
    \compcoordinates
    \node[comp title] at (2.40,4.48) {(c) Triples};
    \draw[comp large] (.10,.43) rectangle (4.70,2.15);
    \draw[draw=CompPurple!65,fill=CompPurple!6,rounded corners=7pt]
      (.10,2.43) rectangle (2.10,4.12);
    \draw[draw=CompPurple!65,fill=CompPurple!6,rounded corners=7pt]
      (2.70,2.43) rectangle (4.70,3.35);
    \node[comp note,text=CompPurple] at (1.10,3.94) {$T_1$};
    \node[comp note,text=CompPurple] at (4.42,3.17) {$T_2$};
    \node[comp note,text=CompBlue] at (2.40,1.96) {$C_3$};
    \complargeedges{draw=CompBlue,line width=1.8pt}
    \foreach \a/\b in {p/u,q/v,r/w,t/ell,u/v,v/w,w/ell}
      \draw[draw=CompOrange,line width=.85pt,
        dash pattern=on 2.5pt off 2pt] (\a)--(\b);
    \draw[draw=CompOrange,line width=.95pt] (s)--(q);
    \draw[draw=CompOrange,line width=.95pt] (q) to[bend left=30] (r);
    \compshortcuts
    \compkeptvertices
  \end{scope}
\end{tikzpicture}
\endgroup
\caption{Compression and triples (\cref{def:compression,def:triples})
for $S=\{s\}$, $d=3$, and $Q=7$, so that $C_1$ and $C_2$ are small and
$C_3$ is large. Orange vertices form $\partial\mathcal C$, the red diamond is
the source, and $V'=\partial\mathcal C\cup\{s\}$. In (b), dashed edges
are shortcuts, labeled by their weights. In (c), $H_{\mathcal B}$ is
blue, $H_0$ orange (striped where the two share edges), and $H_1$
purple; with the components of each $H_p$ as its cells, the triples are
$(H_{\mathcal B},C_3,1)$, $(H_0,V',1)$, $(H_1,T_1,2)$, $(H_1,T_2,2)$,
and four singleton triples of $H_1$.}
\label{fig:mssp-compression}
\end{figure}
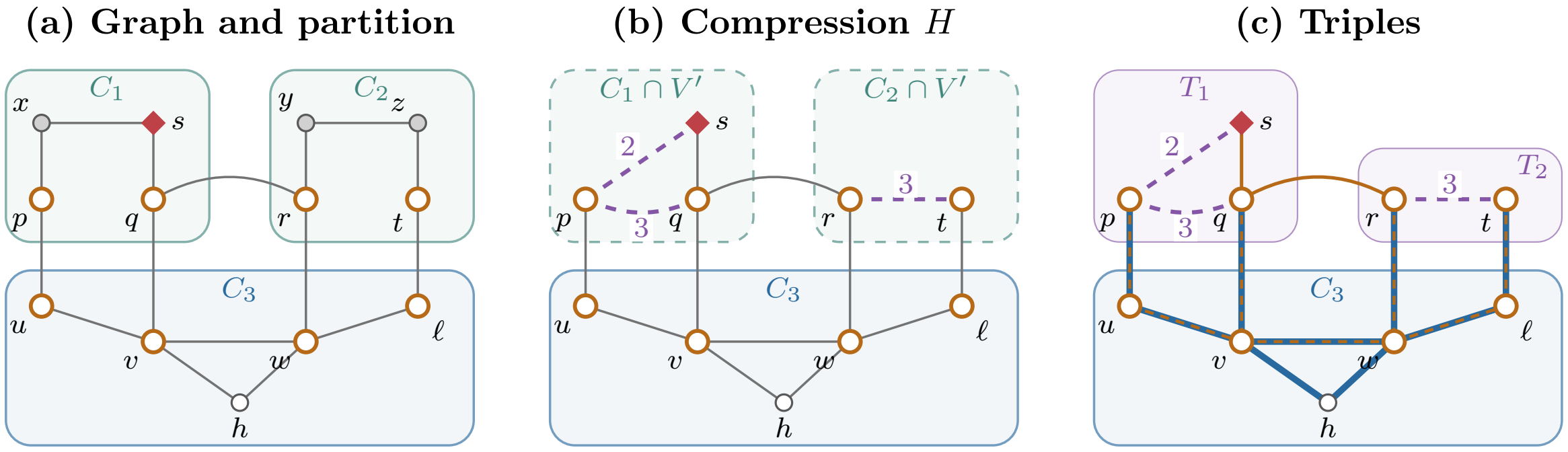

\Cref{fig:mssp-compression} illustrates the partition, its compression,
and the resulting large and boundary triples.
In the setting of \cref{def:triples}, the triples have the following
properties easy to verify:
\begin{enumerate*}[label=\textup{(\alph*)},ref=(\alph*)]
\item\label[property]{it:triples-large} every large triple $(H_{\mathcal B},C_i,1)$
has $H_{\mathcal B}[C_i]=G[C_i]$, so $\diam(H_{\mathcal B}[C_i])\le d$, and
$N_{H_{\mathcal B}}[C_i]=N[C_i]$ and $\vol_{H_{\mathcal B}}(C_i)=\vol(C_i)$;
\item\label[property]{it:triples-boundary} the boundary triples of class
$p$ have $\diam(H_p[T])\le d_p$ for all $T\in\mathcal C_p$,
$\sum_{T\in\mathcal C_p}|N_{H_p}[T]|\le\phi_p|V'|$, and
$\sum_{T\in\mathcal C_p}|T|=|V'|$;
\item\label[property]{it:triples-cover} for every $j\in[J]$, the edges of
$H_j$ are edges of $H$ with weights in $[w_j,2w_j)$ and $H_j[T_j]$ is
connected, and for all $u,v$ with $\{u,v\}\in E(H)$ there is $j\in[J]$
with $u\in T_j$ and $\{u,v\}\in E(H_j)$.
\end{enumerate*}

The third step is the following lemma, a weighted variant of the
batching schedule of~\cite{SXY26}. It runs the searches from all sources in parallel and
postpones the relaxation of the edges of a triple $j$ until enough
sources are ready for it, that is, until their searches have reached
$T_j$ and cannot go on before these edges are relaxed. How many sources
are enough is set by the \emph{share} $f_j>0$ of the triple: with
shares summing to at most $F$, the triple is relaxed only when more
than a fraction $f_j/(2F)$ of the active sources is ready for it, and
the ready sources are then processed in batches of at most
$a_j=\max\{1,\lfloor|S|f_j/F\rfloor\}$, one min-plus product per batch,
of the current distances from the sources of the batch to the vertices
of $T_j$ with the edges of $H_j$ incident to $T_j$. So the share of a triple sets the shape of its products and
how many there are: a larger share gives products with more rows and
fewer of them. In~\cite{SXY26}, the share of a cell is the size of its
neighborhood. We let the shares be arbitrary because our products come
in two shapes: those of the large cells are thin and sparse
(\cref{lem:wide-tiling}), and those of the boundary edges are dense and
of small dimension (\cref{prop:MP}).

\begin{lemma}
\label{lem:weighted-batching}
In the setting of \cref{def:triples}, assume $|S|\ge2$. There is a
deterministic algorithm that, given $H$, $S$, every
$(H_j,T_j,w_j)$, $j\in[J]$, as $T_j$ and
$N_{H_j}[T_j]$ with the edges of $H_j$ incident to $T_j$, and \emph{shares} $f\in\mathbb R_{>0}^J$ and
$F\ge\sum_jf_j$, computes $d_H(s,v)$ for all $(s,v)\in S\times V(H)$
and runs in time
$O(T_{\mathrm{prod}}+T_{\mathrm{book}})$, where:
\begin{itemize}
  \item $T_{\mathrm{prod}}=\log(|S|+1)\sum_{j\in[J]}
  (\diam(H_j[T_j])+1)\cdot F/f_j\cdot
  \MinPlus\bigl(a_j,|T_j|,|U_j|\bigm|a_j|T_j|+e_j,w_j\bigr)$,
  where $a_j=\max\{1,\lfloor|S|f_j/F\rfloor\}$, $U_j=N_{H_j}[T_j]$, and
  $e_j=\vol_{H_j}(T_j)$ for each $j\in[J]$.
  \item $T_{\mathrm{book}}=\bigl(|S|(|V(H)|+\sum_{j}|T_j|)
  +\sum_{j}(|U_j|+e_j)\bigr)\log(|V(H)|+J)$.
\end{itemize}
\end{lemma}

\begin{proof}
Write $n_H=|V(H)|$ and, for $j\in[J]$, $q_j=|U_j|$ and
$d_j=\diam(H_j[T_j])+1$. 
\proofparagraph{Algorithm}
For every $s\in S$, the algorithm sweeps over the distances from $s$
in increasing order, as Dijkstra's algorithm does, but postpones the
relaxation of edges so that it can batch it over $S$. For every
$s\in S$ it maintains:
\begin{itemize}
\item a \emph{label} $D_s(v)\in\mathbb Z\cup\{\infty\}$ for every
$v\in V(H)$, the length of the shortest walk from $s$ to $v$ found so
far;
\item a \emph{level} $\ell_s\in\mathbb Z$,
such that all vertices $v\in V(H)$
with $D_s(v)\le\ell_s$ are \emph{settled}, that is, $D_s(v)=d_H(s,v)$;
\item for every $j\in[J]$, a set $P_{s,j}\subseteq T_j$ of
\emph{pending tails}, the settled vertices $u\in T_j$ whose edges
$\{u,v\}\in E(H_j)$ have not yet been \emph{relaxed} for $s$, that is,
$D_s(v)$ has not yet been replaced by
$\min\{D_s(v),D_s(u)+\operatorname{wt}(u,v)\}$, and a \emph{window
level} $L_{s,j}$, a multiple of $w_j$ by which they must be relaxed.
\end{itemize}
We call $j\in[J]$ \emph{ready} for $s$ if $P_{s,j}\ne\varnothing$ and
$L_{s,j}=\ell_s$, that is, if $j$ has to be relaxed for $s$ before
the search from $s$ can continue. Let $A\subseteq S$ be the set of \emph{active} $s\in S$,
which have not yet settled every vertex reachable from $s$, and let
$R_j=\{s\in A:j\text{ is ready for }s\}$ for $j\in[J]$. 

The procedure
$\mathrm{Settle}(s,\ell)$ inserts every $v\in V(H)$ with $D_s(v)=\ell$
into $P_{s,j}$, and sets $L_{s,j}=w_j\lceil\ell/w_j\rceil$, for every
$j\in[J]$ with $v\in T_j$. Initially $A=S$, and for every $s\in S$,
$D_s(s)=0$, $D_s(v)=\infty$ for $v\ne s$, $\ell_s=0$,
$P_{s,j}=\varnothing$ for $j\in[J]$, and $\mathrm{Settle}(s,0)$ is run. 

While
$A\ne\varnothing$, do one of the following.
\begin{enumerate}[label=\arabic*.,ref=\arabic*]
\item\label[step]{it:step-level} If some $s\in A$ has no ready $j\in[J]$, let $\ell$ be the
minimum of
\[
 \{L_{s,j}:j\in[J],\ P_{s,j}\ne\varnothing\}\cup
 \{D_s(v):v\in V(H),\ \ell_s<D_s(v)<\infty\}.
\]
If this set is empty, remove $s$ from $A$. Otherwise set $\ell_s=\ell$ and run
$\mathrm{Settle}(s,\ell)$.
\item\label[step]{it:step-relax} Otherwise choose $j\in[J]$ with $|R_j|>|A|f_j/(2F)$ and
\emph{relax} it. Such $j$ exists: every $s\in A$ has a ready
$j\in[J]$, so $\sum_j|R_j|\ge|A|>|A|\sum_jf_j/(2F)$.

Partition $R_j$ into batches
$R_{j,1},\ldots,R_{j,g_j}$ with $|R_{j,k}|\le a_j$, where
$g_j=\lceil|R_j|/a_j\rceil$, and, for every $k\in[g_j]$, compute
the min-plus product $X_{j,k}\otimes W_j$ of
$X_{j,k}\in(\mathbb Z\cup\{\infty\})^{R_{j,k}\times T_j}$, padded to $a_j$ rows
with rows of $\infty$, and $W_j\in(\mathbb Z\cup\{\infty\})^{T_j\times U_j}$, where
\[
X_{j,k}[s,u]=\begin{cases}D_s(u)&\text{if }u\in P_{s,j},\\
\infty&\text{otherwise,}\end{cases}
\qquad
W_j[u,v]=\begin{cases}\operatorname{wt}(u,v)&\text{if }\{u,v\}\in E(H_j),\\
\infty&\text{otherwise;}\end{cases}
\]
then set
$D_s(v)=\min\{D_s(v),(X_{j,k}\otimes W_j)[s,v]\}$ for all $s\in R_{j,k}$ and
$v\in U_j$. Then empty $P_{s,j}$ for all $s\in R_j$.
\end{enumerate}
Finally, we output $D_s(v)$ for all $(s,v)\in S\times V(H)$. Note that levels never
decrease, labels never increase, and $P_{s,j}$ is emptied only when
$j$ is relaxed while it is ready for $s$.

\proofparagraph{Invariants}
Fix $s\in S$. We show that at the beginning of every iteration:
\begin{enumerate}[label=\textup{(I\arabic*)},ref=(I\arabic*)]
\item\label{it:inv-walk} every finite $D_s(v)$ is the length of a walk
from $s$ to $v$ in $H$; hence $D_s(v)\ge d_H(s,v)$;
\item\label{it:inv-exact} $D_s(v)=d_H(s,v)$ for every $v$ with
$d_H(s,v)\le\ell_s$, and every such $v\in T_j$ has been inserted into
$P_{s,j}$;
\item\label{it:inv-window} every $u\in P_{s,j}$ satisfies
$L_{s,j}-w_j<D_s(u)=d_H(s,u)\le\ell_s\le L_{s,j}$.
\end{enumerate}
All three hold initially. A relaxation preserves them: its candidates
$D_s(u)+\operatorname{wt}(u,v)$ are lengths of walks, labels only
decrease and never below $d_H(s,v)$, and $P_{s,j}$ is only emptied.
Moreover, when $j$ is ready for $s$, every $u\in P_{s,j}$ has
$\ell_s-w_j<D_s(u)\le\ell_s$ by~\ref{it:inv-window}, so every candidate
exceeds $\ell_s$ because $\operatorname{wt}(u,v)\ge w_j$.

Consider \cref{it:step-level} for $s$ with $\ell'=\ell_s$ and the minimum $\ell$,
where $\ell=\infty$ if the set is empty. Since no $j\in[J]$ is ready
for $s$, every value in the minimum exceeds $\ell'$ by~\ref{it:inv-window},
so $\ell>\ell'$. We claim that every $v$ with
finite $d_H(s,v)\in(\ell',\ell]$ has $d_H(s,v)=\ell$ and
$D_s(v)=\ell$. Let $v$ be such a vertex with $\rho=d_H(s,v)$ minimal, let $(u,v)$ be
the last edge of a shortest path from $s$ to $v$, and let $j\in[J]$
with $u\in T_j$ and $\{u,v\}\in E(H_j)$, which exists by
\cref{it:triples-cover}, so that $\operatorname{wt}(u,v)\ge w_j$. Then
$d_H(s,u)=\rho-\operatorname{wt}(u,v)\le\rho-w_j<\rho$, so $d_H(s,u)\le\ell'$
by the minimality of $\rho$, and $u$ was inserted into $P_{s,j}$
by~\ref{it:inv-exact}. If $u\in P_{s,j}$ now, then
$L_{s,j}=w_j\lceil d_H(s,u)/w_j\rceil\le d_H(s,u)+w_j-1\le\rho-1$
by~\ref{it:inv-window}, and $L_{s,j}$ is a value in the minimum, so
$\ell\le\rho-1<\ell$, a contradiction. Otherwise $P_{s,j}$ was emptied
after the insertion, by a relaxation of $j$ for $s$ with
$u\in P_{s,j}$, which set $D_s(v)\le D_s(u)+\operatorname{wt}(u,v)=\rho$
by~\ref{it:inv-window}; hence $D_s(v)=\rho$ by~\ref{it:inv-walk}. As
$D_s(v)$ is a finite label in $(\ell',\ell]$, the minimality of $\ell$
gives $\rho=\ell$. Thus every $v$ with finite $d_H(s,v)\in(\ell',\ell]$ has
$d_H(s,v)=\ell$, and the argument applies to each of them, which
proves the claim.

Hence, if $\ell=\infty$, then $s$ is removed from $A$ with every
reachable vertex at distance at most $\ell'$ and labeled exactly
by~\ref{it:inv-exact}, and every other vertex labeled $\infty$
by~\ref{it:inv-walk}. Otherwise $\mathrm{Settle}(s,\ell)$ inserts exactly the
vertices at distance $\ell$: a vertex with $D_s(v)=\ell$ has
$d_H(s,v)\le\ell$ by~\ref{it:inv-walk}, and $d_H(s,v)\le\ell'$ would
give $D_s(v)=d_H(s,v)<\ell$ by~\ref{it:inv-exact}. With the claim, this
proves~\ref{it:inv-exact} at level $\ell$. For~\ref{it:inv-window},
the new insertions have distance $\ell$ and window level
$w_j\lceil\ell/w_j\rceil\in[\ell,\ell+w_j)$, and if $P_{s,j}$ was
nonempty with window level $L$, then $L\ge\ell$ by the choice of
$\ell$ and $\ell>\ell'\ge d_H(s,u)>L-w_j$ for its elements $u$, so
$w_j\lceil\ell/w_j\rceil=L$. The invariants
are proved, and the output is correct provided the loop terminates
with $A=\varnothing$.

\proofparagraph{Progress and termination}
\Cref{it:step-level} removes $s$ from $A$ or raises $\ell_s$, to the window level of a
nonempty $P_{s,j}$ or to a label $D_s(v)=\ell$, in which case
$\mathrm{Settle}(s,\ell)$ inserts $v$; \cref{it:step-relax} empties a nonempty set
$P_{s,j}$. Since levels strictly increase and inserted vertices have
exact labels by~\ref{it:inv-exact}, a vertex is inserted at most once
per $s\in S$ into each $P_{s,j}$ with $v\in T_j$, and $P_{s,j}$ becomes
nonempty, and is emptied, at most once per insertion into it. Thus there are at most
$|S|(n_H+1)+2|S|\sum_j|T_j|$ iterations, and the loop terminates with
$A=\varnothing$.

\proofparagraph{Running time}
We bound the work of the algorithm in three parts.
\begin{enumerate}[label=\textup{(R\arabic*)},ref=(R\arabic*)]
\item\label{it:rt-cost} \emph{Cost of a product.} When $j$ is ready
for $s$, the finite entries of the row of $s$ in $X_{j,k}$ lie in
$[\ell_s-w_j+1,\ell_s]$ by~\ref{it:inv-window}, the finite entries of
$W_j$ lie in $[w_j,2w_j)$, and $X_{j,k}$ and $W_j$ have at most
$a_j|T_j|$ and $e_j$ finite entries, so each product costs
$\MinPlus(a_j,|T_j|,q_j\mid a_j|T_j|+e_j,w_j)$.
\item\label{it:rt-count} \emph{Number of products.} An $s\in S$ participates in a relaxation of $j\in[J]$ only while $j$
is ready for $s$, that is, at level $\ell_s=L_{s,j}$, and after the
relaxation $P_{s,j}$ is refilled only by a later $\mathrm{Settle}$ at
a higher level, with a higher window level. So the relaxations of $j$ in which $s$ participates
have distinct window levels, each equal to
$w_j\lceil d_H(s,u)/w_j\rceil$ for some $u\in T_j$
by~\ref{it:inv-window}; the finite distances $d_H(s,u)$, $u\in T_j$,
differ pairwise by at most $(2w_j-1)(d_j-1)$, since
$H_j[T_j]$ has diameter $d_j-1$ and its edges have
weights less than $2w_j$, so these values number at most
$\lceil(2w_j-1)(d_j-1)/w_j\rceil+1\le2d_j$,
and $s$ participates in at most $2d_j$ relaxations of $j$.
Partition the iterations into phases according to
$\lfloor\log_2|A|\rfloor$, which only decreases; in a phase with
$2^i\le|A|<2^{i+1}$ every relaxation of $j$ has
$|R_j|>|A|f_j/(2F)\ge2^if_j/(2F)$ participants, and the
participations number less than $2^{i+2}d_j$, so the phase contains
fewer than $8d_jF/f_j$ relaxations of $j$. With at most
$\lfloor\log_2|S|\rfloor+1$ phases, $j$ is relaxed
$O(d_j(F/f_j)\log(|S|+1))$ times. A relaxation with $|R_j|$
participants performs $g_j=\lceil|R_j|/a_j\rceil\le|R_j|/a_j+1$ products, and the participations sum to at most $2|S|d_j$;
as $a_j\ge |S|f_j/(2F)$, the products of $j$ number
$O(d_j(F/f_j)\log(|S|+1))+2|S|d_j/a_j=O(d_j(F/f_j)\log(|S|+1))$.
With~\ref{it:rt-cost}, the products cost $O(T_{\mathrm{prod}})$.
\item\label{it:rt-book} \emph{Bookkeeping.} The remaining work, namely
maintaining labels, levels, pending tails, and window levels, selecting
$s$ in \cref{it:step-level} and $j$ in \cref{it:step-relax}, and forming the operands $X_{j,k}$ and
$W_j$, can be implemented with heaps, counters, and precomputed lists
in $O(T_{\mathrm{book}})$ time; we postpone the details to
\cref{sec:bookkeeping}.
\end{enumerate}
This concludes the proof of the lemma.
\end{proof}

We now assemble the proof. The large triples receive their
neighborhood sizes as shares, and the boundary triples these sizes
times $R$, up to a constant factor, which makes up for the boundary
having only about $n/R$ vertices.

\msspfromdecomposition*

\begin{proof}
For $n$ below a constant depending on $r$, $\delta$, and $\beta$,
breadth-first search from every source takes $O(1)$ time; so let $n$ be
large. Put $R=\lceil n^r\rceil$, $d=2\lceil6R\ln n\rceil$,
$b=56n/R+|S|$, and $F=2Rb\log_2(2d)$. Then $2\le R\le n$,
$d=n^{r+o(1)}\le n-1$, $b\le58n^{1-r}$, as
$|S|\le2\sqrt n\le2n^{1-r}$, and $112n\le F=n^{1+o(1)}$; so
$Q\ge n^{1+\delta}/|S|\ge F/|S|$ and
$Q\ge n^{1/2+\delta}/2\ge|S|$.

\proofparagraph{Algorithm}
The algorithm runs the following steps.
\begin{enumerate}[label=\arabic*.,ref=\arabic*]
\item\label[step]{it:mssp-step-decompose} Compute a strong
$(d,1+56/R)$-LDSND $\mathcal C=\{C_1,\ldots,C_t\}$ of $G$ by the
algorithm of \cref{thm:fast-decomposition} with parameter $R$. Put
$\mathcal A=\{i\in[t]:|N[C_i]|\le Q\}$ and
$\mathcal B=[t]\setminus\mathcal A$, call $C_i$ \emph{small} if
$i\in\mathcal A$ and \emph{large} if $i\in\mathcal B$, and write
$k_i=|C_i|$, $q_i=|N[C_i]|$, and $\nu_i=\vol(C_i)$. Every
$v\in\partial\mathcal C$ lies in $N[C_i]$ for its own cell and for the
cell of a neighbor in a different cell, so
$|\partial\mathcal C|\le\sum_i|N[C_i]|-n\le56n/R$ by
\cref{def:ldsnd}(ii), and hence $|V'|\le b$ for
$V'=\partial\mathcal C\cup S$.
\item\label[step]{it:mssp-step-compress} Compute the distance matrix of $G[C_i]$ for
every small cell by Seidel's algorithm~\cite{Sei95}, and construct the
compression $H$ of $\mathcal A$ (\cref{def:compression}). By
\cref{it:comp-size}, its weights lie in $[1,d]$.
\item\label[step]{it:mssp-step-triples} Form the large and boundary
triples of \cref{def:triples}, where $\mathcal C_p$ is the strong
$(d_p,29)$-LDSND of $H_p$ with $d_p=2\lceil12\ln|V'|\rceil$ computed by
the algorithm of \cref{thm:fast-decomposition} with $R=2$, which
applies as $|V'|\ge|S|\ge2$. Put $c_1=29$, so that
$d_p\le c_1\log_2n$ and $\phi_p=c_1$.
\item\label[step]{it:mssp-step-shares} Give the large triple of $C_i$,
which we index by $i$, the share $f_i=q_i$, and every boundary triple
$j$ the share $f_j=Rq_j/c_1$, where $q_j=|N_{H_j}[T_j]|$; let
$a_j=\max\{1,\lfloor|S|f_j/F\rfloor\}$ be the batch size of
\cref{lem:weighted-batching}, and $e_j=\vol_{H_j}(T_j)$. By
\cref{it:triples-boundary}, the shares of each class sum to at most
$R\phi_p|V'|/c_1\le Rb$, and there are at most $\log_2(2d)$ classes;
the shares of the large triples sum to at most
$\sum_iq_i\le(1+56/R)n\le Rb$, as $Rb\ge56n$. So
$\sum_jf_j\le2Rb\log_2(2d)=F$, as $\log_2(2d)\ge1$.
\item\label[step]{it:mssp-step-H} Run the algorithm of
\cref{lem:weighted-batching} on $H$, $S$, the large and boundary
triples, the shares $f$, and $F$.
\item\label[step]{it:mssp-step-recover} For every small cell $C_i$,
compute
\[
 d_G(s,v)=\min_{u\in V'\cap C_i}\bigl(d_G(s,u)+d_{G[C_i]}(u,v)\bigr)
 \qquad\text{for all }s\in S\text{ and }v\in C_i
\]
by min-plus products of at most $k_i$ rows $s$ at a time with the
$(V'\cap C_i)\times C_i$ distance matrix of $G[C_i]$.
\end{enumerate}

\proofparagraph{Correctness}
By \cref{thm:fast-decomposition}, $\mathcal C$ is always a strong
$(d,1+56/R)$-LDSND of $G$, so \cref{def:compression,def:triples} apply.
By \cref{it:comp-preserve}, $d_H(s,v)=d_G(s,v)$ for all $s\in S$ and
$v\in V(H)$, so \cref{it:mssp-step-H} outputs $d_G(s,v)$ for all
$(s,v)\in S\times V(H)$; \cref{lem:weighted-batching} applies since
$|S|\ge2$ and $\sum_jf_j\le F$. Every remaining vertex lies in a small
cell $C_i$, and $V'\cap C_i\subseteq V(H)$, so
\cref{it:mssp-step-recover} computes its distances correctly by
\cref{it:comp-recover}.

\proofparagraph{Running time}
The small cells satisfy $1\le k_i\le q_i\le Q$, as $C_i\subseteq N[C_i]$,
and the large cells satisfy $k_i\le q_i\le n$ and $q_i>Q$; moreover
$\sum_ik_i=n$, $\sum_iq_i\le(1+56/R)n\le29n$ by \cref{def:ldsnd}(ii),
and $\sum_i\nu_i=2m$. As $\MM(k,k,k)\le k^{\omega+o(1)}$, $2\le\omega\le9/4$
by~\eqref{eq:U}, and $|S|,k_i\le Q$ for $i\in\mathcal A$,
\begin{equation}
\label{eq:mssp-small}
 \sum_{i\in\mathcal A}\Bigl\lceil\frac{|S|}{k_i}\Bigr\rceil\MM(k_i,k_i,k_i)
 \le n^{o(1)}\sum_{i\in\mathcal A}\bigl(|S|k_i^{\omega-1}+k_i^{\omega}\bigr)
 \le n^{o(1)}\bigl(|S|Q^{\omega-2}+Q^{\omega-1}\bigr)\sum_{i\in\mathcal A}k_i
 \le n^{1+o(1)}Q^{5/4},
\end{equation}
where the middle step uses $k_i^{\omega-1}\le Q^{\omega-2}k_i$ and
$k_i^{\omega}\le Q^{\omega-1}k_i$. As $d=n^{r+o(1)}$, $d$ times this
bound is $n^{o(1)}T_{\mathrm{small}}$, and so are $n$, $nR$, and
$n|S|\le2n^{3/2}$.
\begin{itemize}
\item \emph{\Cref{it:mssp-step-decompose}.} By
\cref{thm:fast-decomposition}, this takes $O((m+nR)\log^2n)$ time
with probability at least $1-n^{-c}$, for any fixed $c>0$.
\item \emph{\Cref{it:mssp-step-compress}.} Seidel's algorithm on
$G[C_i]$ multiplies $O(\log k_i)$ integer matrices with entries at most
$k_i$, in $\tO(\MM(k_i,k_i,k_i))$ time, and $H$ is constructed in
$O(m+n+\sum_{i\in\mathcal A}k_i^2)$ time by \cref{it:comp-time}; as
$k_i^2\le\MM(k_i,k_i,k_i)$, both are within
$n^{o(1)}(m+T_{\mathrm{small}})$ by~\eqref{eq:mssp-small}.
\item \emph{\Cref{it:mssp-step-triples}.} By \cref{lem:trial}, the algorithm of
\cref{thm:fast-decomposition} runs trials on $H_p$, each taking
$O((|E(H_p)|+|V'|)\log n)$ time with $|V'|\le n$, and each accepted
with probability at least $1/2$. For a fixed $c>0$, a class is thus
not accepted within its first $\lceil(c+1)\log_2n\rceil$ trials with
probability at most $n^{-c-1}$; as there are at most
$\log_2(2d)\le n$ classes, with probability at least
$1-n^{-c}$ all classes are, and then all triples are constructed in
$\tO(m+n+\sum_{i\in\mathcal A}k_i^2)$ time.
\item \emph{\Cref{it:mssp-step-H}.} By
\cref{it:triples-large,it:triples-boundary}, the large triple of $C_i$
has $N_{H_{\mathcal B}}[C_i]=N[C_i]$,
$\vol_{H_{\mathcal B}}(C_i)=\nu_i$, and
$\diam(H_{\mathcal B}[C_i])\le d$, and the boundary triples of each
class $p$ have $\diam(H_p[T])\le c_1\log_2n$,
$\sum_T|N_{H_p}[T]|\le c_1b$, and $\sum_T|T|\le b$. The term
$T_{\mathrm{book}}$ of \cref{lem:weighted-batching} is
$\tO(|S|n+m+\sum_{i\in\mathcal A}k_i^2)$, which is within
$n^{o(1)}(m+T_{\mathrm{small}})$. As
$\diam(H_{\mathcal B}[C_i])+1\le2d$, $f_i=q_i$, and $w_i=1$, the large
triple of $C_i$ contributes
$\tO(dF/q_i\cdot\MinPlus(a_i,k_i,q_i\mid a_ik_i+\nu_i,1))$. As
$q_i>Q\ge F/|S|$, the batch size $a_i=\lfloor|S|q_i/F\rfloor$ satisfies
$|S|Q/(2F)\le a_i\le|S|q_i/F\le\sqrt{q_i}$, where the last step uses
$|S|\le2\sqrt n$, $F\ge112n$, and $q_i\le n$. So \cref{lem:wide-tiling}
applies, and with $Fa_i/q_i\le|S|$ the contribution is
$\tO(d(Fq_i+|S|\nu_i)a_i^{-2\beta})
=\tO(d(Fq_i+|S|\nu_i)(|S|Q/F)^{-2\beta})$; summing over the large cells
gives $\tO(d(nF+m|S|)(|S|Q/F)^{-2\beta})=n^{o(1)}T_{\mathrm{large}}$. As $\diam(H_j[T_j])+1=O(\log n)$ and
$f_j=Rq_j/c_1$, a boundary triple $j$ has
$a_j\le\lceil|S|Rq_j/F\rceil$ and contributes
$\tO(F/(Rq_j)\cdot\MinPlus(a_j,|T_j|,q_j\mid a_j|T_j|+e_j,w_j))
=\tO(F/(Rq_j)\cdot w_j\MM(a_j,q_j,q_j))$ by \cref{prop:MP}, as
$w_j\le d<n$ and $|T_j|\le q_j$. Summing over the boundary triples of
a class, using $q_j\le b$, $\sum_jq_j\le c_1b$, and
$\MM(a_j,q_j,q_j)\le\MM(\lceil |S|Rq_j/F\rceil,q_j,q_j)$, and then
over the classes, using $\sum_p2^p\le2d$, gives
\[
 \tO\Bigl(\frac{dFb}{R}\max_{1\le q\le b}\frac{\MM(\lceil|S|Rq/F\rceil,q,q)}{q^2}\Bigr).
\]
Let $1\le q\le b$ be an integer and write $q=n^{x}$, so
$x\le1-r+o(1)$. The row count $\lceil|S|Rq/F\rceil$ is at most
$\max\{1,n^{y}\}$ with $y\le x+r-1/2+o(1)<x$, and \eqref{eq:U}
gives\footnote{By~\eqref{eq:U} with $x$, $x$, and $y$ in place of $x$, $y$, and $z$,
$\omega(x,x,y)\le2x$ if $y\le x/2$, and
$\omega(x,x,y)\le x+y+x^2/(4y)=2x+(y-x/2)^2/y$ if $y>x/2$.}
$\MM(\lceil|S|Rq/F\rceil,q,q)\le q^2n^{g+o(1)}$,\footnote{The
factor $n^{o(1)}$ here is uniform in $q$: for a fixed $\kappa>0$,
round $x$ and $y$ up to the next multiples of $\kappa$; the finitely
many resulting shapes have a common $n^{o(1)}$, $\MM$ is
nondecreasing in each dimension, and the exponent of the rounded
shape exceeds $\omega(y,x,x)$ by at most $3\kappa$, as
$\MM(n^{\kappa}a,n^{\kappa}b,n^{\kappa}c)\le\lceil n^{\kappa}\rceil^3\MM(a,b,c)$.
As $\kappa$ is arbitrary, the exponent is $g+o(1)$.} where $g$ is the
maximum of $(y-x/2)^2/y$ over $0\le x\le1-r$ and $x/2<y\le x+r-1/2$.
This function increases in $y$, and along $y=x+r-1/2$ it increases in
$x$ wherever $y>x/2$, so $g=r^2/2$, attained at $x=1-r$ and $y=1/2$. As
$dFb/R=n^{2-r+o(1)}$, the boundary triples take $n^{o(1)}T_\partial$
time.
\item \emph{\Cref{it:mssp-step-recover}.} For $u,u'\in V'\cap C_i$,
$|d_G(s,u)-d_G(s,u')|\le d_{G[C_i]}(u,u')\le\min\{d,k_i-1\}$, so the
finite entries of every row of the left factor, and the entries of the
right factor, lie in intervals of length $\min\{d,k_i-1\}$. Hence
\cref{prop:MP} with $W=d$, and the inner dimension padded to $k_i$,
computes each of the $\lceil|S|/k_i\rceil$ products of $C_i$ in
$\tO(d\,\MM(k_i,k_i,k_i))$ time, which sums to
$n^{o(1)}T_{\mathrm{small}}$ by~\eqref{eq:mssp-small}.
\end{itemize}
By a union bound, all these bounds hold together with probability at
least $1-2n^{-c}$.
This concludes the proof of the theorem.
\end{proof}

\subsection{Proof of \texorpdfstring{\cref{thm:fast-decomposition}}{the decomposition theorem}}
\label{sec:decomposition-proof}

We restate the definition of strong LDSNDs and the theorem.

\ldsnd*

\fastdecomposition*

The algorithm is the exponential-shift clustering of Miller, Peng, and
Xu~\cite{MPX13}, analyzed as in~\cite{MPVX15}, with integer shifts; we
include the
analysis because we need the bound on $\sum_{C\in\mathcal C}|N[C]|$
and the diameter bound for the induced subgraphs. Every vertex joins
the center $u$ that minimizes its distance to $u$ minus a random shift
$\delta_u$, and as the shifts are memoryless, for every vertex $v$ the
expected number of cells $C$ with $C\cap N[v]\ne\varnothing$ is
$1+O(1/R)$ (\cref{lem:one-trial}); trials that violate the bounds are rejected
(\cref{lem:trial}).

Throughout this subsection, $G$ is an undirected unweighted graph
with $n\ge2$ vertices and $m$ edges, $R$ is a power of two with
$2\le R\le2n$, $T=\lceil3R\ln n\rceil$, and $\lambda=56$. A
\emph{trial} is the following randomized procedure.
\begin{enumerate}
\item For every $u\in V$ independently, draw $\delta_u\in\{0,1,2,\ldots\}$
with $\Pr[\delta_u\ge t]=(1-1/R)^{t}$ for all integers $t\ge0$, that is,
the number of failures before the first success in a sequence of
independent coin flips with success probability $1/R$. Let
$\Delta=\max_{u\in V}\delta_u$.
\item Let $G_r$ be $G$ with an additional vertex $r$ joined to every
$u\in V$ by an edge of length $\Delta-\delta_u\ge0$, all edges of $G$
having length one; lengths zero are allowed here. Compute a
shortest-path tree of $G_r$ rooted at $r$. For $v\in V$, let $c(v)$ be
the vertex following $r$ on the tree path from $r$ to $v$, and let
$\mathcal C$ consist of the nonempty sets $C_u=\{v\in V:c(v)=u\}$, its
\emph{cells}; we call $u$ the \emph{center} of $C_u$, so that distinct
cells have distinct centers.
\item Accept $\mathcal C$ if $\Delta\le T$ and
$\sum_{C\in\mathcal C}|N[C]|\le n+\lambda n/R$.
\end{enumerate}
The algorithm runs trials until one is accepted and returns its
partition.

\begin{lemma}
\label{lem:one-trial}
Let $\mathcal C$ be the partition produced by a trial, and for $v\in V$
let $K_v$ be the number of $C \in \mathcal C$ such that $C \cap N[v] \neq \varnothing$.
\begin{enumerate}[label=\textup{(\alph*)},ref=\textup{(\alph*)}]
\item\label{it:trial-ball} If $v\in C_u$, then $u$ is a minimizer
of $d_G(u',v)-\delta_{u'}$ over $u'\in V$, and the tree path from $u$
to $v$ is a shortest $u$--$v$ path of $G$ that lies in $C_u$ and has
length $d_G(u,v)\le\delta_u$; in particular $u\in C_u$. Consequently, $\diam(G[C])\le2\Delta$
for every $C\in\mathcal C$.
\item\label{it:trial-count}
$\sum_{C\in\mathcal C}|N[C]|=\sum_{v\in V}K_v$, where $K_v\ge1$
for every $v$.
\item\label{it:trial-expect} $\mathbb E[K_v]\le(1-1/R)^{-3}\le1+14/R$
for every $v\in V$.
\end{enumerate}
\end{lemma}

\begin{proof}
We prove the three parts in turn.

\proofparagraph{Part~\ref*{it:trial-ball}}
Every $r$--$v$ path of $G_r$ consists of an edge $ru'$ followed by a
$u'$--$v$ walk of $G$, so its length is at least
$\Delta-\delta_{u'}+d_G(u',v)$, with equality if the walk is a
shortest path of $G$; here $\infty-\delta_{u'}=\infty$. Hence
$d_{G_r}(r,v)=\Delta+\min_{u'}(d_G(u',v)-\delta_{u'})$, which is
finite since $u'=v$ is a candidate. The tree path from $r$ to $v$ has
the form $r,u,\ldots,v$ with $u=c(v)$, and its length is
$\Delta-\delta_u$ plus the length of its $u$--$v$ part, which is at
least $d_G(u,v)$. As the tree path is a shortest path, $u$ attains
the minimum and the $u$--$v$ part is a shortest $u$--$v$ path of $G$.
Every vertex $w$ on this part, including $u$, has the tree path
$r,u,\ldots,w$, a prefix of the tree path to $v$, so $c(w)=u$ and
$w\in C_u$. Finally,
$d_G(u,v)-\delta_u\le d_G(v,v)-\delta_v\le0$. For $v,v'\in C_u$, the
tree paths from $u$ to $v$ and to $v'$ form a walk in $G[C_u]$ of
length at most $2\delta_u\le2\Delta$.

\proofparagraph{Part~\ref*{it:trial-count}}
We have $v\in N[C]$ exactly when $C\cap N[v]\ne\varnothing$. Counting the
pairs $(v,C)$ with $v\in N[C]$ in both ways gives the identity. Since
$v\in N[v]$, we have $K_v\ge1$ for every $v$.

\proofparagraph{Part~\ref*{it:trial-expect}}
Let $\theta=\ln(R/(R-1))$, and let $X_u$, $u\in V$, be independent
with $\Pr[X_u\ge s]=e^{-\theta s}$ for real $s\ge0$. As
$\Pr[\lfloor X_u\rfloor\ge t]=(1-1/R)^t$ for integers $t\ge0$, we may
assume that $\delta_u=\lfloor X_u\rfloor$. Fix $v$, let
$U=\{u\in V:d_G(u,v)<\infty\}$, and for $u\in U$ put
$Y_u=X_u-d_G(u,v)$, so that
$\delta_u-d_G(u,v)\le Y_u<\delta_u-d_G(u,v)+1$. Let $C_u\in\mathcal C$
and $w\in C_u\cap N[v]$; then $u\in U$ by part~\ref{it:trial-ball}, and for every
$u'\in U$, by $d_G(u,v)\le d_G(u,w)+1$, the minimality of $u=c(w)$
from part~\ref{it:trial-ball}, and $d_G(u',w)\le d_G(u',v)+1$,
\[
 Y_u\ge\delta_u-d_G(u,w)-1\ge\delta_{u'}-d_G(u',w)-1
 \ge\delta_{u'}-d_G(u',v)-2>Y_{u'}-3.
\]
As distinct cells have distinct centers, $K_v\le L$, where $L$ is the
number of $u\in U$ with $Y_u\ge\max_{u'\in U}Y_{u'}-3$. For $k\ge1$,
$L\ge k$ exactly when the $k$ largest of the independent variables
$Y_u$, $u\in U$, lie in an interval of length $3$, which by the proof
of~\cite[Lemma~2.2]{MPVX15}, whose rate parameter is our $\theta$ and
whose $\delta_u$, $d(u,c)$, and $2r$ are our $X_u$, $d_G(u,v)$, and
$3$, has probability at most
$(1-e^{-3\theta})^{k-1}$. Hence
$\mathbb E[K_v]\le\sum_{k\ge1}\Pr[L\ge k]\le e^{3\theta}=(1-1/R)^{-3}$.
Finally, $(1-1/R)^{-3}-1=(3R^2-3R+1)/(R-1)^3\le14/R$ for $R\ge2$,
because $14(R-1)^3-R(3R^2-3R+1)=11R^3-39R^2+41R-14$ vanishes at
$R=2$ and is increasing for $R\ge2$.
\end{proof}

By Markov's inequality, the bound in expectation of
\cref{lem:one-trial} is met by a constant fraction of the trials, and
the acceptance test turns it into a guarantee for the returned
partition.

\begin{lemma}
\label{lem:trial}
A trial takes $O((m+nR)\log n)$ time and is accepted with probability
at least $1/2$, and the partition of an accepted trial is a strong
$(2\lceil3R\ln n\rceil,1+56/R)$-LDSND of $G$.
\end{lemma}

\begin{proof}
Let $\mathcal C$ be the partition produced by a trial, and let
$X=\sum_{C\in\mathcal C}|N[C]|-n$.

For every $u$, $\Pr[\delta_u>T]=(1-1/R)^{T+1}\le e^{-(T+1)/R}\le n^{-3}$,
so a union bound gives $\Pr[\Delta>T]\le n^{-2}\le1/4$. By
\cref{lem:one-trial}\ref{it:trial-count} and~\ref{it:trial-expect},
\[
 \mathbb E[X]=\sum_{v\in V}\bigl(\mathbb E[K_v]-1\bigr)\le\frac{14n}{R}.
\]
As $X\ge0$, Markov's inequality gives $\Pr[X>\lambda n/R]\le1/4$.
Hence the trial is rejected with probability at most $1/2$.

By \cref{lem:one-trial}\ref{it:trial-ball} and the first acceptance
condition, every cell $C$ has $\diam(G[C])\le2\Delta\le2T$. The second
acceptance condition reads
$\sum_{C\in\mathcal C}|N[C]|\le(1+\lambda/R)\,n$. Thus
$\mathcal C$ is a strong $(2\lceil3R\ln n\rceil,1+56/R)$-LDSND.

\proofparagraph{Running time}
Each coin flip of step~1 draws $\log_2R\le\log_2n+1$ random bits,
which fit in $O(1)$ words, and succeeds if all of them are zero, in
$O(1)$ time. The sampling of $\delta_u$ is abandoned after $T+1$
failures, since then $\delta_u>T$ and the trial is rejected; this
changes neither which trials are accepted nor the partition of an
accepted trial. Hence step~1 takes $O(n(T+1))=O(nR\log n)$ time. Step~2 is one run of Dijkstra's algorithm on $G_r$, which has
$n+1$ vertices and $m+n$ edges with nonnegative integer lengths; with
a binary heap this takes $O((m+n)\log n)$ time, and the cells are
obtained by bucketing the vertices by $c(v)$. For
$\sum_{C\in\mathcal C}|N[C]|$, process the cells in turn: for each
$C$, scan $N[u]$ for all $u\in C$, mark and count the vertices not yet
marked, and then unmark them; every $N[u]$ is scanned twice, so this
takes $O(m+n)$ time. A trial therefore takes $O((m+nR)\log n)$ time.
\end{proof}

It remains to round $R$ to a power of two and to repeat trials until
one is accepted.

\begin{proof}[Proof of \cref{thm:fast-decomposition}]
Let $R'$ be the smallest power of two with $R'\ge R$, so that
$R\le R'<2R\le2n$, and run trials with the parameter $R'$ until one
is accepted. By \cref{lem:trial}, the output is always a strong
$(2\lceil3R'\ln n\rceil,1+56/R')$-LDSND, which is a strong
$(2\lceil6R\ln n\rceil,1+56/R)$-LDSND, as $R\le R'<2R$ and the
conditions of \cref{def:ldsnd} only weaken when the parameters grow. Trials are independent and
each is accepted with probability at least $1/2$, so for any fixed
$c>0$, after $\lceil c\log_2n\rceil$ trials one has been accepted with
probability at least $1-n^{-c}$, and the total time is then
$O((m+nR)\log^2n)$.
\end{proof}

\subsection{Bookkeeping in the Proof of \texorpdfstring{\cref{lem:weighted-batching}}{the batching lemma}}
\label{sec:bookkeeping}

Apart from its products, the algorithm in the proof of
\cref{lem:weighted-batching} consists of a search from every source,
ordered by a heap as in Dijkstra's algorithm, and the selections in
\cref{it:step-level,it:step-relax}. We implement it, with the notation used there, so that all
work besides the products takes $O(T_{\mathrm{book}})$ time.
\begin{itemize}
\item \emph{Labels and window levels.} Each $s\in S$ keeps a Fibonacci
heap over its finite labels greater than $\ell_s$, keyed by value, and
over the window levels of its nonempty sets $P_{s,j}$. A candidate of
a product is an insert or a decrease-key operation, in $O(1)$
amortized time, charged to the product, whose output is read in any
case.
\item \emph{\Cref{it:step-level} and $\mathrm{Settle}$.} The minimum in \cref{it:step-level} is
read off the heap of $s$, and $\mathrm{Settle}(s,\ell)$ extracts the
entries of key $\ell$: for a label $D_s(v)$, it inserts $v$ into
$P_{s,j}$ for all $j\in[J]$ with $v\in T_j$, read from a precomputed
list; for a window level $L_{s,j}$, $j$ becomes ready for $s$. A set
that becomes nonempty with window level above $\ell$ inserts its
window level into the heap, and one with window level $\ell$ is ready
at once. Each of the at most $n_H+\sum_j|T_j|$ extractions per
$s\in S$ costs $O(\log(n_H+J))$ time.
\item \emph{Selection.} For every $s\in S$, a counter of the
$j\in[J]$ ready for $s$, a list of the $s\in A$ with counter zero, and
a heap over $[J]$ keyed by $|R_j|/f_j$ select $s$ in \cref{it:step-level} and $j$ in
\cref{it:step-relax}; the $j$ of maximum key satisfies the threshold
$|R_j|/f_j>|A|/(2F)$ whenever some $j\in[J]$ does. The counters and
the heap change only when a set $P_{s,j}$ becomes ready or is emptied,
at most $2|S|\sum_j|T_j|$ times, at $O(\log J)$ cost each.
\item \emph{Operands.} Forming the sparse operands $X_{j,k}$ from the
sets $P_{s,j}$ costs at most the number of insertions, and reading the
input and forming the sparse matrices $W_j$ costs
$O(\sum_j(q_j+e_j))$.
\end{itemize}
Summing these bounds gives $O(T_{\mathrm{book}})$.

\section{Proofs for Multiple Source Reachability}
\label{sec:directed-reachability}

The algorithm of~\cite[Section~2]{KP26} and~\cite[Section~6]{SXY26}
reduces the problem to directed acyclic graphs and solves these by a
recursion along a topological order; with dense products, it takes
$n^{o(1)}\MM(|S|,n,n)$ time. Each of its products multiplies the
reachability bits of the sources on the left half of an interval by
the edges from the left to the right half, so the operands and the
products have few nonzero entries in total: $O(n|S|)$ per level of the recursion and $m$
over all levels. We restate the algorithm and bound its products by
\cref{thm:fully-sparse}, which is output-sensitive and rests on
\cref{def:interface}\ref{it:interface-transposed}.

\directedreachability*

\begin{proof}
As in these works, contracting strongly connected components~\cite{Tar72} reduces
the problem in $O(n+m+n|S|)$ time to a directed acyclic graph with at
most $n$ vertices and $m$ edges, so we assume that $G$ is acyclic.

\proofparagraph{Algorithm}
The algorithm runs the following steps.
\begin{enumerate}[label=\arabic*.,ref=\arabic*]
\item\label[step]{it:dr-step-order} Number $V$ in topological order
and add isolated vertices, so that $V=[N]$ for the power of two $N$
with $n\le N<2n$, and $u<v$ for every edge $(u,v)$. Let $A=A_G$, and let $\mathcal I$ be the set of dyadic
intervals $\{(r-1)2^p+1,\ldots,r2^p\}$ with $0\le p\le\log_2N$ and
$r\in[N/2^p]$; every $I\in\mathcal I$ with $|I|\ge2$ is the disjoint
union of its \emph{left half} $L$ and its \emph{right half} $R$ in
$\mathcal I$. Every edge $(u,v)$ has $u\in L$ and $v\in R$ for exactly
one $I\in\mathcal I$, the smallest interval containing $u$ and $v$.
Sort the edges by this interval, and for $I\in\mathcal I$ with
$|I|\ge2$ let $e_I=\nnz(A_{L,R})$ be the number of edges with interval
$I$.
\item\label[step]{it:dr-step-recurse} Initialize
$X\in\{0,1\}^{S\times[N]}$ in dense representation by $X_{sv}=1$
exactly when $s=v$, call $\mathrm{Solve}([N])$, and return $X$. Here
$\mathrm{Solve}(I)$ does nothing if $|I|=1$, and otherwise runs the
following steps for the halves $L$ and $R$ of $I$.
\begin{enumerate}[label=\textup{(\alph*)},ref=\theenumi(\alph*)]
\item Call $\mathrm{Solve}(L)$.
\item\label[step]{it:dr-step-product} Compute
$X_{S,L}\odot A_{L,R}$ by \cref{thm:fully-sparse},
and set $X_{sv}=1$ for every nonzero entry $(s,v)$ of the product.
\item Call $\mathrm{Solve}(R)$.
\end{enumerate}
\end{enumerate}

\proofparagraph{Correctness}
By induction on $|I|$, the following holds for all $s\in S$: if,
when $\mathrm{Solve}(I)$ is called, $X_{sv}=1$ exactly when
$s\leadsto v$ for $v<\min I$, and exactly when $s=v$ or $s\leadsto u$
for some $u<\min I$ with $(u,v)\in E$ for $v\in I$, then afterwards
$X_{sv}=1$ exactly when $s\leadsto v$ for $v\in I$.
Indeed, $\mathrm{Solve}(I)$ changes only the columns in $I$,
and \cref{it:dr-step-product} adds the paths with last edge from
$L$ to $R$. The precondition holds for $\mathrm{Solve}([N])$ and is
passed to both recursive calls: to $\mathrm{Solve}(L)$
unchanged, and to $\mathrm{Solve}(R)$ because, after
$\mathrm{Solve}(L)$ and \cref{it:dr-step-product}, $X_{sv}=1$ for
$v\in R$ exactly when $s=v$ or $s\leadsto u$ for some $u<\min R$ with
$(u,v)\in E$, as $u<\min R$ means $u<\min I$ or $u\in L$.

\proofparagraph{Running time}
Put $\lambda=4/3-\xi$, so that $\lambda>1$.
\begin{itemize}
\item \emph{\Cref{it:dr-step-order}.} The topological order costs
$O(n+m)$ time, the interval of an edge $(u,v)$ is the one of size
$2^p$ for the least $p$ with $\lceil u/2^p\rceil=\lceil v/2^p\rceil$,
found in $O(\log n)$ time, and sorting the edges into one bucket per
interval costs $O(n+m)$ time, so this step costs $O(n+m\log n)$ time.
\item \emph{\Cref{it:dr-step-recurse}.} Initializing and returning
$X$ costs $O(n|S|)$ time, and the calls with $|I|=1$ cost $O(n)$ time.
For $|I|\ge2$, the two operands and the product in
\cref{it:dr-step-product} have at most $|S||L|+e_I+|S||R|=|S||I|+e_I$
nonzero entries, so it costs $O((|S||I|+e_I)^\lambda)$ time, including
forming the operands and updating $X$. Summing over these $I$,
\[
 \sum_{I}(|S||I|+e_I)^\lambda
 =O\biggl(|S|^\lambda\sum_{p=1}^{\log_2N}\frac N{2^p}\,2^{p\lambda}
 +\sum_{I}e_I^\lambda\biggr)
 =O\bigl((|S|N)^\lambda+m^\lambda\bigr),
\]
using that $\mathcal I$ has $N/2^p$ intervals of size $2^p$,
$(a+b)^\lambda\le2^\lambda(a^\lambda+b^\lambda)$, the geometric sum as
$\lambda>1$, and $\sum_Ie_I^\lambda\le(\sum_Ie_I)^\lambda\le m^\lambda$.
\end{itemize}
Together with the $O(n+m+n|S|)$ time of the reduction, the total is
$O(n+m\log n+(n|S|)^\lambda+m^\lambda)=O((m+n|S|)^\lambda)$, as
$|S|\ge1$ and $\lambda>1$.
\end{proof}

\section{Proofs for Dynamic Paths and Reachability}
\label{sec:dynamic-paths}

The incremental algorithm of Karczmarz, Mukherjee, and
Sankowski~\cite[Section~8.2]{KMS22} stores reachability trees of the
graph at the start of a phase of insertions and, for every later
insertion $e_i=a_ib_i$, simple paths to $a_i$ and from $b_i$; a query
$(v,w)$ concatenates the paths of the first insertion $i$ for which both
$v\leadsto a_i$ and $b_i\leadsto w$ exist~\cite[Lemmas~8.4
and~8.5]{KMS22}, and it finds $i$ by a scan of the insertions of the
phase. We derive \cref{thm:incremental-paths} from
the following lemma, which replaces the scan by queries to data
structures of \cref{def:interface} for blocks of $L$ insertions,
followed by a scan of the first block that contains $i$.

\begin{lemma}
\label{lem:incremental-path-transfer}
Let $\beta$ be an admissible saving, and let $1\le L\le\sqrt n$ and
$L\le B\le n$ be integers such that $L$ divides $B$. There is a
deterministic data structure that maintains a directed graph on the
vertex set $[n]$ under edge insertions, with initialization time
$n^{\omega+o(1)}$ and the following worst-case bounds on the word
RAM, where
$T_{\mathrm{qry}}=L+BL^{-2\beta}$ and
$T_{\mathrm{upd}}=nT_{\mathrm{qry}}+n^2L^{-1-2\beta}+\MM(n,B,n)/B$:
\begin{enumerate}[label=\textup{(\alph*)},ref=\textup{(\alph*)}]
\item an edge insertion takes $\tO(T_{\mathrm{upd}})$ time;
\item a query, given $v,w\in[n]$, lists in order the edges of a simple
$v\leadsto w$ path $P'$ in $\tO(T_{\mathrm{qry}})+O(|P'|)$ time, or
reports in $\tO(T_{\mathrm{qry}})$ time that no $v\leadsto w$ path
exists.
\end{enumerate}
\end{lemma}

\begin{proof}
Let $G_t$ be the graph after $t$ insertions and $e_t=a_tb_t$ the edge
of insertion $t$. A vertex $w$ is \emph{reachable} from $v$ in a graph
if the graph has a $v\leadsto w$ path, possibly of length zero, and a
\emph{reachability tree} of a graph from $v$ is an out-tree rooted at
$v$, with edges of the graph, whose vertices are the vertices reachable
from $v$. For integers $a\le b$ let $(a,b]=\{a+1,\ldots,b\}$. 

For
$j\ge0$, \emph{phase}~$j$ consists of insertions $jB+1,\ldots,(j+1)B$,
and for $k\ge1$, the $k$-th \emph{block} is $J_k=((k-1)L,kL]$. For
$t\ge0$ put $s(t)=B\max\{0,\lfloor t/B\rfloor-1\}$,
$K_t=\{k\ge1:s(t)<kL\le t-L\}$, and
$R_t=(\max\{s(t),L\lfloor t/L\rfloor-L\},t]$; after insertion $t$,
$G_{s(t)}$ is the \emph{base graph}. 

Observe that, as $L$ divides $s(t)$, the
interval $(s(t),t]$ is the disjoint union of the blocks $J_k$,
$k\in K_t$, and of $R_t$, every index of $J_k$ precedes every index of
$J_{k'}$ for $k<k'$ and every index of $R_t$, and, as $t-s(t)<2B$,
$|K_t|<2B/L$ and $|R_t|<2L$. Paths are represented, as
in~\cite[Section~8.2]{KMS22}, by purely functional catenable
deques~\cite{KT99} of their edges: appending an edge at either end,
concatenating two deques, and removing the first edge each take $O(1)$
worst-case time and return a new deque without changing their
arguments. The symbol $\bot$ stands for no deque. 

Let $\mathcal D$ be the following data structure for
$U\in\{0,1\}^{n\times L}$ and $V\in\{0,1\}^{L\times n}$. Cutting $U$
into bands of at most $L^2$ rows and $V$ into bands of at most $L^2$
columns gives $\lceil n/L^2\rceil^2$ instances of \cref{def:interface}
for Boolean matrices with $N=L^2$ and $D=L\le\lceil\sqrt N\rceil$, as
in \cref{sec:dynamic-inverse}, and $(U\odot V)_{vw}=1$ exactly when
$(UV)_{vw}>0$; so $\mathcal D$ is built in time $P=\tO(n^2L^{-2\beta})$
and returns any entry of $U\odot V$, chosen adaptively, in time
$Q=\tO(L^{1-2\beta})$, with $Q\ge1$. Up to polylogarithmic factors,
$T_{\mathrm{qry}}=L+(B/L)Q$ and
$T_{\mathrm{upd}}=nT_{\mathrm{qry}}+P/L+\MM(n,B,n)/B$, and below we
bound the operations by these expressions.

\proofparagraph{Algorithm}
After insertion $t$, the algorithm stores the following data.
\begin{itemize}
\item For every $v\in[n]$, a reachability tree $T_v$ of the base graph
$G_{s(t)}$ from $v$, and for every $w\in[n]$, the deque $\tau_{v,w}$ of
the $v\leadsto w$ path in $T_v$ if $w\in T_v$, and $\tau_{v,w}=\bot$
otherwise.
\item For every $i\in(s(t),t]$ and $v,w\in[n]$, the edge $e_i$, deques
$\lambda_{v,i}$ and $\rho_{i,w}$ or $\bot$, and the matrices
$U\in\{0,1\}^{[n]\times(s(t),t]}$ and
$V\in\{0,1\}^{(s(t),t]\times[n]}$ with
$U_{v,i}=[\lambda_{v,i}\ne\bot]$ and $V_{i,w}=[\rho_{i,w}\ne\bot]$.
\item For every $k\in K_t$, the data structure $\mathcal I_k$, which is
$\mathcal D$ built for $U_k=U_{*,J_k}$ and $V_k=V_{J_k,*}$.
\end{itemize}
As $t-s(t)<2B$, these data are stored in arrays indexed by $i\bmod2B$
and $k\bmod(2B/L)$, and the entries for $i\le s(t)$ are discarded.
It runs the following steps.
\begin{enumerate}[label=\arabic*.,ref=\arabic*]
\item\label[step]{it:ip-init} \emph{Initialization.} Compute the trees
$T_v$ of $G_0$ by~\cite[Lemma~8.1]{KMS22}, applied to the graph on
$[n]$ without edges, whose reachability trees are single vertices, and
to $E^+=E(G_0)$. For every $v\in[n]$, set $\tau_{v,v}$ to the empty
deque, then, for the other vertices $w$ of $T_v$ in order of depth,
set $\tau_{v,w}$ to $\tau_{v,z}$ with the edge $zw$ appended, where $z$
is the parent of $w$ in $T_v$~\cite[Section~8.2]{KMS22}, and set
$\tau_{v,w}=\bot$ for $w\notin T_v$.
\item\label[step]{it:ip-query} \emph{Query $(v,w)$ after insertion
$t$.}
\begin{enumerate}[label=\textup{(\alph*)},ref=\theenumi(\alph*)]
\item\label[step]{it:ip-query-base} If $\tau_{v,w}\ne\bot$, return
$\tau_{v,w}$.
\item\label[step]{it:ip-query-search} Otherwise, query $\mathcal I_k$
for $(U_k\odot V_k)_{vw}$ for $k\in K_t$ in increasing order until an
answer is one. If some answer is one, let $J=J_k$ for the first such
$k$, and otherwise let $J=R_t$. Test the indices $i\in J$ in increasing
order for $U_{v,i}=V_{i,w}=1$, and let $i^*$ be the first that passes.
If none passes, report that no $v\leadsto w$ path exists.
\item\label[step]{it:ip-query-concat} Return
$\lambda_{v,i^*}\cdot e_{i^*}\cdot\rho_{i^*,w}$, the deque
$\lambda_{v,i^*}$ with $e_{i^*}$ appended, concatenated with
$\rho_{i^*,w}$.
\end{enumerate}
To list the path, the returned deque is emptied from the front.
\item\label[step]{it:ip-insert} \emph{Insertion $t$}, which inserts
$e_t=a_tb_t$.
\begin{enumerate}[label=\textup{(\alph*)},ref=\theenumi(\alph*)]
\item\label[step]{it:ip-paths} For every $v\in[n]$, answer the query
$(v,a_t)$ by \cref{it:ip-query} on the data after insertion $t-1$,
without listing the path, and set $\lambda_{v,t}$ to the returned deque,
or to $\bot$ if no path exists; likewise set $\rho_{t,w}$ by the query
$(b_t,w)$ for every $w\in[n]$. Set $U_{*,t}$ and $V_{t,*}$, and insert
$e_t$.
\item\label[step]{it:ip-index} Let $k=\lceil t/L\rceil-1$. If
$k\ge1$, run the next $\lceil P/L\rceil$ time steps of building
$\mathcal I_k$ for $U_k$ and $V_k$, which are complete after insertion
$kL<t$.
\item\label[step]{it:ip-trees} Let $j=\lceil t/B\rceil-1$. If $j\ge1$,
run the next $\lceil T_{\mathrm{tree}}/B\rceil$ time steps of computing
reachability trees $T'_v$ of $G_{jB}$ from all $v\in[n]$, from the
trees $T_v$ of $G_{(j-1)B}$ and $E^+=\{e_i:i\in((j-1)B,jB]\}$
by~\cite[Lemma~8.1]{KMS22}, and their deques $\tau'_{v,w}$ as in
\cref{it:ip-init}, where $T_{\mathrm{tree}}=\tO(\MM(n,B,n))$ bounds the
time of this computation. If $t=(j+1)B$, replace $T_v$ and $\tau_{v,w}$
by $T'_v$ and $\tau'_{v,w}$.
\end{enumerate}
\end{enumerate}

\proofparagraph{Correctness}
In \cref{it:ip-index}, the insertions $kL+1,\ldots,(k+1)L$ run at least
$P$ steps of building $\mathcal I_k$, so $\mathcal I_k$ is complete
after insertion $t$ for all $k$ with $kL\le t-L$. In
\cref{it:ip-trees}, the insertions of phase~$j$ run at least
$T_{\mathrm{tree}}$ steps of computing $T'_v$, during which the base
graph is $G_{(j-1)B}$, as $s(t)=(j-1)B$ for $jB\le t<(j+1)B$; also,
$s((j+1)B)=jB$, $G_{(j-1)B}\cup E^+=G_{jB}$, and the edges of $E^+$
have at most $B$ distinct heads, as~\cite[Lemma~8.1]{KMS22} requires.
So, after insertion $t$, the stored data are as stated. We show by
induction on $t$ that, after insertion $t$, every query is answered
correctly and, for all $i\in(s(t),t]$ and $v,w\in[n]$,
\begin{equation}\label{eq:ip-invariant}
 U_{v,i}=[\text{$a_i$ is reachable from $v$ in $G_{i-1}$}],\qquad
 V_{i,w}=[\text{$w$ is reachable from $b_i$ in $G_{i-1}$}],
\end{equation}
and that $\lambda_{v,i}$ represents a simple $v\leadsto a_i$ path in
$G_{i-1}$ if $U_{v,i}=1$, and $\rho_{i,w}$ a simple $b_i\leadsto w$
path in $G_{i-1}$ if $V_{i,w}=1$. By the induction hypothesis, the
queries of \cref{it:ip-paths} in insertion $t$ are correct for
$G_{t-1}$, which gives this for $i=t$; for $i<t$ it holds by the
induction hypothesis. Now fix $t$, put $s=s(t)$, and consider a query $(v,w)$. If
$\tau_{v,w}\ne\bot$, then $\tau_{v,w}$ represents a simple path in
$G_s\subseteq G_t$. Otherwise, $w$ is not reachable from $v$ in $G_s$,
and, for $s\le t'\le t$,
\begin{equation}\label{eq:ip-witness}
 \text{$w$ is reachable from $v$ in $G_{t'}$}
 \iff
 U_{v,i}=V_{i,w}=1\ \text{for some }i\in(s,t'].
\end{equation}
For $t'=s$, both sides are false. For $t'>s$, \eqref{eq:ip-witness}
is the first statement of~\cite[Lemma~8.5]{KMS22} for the phase that starts with the graph
$G_s$ and inserts $e_{s+1},\ldots,e_{t'}$: its hypothesis $l_{v,w}\ge1$
states that $w$ is not reachable from $v$ in $G_s$, and its conditions
$l_{v,a_i}<i-s$ and $l_{b_i,w}<i-s$, that $a_i$ is reachable from $v$
and $w$ from $b_i$ in $G_{i-1}$, state $U_{v,i}=1$ and $V_{i,w}=1$
by~\eqref{eq:ip-invariant}.

By the properties of $K_t$ and $R_t$, and as $(U_k\odot V_k)_{vw}=1$
exactly when $U_{v,i}=V_{i,w}=1$ for some $i\in J_k$,
\cref{it:ip-query-search} finds the least $i^*\in(s,t]$ with
$U_{v,i^*}=V_{i^*,w}=1$ if one exists, and otherwise correctly reports
by~\eqref{eq:ip-witness} with $t'=t$ that no path exists. The deques
$\lambda_{v,i^*}$ and $\rho_{i^*,w}$ represent simple paths $\pi_1$
and $\pi_2$ in $G_{i^*-1}$ by~\eqref{eq:ip-invariant}, so
$\pi_1\cdot e_{i^*}\cdot\pi_2$ is a $v\leadsto w$ walk in $G_t$. As
in~\cite[Lemma~8.4]{KMS22}, if $\pi_1$ and $\pi_2$ had a common vertex
$x$, the $v\leadsto x$ part of $\pi_1$ and the $x\leadsto w$ part of
$\pi_2$ would show that $w$ is reachable from $v$ in $G_{i^*-1}$,
so~\eqref{eq:ip-witness} with $t'=i^*-1\ge s$ would give
$U_{v,i}=V_{i,w}=1$ for some $i<i^*$ in $(s,t]$, contradicting the
choice of $i^*$. So $\pi_1$ and $\pi_2$ are vertex-disjoint, and the
returned path is simple.

\proofparagraph{Running time}
\begin{itemize}
\item \emph{\Cref{it:ip-init}.} \cite[Lemma~8.1]{KMS22} with
$E^+=E(G_0)$ takes $\tO(\MM(n,n,n))=n^{\omega+o(1)}$ time, and the
deques take $O(n^2)$ time, one append each.
\item \emph{\Cref{it:ip-query}.} \Cref{it:ip-query-base,it:ip-query-concat}
take $O(1)$ time, and \cref{it:ip-query-search} makes $|K_t|<2B/L$
queries, in time $Q$ each, and at most $\max\{L,|R_t|\}<2L$ tests, in
$O(1)$ time each. So a query takes $O(T_{\mathrm{qry}})$ time, as
$Q\ge1$, and listing $P'$ takes $O(|P'|)$ further time.
\item \emph{\Cref{it:ip-insert}.} \Cref{it:ip-paths} answers $2n$
queries and sets $U_{*,t}$ and $V_{t,*}$ in $O(nT_{\mathrm{qry}})$
time, and \cref{it:ip-index} takes $\lceil P/L\rceil$ time. For a set
$E^+$ of edges with at most $B$ distinct heads, the proof
of~\cite[Lemma~8.1]{KMS22} takes $O(n^2)$ time and Boolean products,
with witnesses~\cite{AGMN92,GILPU21}, of matrices with at most $n$ rows
and columns and inner dimension at most $B$, so
$T_{\mathrm{tree}}=\tO(\MM(n,B,n))$, as $\MM(n,B,n)\ge n^2$, and
\cref{it:ip-trees} takes $\tO(\MM(n,B,n)/B)$ time, with $O(1)$ time
for the replacement by exchanging pointers. So an insertion takes
$\tO(T_{\mathrm{upd}})$ time.\qedhere
\end{itemize}
\end{proof}

With $L$ slightly below and $B$ slightly above $\sqrt n$, as for
\cref{thm:dynamic-inverse}, each of the $B/L$ queries to the data structure of \cref{def:interface}
costs polynomially less than $L$, and the recomputation of the trees costs
$\MM(n,B,n)/B=n^{3/2-\Omega(1)}$ per insertion with the bounds of~\cite{Uzn26,ABZ26}.

\incrementalpaths*

\begin{proof}
For $n$ below a suitable constant, every operation takes $O(1)$ time,
with a graph search for each query. Otherwise let $L$ and $B$ be
as in the proof of \cref{thm:dynamic-inverse}, so that $L$ divides $B$
and $L\le\sqrt n\le B\le n$, and apply
\cref{lem:incremental-path-transfer} with these $L$ and $B$. Its
$T_{\mathrm{qry}}$ and $T_{\mathrm{upd}}$ are the expressions of
\cref{lem:inverse-transfer}, so the bounds
$T_{\mathrm{qry}}=O(n^{1/2-\beta(1-\beta)/2})$ and
$T_{\mathrm{upd}}=O(n^{3/2-\beta(1-2\beta)/2})$ shown there hold, and
the lemma gives the theorem.
\end{proof}

\section{Proofs for Dynamic Shortest Paths}
\label{sec:dynamic-shortest-paths}

In this section, we derive
\cref{lem:dynamic-bounded-distances}, from which
\cref{thm:dynamic-approx-mssp} follows as described after its statement,
from the reduction of van den Brand and
Karczmarz~\cite[Appendix~A]{BK23}, with \cref{cor:inverse-ring} in place
of their Lemma~A.1 and with $h+1$ primes greater than $n$ in place of
their prime in $[n^h,2n^h]$.

For an integer $h\ge1$, write $d_G^h(s,t)=d_G(s,t)$ if
$d_G(s,t)\le h$, and $d_G^h(s,t)=\infty$ otherwise. For a prime $p$, $R_p=\mathbb F_p[x]/(x^{h+1})$ is the ring of
\cref{sec:dynamic-inverse}.

By \cref{cor:inverse-ring}, the inverse of $I-xA_G$ over $R_p$ is
maintained under edge updates within a factor $\tO(h)$ of the bounds of
\cref{thm:dynamic-inverse}, and entry $(s,t)$ of this
inverse over $R_p$ for $h+1$ primes $p$ greater than $n$, or, with high
probability, for a constant number of random
primes~\cite[Section~9]{BK23}, determines $d_G^h(s,t)$.

\begin{lemma}
\label{lem:dynamic-bounded-distances}
Let $\beta$ be an admissible saving, and set
$\xi=\beta(1-2\beta)/2$ and $\xi'=\beta(1-\beta)/2$. Let $G=(V,E)$ be a
directed unweighted graph with $n$ vertices that undergoes edge
insertions and deletions,
let $1\le h\le n$ be an integer, and let $\mathcal W\subseteq V\times V$ be
a set of pairs, given initially, that undergoes insertions and removals
of pairs. Using the bounds~\eqref{eq:U} of~\cite{Uzn26}, there is a deterministic data structure that maintains
$d_G^h(s,t)$ for all $(s,t)\in\mathcal W$, with initialization time
$h^2n^{\omega+o(1)}$ and the following worst-case bounds on the word
RAM:
\begin{enumerate}[label=\textup{(\alph*)},ref=\textup{(\alph*)}]
\item an edge insertion or deletion takes
$\tO(h^2(n^{3/2-\xi}+|\mathcal W|))$ time;
\item adding a pair to $\mathcal W$ takes $\tO(h^2n^{1/2-\xi'})$ time;
\item removing a pair from $\mathcal W$, or returning $d_G^h(s,t)$ for
$(s,t)\in\mathcal W$, takes $O(1)$ time.
\end{enumerate}
There is also a randomized version with $h$ in place of $h^2$ in
these bounds, correct with high probability throughout any
polynomial-length, possibly adaptive, sequence of operations.
\end{lemma}

\begin{proof}
For $n$ below a suitable constant, every operation takes $O(1)$ time,
by recomputing all distances; otherwise let $V=[n]$, let $A=A_G$ be
the adjacency matrix of the current graph, and put $M=I-xA$. For
$j\ge0$, $(A^j)_{st}$ is the number of $s\leadsto t$ walks with $j$
edges, an integer in $[0,n^h]$ for $j\le h$, and, as a shortest walk is
a path, $d_G^h(s,t)=\min\{j\in\{0,\ldots,h\}:(A^j)_{st}\ne0\}$ with
$\min\varnothing=\infty$. For every prime $p$, in $R_p^{n\times n}$,
$M\sum_{j=0}^hA^jx^j=I-x^{h+1}A^{h+1}=I$, so
\begin{equation}\label{eq:dynamic-distance-series}
 Z=M^{-1}=\sum_{j=0}^hA^jx^j\qquad\text{in }R_p^{n\times n},
\end{equation}
and coefficient $j$ of $Z_{st}$ is $(A^j)_{st}\bmod p$. Inserting an
absent edge $(a,b)$ adds $-x$ to the entry $(a,b)$ of $M$, and deleting
a present one adds $x$; other updates are ignored. 

For $\lambda\in\{x,-x\}$, the constant term of $1+\lambda(X_{t-1})_{ji}$
in~\eqref{eq:inverse-correction} is one, so it is a unit of $R_p$,
and \cref{cor:inverse-ring} applies to $M$ over $R_p$ under edge
updates, with the inverse $X_0=M^{-1}$ computed by the Newton iteration
$Y\leftarrow Y(2I-MY)\bmod x^{2\ell}$, starting from $Y=I$ and $\ell=1$
and doubling $\ell$, for which $I-MY_{\mathrm{new}}=(I-MY)^2$.

The deterministic version uses the $r=h+1$ least primes
$p_1<\cdots<p_r$ greater than $n$, so that $p_1\cdots p_r>n^h$. The
randomized version uses a constant number $r$ of primes
$p_1,\ldots,p_r$, chosen below, drawn independently and uniformly from
the primes in $(n^2,2n^2]$. In both cases $p_i\le2n^2$, by the prime
number theorem for the deterministic version, and the primes are found
by the sieve of Eratosthenes up to $2n^2$. For $i\in[r]$, write
$Z^{(i)}$ for $Z$ over $R_{p_i}$, and for $(s,t)\in\mathcal W$ let
$\delta(s,t)$ be the least $j\in\{0,\ldots,h\}$ such that coefficient
$j$ of $Z^{(i)}_{st}$ is nonzero for some $i\in[r]$, and
$\delta(s,t)=\infty$ if there is none.

\proofparagraph{Algorithm}
For $i\in[r]$, let $\mathcal S_i$ be the data structure of
\cref{cor:inverse-ring} for $M$ over $R_{p_i}$, with the mask
$\mathcal W$ of \cref{cor:dynamic-inverse-mask} and with
$X_0=Z^{(i)}$. The structures
$\mathcal S_1,\ldots,\mathcal S_r$ share their mask: a doubly linked
list of \emph{records}, one for every $(s,t)\in\mathcal W$, which holds
$Z^{(1)}_{st},\ldots,Z^{(r)}_{st}$ and $\delta(s,t)$, and an array
indexed by $V\times V$ with a pointer to the record of every pair of
$\mathcal W$, where $\delta(s,t)$ is computed whenever the record of
$(s,t)$ is created or its entries change. An edge update is performed
in $\mathcal S_1,\ldots,\mathcal S_r$, which update the entries of all
records. Adding $(s,t)$ to $\mathcal W$ creates its record, with
$Z^{(i)}_{st}$ from a query to $\mathcal S_i$ for every $i\in[r]$;
removing it unlinks its record and
clears its pointer; the distance of $(s,t)\in\mathcal W$ is returned as
the stored $\delta(s,t)$.

\proofparagraph{Correctness}
By \cref{cor:inverse-ring}, after every operation the record of $(s,t)$ holds $Z^{(i)}_{st}$ for
the current graph, so by~\eqref{eq:dynamic-distance-series} the stored
$\delta(s,t)$ is the least $j\le h$ for which some $p_i$ does not divide
$(A^j)_{st}$. As $(A^j)_{st}=0$ for $j<d_G^h(s,t)$, the stored
$\delta(s,t)$ equals $d_G^h(s,t)$ unless $d_G^h(s,t)\le h$ and all
$p_i$ divide $N_{st}=(A^{d_G^h(s,t)})_{st}\in[1,n^h]$. In the
deterministic version, this cannot happen, as then $p_1\cdots p_r$
would divide $N_{st}$, but $p_1\cdots p_r>n^h\ge N_{st}$.

In the randomized version, we make precise the remark
of~\cite[Sections~3 and~9]{BK23}. The integer $N_{st}$ has at most $h/2$ prime
divisors greater than $n^2$, and $(n^2,2n^2]$ contains at least
$n^2/(4\ln n)$ primes by the prime number theorem, so a $p_i$ divides
$N_{st}$ with probability at most $2h\ln n/n^2\le n^{-1/2}$, and all of
them with probability at most $n^{-r/2}$. Let $c_0,c_1\ge1$ be
integers, and fix an adversary that makes at most $n^{c_0}$
operations, each chosen depending on the earlier returned distances and
on randomness independent of $p_1,\ldots,p_r$. In the run in which
every returned distance is $d_G^h(s,t)$, the graphs and sets
$\mathcal W$ are determined by the adversary alone, and the actual run
coincides with it until a stored $\delta(s,t)$ differs from
$d_G^h(s,t)$. So the actual run fails only if, after the initialization
or one of the at most $n^{c_0}$ operations of this run and for one of
the at most $n^2$ pairs of $\mathcal W$, all $p_i$ divide $N_{st}$,
which has probability at most $n^{c_0+3-r/2}\le n^{-c_1}$ for
$r=2(c_0+c_1+3)$.

\proofparagraph{Running time}
By \cref{cor:inverse-ring}, a query to $\mathcal S_i$ takes
$\tO(hn^{1/2-\xi'})$ time, and an update
$\tO(h(n^{3/2-\xi}+|\mathcal W|))$ time, where $\tO(h|\mathcal W|)$ is
for the mask. As $\delta(s,t)$ is
computed from $r(h+1)$ coefficients, an edge update takes
$\tO(rh(n^{3/2-\xi}+|\mathcal W|))$ time, adding a pair
$\tO(rhn^{1/2-\xi'})$ time, and
removing a pair or returning a distance $O(1)$ time. The
initialization takes $O(n^2\log\log n)$ time for the sieve,
$rhn^{\omega+o(1)}$ time for the $r$ Newton iterations, each with
$O(\log h)$ products of $n\times n$ matrices over $R_{p_i}$
by~\cref{lem:truncated-arithmetic}\ref{it:dsp-products}, and
$O(rhn^2)$ time for the records. With $r=h+1$ in the deterministic and
$r=O(1)$ in the randomized version, this gives the stated bounds.
\end{proof}

\section{Proofs for Spanners}
\label{sec:spanners}

This section proves our two spanner results: \cref{lem:truncated-spanner},
an additive-two spanner for the pairs at distance at most $K-2$, built
with breadth-first searches of depth $K$, and \cref{thm:full-spanner},
the additive-two spanner for all pairs. The proof of
\cref{thm:full-spanner} reuses the proof of \cref{lem:truncated-spanner},
with the distances from the centers computed by
\cref{thm:mssp-from-decomposition} instead of by searches, and the
proof of \cref{thm:dense-distance-parameters} in \cref{sec:diameter}
uses \cref{lem:truncated-spanner} directly. In this section,
$I\in\{0,1\}^{V\times V}$ is the identity matrix.

Both constructions build on the additive-two spanner of Aingworth,
Chekuri, Indyk, and Motwani~\cite{ACIM99}, which keeps the edges at
vertices of low degree and a breadth-first search tree from each of
$\tO(\sqrt n)$ vertices that dominate the vertices of high degree;
see~\cite{Elk05,DGPV09,TZ24,LL24,Qi25,CL26} for further additive and
near-additive spanners. Knudsen~\cite[Theorem~5]{Knu17} constructs such
a spanner with $O(n^{3/2})$ edges in $O(n^2)$ time, and
\cref{it:ts-clusters,it:ts-classes} of the proof of
\cref{lem:truncated-spanner} are a variant of his
clustering~\cite[Lemmas~2--4 and Theorem~5]{Knu17}, in which all steps
but the searches from the centers of the clusters take $\tO(m+n)$ time.
We group the centers of clusters of similar sizes into $O(\log n)$
classes; one step of the searches from the centers $S_r$ of a class
multiplies a dense $|S_r|\times n$ matrix with a sparse matrix with
$O(n^2/|S_r|)$ nonzero entries, which the following lemma computes by
\cref{def:interface}\ref{it:interface-transposed}.

\begin{lemma}
\label{lem:unbalanced}
Let $\beta$ be an admissible saving, and fix
$0<\gamma\le1$. Using the bounds~\eqref{eq:U} of~\cite{Uzn26}, there
is a deterministic algorithm that, given integer matrices with entries bounded by
$n^{O(1)}$ in absolute value, $A$ of size $D\times n$ with
$n^{\gamma/2}<D\le\lceil\sqrt n\rceil$ in dense and $B$ of size
$n\times n$ with $\nnz(B)=O(n^2/D)$ in sparse representation, computes
$AB$ in $\tO_\gamma(n^2D^{-2\beta})$ time.
\end{lemma}

\begin{proof}
Split $[n]$ into $\lceil n/D^2\rceil$ intervals of at most $D^2$
indices, and the nonzero entries of each block $B_{J,K}$, for intervals
$J$ and $K$, into sets of at most $D^3$ entries; as $D^2\le4n$, there
are at most $\lceil n/D^2\rceil^2+\nnz(B)/D^3=O(n^2/D^4)$ sets. For
each set, with $B'$ the matrix that agrees with $B_{J,K}$ on it and is
zero elsewhere, add $A_{*,J}B'$ to $(AB)_{*,K}$, computed by
\cref{def:interface}\ref{it:interface-transposed} with $D^2$ in place of $n$ after padding
$A_{*,J}$ to $D\times D^2$ and $B'$ to $D^2\times D^2$ with zeros, in
$\tO(D^{4-2\beta})$ time; entries of size $n^{O(1)}$ are of size
$D^{O_\gamma(1)}$, as $D>n^{\gamma/2}$. The total is
$\tO_\gamma(n^2D^{-2\beta})$.
\end{proof}

The truncated spanner keeps the edges that remain after the clustering
and a breadth-first search tree of depth $K$ from every center; for
the centers of a large class, these trees take $K$ products of
\cref{lem:unbalanced}.

\begin{lemma}
\label{lem:truncated-spanner}
Let $\beta$ be an admissible saving, and fix
$0<\gamma\le1$.
Using the bounds~\eqref{eq:U} of~\cite{Uzn26}, there is a deterministic algorithm that, given a connected undirected unweighted graph $G=(V,E)$ with
$n\ge2$ vertices and $m\le n^{2-\gamma}$ edges and an integer
$2\le K\le n-1$, returns a subgraph $H_K$ of $G$ with $O(n^{3/2})$ edges
such that $d_{H_K}(u,v)$ is a $(1,2)$-approximation of $d_G(u,v)$ for
all $u,v\in V$ with $d_G(u,v)\le K-2$, and runs in
$O_\gamma(Kn^{2-c_\gamma})$ time, where $c_\gamma=\gamma\beta/2$.
\end{lemma}

\begin{proof}
Put $t=\lceil\sqrt n\rceil$. 

\proofparagraph{Algorithm}
The algorithm runs the following steps.
\begin{enumerate}[label=\arabic*.,ref=\arabic*]
\item\label[step]{it:ts-clusters} Put $G_0=G$.
For $i=1,2,\ldots$, we iteratively remove the edges incident to the closed neighborhood of a vertex of maximum degree in $G_{i-1}$ to create $G_{i} = (V,E_i)$, until the maximum degree of $G_{i-1}$ is less than $t$ or $G_{i-1}$ has no edges.
That is, let $u_i$ be a vertex of maximum degree in $G_{i-1}$, put
$C_i=N_{G_{i-1}}[u_i]$, and let $G_i=(V,E_i)$ arise from $G_{i-1}$ by
removing all edges incident to $C_i$; the vertices of $C_i$ stay, isolated.

Let $\ell$ be the number
of these $G_i$, and call $C_1,\ldots,C_\ell$ the \emph{clusters} and
$u_1,\ldots,u_\ell$ their \emph{centers}. 
Note that $E_i$ does not contain any edges incident to $C_1\cup\cdots\cup C_i$, so
the clusters are pairwise disjoint, since the vertices of
$C_i=N_{G_{i-1}}[u_i]$ are not isolated in $G_{i-1}$, and as
$G_i\subseteq G_{i-1}$, $t<|C_{i+1}|\le|C_i|$ for $i\in[\ell-1]$, so
$\ell t<\sum_{i\in[\ell]}|C_i|\le n$ and
$\ell\le n/t\le\sqrt n$. As $2|E_i|$ is at most $n$ times the maximum
degree of $G_i$, $|E_{i-1}|<n|C_i|$ for $i\in[\ell]$ and
$|E_\ell|<nt/2$.
\item\label[step]{it:ts-classes} We define the \emph{classes} as the nonempty
sets $\mathcal I_r=\{i\in[\ell]:2^r\le|C_i|<2^{r+1}\}$,
$0\le r\le\log_2n$; they partition $[\ell]$ into $O(\log n)$ sets of
consecutive indices. For a class $\mathcal I_r$, let
$i_r=\min\mathcal I_r$ be the index of the first cluster of that class, and let $S_r=\{u_i:i\in\mathcal I_r\}$ be the set of centers of that class. Moreover, set $L_r=G_{i_r-1}$
and let $A_{L_r}\in\{0,1\}^{V\times V}$ be the adjacency matrix of $L_r$.
Then $G_{i-1}\subseteq L_r$ for $i\in\mathcal I_r$, 
$|S_r|=|\mathcal I_r|\le\ell\le\sqrt n$, and
$|S_r||C_{i_r}|<2\sum_{i\in\mathcal I_r}|C_i|\le2n$, so
$|E(L_r)|<n|C_{i_r}|<2n^2/|S_r|$.
\item\label[step]{it:ts-forests} For every class $\mathcal I_r$, compute
breadth-first search trees $T_s$ of $L_r$ rooted at $s$ of depth $K$
for all $s\in S_r$ in parallel: by breadth-first search if
$|S_r|\le n^{\gamma/2}$, and otherwise by multiplying the Boolean matrix $X^r$ exactly $K$ times from
the right by $A_{L_r}+I$ with Boolean products~$\odot$,
where $X^{r}_{ss}=1$ for $s\in S_r$ and all other entries $0$.
Each Boolean product is the support of an integer product with entries at most $n$, which is computed by
\cref{lem:unbalanced} with $D=|S_r|$. Its
hypotheses hold:
$n^{\gamma/2}<|S_r|\le\lceil\sqrt n\rceil$ in this case and by
\cref{it:ts-classes}, and
$\nnz(A_{L_r}+I)\le2|E(L_r)|+n<4n^2/|S_r|+n=O(n^2/|S_r|)$ by
\cref{it:ts-classes}, as $|S_r|\le n$.
To obtain the parent of every vertex in these trees, we use the deterministic witness algorithm
of~\cite{AN96}, which replaces each such product by $\log^{O(1)}n$ products of the same form.

\item\label[step]{it:ts-output} Return
$H_K=\bigl(V,E_\ell\cup\bigcup_{i=1}^{\ell}T_{u_i}\bigr)$. Note that $|E(H_K)|<nt/2+n\ell=O(n^{3/2})$. 
\end{enumerate}

\proofparagraph{Correctness}
Let $u,v\in V$
with $d_G(u,v)\le K-2$, and let $P$ be a shortest $u$--$v$ path in
$G$. If $V(P)\cap C_i=\varnothing$ for all $i\in[\ell]$, then
$E(P)\subseteq E_\ell\subseteq E(H_K)$ and $d_{H_K}(u,v)=d_G(u,v)$.
Otherwise let $i=\min\{j\in[\ell]:C_j\cap V(P)\ne\varnothing\}$,
$w\in C_i\cap V(P)$, and $L_r=G_{i_r-1}$ for the class
$\mathcal I_r\ni i$. As $V(P)\cap C_j=\varnothing$ for $j\in[i-1]$ and
$w\in N_{G_{i-1}}[u_i]$, the edges of $P$ and, if $w\ne u_i$, the edge $\{u_i,w\}$ lie in
$E_{i-1}\subseteq E(L_r)$. Hence $d_{L_r}(u_i,u)+d_{L_r}(u_i,v)\le d_G(u,v)+2$
and $d_{L_r}(u_i,u),d_{L_r}(u_i,v)\le d_G(u,v)+1\le K-1$, and
$T_{u_i}$ contains a $u_i$--$u$ and a $u_i$--$v$ path of these
lengths, so $d_{H_K}(u,v)\le d_G(u,v)+2$.

\proofparagraph{Running time}
\begin{itemize}
\item \emph{\Cref{it:ts-clusters,it:ts-classes}.} These take
$\tO(m+n)$ time with a max-priority queue over the degrees in
$G_{i-1}$, as every removed edge decreases two keys by one; $E_\ell$ and
the $O(\log n)$ sets $E(L_r)$, with sorted adjacency lists, take
$\tO(m+n)$ time each.
\item \emph{\Cref{it:ts-forests}.} A class with $|S_r|\le n^{\gamma/2}$
takes $O(|S_r|(m+n))=O(n^{2-\gamma/2})$ time. Otherwise each of the
$K\log^{O(1)}n$ products of each of the $O(\log n)$ classes takes
$\tO_\gamma(n^{2-\gamma\beta})=\tO_\gamma(n^{2-2c_\gamma})$ time by
\cref{lem:unbalanced}, applied as in \cref{it:ts-forests}, and the
margin $c_\gamma$ absorbs the polylogarithmic factors.\qedhere
\end{itemize}
\end{proof}

Trees of full depth would take up to $n-1$ products. For a large class,
the proof of \cref{thm:full-spanner} instead computes the distances from
its centers by \cref{thm:mssp-from-decomposition}, which is
subquadratic as $L_r$ has fewer than $2n^2/|S_r|$ edges, and recovers
the trees from these distances by three products with
witnesses~\cite{AGMN92,AN96}; for a small class, breadth-first search
suffices, which is where the bound on $m$ enters.

\fullspanner*

\begin{proof}
Recall that $\xi=\beta\varepsilon/16$, and
put $\tau=4/5-\varepsilon/4$ and $\eta=\beta\varepsilon/8$.

\proofparagraph{Algorithm}
The algorithm runs \cref{it:ts-clusters,it:ts-classes,it:ts-output} of
the proof of \cref{lem:truncated-spanner}, with $H$ in place of $H_K$,
and replaces \cref{it:ts-forests} for every class $\mathcal I_r$, with $S_r$ and $L_r$ as
there, by the following steps.
\begin{enumerate}[label=3\alph*.,ref=3\alph*]
\item\label[step]{it:fs-distances} If $|S_r|\le n^{1/5+\varepsilon/2}$,
compute a breadth-first search tree $T_s$ of $L_r$ rooted at $s$ of
depth $n-1$ for every $s\in S_r$ by breadth-first search, and skip
\cref{it:fs-parents}. Otherwise compute $d_{L_r}(s,v)$ for every $(s,v) \in S_r\times V$ by
\cref{thm:mssp-from-decomposition}, applied to $L_r$ and $S_r$ with
$\eta$, $\varepsilon/4$, and $n^\tau$ in place of its parameters
$r$, $\delta$, and $Q$.
\item\label[step]{it:fs-parents} For $j\in\{0,1,2\}$, let
$Y^{(j)}\in\{0,1\}^{S_r\times V}$ have $Y^{(j)}_{sw}=1$ exactly when
$d_{L_r}(s,w)<\infty$ and $d_{L_r}(s,w)\equiv j\pmod3$, and compute
$Y^{(j)}\odot A_{L_r}$ with witnesses as in \cref{it:ts-forests} of the
proof of \cref{lem:truncated-spanner}. For $s\in S_r$, let
$T_s=\{\{v,\pi_s(v)\}:v\in V,\ 1\le d_{L_r}(s,v)<\infty\}$, where
$\pi_s(v)$ is the witness found for $(s,v)$ in $Y^{(j)}\odot A_{L_r}$ for
$j\in\{0,1,2\}$ with $j\equiv d_{L_r}(s,v)-1\pmod3$.
\end{enumerate}

\proofparagraph{Correctness}
In \cref{it:fs-parents}, $w=\pi_s(v)$ is a neighbor of $v$ in $L_r$, so
$|d_{L_r}(s,w)-d_{L_r}(s,v)|\le1$, and $d_{L_r}(s,w)\equiv d_{L_r}(s,v)-1\pmod3$ gives
$d_{L_r}(s,w)=d_{L_r}(s,v)-1$; the neighbor of $v$ on a shortest $s$--$v$ path
in $L_r$ is a witness. Hence every $T_s$ is a breadth-first search tree
of $L_r$ rooted at $s$ of depth $n-1$, and the correctness proof of
\cref{lem:truncated-spanner} applies with depth $n-1$ in place of $K$,
as finite distances in $L_r$ are at most $n-1$, and without the
restriction $d_G(u,v)\le K-2$.

\proofparagraph{Running time}
\Cref{it:ts-clusters,it:ts-classes,it:ts-output} take $\tO(m+n)$ time.
There are $O(\log n)$ classes, and by \cref{it:ts-classes} each has
$|S_r|\le\sqrt n$ and $|E(L_r)|<2n^2/|S_r|$.
\begin{itemize}
\item \emph{\Cref{it:fs-distances}.} If $|S_r|\le n^{1/5+\varepsilon/2}$,
the searches take $O(|S_r|(m+n))=O(n^{2-\varepsilon/2})$ time.
Otherwise $|E(L_r)|<2n^{9/5-\varepsilon/2}$, and
\cref{thm:mssp-from-decomposition} applies, as
$2\le|S_r|\le\sqrt n$ and $|S_r|Q>n^{1+\varepsilon/4}$. Its terms are
$T_{\mathrm{small}}=n^{1+\eta}Q^{5/4}=n^{2+\eta-5\varepsilon/16}$,
$T_{\mathrm{large}}\le3n^{2+\eta-\beta\varepsilon/2}$, as $|S_r||E(L_r)|<2n^2$,
and $T_\partial=n^{2-\eta+\eta^2/2}$. These exponents and
that of $|E(L_r)|$ are below $2-\xi=2-\eta/2$ by
fixed margins.
\item \emph{\Cref{it:fs-parents}.} As $|S_r|>n^{1/5+\varepsilon/2}$ and
$\nnz(A_{L_r})=O(n^2/|S_r|)$, each of the $\log^{O(1)}n$ products takes
$\tO(n^{2-2\beta/5})$ time by \cref{lem:unbalanced} with $D=|S_r|$
and $\gamma=2/5$, and $\xi<2\beta/5$.\qedhere
\end{itemize}
\end{proof}

\section{Proofs for Diameter, Radius, and Eccentricities}
\label{sec:diameter}

Recall that $e_G(v)=\max_{u\in V}d_G(u,v)$ is the eccentricity of $v$
and $\rad(G)=\min_{v\in V}e_G(v)$ the radius of $G$. For $v\in V$ and
nonempty $A\subseteq V$, $d_G(v,A)=\min_{a\in A}d_G(v,a)$.

In the line of work started by Aingworth, Chekuri, Indyk, and
Motwani~\cite{ACIM99}, the estimators of~\cite{RV13,CLRSTV14,CGR16}
search from $\tO(\sqrt n)$ vertices, which \cref{thm:mssp-sqrt} does in
subquadratic time for $m\le n^{3/2}$. We prove
\cref{thm:dense-distance-parameters} by running the same estimators on
the additive-two spanner of \cref{lem:truncated-spanner}, whose
$O(n^{3/2})$ edges bring \cref{thm:mssp-sqrt} back into play, as long
as the diameter is below its cutoff~$K$; for larger diameters, a
near-additive spanner~\cite{Elk05} and random landmarks suffice
(\cref{lem:spanner-landmarks}). This proof, like those of
\cref{thm:distance-parameters,thm:weighted-distance-parameters}, uses
the estimators in the following form from~\cite{KRQVW26}.

\begin{proposition}[{\cite[Algorithms~1 and~4, Theorems~3.1 and~6.1]{KRQVW26} with $k=2$}]
\label{prop:krqvw}
Let $G=(V,E)$ be a connected undirected graph with weights at most $W$, let
$\varnothing\ne A\subseteq V$, let $w$ maximize $d_G(w,A)$, put
$B={\{u\in V:d_G(w,u)<d_G(w,A)\}}$ and $X=A\cup B\cup\{w\}$, and let
\[
 \widetilde D=\max_{x\in X}e_G(x),\quad
 \widetilde R=\min_{x\in X}e_G(x),\quad
 \widetilde e(v)=\max\Bigl\{\max_{y\in A\cup\{w\}}d_G(v,y),\,
 \max_{x\in B}\bigl(e_G(x)-d_G(x,v)\bigr)\Bigr\}.
\]
Then $(2\diam(G)-W)/3\le\widetilde D\le\diam(G)$,
$\rad(G)\le\widetilde R\le(3\rad(G)+W)/2$, and
$(3e_G(v)-2W)/5\le\widetilde e(v)\le e_G(v)$ for all $v\in V$.
\end{proposition}

\begin{proof}[Proof sketch]
Kirkpatrick, Roditty, Qi, and Vassilevska Williams~\cite{KRQVW26} take $A$ to be a hitting set, but their proofs use only
that $w$ maximizes $d_G(w,A)$. We sketch the bound on $\widetilde e$,
whose written proof in~\cite{KRQVW26} is incomplete.
The upper bound follows from $e_G(x)\le e_G(v)+d_G(x,v)$. Let
$e=e_G(v)=d_G(v,\hat v)$ and $r=2(e+W)/5$. If $d_G(\hat v,y)\le r$ for
some $y\in A$, then $d_G(v,y)\ge e-r$. Otherwise $d_G(w,A)>r$, so $B$
contains every vertex within distance $r$ of $w$. If
$d_G(v,w)\ge e-r$, the term $y=w$ gives the bound. Otherwise the last
vertex $x$ with $d_G(w,x)\le r$ on a shortest $w$--$v$ path lies in
$B$ and has $d_G(x,v)<(e+W)/5$, so
$e_G(x)-d_G(x,v)\ge e-2d_G(x,v)>(3e-2W)/5$.
\end{proof}

We derive \cref{thm:dense-distance-parameters} from \cref{prop:krqvw},
\cref{lem:truncated-spanner}, \cref{thm:mssp-sqrt}, and the following
lemma, which handles large eccentricities: searches from random
landmarks in a sparse spanner $H_0$ with
$d_{H_0}\le\frac54d_G+O(1)$~\cite{Elk05} have additive errors that are
small relative to such eccentricities.

\begin{lemma}
\label{lem:spanner-landmarks}
Fix $0<\eta/2<\rho<1/3$. There are a constant $b_0\ge0$ and a
randomized algorithm that, given a connected undirected unweighted graph
$G=(V,E)$ with $n$ vertices and $m$ edges and an integer
$1\le r\le n$, returns $L(v)$ for all $v\in V$ such that, with high
probability, $\tfrac45(e_G(v)-r-b_0)\le L(v)\le e_G(v)$ for all
$v\in V$, and runs in $\tO(mn^\rho+n^{2+\eta}/r)$ time.
\end{lemma}

\begin{proof}
By~\cite[Theorem~2.15]{Elk05} with $\varepsilon=1/4$, there is a constant
$b_0\ge0$ such that a subgraph $H_0$ of $G$ with $O(n^{1+\eta})$ edges
and $d_{H_0}\le\frac54d_G+b_0$ is constructed in $O(mn^\rho)$ time, for
$n$ above a constant; for smaller $n$, put $H_0=G$. For a fixed $c>0$,
let $Y$ be the set of $\lceil(c+1)(n/r)\ln n\rceil$ independent
uniformly random vertices, and return
$L(v)=\frac45(\max_{y\in Y}d_{H_0}(y,v)-b_0)$, computed by breadth-first
search in $H_0$ from every $y\in Y$ in $\tO(n^{2+\eta}/r)$ time. As
$d_{H_0}\le\frac54d_G+b_0$, $L(v)\le e_G(v)$. As $G$ is connected and
$r\le n$, every set $B_u=\{x\in V:d_G(u,x)\le r\}$, $u\in V$, has at
least $r$ elements, so $Y\cap B_u\ne\varnothing$ for all $u\in V$ with
probability at least $1-n(1-r/n)^{|Y|}\ge1-n^{-c}$. Then, for $v\in V$ and $u\in V$ with
$d_G(u,v)=e_G(v)$, some $y\in Y$ has $d_G(u,y)\le r$, so
$d_{H_0}(y,v)\ge d_G(y,v)\ge e_G(v)-r$, which gives the lower bound.
\end{proof}

The eccentricity of a single vertex determines the diameter up to a
factor~$2$, and so decides which of the two approaches applies.

\densedistanceparameters*

\begin{proof}
Put $c_\gamma=\gamma\beta/2$, so that the saving of the theorem is
$\xi=c_\gamma/10$, and put $a=c_\gamma/4$, $r=\lceil n^a\rceil$,
$\eta=a/2$, and $\rho=\gamma/4$, so that $0<\eta/2<\rho<1/3$, let $b_0$
be the constant of \cref{lem:spanner-landmarks} for $\eta$ and $\rho$,
and put $b=r+b_0$ and $K=\lceil24b\rceil+2$. As $K\le24n^a+24b_0+27$,
$K\le n-1$ for $n$ above a constant depending on $\gamma$; for smaller
$n$, breadth-first search from every vertex takes $O_\gamma(1)$ time.
Let $D=\diam(G)$ and $R=\rad(G)$, and compute $e_G(v_0)$ for a fixed
$v_0\in V$ by breadth-first search in $O(m+n)$ time.

\proofparagraph{Algorithm}
\begin{enumerate}[label=\arabic*.,ref=\arabic*]
\item\label[step]{it:dd-small} If $e_G(v_0)\le12b$, construct $H=H_K$
by \cref{lem:truncated-spanner}. Select $X_H$ and $X_G$, the sets $X$
of \cref{prop:krqvw} for $H$ and for $G$, each for a set $A$ of
$\lceil3\sqrt n\ln n\rceil$ independent uniformly random vertices,
resampled until $|B|<\lceil\sqrt n\rceil$, with $w$ and $B$ found by
breadth-first search from $A$ and from $w$. Compute $d_H$ on $(X_H\cup X_G)\times V$ by
\cref{thm:mssp-sqrt}, applied to $H$ plus $N-n=O(n)$ isolated vertices,
where $N\ge n$ is the least integer with $|E(H)|\le N^{3/2}$, and to groups of at most
$\lceil\sqrt N\rceil$ sources. With $\widetilde D$ and $\widetilde e$ of
\cref{prop:krqvw} for $H$ and $X_H$, return $(3\widetilde D+1)/2$,
$(5\widetilde e(v)+2)/3$ for all $v\in V$, and $z\in X_G$ minimizing
$e_H(z)$.
\item\label[step]{it:dd-large} Otherwise compute $L$ by
\cref{lem:spanner-landmarks} and return $\frac32\max_{v\in V}L(v)$,
$\frac32L(v)$ for all $v\in V$, and $z\in V$ minimizing $L(z)$.
\end{enumerate}

\proofparagraph{Correctness}
By the triangle inequality,
\begin{equation}\label{eq:diameter-test}
 e_G(v_0)\le D\le2e_G(v_0),\qquad e_G(v)\ge D/2\quad(v\in V).
\end{equation}
In \cref{it:dd-small}, $D\le24b\le K-2$ by~\eqref{eq:diameter-test}, so
$d_G\le d_H\le d_G+2$ by \cref{lem:truncated-spanner}, as
$H\subseteq G$. Hence $H$ is connected, $e_G\le e_H\le e_G+2$, and
$D\le\diam(H)\le D+2$, so \cref{prop:krqvw} for $H$ and $W=1$ gives
$D\le\diam(H)\le(3\widetilde D+1)/2\le(3D+7)/2$ and
$e_G(v)\le e_H(v)\le(5\widetilde e(v)+2)/3\le(5e_G(v)+12)/3$, and
\cref{prop:krqvw} for $G$ and $W=1$ gives
$R\le e_G(z)\le e_H(z)\le\min_{x\in X_G}e_G(x)+2\le(3R+5)/2$.
In \cref{it:dd-large}, $e_G(v)\ge e_G(v_0)/2>6b$ for all $v\in V$
by~\eqref{eq:diameter-test}, so, with high probability,
$\frac23e_G(v)<\frac45(e_G(v)-b)\le L(v)\le e_G(v)$ for all $v\in V$.
Hence $D\le\frac32\max_vL(v)\le\frac32D$, and
$e_G(z)\le\frac32L(z)\le\frac32L(v)\le\frac32R$ for $v\in V$ with
$e_G(v)=R$.

\proofparagraph{Running time}
\begin{itemize}
\item \emph{\Cref{it:dd-small}.} As $K=O_\gamma(n^a)$ and
$c_\gamma=4a$, \cref{lem:truncated-spanner} takes
$O_\gamma(n^{2-3a})$ time. For $u\in V$, let $N_u$ be a set of
$\lceil\sqrt n\rceil$ vertices nearest to $u$. As
$(1-\lceil\sqrt n\rceil/n)^{\lceil3\sqrt n\ln n\rceil}\le n^{-3}$, a
sample $A$ satisfies $A\cap N_u\ne\varnothing$ for all $u\in V$ with
probability at least $1-n^{-2}$, and
then $B$ is contained in $N_w$ minus a farthest vertex of $N_w$, so
$|B|<\lceil\sqrt n\rceil$. Hence the selections take $\tO(m+n^{3/2})$
time with high probability, and $|X_H\cup X_G|=O(\sqrt n\log n)$, so \cref{thm:mssp-sqrt} runs on
$O(\log n)$ groups, in $O(n^{2-3\beta/10+\beta^2})$ time each with high
probability, and the estimators and $z$ take $\tO(n^{3/2})$ time.
\item \emph{\Cref{it:dd-large}.} As $m\le n^{2-\gamma}$ and $r\ge n^a$,
\cref{lem:spanner-landmarks} takes $\tO(n^{2-3\gamma/4}+n^{2-a/2})$ time.
\end{itemize}
The savings $\gamma$, $1/2$, $3a$, $3\beta/10-\beta^2\ge\beta/4>\beta/20$,
$3\gamma/4$, and $a/2=c_\gamma/8$ exceed $c_\gamma/10$ by fixed margins, as
$\beta\le1/50$ and $\gamma\le1$, which absorb the
polylogarithmic factors.
\end{proof}

\section{Proofs for Dynamic Spanners and Approximate Paths}
\label{sec:dynamic-spanners}

This section proves \cref{thm:dynamic-near-additive-spanner}: a
dynamic $(1+\varepsilon,n^{o(1)})$-spanner with $n^{1+o(1)}$ edges and
$O(n^{3/2-\xi})$ worst-case update time. We obtain it from the
construction of Bergamaschi, Henzinger, Probst Gutenberg, Vassilevska Williams, and Wein~\cite[Section~6]{BHGWW21}, whose
update time with the bounds of~\cite{Uzn26,ABZ26} is $n^{3/2+o(1)}$, by replacing its
bottleneck, a data structure for shortest paths of bounded length, with
\cref{lem:dynamic-short-paths} below, which rests on the dynamic inverse
of \cref{sec:dynamic-inverse}.

The construction of~\cite{BHGWW21} rebuilds the spanner after every update from a
hierarchy of sampled vertex sets $V=A_0\supseteq A_1\supseteq\cdots\supseteq A_k$:
it adds a dynamic $O(\log n)$-spanner $\tilde G$ of $G$ and shortest
paths between nearby active vertices of every level $i$, found by
breadth-first searches for $i$ below a switch level $\gamma$ and, for
$i\ge\gamma$, by queries to a data structure for shortest paths of
length at most a cutoff $h=n^{o(1)}$. That data structure finds
successors on shortest paths as witnesses of products $F(I-xA_G)^{-1}$
modulo $x^{h+1}$, where $F$ is $A_G$ with the columns outside a random
set replaced by zeros, by the witness isolation of
Seidel~\cite{Sei95}, as in~\cite[Section~5.3 and Lemmas~5.12
and~5.13]{BHGWW21}. \Cref{lem:dynamic-short-paths} maintains these
products by \cref{cor:inverse-ring} over truncated polynomials, as in
\cref{sec:dynamic-shortest-paths}, and the proof of
\cref{thm:dynamic-near-additive-spanner} runs the hierarchy with a
lower switch level $\gamma$. The spanner $\tilde G$
of~\cite[Theorem~6.3]{BHGWW21} has expected size and expected update
time; we use instead the dynamic spanner of Bernstein, Forster, and
Henzinger~\cite{BFH19}, whose update time is worst-case with high
probability.

Let $R_p=\mathbb F_p[x]/(x^{h+1})$ for a prime $p$, as in
\cref{sec:dynamic-inverse}, and write
$d_G^h(s,t)=d_G(s,t)$ if $d_G(s,t)\le h$, and $d_G^h(s,t)=\infty$
otherwise.

\begin{lemma}
\label{lem:dynamic-short-paths}
Let $\beta$ be an admissible saving, and set
$\xi=\beta(1-2\beta)/2$ and $\xi'=\beta(1-\beta)/2$. Let $G=(V,E)$ be a
directed unweighted graph with $n$ vertices that undergoes edge
insertions and deletions,
and let $1\le h\le n$ be an integer. Using the bounds~\eqref{eq:U} of~\cite{Uzn26}, there is a randomized data
structure with initialization time $hn^{\omega+o(1)}$ and the following
worst-case bounds on the word RAM:
\begin{enumerate}[label=\textup{(\alph*)},ref=\textup{(\alph*)}]
\item an edge insertion or deletion takes $\tO(hn^{3/2-\xi})$ time;
\item a distance query, given $s,t\in V$, returns $d_G^h(s,t)$ in
$\tO(hn^{1/2-\xi'})$ time;
\item a path query, given $s,t\in V$ with $d_G^h(s,t)<\infty$, lists
the vertices of a shortest $s\leadsto t$ path in $G$ in order in
$\tO(h^2n^{1/2-\xi'})$ time.
\end{enumerate}
For every polynomial-length sequence of edge updates fixed in advance,
with high probability all queries, which may be chosen adaptively, are
answered correctly.
\end{lemma}

\begin{proof}
Write $u=3/2-\xi$ and $q=1/2-\xi'$ for the exponents of the lemma. For
$n$ below a suitable constant, every operation takes $O(1)$ time, by
breadth-first searches; otherwise let $V=[n]$, let $A=A_G$ be the
adjacency matrix of the current graph, and put $M=I-xA$, so that
$Z=M^{-1}=\sum_{j=0}^hA^jx^j$ in $R_p^{n\times n}$ for every prime $p$
by~\eqref{eq:dynamic-distance-series}. For $C\subseteq V$, let $A^C$
be $A$ with the columns outside $C$ set to zero, and
\[
 \hat M^C=\begin{pmatrix}M&0\\-A^C&I\end{pmatrix},\qquad
 (\hat M^C)^{-1}=\begin{pmatrix}Z&0\\A^CZ&I\end{pmatrix}
 \qquad\text{in }R_p^{2n\times2n}.
\]
For $s,t\in V$ with $1\le d=d_G(s,t)\le h$, let $W_{st}\ne\varnothing$
be the set of \emph{successors} of $s$ toward $t$, the $v\in V$ with
$(s,v)\in E$ and $d_G(v,t)=d-1$. For an out-neighbor $v$ of $s$,
$(A^{d-1})_{vt}\ne0$ only if $d_G(v,t)\le d-1$, that is, as
$d\le1+d_G(v,t)$, only if $v\in W_{st}$. So coefficient $d-1$ of
$(A^CZ)_{st}$ is $N^C_{st}\bmod p$ for
\begin{equation}\label{eq:spl-witness-count}
 N^C_{st}=\sum_{v\in W_{st}\cap C}(A^{d-1})_{vt},
\end{equation}
where $(A^{d-1})_{vt}$, the number of shortest $v\leadsto t$ paths,
lies in $[1,n^h]$. Put $\mu=\lceil\log_2(n+1)\rceil$ and, for
$\ell\in[\mu]$, let $V_\ell$ be the set of $v\in V$ with
$\lfloor v/2^{\ell-1}\rfloor$ odd, so that
$v=\sum_{\ell:\,v\in V_\ell}2^{\ell-1}$.

Let $c_0,c_1\ge1$ be integers, fix a sequence of at most $n^{c_0}$ edge
updates, and put $r=2(c_0+c_1+3)$ and
$r'=\lceil(c_0+c_1+3)\log_{8/7}n\rceil$. The data structure draws primes
$p_1,\ldots,p_r$ independently and uniformly from the primes in
$(n^2,2n^2]$ and, independently, sets $C_{w,y}\subseteq V$ for
$(w,y)\in[\mu]\times[r']$, each containing every vertex independently
with probability $2^{-w}$. For $i\in[r]$, write $Z^{(i)}$ for $Z$ over
$R_{p_i}$, and define $\delta(s,t)$ for $s,t\in V$ as in the proof of
\cref{lem:dynamic-bounded-distances}.

\Cref{cor:inverse-ring} requires the denominators
$1+\lambda(X_{t-1})_{ji}$ in~\eqref{eq:inverse-correction} to be units
of $R_p$. The entry changes
of $\hat M^C$ below add $\lambda=\pm x$ to an entry $(a,b)$ or
$\lambda=\pm1$ to an entry $(n+a,b)$, with $a,b\in[n]$, so the matrix
stays of the form $\begin{psmallmatrix}M'&0\\-F&I\end{psmallmatrix}$
with $M'\equiv I\pmod x$, so $M'$ is invertible over $R_p$, and its inverse
$X_{t-1}=\begin{psmallmatrix}M'^{-1}&0\\FM'^{-1}&I\end{psmallmatrix}$
has $(X_{t-1})_{b,n+a}=0$. So the denominators are
$1\pm x(X_{t-1})_{ba}$ and $1$, units of $R_p$. For $i\in[r]$ and
$(w,y,\ell)\in[\mu]\times[r']\times[\mu]$, let
$\mathcal S_{i,w,y,\ell}$ be the data structure of
\cref{cor:inverse-ring} for $\hat M^C$ over $R_{p_i}$ with
$C=C_{w,y}\cap V_\ell$, for dimension $2n$.

\proofparagraph{Algorithm}
The algorithm stores $A$ and runs the following steps.
\begin{enumerate}[label=\arabic*.,ref=\arabic*]
\item\label[step]{it:spl-init} \emph{Initialization.} Find the primes
up to $2n^2$ with the sieve of Eratosthenes, and draw
$p_1,\ldots,p_r$ and the sets $C_{w,y}$. For every $i\in[r]$, compute
$Z^{(i)}$ by the Newton iteration of the proof of
\cref{lem:dynamic-bounded-distances}, and for every $(w,y,\ell)$ and
$C=C_{w,y}\cap V_\ell$, compute $A^CZ^{(i)}$ and initialize
$\mathcal S_{i,w,y,\ell}$ with $X_0=(\hat M^C)^{-1}$.
\item\label[step]{it:spl-update} \emph{Edge update.} For the insertion
of an absent edge $(a,b)$, set $A_{ab}=1$ and, in every
$\mathcal S_{i,w,y,\ell}$, add $-x$ to the entry $(a,b)$ of $\hat M^C$
and then, if $b\in C_{w,y}\cap V_\ell$, add $-1$ to its entry
$(n+a,b)$. The deletion of a present edge is symmetric, with $A_{ab}=0$
and $x$ and $1$ added. Other updates are ignored.
\item\label[step]{it:spl-distance} \emph{Distance query $(s,t)$.} For
every $i\in[r]$, obtain $Z^{(i)}_{st}$, the entry $(s,t)$ of
$(\hat M^C)^{-1}$, by a query to $\mathcal S_{i,1,1,1}$. Return
$\delta(s,t)$.
\item\label[step]{it:spl-successor} \emph{Successor search $(s,t)$},
for $d=\delta(s,t)\in[1,h]$. For every $(w,y)\in[\mu]\times[r']$,
obtain $(A^CZ^{(i)})_{st}$, the entry $(n+s,t)$ of $(\hat M^C)^{-1}$,
by a query to $\mathcal S_{i,w,y,\ell}$ for all $i\in[r]$ and
$\ell\in[\mu]$, let $b_\ell=1$ if coefficient $d-1$ of one of the $r$
answers for $\ell$ is nonzero and $b_\ell=0$ otherwise, and put
$v=\sum_{\ell=1}^\mu b_\ell2^{\ell-1}$. Return the first of these
$\mu r'$ vertices $v$ with $v\in V$, $A_{sv}=1$, and
$\delta(v,t)=d-1$, computed by \cref{it:spl-distance}; if there is
none, report failure.
\item\label[step]{it:spl-path} \emph{Path query $(s,t)$.} Put
$d=\delta(s,t)$ and $v_0=s$, let $v_j$ be the vertex returned by
\cref{it:spl-successor} for $(v_{j-1},t)$ for $j=1,\ldots,d$, and
return $v_0,\ldots,v_d$.
\end{enumerate}

\proofparagraph{Correctness}
By \cref{cor:inverse-ring}, the queries to
$\mathcal S_{i,w,y,\ell}$ return the entries of $(\hat M^C)^{-1}$ for
the current graph. Let $G_0,\ldots,G_T$, with $T\le n^{c_0}$, be the
graphs after the initialization and after every update, which the
fixed sequence determines, and consider the following events.
\begin{itemize}
\item $\mathcal E_1$: for all $\tau\in\{0,\ldots,T\}$ and $s,t\in V$
with $d=d_{G_\tau}(s,t)\le h$, some $p_i$ does not divide
$(A_{G_\tau}^d)_{st}$.
\item $\mathcal E_2$: for all $\tau\in\{0,\ldots,T\}$ and $s,t\in V$
with $1\le d_{G_\tau}(s,t)\le h$, the $w\in[\mu]$ with
$2^{w-1}\le|W_{st}|<2^w$ in $G_\tau$ has some $y\in[r']$ with
$|W_{st}\cap C_{w,y}|=1$.
\end{itemize}
Under $\mathcal E_1$, $\delta(s,t)=d_G^h(s,t)$ for all $s,t\in V$, as in
the proof of \cref{lem:dynamic-bounded-distances}, so
\cref{it:spl-distance} is correct. Under $\mathcal E_1$ and
$\mathcal E_2$, consider \cref{it:spl-successor} for $(s,t)$, with
$d=d_G(s,t)\in[1,h]$, and the pair $(w,y)$ of $\mathcal E_2$, with
$W_{st}\cap C_{w,y}=\{v\}$. By~\eqref{eq:spl-witness-count},
$N^C_{st}=[v\in V_\ell]\,(A^{d-1})_{vt}$ for $C=C_{w,y}\cap V_\ell$,
and some $p_i$ does not divide $(A^{d-1})_{vt}$ by $\mathcal E_1$, as
$d_G(v,t)=d-1$; so $b_\ell=[v\in V_\ell]$ for every $\ell$, and this
pair yields $v$, which passes the tests. Every vertex that passes them
is a successor of $s$ toward $t$, as $\delta=d_G^h$ under $\mathcal E_1$. So, by induction on $j$, the vertices
of \cref{it:spl-path} satisfy $\delta(v_{j-1},t)=d-j+1\ge1$ and
$v_j\in W_{v_{j-1}t}$, and $v_0,\ldots,v_d$ is a shortest
$s\leadsto t$ path.

The queries do not change $G_0,\ldots,G_T$. As in the proof of
\cref{lem:dynamic-bounded-distances}, each $p_i$ divides a fixed integer
in $[1,n^h]$ with probability at most $n^{-1/2}$, so $\mathcal E_1$
fails for given $(\tau,s,t)$ with probability at most $n^{-r/2}$. For
given $(\tau,s,t)$ with $m=|W_{st}|$ and $2^{w-1}\le m<2^w$, and every
$y$, $\Pr[|W_{st}\cap C_{w,y}|=1]=m2^{-w}(1-2^{-w})^{m-1}
\ge\frac12(1-2^{-w})^{2^w}\ge\frac18$, so $\mathcal E_2$ fails for
$(\tau,s,t)$ with probability at most $(7/8)^{r'}$. Both bounds are at
most $n^{-(c_0+c_1+3)}$, and there are at most $2n^{c_0+2}$ triples
$(\tau,s,t)$, so some query is answered incorrectly with probability at
most $4n^{-c_1-1}\le n^{-c_1}$.

\proofparagraph{Running time}
By \cref{cor:inverse-ring}, for dimension $2n$, an entry change of
$\mathcal S_{i,w,y,\ell}$ takes $\tO(hn^u)$
time and a query $\tO(hn^q)$ time, and there are
$r\mu^2r'=O(\log^3n)$ of these structures.
\begin{itemize}
\item \emph{\Cref{it:spl-init}.} The sieve takes $O(n^2\log\log n)$
time, and the $r$ Newton iterations and the $O(\log^3n)$ products
$A^CZ^{(i)}$ take $hn^{\omega+o(1)}$ time by
\cref{lem:truncated-arithmetic}\ref{it:dsp-products}.
\item \emph{\Cref{it:spl-update}.} At most two entry changes per
structure take $\tO(hn^u)$ time.
\item \emph{\Cref{it:spl-distance}.} The $r$ queries and computing
$\delta(s,t)$ take $\tO(hn^q)$ time.
\item \emph{\Cref{it:spl-successor}.} The $O(\log^3n)$ queries and
$\mu r'$ runs of \cref{it:spl-distance} take $\tO(hn^q)$ time.
\item \emph{\Cref{it:spl-path}.} One run of \cref{it:spl-distance} and
$d\le h$ runs of \cref{it:spl-successor} take $\tO(h^2n^q)$ time.
\qedhere
\end{itemize}
\end{proof}

The construction of~\cite[Section~6]{BHGWW21}, with
\cref{lem:dynamic-short-paths} for the levels from a switch level of
about $k/2$ on, gives \cref{thm:dynamic-near-additive-spanner}.

\dynamicnearadditivespanner*

\begin{proof}
Put $\eta=\beta(1-2\beta)/2$, the saving $\xi$ of
\cref{lem:dynamic-short-paths}, write $u=3/2-\eta$ and
$q=1/2-\beta(1-\beta)/2\le1/2-\eta$ for its exponents, and put
$a=1/2-\eta/3$, so that $\xi=\eta/4$. As
in~\cite[Section~6]{BHGWW21}, let $k=\lceil\sqrt{\log n}\rceil$,
$\varepsilon'=\varepsilon/(20(k+1))$, and
$b=\lceil\log n/\varepsilon'\rceil$, so that, for fixed $\varepsilon$,
$b=O(\log^{3/2}n)$, $b^{k+1}=2^{O(\sqrt{\log n}\log\log n)}=n^{o(1)}$,
and $n^{1/k}=n^{o(1)}$, and sample sets
$V=A_0\supseteq A_1\supseteq\cdots\supseteq A_k\supseteq A_{k+1}=\varnothing$,
where, for $j\in[k]$, every vertex is sampled for $A_j$ with
probability $\min\{1,cn^{-j/k}\ln n\}$ and then added to
$A_1,\ldots,A_j$, for a sufficiently large constant $c$, so that the
hitting arguments in the proof of~\cite[Claim~6.7]{BHGWW21} hold with
high probability after every update. Put
$\gamma=\lfloor ak\rfloor$ and $h=\lfloor b^{k+1}/(8\log n)\rfloor$. By
a Chernoff bound, $|A_\gamma|=O(kn^{1-\gamma/k}\log n)=n^{1-a+o(1)}$
with high probability, as $\gamma/k>a-1/k$.

\proofparagraph{Algorithm}
The algorithm maintains the data structure $\mathcal P$ of
\cref{lem:dynamic-short-paths} for $G$, with both orientations of every
edge, and with this $h$. It also maintains $\lceil c\log_2n\rceil$ independent copies
of the dynamic $(2k'-1)$-spanner of $G$
of~\cite[Theorem~1.4 and Corollary~3.7]{BFH19} for
$k'=\lceil\log n/\log\log n\rceil$, of expected size
$O(k'n^{1+1/k'}\log^7n\log\log n)=\tO(n)$, as $n^{1/k'}\le\log n$, and
with worst-case update
time $O(14^{k'/2}\log^3n)=n^{o(1)}$ with high probability against an
oblivious adversary; as $2k'-1\le\log n$, every copy has stretch at
most $\log n$. Let $\tilde G$ be a copy with the fewest edges. After
the initialization and after every update, the algorithm constructs $H$
as in~\cite[Section~6]{BHGWW21}: it determines the active vertices by
breadth-first searches in $\tilde G$ to depth $b^i$ from the active
vertices of $A_i\setminus A_{i+1}$, for $i=k,\ldots,0$, adds the edges
of $\tilde G$ to $H$, and, for every $i\in\{0,\ldots,k\}$ and all
active $a,a'\in A_i\setminus A_{i+1}$ with
$d_G(a,a')\le b^{i+1}/(8\log n)$, adds a shortest $a\leadsto a'$ path in
$G$ to $H$. For $i<\gamma$, these paths are found by a breadth-first
search in $G$ to depth $b^{i+1}/(8\log n)$ from every active vertex of
$A_i\setminus A_{i+1}$; for $i\ge\gamma$, by a distance query to
$\mathcal P$ for every such pair and, if
$d_G^h(a,a')\le b^{i+1}/(8\log n)$, a path query.

\proofparagraph{Correctness}
By Markov's inequality, after a given update, each copy has at most
twice its expected size with probability at least $1/2$, so $\tilde G$
has $\tO(n)$ edges except with probability at most $n^{-c}$, and, by a
union bound, with high probability after every update. The random
choices of the sets $A_j$, of $\tilde G$, and of $\mathcal P$ are
independent, and the updates are fixed in advance. So, by
\cref{lem:dynamic-short-paths}, with high probability all queries to
$\mathcal P$ are answered correctly, and then $H$ contains the paths
of~\cite[Section~6]{BHGWW21}, as distances are integers and
$b^{i+1}/(8\log n)<h+1$ for $i\le k$. The proofs
of~\cite[Lemma~6.5 and Claim~6.7]{BHGWW21} use of $\tilde G$ only that
it is a subgraph of $G$ with stretch at most $\log n$ that is
independent of the sets $A_j$, and do not involve $\gamma$. By them,
$H\subseteq G$ satisfies
$d_G(s,t)\le d_H(s,t)\le(1+\varepsilon)d_G(s,t)+b^{k+1}$, and, with
high probability after every update
\begin{itemize}
\item every $v\in V$ and level $i$ have $O(n^{1/k}\log n)$ active
vertices of $A_i\setminus A_{i+1}$ within distance $b^{i+1}/8$ from $v$
in $\tilde G$, and
\item every active $a\in A_i\setminus A_{i+1}$ has at most
$n^{(i+1)/k}$ vertices within distance $b^{i+1}/8$ from $a$ in
$\tilde G$.
\end{itemize}
Then $H$ has $\tO(n^{1+1/k}b^{k+1})=n^{1+o(1)}$
edges~\cite[Section~6]{BHGWW21}.

\proofparagraph{Running time}
With high probability, by the two properties above, an update takes
the following time.
\begin{itemize}
\item \emph{Data structures.} The copies of the spanner take $n^{o(1)}$
time, and $\mathcal P$, by two directed edge updates,
$\tO(hn^u)=n^{u+o(1)}$ time.
\item \emph{Active vertices and $\tilde G$.} As $b^i\le b^{i+1}/8$,
by the first property, every vertex is reached by
$O(kn^{1/k}\log n)$ of the searches in $\tilde G$, so these take
$\tO(kn^{1/k}|E(\tilde G)|)=n^{1+o(1)}$ time.
\item \emph{Levels $i<\gamma$.} As $\tilde G$ has stretch at most
$\log n$, a search from $a$ reaches $v$ only if $a$ is within distance
$b^{i+1}/8$ from $v$ in $\tilde G$, so every vertex is reached by
$O(n^{1/k}\log n)$ searches of level $i$. A search from $a$ scans only
the edges of vertices at depth below $\lfloor b^{i+1}/(8\log n)\rfloor$,
whose neighbors are within distance $b^{i+1}/(8\log n)$ from $a$ in
$G$, hence within $b^{i+1}/8$ in $\tilde G$, so these vertices have
degree at most $n^{(i+1)/k}\le n^{\gamma/k}\le n^a$ by the second
property. So these searches take $\tO(kn^{1+1/k+a})=n^{1+a+o(1)}$ time.
\item \emph{Levels $i\ge\gamma$.} At most $|A_\gamma|^2=n^{2-2a+o(1)}$
pairs, each with a distance query and at most one path query, in
$\tO(h^2n^q)$ time, take $n^{2-2a+q+o(1)}$ time.
\end{itemize}
As $u<1+a=3/2-\eta/3$ and $2-2a+q\le3/2-\eta/3$, an update takes
$n^{\max\{u,1+a,2-2a+q\}+o(1)}=n^{3/2-\eta/3+o(1)}=O(n^{3/2-\xi})$
time. The initialization of $\mathcal P$ takes
$hn^{\omega+o(1)}=n^{\omega+o(1)}$ time, inserting the edges of $G$
into the copies takes $n^{2+o(1)}$ time, and the first construction of
$H$ takes the time of an update.
\end{proof}

\bibliographystyle{alpha}
\nocite{PaghWeb}
\bibliography{stoc-references}
\end{document}